\pdfoutput=1
\documentclass[11pt]{article}
\usepackage[margin=1in]{geometry}
\usepackage{amsmath,amssymb,amsthm,mathtools}
\usepackage{booktabs}
\usepackage{array}
\usepackage{graphicx}
\usepackage[round]{natbib}
\usepackage[hidelinks]{hyperref}
\usepackage[capitalise]{cleveref}

\newtheorem{theorem}{Theorem}
\newtheorem{proposition}{Proposition}
\newtheorem{corollary}{Corollary}
\newtheorem{lemma}{Lemma}[section]

\theoremstyle{definition}
\newtheorem{definition}{Definition}
\newtheorem{assumption}{Assumption}
\theoremstyle{remark}
\newtheorem{remark}{Remark}[section]
\crefname{theorem}{Theorem}{Theorems}
\crefname{proposition}{Proposition}{Propositions}
\crefname{lemma}{Lemma}{Lemmas}
\crefname{corollary}{Corollary}{Corollaries}
\crefname{conjecture}{Conjecture}{Conjectures}
\crefname{definition}{Definition}{Definitions}
\crefname{assumption}{Assumption}{Assumptions}
\crefname{remark}{Remark}{Remarks}
\crefname{appendix}{Appendix}{Appendices}
\crefname{subappendix}{Appendix}{Appendices}

\newcommand{\R}{\mathbb{R}}
\newcommand{\Prob}{\mathbb{P}}
\newcommand{\E}{\mathbb{E}}
\newcommand{\Mset}{\mathcal{M}}
\newcommand{\Nset}{\mathcal{N}}
\newcommand{\thnu}{\theta_{\nu}}
\newcommand{\Fm}{F^{-}}
\newcommand{\chat}{\widehat{c}}

\newcommand{\Bin}{\mathrm{Bin}}

\newcommand{\dtv}{d_{\mathrm{TV}}}

\newcommand{\ind}{\mathbf{1}}

\newcommand{\Smax}[1][]{S^{#1}_{\max}}

\newcommand{\Pcl}{\mathcal P}

\newcommand{\sa}{\sigma_\alpha}

\title{Naive and honest critical values for simulation-based tests\\ with nuisance parameters}
\author{Ruiqi Zhao\\[2pt]
{\normalsize School of Data Science, The Chinese University of Hong Kong, Shenzhen}\\
{\normalsize\texttt{124090916@link.cuhk.edu.cn}}}
\date{}

\begin{document}
\maketitle

\begin{abstract}
Simulation-based tests with nuisance parameters are often calibrated by estimating the null quantile of a statistic locally from a library of simulations and maximizing it over the nuisance space. We study this step at a finite simulation budget $B$ and ask for validity with high probability over calibrations. For kernel-weighted and nearest-neighbour quantiles on evaluation lattices whose spacing is proportional to the bandwidth, the rescaled size error of this naive critical value converges, conditionally on the design, to the maximum of a Gaussian field with parabolic drift, and every bandwidth of the mean-squared-error order violates the level with probability bounded away from zero. At a least favourable point on the boundary, a bandwidth of the interior order violates it with probability tending to one; only $k=o(B^{2/(d+2)})$ neighbours are safe at interior, vertex and face points of the types we treat. At every budget, the probability of violation is a Gaussian orthant probability up to an error that vanishes when $k/\log^5(NB)\to\infty$, for $N$ evaluation points. Calibration that is valid with high probability uniformly over a class has an instance-dependent price, with lower and upper bounds that share their integrand; an adaptive tree pays it up to constants, non-adaptive designs cannot on peaked instances, and under a declared curvature it is parametric at non-degenerate peaks and, in one dimension, at boundary points where the gap has a non-zero derivative. Pre-specified simulations confirm the interior limits and find the face limits not reached at budgets up to $2\cdot10^7$; on the counting benchmark distributed with LF2I, estimate-then-maximize with its boosted quantile regressor (LF2I itself uses approximations to this rule, which we did not test) was nearly valid on average but violated the level with probability $0.21$ to $1$.
\end{abstract}

\section{Introduction}\label{sec:intro}

Simulation-based inference constructs tests and confidence sets for models whose likelihood can be simulated but not evaluated \citep{cranmer2020,hermans2022}. A frequentist route, followed by ACORE, LF2I and WALDO \citep{dalmasso2020acore,dalmasso2024lf2i,masserano2023waldo} and by an extension of LF2I that learns the $p$-value function \citep{alkadhim2024}, is the Neyman construction: a statistic $T(x;\mu)$ is learned from simulations, and a critical value is calibrated so that $T$ exceeds it with probability at most $\alpha$ under $\mu=\mu_0$. With a nuisance parameter $\nu$, a valid test needs a critical value at least as large as the $(1-\alpha)$-quantile of $T$ at every null value $(\mu_0,\nu)$. A natural amortized recipe estimates these quantiles locally from a library of simulations and takes the maximum over $\nu$: LF2I states the extremum over the nuisance of an estimated quantile function as the principle that guarantees coverage and, because it is numerically unwieldy, replaces it by profiling or marginalizing approximations \citep{dalmasso2024lf2i}, partition-based local conformal calibration has this form \citep{cabezas2026trust}, as does estimating the quantile function over a constraint set and taking a supremum \citep{stanley2025}. For composite null hypotheses the available guarantees hold as the calibration sample grows \citep[Theorem~8]{dalmasso2024lf2i}; supremum or confidence-set restricted calibrations are valid but can be conservative \citep{bergerboos1994,masserano2024nuisance}; and pooled calibration through a learned representation gives finite-simulation coverage at each fixed parameter \citep{tangallen2026recap}.

This paper studies the calibration step itself, for a fixed statistic and a finite budget $B$ of simulator calls. Because one calibration usually serves a whole analysis, we ask for validity with high probability over calibrations, not only on average. The paper has three messages. First, the estimate-then-maximize critical value can be nearly right on average and too small with high probability: near the bandwidth that is best for estimating the quantile its error has the right order, but the level is exceeded with probability bounded away from zero, and when the least favourable point lies on the boundary of the nuisance space a bandwidth tuned for the interior fails with probability tending to one. Second, validity with high probability uniformly over a class of models, which we call honesty, has an instance-dependent price, which we identify up to constants and which an adaptive design pays. Third, the pattern of the first message also appears with a learned regressor that the theorems do not cover: on the counting benchmark distributed with LF2I, estimate-then-maximize with the boosted quantile regressor of LF2I, not the approximations to it that LF2I uses, was nearly valid on average and violated the level with probability $0.21$ to $1$.

\paragraph{Contributions.}
We distinguish validity under one calibration, uniform validity in expectation over calibrations, and uniform validity with high probability over calibrations (PAC validity); a procedure with the last property over a model class is called \emph{honest}.
\begin{enumerate}
\item \emph{The naive critical value} (\cref{sec:exact}). For kernel-weighted and nearest-neighbour local quantiles, conditionally on the design (i.i.d., grid or low-discrepancy) and on an evaluation lattice whose spacing is a fixed fraction of the bandwidth, the rescaled size error converges to minus a multiple of the maximum of a Gaussian field with parabolic drift (\cref{thm:U}). Every bandwidth of the mean-squared-error order leaves a probability of violation bounded away from zero, which vanishes if and only if the bandwidth is undersmoothed in order (\cref{cor:trichotomy}). PAC validity at $\beta=0.05$ needs a bandwidth below $23$--$42\%$ of the oracle one, depending on the kernel and the lattice spacing, in our computations for $d=1$ (\cref{tab:kernels}), and at every level $\beta\le1/2$ it is lost before validity on average (\cref{thm:U}(iv)). At a vertex the critical number of neighbours is of order $B^{2/(d+2)}$ (\cref{thm:corner}). On a face the probability of violation is that of a Poisson count vanishing, the thresholds of PAC validity at all levels merge to first order, and a bandwidth of the interior order fails with probability tending to one (\cref{thm:face,cor:face}). Only $k=o(B^{2/(d+2)})$ neighbours are safe at interior, vertex and face points of the types treated here, and this order cannot be relaxed to $O(B^{2/(d+2)})$ (\cref{cor:safe}).
\item \emph{Finite budgets} (\cref{sec:finite}). At every budget and location, the probability of violation lies between explicit bounds (\cref{prop:sandwich}) and is a Gaussian orthant probability up to an error that vanishes when the effective number of neighbours grows faster than $\log^5(NB)$, $N$ being the number of evaluation points (\cref{thm:R}). Both statements apply to any non-negative weights fixed before the responses, including weights learned on a separate part of a library on the null slice.
\item \emph{The price of honesty} (\cref{sec:price}). Over classes defined by a Kolmogorov modulus $L$ that exceeds that of the instance, any honest procedure needs $B\gtrsim\alpha(1-\alpha)\log(1/\beta)L^d\int\Delta_\eta^{-(d+2)}$ calls to bring its critical value within $\eta$ of the oracle with probability one half, where $\Delta_\eta$ is the probability gap at the target threshold; no density bound is needed and atoms are allowed (\cref{thm:LB}). An adaptive certified tree attains this price in rate and integrand, up to constants and a $\log\log$ factor, once the declared modulus is above about twice that of the instance (\cref{thm:UB,thm:calib}). On a flat, for instance pivotal, instance an honest procedure still pays the rate $B^{-1/(d+2)}$ (\cref{cor:LBshapes}), and non-adaptive designs, such as grids and amortized libraries, lose a power of $B$ on peaked instances (\cref{thm:NA}). Under a declared curvature, a grid with a bias-aware rank is honest at every budget and, under a density condition, rate-optimal over the class up to a logarithmic factor (\cref{thm:B1}; \cref{thm:B2,thm:B6} in \cref{app:further}), and for instances that satisfy a regularity condition (SR) the adaptive price becomes $H^{d/2}\int\Delta_\eta^{-(d+4)/2}$, which is the parametric rate on non-degenerate peaks (\cref{thm:Hprice}; \cref{cor:Hrates} in \cref{app:further}). In one dimension (SR) is not needed: the price gains one term $\Delta_\eta^{-2}$ per vertex, with bounds that match up to a term independent of $\eta$, and is again parametric where the gap vanishes with a non-zero derivative (\cref{thm:Hd1,cor:Hd1}).
\item \emph{Experiments} (\cref{sec:experiments}). All three simulations were pre-specified. A frozen test with a learned WALDO-type statistic confirmed the predicted probabilities of violation, the sign change of the mean size error and the kernel dependence; a post-hoc pattern in it was not reproduced by a pre-specified confirmation run. On a face, the bounds of \cref{prop:sandwich} held, the limit constants were not reached at budgets up to $2\cdot10^7$, and a Gaussian approximation with the exact window covariances and the exact marginals, which \cref{thm:R} does not cover, predicted the probability of violation to within $0.03$. On the LF2I benchmark, whose least favourable nuisance value lies on the boundary, estimate-then-maximize with the boosted quantile regressor of LF2I, not the approximations that LF2I uses, violated the level with probability between $0.21$ and $1$ in all $22$ configurations, including the default tuning, with average size excess within $0.022$ of zero; an honest tree never violated the level but needed a budget of $10^4$ to $10^6$ to return a finite critical value.
\end{enumerate}

\Cref{tab:status} lists the status of the results.

\begin{table}[tp]
\centering
\caption{Status of the results. ``Proved'': a complete proof is in the appendix. ``Numerical'': Monte Carlo or exact computation. ``Pre-specified'': code, predictions and reading rules fixed, with recorded hashes, before the responses (\cref{sec:experiments}).}
\label{tab:status}
\footnotesize
\begin{tabular}{@{}>{\raggedright\arraybackslash}p{0.25\textwidth}>{\raggedright\arraybackslash}p{0.085\textwidth}>{\raggedright\arraybackslash}p{0.11\textwidth}>{\raggedright\arraybackslash}p{0.46\textwidth}@{}}
\toprule
Result & Where & Status & Scope \\
\midrule
\cref{thm:U}, \cref{cor:trichotomy,cor:Sbeta}; analytic part of \cref{cor:oracle} & \S\ref{sec:lattice}--\ref{sec:bandwidth} & proved & interior non-degenerate least favourable point; designs satisfying (D); fixed relative spacing in (ii)--(iv) \\
\cref{thm:Uc} & App.~\ref{app:further} & proved & Lipschitz kernel weights \\
\cref{thm:transfer}, \cref{prop:LL} & App.~\ref{app:further} & proved & local linear: i.i.d.\ design, positive response density, interior compact; distributional statements only \\
Limit constants (\cref{tab:kernels}) & \S\ref{sec:bandwidth}, \ref{sec:corner}; App.~\ref{app:numerics} & numerical & $d=1$; corner constants $d\le2$ \\
\cref{thm:corner} & \S\ref{sec:corner} & proved & vertex of the cube, gradient with positive entries, $k$-nearest neighbours \\
\cref{thm:face}, \cref{cor:face} & \S\ref{sec:face} & proved & relative interior of a face under (F1), $k$-nearest neighbours in an unconditional norm, relative spacings in a compact interval \\
\cref{prop:face-exist} & App.~\ref{app:further} & proved & existence of the thresholds for fixed evaluation points \\
\cref{cor:safe} & \S\ref{sec:face} & proved & interior, vertex and face, each under its own assumptions; fixed relative spacing \\
\cref{prop:sandwich} & \S\ref{sec:finite} & proved & any location, every budget; any weights fixed before the responses \\
\cref{thm:R} & \S\ref{sec:finite} & proved & as \cref{prop:sandwich}; the bound vanishes if $\kappa_{\mathcal G}/\log^5(NB)\to\infty$; Gaussian marginals \\
\cref{prop:impossible} & App.~\ref{app:setup} & proved & continuity in total variation only; $T$ unbounded above \\
\cref{thm:LB}, \cref{cor:LBshapes}, \cref{prop:finite} & \S\ref{sec:lb} & proved & Kolmogorov-modulus classes; declared modulus larger than that of the instance; $\beta<1/4$ \\
\cref{thm:AC1,thm:UB,thm:calib} & \S\ref{sec:adaptive} & proved & local modulus class; accuracy with probability one half to $1-1.02\beta$; for matching, $h_0\ge1$ and a declared modulus above about twice that of the instance \\
\cref{thm:NA}, \cref{cor:SEP} & \S\ref{sec:na} & proved & Gaussian location family \\
\cref{thm:B1} & \S\ref{sec:na} & proved & declared curvature class \\
\cref{thm:B2,thm:B6} & App.~\ref{app:further-grid} & proved & declared curvature class with (P2); the class differs from that of \cref{thm:NA}, so the comparison with it is of rates \\
\cref{thm:B3}, \cref{cor:B4} & App.~\ref{app:further} & proved & sup-norm $k$-nearest neighbours, interior point, fixed $s$; iterated limit in \cref{cor:B4} \\
\cref{thm:Hprice}; \cref{cor:Hrates}, \cref{prop:QNA} & \S\ref{sec:curv-price}; App.~\ref{app:further-rates}, \ref{app:curv-rates} & proved & declared curvature class; (SR) for the upper bound and the matching; $H>H_0+4H_1$ for the matching lower bound; non-adaptive lower bound on the Gaussian location family \\
\cref{thm:Hd1}, \cref{cor:Hd1} & \S\ref{sec:curv-price} & proved & $d=1$, without (SR); $H>5H_0$ for the matching lower bound; for the corollary, a vertex with a non-zero derivative and a density bound \\
Stratified price at the boundary, $d\ge2$ & \S\ref{sec:discussion} & open problem & declared curvature \\
Gaussian face model; exploratory runs & App.~\ref{app:numerics} & numerical; exploratory & Gaussian model: independent cells, faces of dimension $\le3$, or sup-norm windows, $d=2$; the runs: not pre-specified, idealized models, $d\le2$ \\
Frozen test, confirmation run & \S\ref{sec:exp-frozen} & pre-specified & one model, $d=1$ \\
Simulation on a face & \S\ref{sec:exp-face} & pre-specified & one model, $d=2$, nearest neighbours; one completeness rule failed in part \\
LF2I benchmark & \S\ref{sec:exp-lf2i} & pre-specified & one benchmark, $d=1$ nuisance; exact WALDO; boosted regressors outside the theorems \\
\bottomrule
\end{tabular}
\end{table}

\paragraph{Related work: simulation-based calibration.}
On the calibration side, the order-statistic inequality of \citet{paulkuchibhotla2026} for non-identically distributed scores and the coverage bound of RECAP \citep{tangallen2026recap} are the closest finite-sample results, and maximized Monte Carlo tests \citep{dufour2006} take the maximum of simulated $p$-values over the nuisance. SLICE \citep{cortinovis2026slice} builds anytime-valid confidence sequences from fresh simulations at every candidate of a finite evaluation grid and treats composite nulls by an infimum over the null; as noted there, coverage beyond the evaluation grid requires additional control between grid points. \Cref{prop:impossible} shows that some such control is unavoidable, and \cref{sec:price} quantifies what it costs.

\paragraph{Related work: limit theory.}
The limit theorems use the technique of \citet{armstrong2015} for Kolmogorov--Smirnov statistics of conditional moment inequalities; the winner's-curse bias of plug-in suprema in intersection bounds is discussed by \citet{chernozhukov2013}, and the bias of kernel estimates at a peak is classical \citep{muller1989,sheathermarron1990}. The maximum over the nuisance is a directionally but not fully differentiable functional of the quantile surface: such functionals admit no locally unbiased estimators \citep{hirano2012}, the standard bootstrap needs modification for them \citep{fangsantos2019}, and selecting the largest of several estimates biases inference on it \citep{andrews2024winners}; the median below the mean in \cref{thm:U}(iv) is related to this bias. That the median of a convex function of a Gaussian vector does not exceed its mean is due to \citet{kwapien1994}; we need the strict inequality. Uniform Bahadur representations for local polynomial quantile regression are due to \citet{guerresabbah2012} and \citet{konglintonxia2010}. Poisson limits for the number of exceedances of a boundary by a normal sequence, when the mean number is bounded, are due to \citet{husler1983}; \citet{holstjanson1990} give explicit Chen--Stein bounds \citep{arratia1989}, and \citet{huslerkratz1994,huslerkratz1995} rates for non-stationary sequences with the largest correlation below one; \cref{thm:face} follows the same route for non-Gaussian local quantile events, with a moderate-deviation approximation \citep{chenfangshao2013} and a correlation bound derived from the geometry of the windows. Poisson limits for nearest-neighbour balls, without responses, are in \citet{gyorfi2019} and \citet{chenavier2022}. Gumbel limits for maxima of Gaussian fields and for the maximal deviation of kernel estimates are classical \citep{piterbarg1996,bickelrosenblatt1973}, and the convergence of normal maxima to the Gumbel law is logarithmically slow \citep{hall1979}. The Gaussian approximation of \cref{thm:R} uses the high-dimensional central limit theorem for hyperrectangles \citep{cck2017,cckk2022}.

\paragraph{Related work: honest calibration and certified optimization.}
That an honest procedure cannot adapt to an unknown easy instance is the calibration counterpart of results on honest and adaptive confidence sets \citep{li1989,low1997,cailow2004}; bias-aware critical values for a declared smoothness class are due to \citet{armstrongkolesar2018,armstrongkolesar2020}, whose object is a linear functional, and the bias-aware rank is the analogue for a maximum over nuisance values, where only the least favourable point matters and the first-order term vanishes there. That only one cell must be correct is the intersection--union principle \citep{berger1982,bergerhsu1996}. The lower bounds use the transportation inequality of the best-arm identification literature \citep{kaufmann2016,garivier2019}; the adaptive procedure belongs to the family of certified optimistic tree searches \citep{bachoc2021,demontbrun2024}. The upper bound of \cref{thm:UB} is the calibration counterpart of \citet[Proposition~4.1]{demontbrun2024}, who obtain the integral $L^d\int(f^\ast-f+\varepsilon)^{-(d+2)}$ for noisy evaluations and leave an instance-dependent lower bound in the stochastic setting open; \cref{thm:LB} is such a lower bound for calibration. For smooth functions observed with Gaussian noise, the local minimax rates of zeroth-order optimization are due to \citet{wang2019smooth}, who do not certify the output and work with a local minimax risk around a known reference function; \cref{thm:Hprice} is an honest counterpart for calibration. The companion paper \citep{companionTheory} studies certified Lipschitz optimization with exact and noisy evaluations. It shares two devices with \cref{sec:price}, the path union behind \cref{thm:AC1} and the far-subtree lemma (\cref{lem:farII}), both proved here in the form needed; the calibration results, including \cref{thm:LB,thm:UB,thm:calib,thm:NA,prop:finite}, the declared-curvature results and all of \cref{sec:exact}, appear only in the present paper, which is self-contained.

\section{Setup}\label{sec:setup}

\subsection{Model, statistic and the null slice}

Let $\theta=(\mu,\nu)\in\Theta=\Mset\times\Nset$, where $\mu$ is the parameter of interest and $\nu$ a nuisance parameter. We test $H_0:\mu=\mu_0$ and write $\thnu:=(\mu_0,\nu)$ for the points of the null slice; throughout, $\Nset=[0,1]^d$. A test statistic $T(x;\mu)$ is given; it may depend on the tested value $\mu$, as in ACORE and LF2I, and it has been trained on separate simulations and is held fixed. We assume that $T$ is almost surely finite. On the null slice let
\[
F_\nu(t):=\Prob_{\thnu}\{T(X;\mu_0)\le t\},\qquad \Fm_\nu(t):=\Prob_{\thnu}\{T(X;\mu_0)<t\},\qquad S_\nu(t):=1-F_\nu(t).
\]
Every test in this paper rejects when $T(X;\mu_0)>c$, where $c$ is computed from calibration simulations that are independent of the observed data $X$; conditionally on the calibration, the size at $\nu$ is $S_\nu(c)$.

\begin{lemma}[Smallest valid critical value]\label{lem:t0}
For $\alpha\in(0,1)$ let $t_0(\nu):=\inf\{t:S_\nu(t)\le\alpha\}$. Then $t_0(\nu)$ is finite and (i) $S_\nu(t_0(\nu))\le\alpha$; (ii) $\Fm_\nu(t_0(\nu))\le1-\alpha$; (iii) $S_\nu(c)\le\alpha$ for every $c\ge t_0(\nu)$.
\end{lemma}

Let $c^\ast:=\sup_\nu t_0(\nu)$ be the \emph{oracle critical value} and $\Smax(c):=\sup_{\nu\in\Nset}S_\nu(c)$ the worst-case size of a critical value $c$. A point $\nu^\ast$ with $t_0(\nu^\ast)=c^\ast$ is \emph{least favourable}. For an accuracy $\eta\ge0$ we write
\[
\Delta(\nu):=\alpha-S_\nu(c^\ast)\ \ge0,\qquad \Delta_\eta(\nu):=\alpha-S_\nu(c^\ast+\eta)=\Delta(\nu)+\Prob_{\thnu}\{c^\ast<T\le c^\ast+\eta\},
\]
the \emph{probability gaps} at the oracle critical value and at the target threshold $c^\ast+\eta$. $\Delta\equiv0$ for a pivotal statistic.

\begin{lemma}[The event of a violation]\label{lem:pac}
If $c^\ast<\infty$, then for every $c\in\R$, $\Smax(c)>\alpha$ if and only if $c<c^\ast$.
\end{lemma}

So a calibration violates the level somewhere on the null slice exactly when its critical value falls below $c^\ast$; this does not require the supremum defining $c^\ast$ to be attained. Proofs of the two lemmas are in \cref{app:setup}.

\subsection{Three notions of validity, procedures and honesty}

\begin{definition}[Validity]\label{def:validity}
Fix $\alpha,\beta\in(0,1)$. A calibration outcome $\chat$ is
\begin{enumerate}
\item \emph{uniformly valid under one calibration} if $\Smax(\chat)\le\alpha$;
\item \emph{uniformly marginally valid} if $\sup_{\nu}\E\,S_\nu(\chat)\le\alpha$;
\item \emph{uniformly PAC valid} at level $\beta$ if $\Prob\{\Smax(\chat)\le\alpha\}\ge1-\beta$,
\end{enumerate}
where $\Prob$ and $\E$ are over the calibration simulations.
\end{definition}

The last two do not imply each other. PAC validity allows a fraction $\beta$ of calibrations with $\Smax(\chat)>\alpha$, of arbitrary severity; marginal validity averages over calibrations and can coexist with calibrations that violate the level with probability larger than $\beta$. Since a calibration is typically used for a whole analysis, for several tested values and for the confidence set they define, the PAC notion describes what a user of one calibration faces. By \cref{lem:pac}, PAC validity is the event $\{\chat\ge c^\ast\}$.

\begin{definition}[Calibration procedures]\label{def:procedure}
A calibration procedure with budget $B$ chooses parameters $\theta^{(1)},\dots,\theta^{(B)}$ sequentially; $\theta^{(q)}$ may depend on internal randomness and on the outputs of the first $q-1$ calls. Given $\theta^{(q)}$, the simulator returns full data $X^{(q)}\sim P_{\theta^{(q)}}$, independently of everything else; in particular, the procedure cannot share random numbers with the simulator. After the last call it outputs $\chat\in\R\cup\{+\infty\}$. The procedure is \emph{non-adaptive} if the joint law of $(\theta^{(1)},\dots,\theta^{(B)})$ does not depend on the outputs. It is \emph{honest} over a class $\Pcl$ of models at levels $(\alpha,\beta)$ if it is uniformly PAC valid at level $\beta$ for every $P\in\Pcl$.
\end{definition}

The exclusion of common random numbers matters: a procedure that reuses the simulator's internal randomness across parameter values can make maximized Monte Carlo tests exact \citep{dufour2006}, and Monte Carlo confidence sets can then be computed from one shared sample \citep{glazer2026}. Grids and amortized nearest-neighbour libraries are non-adaptive in the sense of \cref{def:procedure}.

Some quantitative information about the model is unavoidable: if the only assumption is that $\nu\mapsto P_{\thnu}$ is continuous in total variation and $T$ is unbounded above, then any procedure with finitely many calls that is uniformly PAC valid for every such model has $\Prob\{\chat<\infty\}\le\beta$ for every model, and hence power at most $\beta$; a model can be modified on a small ball of nuisance values that the calls avoid with high probability, by mixing in a point mass at a sample point where $T$ is large. This is the argument of \citet{bahadursavage1956} and \citet{donoho1988} in our access model (\cref{prop:impossible} in \cref{app:setup}); it is why \cref{sec:price} works with classes defined by a declared modulus or a declared curvature.

\subsection{The naive estimate-then-maximize critical value}\label{sec:naive}

The amortized calibrations used in practice estimate the null quantile function $\nu\mapsto t_0(\nu)$ from a library of simulations and take its maximum. We study this step for a fixed library on the null slice. A design $\nu_1,\dots,\nu_B\in\Nset$ is given, deterministic or random; if random, it is independent of the responses, and everything below is conditional on it. Given the design, the responses $T_j:=T(X_j;\mu_0)$, $X_j\sim P_{\theta_{\nu_j}}$, are independent. The design has a continuous density $q$ on $\Nset$ with $0<q_{\min}\le q\le q_{\max}$; write $q^\ast:=q(\nu^\ast)$.

\paragraph{Local quantile estimators.}
Fix a \emph{window profile} $K:\R^d\to[0,K_{\max}]$: bounded and Riemann integrable, supported in $[-1,1]^d$, with $\int K>0$, and \emph{unconditional}, $K(\varepsilon_1w_1,\dots,\varepsilon_dw_d)=K(w)$ for all signs $\varepsilon_i$. Examples are the indicator of $[-1,1]^d$ or of the unit ball of any unconditional norm, and the product Epanechnikov and triangular kernels. Fix a bandwidth $r>0$ and a point $x\in\Nset$.
\begin{itemize}
\item[(W)] \emph{Kernel-weighted quantile}: weights $w_j(x):=K((\nu_j-x)/r)$.
\item[(N)] \emph{$k$-nearest neighbours} in an unconditional norm $\|\cdot\|$ with unit ball $B_1\subset[-1,1]^d$: $w_j(x):=1$ for the $k$ design points closest to $x$ (ties broken by a rule that depends on the design only) and $0$ otherwise; the nominal radius $r$ is defined by $k=Bq^\ast r^d\mathrm{vol}(B_1)$.
\end{itemize}
Both define
\[
\widehat q(x):=\inf\Bigl\{t:\sum_jw_j(x)\ind\{T_j\le t\}\ge(1-\alpha)\sum_jw_j(x)+e(x)\Bigr\},
\]
with a \emph{rank excess} $e(x)\in[0,\bar e]$ that may depend on the design but not on the responses. For (N) with $e=m-(1-\alpha)k$, $\widehat q(x)$ is the $m$-th order statistic of the $k$ neighbours; the usual rank conventions ($m=\lceil(1-\alpha)k\rceil$, the rank of \texttt{numpy.quantile(method="higher")}, and the conformal rank $\lceil(1-\alpha)(k+1)\rceil$) all have bounded excess. Partition-based calibration with non-overlapping boxes \citep{cabezas2026trust} is (W) with the cubic profile and well-separated evaluation points. The third estimator is
\begin{itemize}
\item[(LL)] \emph{local linear quantile regression} \citep{yujones1998}: $\widehat q(x):=\widehat a(x)$, where $(\widehat a(x),\widehat b(x))$ minimizes $\sum_jK((\nu_j-x)/r)\,\rho_{1-\alpha}(T_j-a-b^\top(\nu_j-x))$ and $\rho_\tau$ is the check loss (the lexicographically smallest minimizer, which is measurable).
\end{itemize}

\paragraph{The naive critical value.}
Evaluation points are either a lattice of \emph{cell centres} $\nu_g:=\nu^\ast+ru_g$, $u_g\in s(\mathbb Z^d+U)$, intersected with $\Nset$, with relative spacing $s>0$ and offset $U\in[0,1)^d$, or a continuum. The naive critical value is
\[
\chat:=\max_g\widehat q(\nu_g)\qquad\text{or}\qquad\chat:=\sup_{x}\widehat q(x).
\]
The lattice is written relative to the unknown $\nu^\ast$ only for the analysis; a fixed lattice of centres corresponds to an offset $U_B$ that changes with $B$. When the design is a grid and the weights select the repeated simulations at a single grid point, $\chat$ is a finite-grid Monte Carlo critical value in the spirit of maximized Monte Carlo tests \citep{dufour2006}.

\paragraph{Design condition.}
For $\eta\in(0,1]$ and a constant $L_0$ (fixed below in each result), let
\[
\delta_B(\eta):=\sup_C\frac{|\#\{j:\nu_j\in C\cap\Nset\}-B\int_{C\cap\Nset}q|}{Br^d},
\]
where $C$ ranges over half-open axis-parallel boxes with all side lengths in $[\eta r,L_0r]$. The design satisfies \emph{(D)} if $\delta_B(\eta)\to0$ for every $\eta\in(0,1]$.

\begin{lemma}[Designs that satisfy (D)]\label{lem:designs}
Let $\kappa:=Br^d$ up to a constant, with $\kappa/\log B\to\infty$ and $r\to0$.
\begin{enumerate}
\item[(a)] If $\nu_1,\dots,\nu_B$ are i.i.d.\ with density $q$, or a Poisson process of intensity $Bq$, then for every $\eta,\varepsilon>0$, $\Prob\{\delta_B(\eta)>\varepsilon\}\le C\min(\varepsilon,\eta)^{-2d}B^2e^{-c\varepsilon^2\kappa}\to0$.
\item[(b)] A regular grid ($q\equiv1$, $B=m^d$ points $((i_1-\frac12)/m,\dots,(i_d-\frac12)/m)$) satisfies $\delta_B(\eta)\le C\kappa^{-1/d}$.
\item[(c)] A sequence with star discrepancy $D^\ast_B=o(r^d)$ ($q\equiv1$) satisfies (D); for the Sobol sequence it suffices that $\kappa\gg(\log B)^d$.
\end{enumerate}
\end{lemma}

The proof is in \cref{app:designs}. In the results of \cref{sec:exact} the design enters only through three deterministic quantities (window sums of the gap, window overlaps, and nearest-neighbour radii), and each is controlled by (D) to a \emph{relative} accuracy $o(1)$: the gap is of order $r^2$ on a window around $\nu^\ast$, and design fluctuations multiplied by $r^2$ are negligible on the scale $\sqrt\kappa$ of the noise.

\paragraph{Conditioning convention.}
The statistic, the window profile, the bandwidth, the evaluation points, the ranks and every tuning choice are fixed before the calibration responses are generated; they may use the model, the design and independent pilot simulations, but not the responses. Probabilities and expectations are over the responses, conditionally on these choices and on the design. A statement that holds for every admissible design also holds after integrating over the design.

\section{Exact asymptotics of the naive critical value}\label{sec:exact}

For a continuous statistic the size of a single calibration is not a fixed number, and even without bias the empirical quantile of one window falls below the true one about half of the time. We therefore study the signed size excess $\Smax(\chat)-\alpha$ in the regime where bias and noise are of the same order.

\subsection{Assumptions and scaling}\label{sec:scaling}

\begin{assumption}\label{ass:exact}
\begin{enumerate}
\item[(A1)] For some $\varepsilon_0>0$ every $F_\nu$ has a density $f_\nu(t)$ on $[c^\ast-\varepsilon_0,c^\ast+\varepsilon_0]$ with $f_{\min}\le f_\nu(t)\le f_{\max}$, jointly continuous in $(\nu,t)$; write $f^\ast:=f_{\nu^\ast}(c^\ast)$.
\item[(A2)] $\Delta$ has a unique zero $\nu^\ast$, in the interior of $\Nset$; $\Delta(\nu)=\frac12(\nu-\nu^\ast)^\top A(\nu-\nu^\ast)+o(\|\nu-\nu^\ast\|^2)$ as $\nu\to\nu^\ast$, with $A\succ0$ (for instance, $\Delta$ is $C^2$ near $\nu^\ast$ with Hessian $A$); and $\inf_{\|\nu-\nu^\ast\|\ge\varepsilon}\Delta>0$ for every $\varepsilon>0$.
\end{enumerate}
\end{assumption}

Under (A1), $\Delta(\nu)=F_\nu(c^\ast)-(1-\alpha)$, and (A2) says that $\nu^\ast$ is the unique least favourable point and is non-degenerate. Write $\sa:=\sqrt{\alpha(1-\alpha)}$ and, for the window profile $K$,
\[
c_K:=\frac{(\int K)^2}{\int K^2},\qquad\kappa:=c_Kq^\ast Br^d,\qquad\Lambda_B:=\frac{\sqrt\kappa\,r^2}{\sa},
\]
\[
b_K(u):=\tfrac12\bigl(u^\top Au+\mathrm{tr}(A\Sigma_K)\bigr),\qquad \Sigma_K:=\frac{\int ww^\top K(w)\,dw}{\int K},
\]
\[
\rho_K(u,u'):=\frac{\int K(w-u)K(w-u')\,dw}{\int K^2}.
\]
$\kappa$ is the effective number of neighbours ($\kappa=k$ for (N)), $r^2b_K(u)$ is the $K$-weighted average of $\Delta$ over the window centred at $\nu^\ast+ru$ to second order, and $\rho_K$ is the normalized overlap of two windows; by unconditionality, $\Sigma_K$ is diagonal and the cross terms in $b_K$ vanish. Let $\mathbb L:=s(\mathbb Z^d+U)$, let $Z_K$ be the centred Gaussian field on $\mathbb L$ with covariance $\rho_K$, and
\[
M_\Lambda:=\sup_{u\in\mathbb L}\bigl[Z_K(u)-\Lambda b_K(u)\bigr],\qquad\psi_K(\Lambda):=\E M_\Lambda,\qquad p_K(\Lambda):=\Prob\{M_\Lambda<0\}.
\]
For the cubic profile $K=\ind_{[-1,1]^d}$, $c_K=2^d$, $\Sigma_K=I/3$ and $\rho_K(u,u')=\prod_i(1-|u_i-u'_i|/2)_+$. In the rest of this section, (D) is assumed with $L_0:=2\bar\rho+2$, where $\bar\rho=1$ for (W) and $\bar\rho:=2(2q^\ast/q_{\min})^{1/d}$ for (N), and $r\to0$, $\kappa/\log B\to\infty$.

\subsection{Lattice of evaluation points}\label{sec:lattice}

\begin{theorem}[Exact asymptotics, conditional on the design]\label{thm:U}
Under \cref{ass:exact}, for the estimators (W) and (N):
\begin{enumerate}
\item[(i)] \emph{Bias regime.} If $\Lambda_B\to\infty$ and $\Lambda_B^2/\log(2+1/s_B)\to\infty$, with $s_B\to s_\infty\in[0,\infty)$ (and $U_B\to U$ if $s_\infty>0$), then $(\Smax(\chat)-\alpha)/r^2\to b_{K,\min}$ in probability and in $L^1$, where $b_{K,\min}:=\inf_{u\in s_\infty(\mathbb Z^d+U)}b_K(u)$, and $b_{K,\min}=b_K(0)=\frac12\mathrm{tr}(A\Sigma_K)$ if $s_\infty=0$.
\item[(ii)] \emph{Critical regime.} If $s>0$ is fixed, $U_B\to U$ and $\Lambda_B\to\Lambda\in(0,\infty)$, then
\[
\frac{f^\ast\sqrt\kappa\,(\chat-c^\ast)}{\sa}\Rightarrow M_\Lambda,\quad\sqrt\kappa\,(\Smax(\chat)-\alpha)\Rightarrow-\sa M_\Lambda,\quad\sqrt\kappa\,(\E\Smax(\chat)-\alpha)\to-\sa\psi_K(\Lambda).
\]
\item[(iii)] \emph{Two phase transitions.} $\psi_K$ is continuous and strictly decreasing, with slope at most $-b_{K,\min}$, from $+\infty$ to $-\infty$; let $\Lambda^\ast_K$ be its zero. $p_K$ is the distribution function of $\hat\Lambda:=\sup_uZ_K(u)/b_K(u)$, continuous and strictly increasing from $0$ to $1$; let $\Lambda_{K,\beta}$ be its $\beta$-quantile. In the setting of (ii),
\[
\sqrt\kappa\Bigl(\sup_\nu\E\,S_\nu(\chat)-\alpha\Bigr)\to-\sa\psi_K(\Lambda),\qquad\Prob\{\Smax(\chat)>\alpha\}\to p_K(\Lambda).
\]
Hence $\chat$ is asymptotically uniformly marginally valid if $\Lambda<\Lambda^\ast_K$ and not if $\Lambda>\Lambda^\ast_K$, and asymptotically PAC valid at level $\beta$, in the sense $\limsup\Prob\{\Smax(\chat)>\alpha\}\le\beta$, if and only if $\Lambda\le\Lambda_{K,\beta}$. In terms of $\kappa$, $\Lambda_B=\Lambda$ at $\kappa=(\sa\Lambda)^{2d/(d+4)}(c_Kq^\ast B)^{4/(d+4)}$.
\item[(iii$'$)] \emph{The two ends.} Let $s>0$ be fixed and $U_B\to U$. If $\Lambda_B\to0$, then $\Prob\{\Smax(\chat)>\alpha\}\to0$ and $\sqrt\kappa(\sup_\nu\E\,S_\nu(\chat)-\alpha)\to-\infty$. If $\Lambda_B\to\infty$, then $\Prob\{\Smax(\chat)>\alpha\}\to1$ and $(\sup_\nu\E\,S_\nu(\chat)-\alpha)/r^2\to b_{K,\min}>0$.
\item[(iv)] \emph{Order and size of the thresholds.} $\Phi^{-1}\circ p_K$ is concave and $p_K(\Lambda^\ast_K)>1/2$; hence $\Lambda_{K,\beta}<\Lambda^\ast_K$ for every $\beta\le1/2$. As $\Lambda\to0$, $\log p_K(\Lambda)\asymp-\Lambda^{-d/2}$, and $\psi_K(\Lambda)$ and the median of $M_\Lambda$ both equal $\sqrt{d\log(1/\Lambda)}\,(1+o(1))$; hence $\Lambda_{K,\beta}\asymp(\log(1/\beta))^{-2/d}$ as $\beta\to0$. The constants depend on $(d,s,U,A,K)$.
\end{enumerate}
If the design is random, independent of the responses, and $\delta_B(\eta)\to0$ in probability for every $\eta$, then (i)--(iii$'$) hold in probability over the design (conditional laws and expectations converge in probability), and also unconditionally.
\end{theorem}

The proof is in \cref{app:thm1}. Three consequences of the conditioning on the design are worth stating. First, the limit does not depend on the design beyond $q^\ast$: i.i.d., Poisson, grid and low-discrepancy designs (\cref{lem:designs}) all give the same limit, and for random designs the statement is quenched (conditional on the realized design), which is stronger than averaging over the design. Second, for (N) with the sup norm on exactly $B$ i.i.d.\ uniform points, the limit is that of the cubic profile, with $\kappa=k$; with the Euclidean norm, the cube is replaced by the Euclidean ball. Third, in the bias regime (i) with a vanishing relative spacing, the size excess is $\frac12\mathrm{tr}(A\Sigma_K)r^2(1+o_p(1))$ for every design that satisfies (D).

\paragraph{Relation to earlier results.}
The limit in (ii) has the structure of the limit of \citet{armstrong2015} for Kolmogorov--Smirnov statistics of conditional moment inequalities, with the moment function $\ind\{T\le c^\ast\}-(1-\alpha)$, and the proof uses the same technique; it is not a special case of his theorem, whose statistic also takes the infimum over window widths, so that its limit is non-positive and records no sign. Peak-height estimation \citep{muller1989} sidesteps the bias at a maximum by using a second bandwidth, and \citet{chernozhukov2013} correct plug-in suprema in intersection bounds by a precision adjustment; at a single fixed bandwidth, the sign of the error is what decides validity. For the estimate-then-maximize rule, with an absolutely continuous statistic and a quantile regression whose implied conditional distribution functions are consistent uniformly over the null and the threshold, \citet[Theorem~8]{dalmasso2024lf2i} show that the critical value converges in probability to $c^\ast$; (ii) is consistent with this, the error being of order $\kappa^{-1/2}$, and adds that consistency does not give PAC validity. What is new here is the pair of transitions in (iii) at a fixed width, their order and size in (iv), and, in \cref{sec:bandwidth}, the consequences for the bandwidth.

\paragraph{The two transitions.}
Since $\sup_\nu\E S_\nu(\chat)$ and $\E\Smax(\chat)$ agree to first order, uniform marginal validity is lost exactly at $\Lambda^\ast_K$. At $\Lambda^\ast_K$ the limit $M_{\Lambda^\ast_K}$ has mean zero, and (iv) says that its median is negative. The reason is structural: $M_\Lambda$ is a convex function of a Gaussian field, so by Ehrhard's inequality \citep{ehrhard1983} the inverse normal transform of its distribution function is concave, and Jensen's inequality puts the median below the mean, which is the argument of \citet{kwapien1994}; the inequality is strict because $M_\Lambda$ is not Gaussian. At the threshold of validity on average, the level is therefore exceeded in more than half of the calibrations, and validity with high probability at any level $\beta\le1/2$ is lost strictly earlier; in the terminology of \citet{chernozhukov2013}, the naive critical value is not half-median-unbiased for $c^\ast$ at $\Lambda^\ast_K$. The excess of $p_K(\Lambda^\ast_K)$ over one half is small in the interior, between $0.502$ and $0.514$ in our computations for three profiles and $s\in[0.025,1]$ (\cref{app:numerics}); it is larger at a corner (\cref{thm:corner}). What matters more in practice is the gap between $\Lambda_{K,\beta}$ and $\Lambda^\ast_K$, which we quantify in terms of the bandwidth in \cref{sec:bandwidth}. The rate in (iv) comes from the number of effectively independent windows near $\nu^\ast$ whose drift is at most of order one, which is of order $\Lambda^{-d/2}$; all of them must stay below their drift.

\paragraph{Scale and parametrization.}
The limit depends on $\Lambda$ and $A$ only through $\Lambda A$, because $\Lambda b_K(u)=\frac12u^\top(\Lambda A)u+\frac12\mathrm{tr}(\Lambda A\Sigma_K)$. For $d=1$ we write $\Lambda':=\Lambda A/2$, so that $\Lambda b_K(u)=\Lambda'(u^2+\mu_2(K))$ with $\mu_2(K):=\int w^2K/\int K$, and all limit constants are functions of $(\Lambda',s,U,K)$. A small curvature acts like undersmoothing: for a statistic trained to be nearly pivotal, $A$ is small, so at a given bandwidth $\Lambda'$ is small and so is the probability of violation $p_K(\Lambda')$; validity in both senses holds in the limit $\Lambda'\to0$, by (iii$'$). A fixed grid spacing corresponds to $s\to\infty$ as $r\to0$ and is not covered.

\subsection{The bandwidth}\label{sec:bandwidth}

\begin{corollary}[Bandwidth trichotomy]\label{cor:trichotomy}
Assume \cref{ass:exact}, (D), $r\to0$, $\kappa/\log B\to\infty$, a fixed relative spacing $s>0$ and an arbitrary offset $U_B$. Let $\vartheta_B:=Br^{d+4}$, so that $\Lambda_B=(c_Kq^\ast\vartheta_B)^{1/2}/\sa$. For (W) and (N), conditionally on the design:
\begin{enumerate}
\item[(a)] if $\vartheta_B\to0$, that is $r=o(B^{-1/(d+4)})$, then $\Prob\{\Smax(\chat)>\alpha\}\to0$ and $\sqrt\kappa(\sup_\nu\E S_\nu(\chat)-\alpha)\to-\infty$;
\item[(b)] if $\vartheta_B\in[\vartheta_1,\vartheta_2]\subset(0,\infty)$ for large $B$, every limit point of $\Prob\{\Smax(\chat)>\alpha\}$ is of the form $p_K(\Lambda;s,U)$ with $\Lambda\in[\Lambda(\vartheta_1),\Lambda(\vartheta_2)]$ and $U$ a limit point of $U_B$ on the torus; in particular $0<\liminf\Prob\{\Smax(\chat)>\alpha\}\le\limsup\Prob\{\Smax(\chat)>\alpha\}<1$;
\item[(c)] if $\vartheta_B\to\infty$ (with $r\to0$), then $\Prob\{\Smax(\chat)>\alpha\}\to1$.
\end{enumerate}
Hence $\Prob\{\Smax(\chat)>\alpha\}\to0$ if and only if $r=o(B^{-1/(d+4)})$, and for (N) if and only if $k=o(B^{4/(d+4)})$.
\end{corollary}

So with a fixed relative spacing, \emph{every} bandwidth of the order of the mean-squared-error rate leaves a probability of violation bounded away from zero, whatever the kernel, the offset and the design; for the probability of violation to vanish, the bandwidth must be undersmoothed in order. This is to be distinguished from PAC validity at a fixed level $\beta$, which is attained within (b), by \cref{thm:U}(iii), exactly when $\Lambda\le\Lambda_{K,\beta}$, that is, by undersmoothing by a constant factor. For a finer evaluation grid ($s_B\to0$) the conclusion does not follow from (b), because refining the grid can only increase $\chat$; for Lipschitz profiles the lower half still holds, $\liminf\Prob\{\Smax(\chat)>\alpha\}\ge p^c_K(\Lambda(\vartheta_1))>0$, for every $s_B$ whose inverse grows at most polynomially in $B$ (\cref{app:bandwidth}). If the bandwidth is chosen from an independent pilot sample, with $B\widehat r^{\,d+4}\in[\vartheta_1,\vartheta_2]$ with probability tending to one and an evaluation grid that scales with $\widehat r$, the probability of violation stays bounded away from zero (proof sketch in \cref{app:bandwidth}); bandwidths chosen on the calibration sample itself are not covered.

\begin{corollary}[The oracle bandwidth and its sign]\label{cor:oracle}
In the setting of \cref{thm:U}(ii), if $r$ minimizes the first-order (Bahadur) pointwise mean squared error of the window quantile at $\nu^\ast$, then $\Lambda_Bb_K(0)\to\sqrt d/2$; for $d=1$, $\Lambda'_{\mathrm{MSE}}=1/(2\mu_2(K))$, which is $3/2$, $5/2$ and $3$ for the cubic, Epanechnikov and triangular profiles. If $r=c\,r_{\mathrm{MSE}}$, then $\Lambda=c^{(d+4)/2}\Lambda_{\mathrm{MSE}}$; for $d=1$ the naive critical value is asymptotically uniformly marginally valid if $c<c_{\mathrm{crit},K}(s,U):=(\Lambda'^\ast_K(s,U)/\Lambda'_{\mathrm{MSE}})^{2/5}$ and not if $c>c_{\mathrm{crit},K}$. The same holds with a continuous index (\cref{thm:Uc}) with $\Lambda'^\ast_{K,c}$ in place of $\Lambda'^\ast_K$.
\end{corollary}

\begin{table}[tp]
\centering\small
\caption{Limit constants for $d=1$ at selected lattice spacings $s$ (offset $U=0$) and for the continuous index; numerical (\cref{app:numerics}). $c_{\mathrm{crit}}<1$: the oracle bandwidth is anti-conservative on average. Last column: the largest $r/r_{\mathrm{MSE}}$ that gives asymptotic PAC validity at $\beta=0.05$.}
\label{tab:kernels}
\begin{tabular}{@{}llcccccc@{}}
\toprule
Profile & $s$ & $\Lambda'^\ast_K$ & $p_K(\Lambda'^\ast_K)$ & $p_K(\Lambda'_{\mathrm{MSE}})$ & $c_{\mathrm{crit}}$ & $r/r_{\mathrm{MSE}}$ for PAC \\
\midrule
cube ($\Lambda'_{\mathrm{MSE}}=3/2$) & $1$ & $0.746$ & $0.509$ & $0.682$ & $0.756$ & $0.265$ \\
& $0.25$ & $1.280$ & $0.503$ & $0.551$ & $0.938$ & $0.349$ \\
& $0.025$ & $1.711$ & $0.503$ & $0.460$ & $1.054$ & $0.413$ \\
Epanechnikov ($5/2$) & $1$ & $1.036$ & $0.510$ & $0.690$ & $0.703$ & $0.241$ \\
& $0.25$ & $1.567$ & $0.508$ & $0.626$ & $0.830$ & $0.286$ \\
& $0.025$ & $1.639$ & $0.506$ & $0.613$ & $0.845$ & $0.294$ \\
& continuous & $1.636$ & -- & $0.615$ & $0.844$ & -- \\
triangular ($3$) & $1$ & $1.183$ & $0.514$ & $0.692$ & $0.689$ & $0.237$ \\
& $0.25$ & $1.864$ & $0.505$ & $0.627$ & $0.827$ & $0.288$ \\
& $0.025$ & $1.984$ & $0.507$ & $0.613$ & $0.848$ & $0.295$ \\
& continuous & $1.986$ & -- & $0.612$ & $0.848$ & -- \\
\bottomrule
\end{tabular}
\end{table}

\Cref{tab:kernels} shows the consequence. For the cubic profile the sign of the average size error at the oracle bandwidth depends on the lattice spacing: the oracle bandwidth is anti-conservative for $s$ above $s^\ast\approx0.1$ and conservative below; for the Epanechnikov and triangular kernels it is anti-conservative at every spacing we computed and in the continuous limit, where the bandwidth must be narrowed to about $84\%$ of the oracle one to restore validity on average. With a continuous index the cube is conservative ($c_{\mathrm{crit}}\ge1.08$ on the finest lattice we computed; this case is outside the scope of \cref{thm:Uc}), so the sign at the oracle bandwidth is opposite for the two kinds of profile. All of this is numerical; the analytic part of \cref{cor:oracle} is the formula for $\Lambda'_{\mathrm{MSE}}$. The average size excess at the oracle bandwidth is of order $\kappa^{-1/2}$, about $0.06/\sqrt\kappa$ for the smooth kernels with a continuous index, but the probability of exceeding the level is of order one, about $0.61$. Estimating the quantile surface well and calibrating validly are different goals: PAC validity at $\beta=0.05$ needs a bandwidth below $23$--$42\%$ of the oracle one in these computations (rounded outward; the truncation of the lattice makes these upper limits conservative). The oracle bandwidth uses the unknown $\nu^\ast$ and curvature and does not correspond to cross-validation or to the usual bandwidth rules for quantile regression, which target integrated risks; \cref{cor:trichotomy} is the statement that does not depend on it.

\begin{corollary}[The price of PAC validity for the naive method]\label{cor:Sbeta}
In the setting of \cref{thm:U}(ii),
\[
B^{2/(d+4)}(\chat-c^\ast)\Rightarrow \Omega_\Lambda M_\Lambda,\qquad \Omega_\Lambda:=\frac{\sa^{4/(d+4)}(c_Kq^\ast)^{-2/(d+4)}}{f^\ast\,\Lambda^{d/(d+4)}} .
\]
For $\beta<1/2$, among the limits $\Lambda\le\Lambda_{K,\beta}$ for which $\chat$ is asymptotically PAC valid at level $\beta$, the limit median accuracy $\Omega_\Lambda\mathrm{med}(M_\Lambda)$ is smallest at $\Lambda=\Lambda_{K,\beta}$, and as $\beta\to0$
\[
\Omega_{\Lambda_{K,\beta}}\asymp\bigl(\log(1/\beta)\bigr)^{2/(d+4)},\qquad\mathrm{med}(M_{\Lambda_{K,\beta}})=\sqrt{2\log\log(1/\beta)}\,(1+o(1)) .
\]
\end{corollary}

The factor $\sqrt{2\log\log(1/\beta)}$ comes from the maximum itself: in the limit the level is exceeded exactly when every window stays below its drift, and of the order of $\Lambda^{-d/2}\asymp\log(1/\beta)$ effectively independent windows near $\nu^\ast$ have a drift of order one. Choosing $\Lambda\le\Lambda_{K,\beta}$ requires the curvature $A$, so the undersmoothed naive method is not honest; \cref{sec:critical-rule} compares it with an honest rule that needs only an upper bound on the curvature and does not pay this factor. The limits are iterated, first $B\to\infty$ at fixed $\Lambda$ and then $\beta\to0$.

\paragraph{Extensions.}
With Lipschitz kernel weights the critical regime extends to a continuous index, whose limits the lattice limits approach as the relative spacing vanishes (\cref{thm:Uc}), and local linear quantile regression has the same distributional limits as the kernel-weighted quantile with the same kernel, under conditions that include a positive response density and an interior compact (\cref{thm:transfer,prop:LL}); both are stated in \cref{app:further}.

\subsection{A least favourable corner}\label{sec:corner}

When the least favourable point lies on the boundary, the gap grows linearly, and the windows near it are asymmetric. We treat a vertex of the cube with $k$-nearest-neighbour windows. Let $\nu^\ast=0$ and assume (A1) and
\begin{itemize}
\item[(C1)] $\Delta(0)=0$, $\Delta(\nu)=g^\top\nu+o(\|\nu\|)$ on $O:=\R^d_{\ge0}$ with $g\in(0,\infty)^d$, and $\inf_{\|\nu\|_\infty\ge\varepsilon}\Delta>0$ for every $\varepsilon>0$.
\end{itemize}
Write $\bar g:=\|g\|_1$, $\tilde g:=g/\bar g$, $q_0:=q(0)$ and $h:=(k/(Bq_0))^{1/d}$; the evaluation points are $c_g=hu_g$, $u_g\in s(\mathbb Z^d+U)\cap O$. In units of $h$, the limit window of a centre $u\in O$ is $W_u:=(u+\rho_uB_1)\cap O$, where $\rho_u$ solves $\mathrm{vol}((u+\rho B_1)\cap O)=1$; for the sup norm, $W_0=[0,1]^d$, and $W_u=u+[-\frac12,\frac12]^d$ when $\min_iu_i\ge\frac12$. Let $m(u)$ be the centroid of $W_u$, $b_\angle(u):=\tilde g^\top m(u)$, $Z_\angle$ the centred Gaussian field with covariance $\mathrm{vol}(W_u\cap W_{u'})$, $\Lambda_\angle:=\sqrt k\,\bar gh/\sa$, and define $M^\angle_\Lambda$, $\psi_\angle$, $p_\angle$ as before.

\begin{theorem}[Least favourable corner]\label{thm:corner}
Under (A1), (C1), (D) (in units of $h$), $k\to\infty$, $h\to0$ and $k/\log B\to\infty$, for (N) with an unconditional norm, conditionally on the design:
\begin{enumerate}
\item[(i)] if $\Lambda_\angle\to\infty$ and $\Lambda_\angle^2/\log(2+1/s_B)\to\infty$, then $(\Smax(\chat)-\alpha)/h\to\bar g\,b_{\angle,\min}$ in probability and in $L^1$;
\item[(ii)] if $s>0$ is fixed, $U_B\to U$ and $\Lambda_\angle\to\Lambda\in(0,\infty)$, then $\sqrt k(\Smax(\chat)-\alpha)\Rightarrow-\sa M^\angle_\Lambda$, with convergence of expectations;
\item[(iii)] the two transitions and their order hold as in \cref{thm:U}(iii)--(iii$'$), with $p_\angle(\Lambda^\ast_\angle)>1/2$, and $\Lambda_\angle=\Lambda$ at $k=(\sa\Lambda/\bar g)^{2d/(d+2)}(Bq_0)^{2/(d+2)}$;
\item[(iv)] as $\Lambda\to0$, $\log p_\angle(\Lambda)\asymp-\Lambda^{-d}$, and $\psi_\angle(\Lambda)$ and the median of $M^\angle_\Lambda$ equal $\sqrt{2d\log(1/\Lambda)}\,(1+o(1))$; hence $\Lambda_{\angle,\beta}\asymp(\log(1/\beta))^{-1/d}$.
\end{enumerate}
For $d=1$ the windows are $[a_u,a_u+1]$ with $a_u=\max(u-\frac12,0)$ and $b_\angle(u)=\max(u,\frac12)$.
\end{theorem}

So at a corner the critical number of neighbours is of order $B^{2/(d+2)}$, the naive error is of order $B^{-1/(d+2)}$, and the bandwidth trichotomy of \cref{cor:trichotomy} holds with $k=o(B^{2/(d+2)})$; the oracle bandwidth of the corner cell satisfies $\Lambda_\angle b_\angle(0)\to\sqrt{d/2}$ and lies in the middle regime. For the sup norm, the limit $b^\ast_\angle:=\inf_Ob_\angle$ of $b_{\angle,\min}$ as $s\to0$ satisfies $b^\ast_\angle\ge\frac d2(\prod_i\tilde g_i)^{1/d}$, with equality if and only if $\max_i\tilde g_i/\min_i\tilde g_i\le2$: away from the corner, the nearest-neighbour windows become boxes attached to the corner whose sides adapt to the direction of the gradient. Numerically (\cref{app:numerics}), $p(\Lambda^\ast)$ is about $0.516$ at the end of an interval and $0.522$--$0.525$ at a corner of the square, larger than in the interior, and PAC validity at $\beta=0.05$ requires about half of the number of neighbours at the marginal threshold in $d=2$. The proof (\cref{app:corner}) also shows that the structure lemma behind \cref{thm:U}(iv) does not need the covariance of the limit field to be positive definite; this matters at the boundary, where cells near the corner share their window. A least favourable point in the relative interior of a face, where the gap grows linearly in the normal direction and quadratically along the face, behaves differently (\cref{sec:face}).

\subsection{A least favourable point on a face}\label{sec:face}

When $\nu^\ast$ lies in the relative interior of a face of dimension $d_F\in\{1,\dots,d-1\}$, the gap grows linearly in the $d_N:=d-d_F$ normal directions and quadratically along the face, and the number of windows that compete for the maximum grows. After reflecting coordinates, write $\nu=(\nu_N,\nu_T)\in[0,1]^{d_N}\times[0,1]^{d_F}$, with the face in $\{\nu_N=0\}$ and $\nu^\ast=(0,\nu^\ast_T)$, $\nu^\ast_T\in(0,1)^{d_F}$. Assume (A1) and
\begin{itemize}
\item[(F1)] $\Delta(\nu)=g^\top\nu_N+\frac12(\nu_T-\nu^\ast_T)^\top A(\nu_T-\nu^\ast_T)+o(\|\nu_N\|_1+\|\nu_T-\nu^\ast_T\|^2)$ as $\nu\to\nu^\ast$ in $\Nset$, with $g\in(0,\infty)^{d_N}$ and $A\succ0$, and $\inf_{\|\nu-\nu^\ast\|\ge\varepsilon}\Delta>0$ for every $\varepsilon>0$.
\end{itemize}
We treat $k$-nearest neighbours in an unconditional norm, as at a corner: $h:=(k/(Bq^\ast))^{1/d}$, evaluation points $c_g=\nu^\ast+hu_g\in\Nset$ with $u_g\in s_B(\mathbb Z^d+U_B)$, relative spacings $s_B$ in a fixed compact interval $[s_1,s_2]\subset(0,\infty)$ and an arbitrary offset $U_B$, neighbour sets $J_g$ and rank excesses $e_g$. In units of $h$, the limit window of a centre $u\in O_F:=\R^{d_N}_{\ge0}\times\R^{d_F}$ is $W_u:=(u+\rho_uB_1)\cap O_F$ with $\mathrm{vol}(W_u)=1$; moving $u$ along the face translates it, and its normal drift $b_F(u_N):=\tilde g^\top\int_{W_u}w_N\,dw$, with $\tilde g:=g/\bar g$ and $\bar g:=\|g\|_1$, depends on $u_N$ only. Let $m_\flat$ be the minimum of $b_F$ over the normal parts $u_N\ge0$ of the lattice, the drift of the first normal layer, and
\[
\Lambda_B:=\frac{\sqrt k\,\bar gh}{\sa},\qquad a_B:=\Lambda_Bm_\flat,\qquad\varepsilon_B:=\frac{\sqrt k\,h^2}{2\sa}.
\]
In standard units a window centred at $u_g$ has drift close to $\Lambda_Bb_F(u_{g,N})+\varepsilon_Bu_{g,T}^\top Au_{g,T}$, so all cells of the first layer within about $\varepsilon_B^{-1/2}$ cells of $\nu^\ast$ along the face compete, and their number tends to infinity. The limit is expressed through the exact standardized drifts
\[
m_g:=\frac{\sum_{j\in J_g}\Delta(\nu_j)-e_g}{\bigl(\sum_{j\in J_g}F_{\nu_j}(c^\ast)(1-F_{\nu_j}(c^\ast))\bigr)^{1/2}},\qquad\lambda_B:=\sum_g\bar\Phi(m_g),\qquad\bar\Phi:=1-\Phi ;
\]
$\lambda_B$ is the expected number of cells that would exceed $c^\ast$ if each cell were Gaussian. The exact exceedance probabilities are $p_g:=\Prob\{\chat_g>c^\ast\}$. Let $G$ be a standard Gumbel variable, $\Prob\{G\le x\}=\exp(-e^{-x})$, so that $\E G=\gamma$, Euler's constant.

\begin{theorem}[Least favourable point on a face]\label{thm:face}
Assume (A1), (F1) and (D) (in units of $h$, with the constant $L_0$ of \cref{app:face}), $k\to\infty$, $h\to0$, $k/\log B\to\infty$ and relative spacings $s_B\in[s_1,s_2]\subset(0,\infty)$. For (N) with an unconditional norm, conditionally on the design:
\begin{enumerate}
\item[(i)] \emph{Poisson regime.} $\Prob\{\Smax(\chat)>\alpha\}-\exp(-\lambda_B)\to0$. The same holds with $\lambda_B$ replaced by $\sum_gp_g$, and $\Prob\{\Smax(\chat)>\alpha\}-\prod_g(1-p_g)\to0$.
\item[(ii)] \emph{Gumbel limit.} If $\lambda_B\to e^{-x}$ with $x\in\R$, then $a_B^2=d_F\log(1/h)\,(1+o(1))$, $k/B^{2/(d+2)}\to\infty$,
\[
\frac{a_Bf^\ast\sqrt k\,(\chat-c^\ast)}{\sa}\Rightarrow G-x,\qquad\Prob\{\Smax(\chat)>\alpha\}\to\exp(-e^{-x}),
\]
and $a_B\sqrt k(\sup_\nu\E S_\nu(\chat)-\alpha)\to\sa(x-\gamma)$; the same limit holds with $\E\Smax(\chat)$ and with $\E S_{\nu^\ast}(\chat)$.
\item[(iii)] \emph{Sharpness.} If $a_B^2/(d_F\log(1/h))\to\theta\in[0,\infty]$ with $\theta\ne1$, then $\Prob\{\Smax(\chat)>\alpha\}\to0$ if $\theta<1$ and $\to1$ if $\theta>1$.
\end{enumerate}
For random designs the statements hold in probability over the design as in \cref{thm:U}, with $\lambda_B$, which depends on the design, converging in probability in (ii).
\end{theorem}

So on a face the lower bound of \cref{prop:sandwich} is asymptotically exact: at the level that matters, the cells are asymptotically independent. In the interior it is not: in the setting of \cref{thm:U}(ii), whenever two windows of the limit lattice overlap, the limit $p_K(\Lambda)$ of the probability of violation exceeds the limit $\prod_u\Phi(\Lambda b_K(u))$ of $\prod_g(1-p_g)$ (\cref{app:face-more}). The marginal statements in (ii) concern the bounded quantities $S_\nu(\chat)$; the expectation of $\chat$ itself need not exist.

\begin{corollary}[The thresholds merge]\label{cor:face}
In the setting of \cref{thm:face}, let
\[
k^\ast_B:=(Bq^\ast)^{2/(d+2)}\Bigl(\frac{\sa^2\,d_F\log B}{(d+2)\,\bar g^2m_\flat^2}\Bigr)^{d/(d+2)} .
\]
\begin{enumerate}
\item[(a)] Along sequences with $\lambda_B\to e^{-x}$, $\chat$ is asymptotically uniformly marginally valid if $x<\gamma$ and not if $x>\gamma$, and asymptotically PAC valid at level $\beta$, in the sense of \cref{thm:U}(iii), if and only if $x\le-\log\log(1/\beta)$. At $x=\gamma$, where the sign of the first-order marginal error changes,
\[
\Prob\{\Smax(\chat)>\alpha\}\to\exp(-e^{-\gamma})=0.5704\ldots,
\]
whatever $d$, $d_F$, $g$, $A$, the unconditional norm, $s_B$, $U_B$, the design and $\alpha$, which enter only through the number of neighbours at which this happens.
\item[(b)] For every $\eta\in(0,1)$, $\Prob\{\Smax(\chat)>\alpha\}\to0$ if $k\le(1-\eta)k^\ast_B$ and $\to1$ if $k\ge(1+\eta)k^\ast_B$. Hence every sequence along which the probability of violation has a limit in $(0,1)$ has $k/k^\ast_B\to1$: the thresholds of PAC validity at all levels merge to first order, and along sequences with $\lambda_B\to e^{-x}$ the threshold of marginal validity joins them.
\item[(c)] If $k\asymp B^{2/(d+2)}$, the order that minimizes the first-order mean squared error of the window quantile at $\nu^\ast$, where the window is one-sided and its bias is of order $h$, then $\Lambda_B$ is bounded and $\Prob\{\Smax(\chat)>\alpha\}\to0$. If $k\asymp B^{4/(d+4)}$, the interior order of \cref{cor:oracle}, then $\Prob\{\Smax(\chat)>\alpha\}\to1$.
\end{enumerate}
\end{corollary}

For evaluation points at fixed positions, with nested neighbour sets and (D) at a fixed scale, there are numbers of neighbours along which $\lambda_B$ tends to any prescribed value (\cref{prop:face-exist} in \cref{app:further}); for evaluation points that move with the bandwidth this is open.

\begin{corollary}[A number of neighbours that is safe at interior, vertex and face points]\label{cor:safe}
For $k$-nearest neighbours with a fixed relative spacing and an arbitrary offset, if $k\to\infty$, $k/\log B\to\infty$ and $k=o(B^{2/(d+2)})$, then $\Prob\{\Smax(\chat)>\alpha\}\to0$ at an interior least favourable point (under the assumptions of \cref{thm:U}), at a vertex (under those of \cref{thm:corner}) and on a face (under those of \cref{thm:face}). The order cannot be relaxed to $O(B^{2/(d+2)})$, because of the vertex; on a face the threshold is at $k^\ast_B$, larger by a factor of order $(\log B)^{d/(d+2)}$, and in the interior at the order $B^{4/(d+4)}$.
\end{corollary}

The corollary covers these three geometries only; faces on which a normal component of the gradient vanishes, degenerate curvature along the face, several least favourable points and windows other than nearest neighbours are not covered. It is also stated for a relative spacing that is fixed in each setting: one grid with fixed absolute positions and a varying $k$ is covered on a face, by the uniformity in $s_B$, but not, as written, in the interior or at a vertex.

The probability of violation is thus the probability that a Poisson variable with mean $\lambda_B$ vanishes. Two facts make the Poisson approximation work: cells with disjoint windows are exactly independent given the design, and, unlike at a corner, distinct cells on a face have distinct windows, so overlapping cells have correlation bounded away from one (\cref{lem:face-geom}). The Gaussian approximation at the level $a_B\asymp\sqrt{\log B}$ is a moderate-deviation statement \citep{chenfangshao2013}, available because $k\gg B^{2/(d+2)}$ there. The route, a Chen--Stein bound with the largest correlation below one, is that of \citet{huslerkratz1994,huslerkratz1995} for normal sequences crossing a boundary; here the events are non-Gaussian local quantile events, and the correlation bound comes from the geometry of the windows. The constant $\exp(-e^{-\gamma})$ is the probability that a Gumbel variable falls below its mean, the same for every location and scale, so its universality is that of the Gumbel limit; what is specific to the face is the Poisson regime, the merging of the thresholds and the bandwidth calculus below.

On a face the conclusions differ from the interior in three ways. First, the bandwidth calculus: the window at $\nu^\ast$ is one-sided and its bias is of order $h$, so the pointwise mean-squared-error optimal number of neighbours is of order $B^{2/(d+2)}$, much smaller than the interior order $B^{4/(d+4)}$; at that order the naive critical value is conservative, it fails once $k$ exceeds it by a factor of order $(\log B)^{d/(d+2)}$, and at the interior order it fails with probability tending to one (\cref{cor:face}(b),(c)). A bandwidth that suits an interior least favourable point is therefore far too wide when the least favourable point lies on a face. Second, the thresholds of PAC validity at all levels merge to first order, whereas in the interior \cref{thm:U}(iv) keeps them apart. Third, along sequences with $\lambda_B\to e^{-x}$ the probability of violation at the threshold of validity on average tends to $\exp(-e^{-\gamma})\approx0.570$, the probability that a Gumbel variable falls below its mean; this constant is a limit that is not reached at practical budgets.

The convergence is slow, as for normal maxima \citep{hall1979}. In a Gaussian model of the limit (\cref{app:numerics}), in which $\varepsilon$ stands for $\varepsilon_B$ times the curvature along the face, the probability of violation at the marginal threshold is $0.528$ at $\varepsilon=10^{-1}$ and reaches $0.566$ only at $\varepsilon=10^{-24}$, for independent cells along a one-dimensional face; in the pre-specified simulation of \cref{sec:exp-face}, with budgets up to $2\cdot10^7$, it was $0.51$ to $0.53$. The proofs are in \cref{app:face}.

\subsection{Finite budgets at any location}\label{sec:finite}

The limit theorems describe particular geometries. Two statements hold at every budget, for every location and number of least favourable points, and for every finite set of evaluation points. In this subsection the design, a finite set $\mathcal G$ of $N$ evaluation points, non-negative weights $w_{gj}$ with $W_g:=\sum_jw_{gj}>0$ (nearest neighbours, kernel weights with any profile, or any other weights that do not depend on the responses) and rank excesses $e_g\in[0,\bar e]$ are fixed before the responses, and the design points lie in $\Nset$ as in \cref{sec:naive}; the \emph{window} of $g$ is $\{j:w_{gj}>0\}$, $\chat_g$ is the weighted quantile of \cref{sec:setup} at $g$, $\chat:=\max_g\chat_g$, and $p_g:=\Prob\{\chat_g>c^\ast\}$.

\begin{proposition}[Finite-budget bounds]\label{prop:sandwich}
Let the design, the evaluation points, the weights and the rank excesses be fixed before the responses, let $c^\ast<\infty$, and assume that no $F_{\nu_j}$ has an atom at $c^\ast$. Then, wherever the least favourable point lies and for every budget,
\[
\prod_g(1-p_g)\ \le\ \Prob\{\Smax(\chat)>\alpha\}\ \le\ \prod_{g\in I}(1-p_g)
\]
for every set $I$ of evaluation points whose windows are pairwise disjoint.
\end{proposition}

The lower bound is the probability of violation that independent cells would have; it follows from Harris' inequality, because each event $\{\chat_g\le c^\ast\}$ is increasing in the indicators $\ind\{T_j\le c^\ast\}$. The upper bound uses only that cells with disjoint windows are independent. Neither bound uses the null slice: \cref{prop:sandwich} holds for any independent responses without atoms at $c^\ast$, with weights fixed before the responses.

The second statement compares the probability of violation with a Gaussian orthant probability. Let $F_j:=F_{\nu_j}(c^\ast)$, $\Delta_j:=F_j-(1-\alpha)$, $v_g:=\sum_jw_{gj}^2F_j(1-F_j)$, $\mu_g:=\sum_jw_{gj}\Delta_j-e_g$ and $m_g:=\mu_g/\sqrt{v_g}$, which for nearest neighbours is the standardized drift of \cref{sec:face}; let $\bar w_g:=\max_jw_{gj}$ and $\kappa_{\mathcal G}:=\min_g\sum_jw_{gj}^2/\bar w_g^2$, which is $k$ for nearest neighbours; and let $P_G:=\Prob\{Z_g\le m_g\text{ for all }g\text{ with }v_g>0\}$ for a centred Gaussian vector $Z$ with $\mathrm{Cov}(Z_g,Z_{g'})=\sum_jw_{gj}w_{g'j}F_j(1-F_j)/\sqrt{v_gv_{g'}}$, the correlation of the window sums.

\begin{theorem}[Gaussian approximation at a finite budget]\label{thm:R}
Under the assumptions of \cref{prop:sandwich}, with the design points in $\Nset$, let $\kappa_{\mathcal G}\ge4\bar e/(\alpha\min_g\bar w_g)$. Then
\[
\bigl|\Prob\{\Smax(\chat)>\alpha\}-P_G\bigr|\le C_1\Bigl(\frac{\log^5(\max(N,2)B)}{\sa^2\kappa_{\mathcal G}}\Bigr)^{1/4}+2N\exp\Bigl(-\frac{\alpha\kappa_{\mathcal G}}{19}\Bigr),
\]
where $C_1$ is an absolute constant, given by the constant of \citet[Theorem~2.1]{cckk2022} with $b_1=b_2=1$.
\end{theorem}

The violation event is the event that a sum of $B$ independent vectors, one for each simulation, lies in a hyperrectangle; the windows may overlap arbitrarily, and correlations close to one do no harm. The proof (\cref{app:gauss}) treats the cells whose window variance is small by a Bernstein bound and the others by the high-dimensional central limit theorem for hyperrectangles of \citet{cckk2022}. In the critical regimes of \cref{thm:U,thm:corner} and in \cref{thm:face}(ii) the number of neighbours is at least a power of $B$ (for kernel weights whose profile is bounded below near the origin, (D) gives $\kappa_{\mathcal G}\ge c_2\kappa$ for large $B$, and then the condition of \cref{thm:R} on $\kappa_{\mathcal G}$ holds; \cref{app:gauss}), so $\Prob\{\Smax(\chat)>\alpha\}-P_G\to0$ and the limits there are limits of $P_G$; where only $k/\log B\to\infty$ is assumed, as in \cref{cor:safe}, the bound gives no conclusion. The bound has no numerical value at practical budgets: for $N=10^3$, $B=2\cdot10^7$ and $k=5000$ the factor multiplying $C_1$ is $13.3$. $P_G$, like $\lambda_B$, depends on $c^\ast$ and is not a diagnostic that a user can compute, and the Gaussian approximation with the exact marginals $p_g$, which predicted the pre-specified simulation of \cref{sec:exp-face} to within $0.03$, is not covered by \cref{thm:R}.

\Cref{prop:sandwich,thm:R} use the weights only through the requirement that they are fixed before the responses. They therefore apply to weights learned from a separate part of the simulation library, as the conditioning convention of \cref{sec:setup} allows: for instance, to the weights of a quantile regression forest \citep{meinshausen2006} grown on one part of a library on the null slice, with the leaf counts that define the weights taken on the other part, $B$ being the size of the second part; the first part is spent on learning the weights. The library must be split once, into the part that shapes the weights and the part whose responses are weighted: in a forest whose trees each split their own subsample \citep{wager2018,athey2019grf}, a response that shaped one tree is weighted by others. A forest grown on the whole library weights the responses that shaped its leaves, and gradient-boosted and neural quantile regression are not weighted quantiles; neither is covered. For a library amortized over $(\mu,\nu)$, as in LF2I, \cref{prop:sandwich} still holds, but \cref{thm:R} does not apply, because its proof uses $F_j\ge1-\alpha$ at every design point.

\section{The price of honest calibration}\label{sec:price}

\Cref{sec:exact} shows that the naive critical value is valid with high probability only if the bandwidth is undersmoothed with a factor that depends on the unknown curvature. This section asks what a procedure that is valid with high probability for \emph{every} model in a class must pay, and how to pay it. Honest calibration is one-sided certified maximization of $\nu\mapsto t_0(\nu)$, observed only through order statistics of simulations; the gap $\Delta_\eta$ of \cref{sec:setup} plays the role of the optimization gap, the confidence level $\beta$ that of a failure probability, and the binomial variance $\alpha(1-\alpha)$ that of a noise variance. The certified-optimization counterpart is studied in the companion paper \citep{companionTheory}.

\subsection{Classes}\label{sec:classes}

Write $R(\nu):=\{t:F_\nu(t)\ge1-\alpha\}$ for the upper-tail region and use the sup norm $\|\cdot\|$ on $\Nset$ unless stated otherwise.

\begin{definition}[Classes]\label{def:classes}
$\Pcl^{\mathrm{glob}}(L)$ is the set of models whose null distributions satisfy $\sup_t|F_\nu(t)-F_{\nu'}(t)|\le L\|\nu-\nu'\|$ for all $\nu,\nu'$. $\Pcl^{\mathrm{loc}}(L,r)$ requires this only for $\|\nu-\nu'\|\le r$ and only for $t\in R(\nu)\cup R(\nu')$. For a declared curvature $H$ and a known lower bound $\underline t$, $\Pcl(L,H;\underline t)$ is the set of models such that
\begin{itemize}
\item[(P0$'$)] $c^\ast\ge\underline t$, and either $\sup_\nu t_0(\nu)$ is attained or $\underline t<c^\ast$;
\item[(P1)] for every $t\ge\underline t$, $\varphi_t(\nu):=\Fm_\nu(t)$ is $C^1$ on $\Nset$ with $|\partial_i\varphi_t|\le L$ and $\|\nabla\varphi_t(\nu)-\nabla\varphi_t(\nu')\|_2\le H\|\nu-\nu'\|_2$.
\end{itemize}
\end{definition}

The classes constrain only the distribution of the statistic on the null slice; the data model is otherwise arbitrary, and the statistic may have atoms. $\Pcl^{\mathrm{glob}}(L)\subset\Pcl^{\mathrm{loc}}(L,r)$, so a lower bound for procedures that are honest over $\Pcl^{\mathrm{glob}}(L)$ applies to procedures honest over $\Pcl^{\mathrm{loc}}(L,r)$. In (P1), boundary points use the continuous extension of the gradient; taking $\underline t:=t_0(\nu_1)$ at any point $\nu_1$ where $t_0$ has been computed makes (P0$'$) automatic, and the closer $\underline t$ is to $c^\ast$, the smaller the $H$ that can be certified. The class $\Pcl(L,H;\underline t)$ is monotone: larger $(L,H)$ or smaller $\underline t$ give a larger class, so a declared curvature can be certified conservatively.

\begin{lemma}\label{lem:cstar}
(i) If $P\in\Pcl^{\mathrm{glob}}(L_F)$, then $c^\ast$ is finite, $\Smax$ is right-continuous, $\Delta\ge0$ attains its minimum $\Delta_{\min}:=\alpha-\Smax(c^\ast)$, and $\Delta_\eta$ is $L_F$-Lipschitz and attains its minimum $g_\eta\ge0$.
(ii) If $P\in\Pcl^{\mathrm{loc}}(L,r)$, then $c^\ast$ is finite, $c^\ast+\eta\in R(\nu)$ for every $\nu$, $|\Delta_\eta(\nu)-\Delta_\eta(\nu')|\le L\|\nu-\nu'\|$ whenever $\|\nu-\nu'\|\le r$, and $\Delta_\eta$ attains its minimum $g_\eta\ge0$.
\end{lemma}

We write $L_\eta$ for the smallest constant with $|\Delta_\eta(\nu)-\Delta_\eta(\nu')|\le L_\eta\|\nu-\nu'\|$ for all $\nu,\nu'$; under (i), $L_\eta\le L_F$, and under (ii), $L_\eta\le L$ because $\Nset$ is convex. No continuity of $T$ is needed (\cref{app:lower}). $g_\eta=0$ if and only if some least favourable point puts no mass of $T$ on $(c^\ast,c^\ast+\eta]$.

\subsection{An instance-dependent lower bound}\label{sec:lb}

\begin{assumption}[Base instance]\label{ass:base}
$\alpha\le1/2$, $\beta<1/4$ and $P_0\in\Pcl^{\mathrm{glob}}(L_F)$; for some $\omega\in(0,1/4]$, $\varsigma:=L-L_F/(1-2\omega)>0$; put $m_0:=\min(\omega\alpha,\varsigma)$.
\end{assumption}

Call $\bar\Delta:\Nset\to[0,\infty)$ an \emph{admissible majorant of slope} $\lambda\in[0,1)$ if $\bar\Delta$ is $\lambda \varsigma$-Lipschitz and $\bar\Delta\ge\Delta_\eta$ on $\{\bar\Delta<(1+\lambda)m_0\}$. Let $c_{\alpha,\omega}:=\alpha(1-2\omega)(1-\alpha-\omega\alpha)/2$ and $V_{d,\lambda}:=(2(1+\lambda)/(1-\lambda))^d$.

\begin{theorem}[Price of validity]\label{thm:LB}
Under \cref{ass:base}, let a procedure with budget $B$ be honest over $\Pcl^{\mathrm{glob}}(L)$ at levels $(\alpha,\beta)$. If $\Prob_{P_0}\{\chat\le c^\ast+\eta\}\ge1/2$, then for every admissible majorant $\bar\Delta$ of slope $\lambda$
\[
B\ \ge\ c_{\alpha,\omega}\,\log\frac1{4\beta}\,\Bigl(\frac \varsigma2\Bigr)^d\,\frac1{V_{d,\lambda}}\int_{\{\bar\Delta<m_0\}}\frac{dx}{\bar\Delta(x)^{d+2}} .
\]
\end{theorem}

The proof (\cref{app:lower}) perturbs $P_0$, for every $x$ with $\bar\Delta(x)+\zeta<m_0$, by a \emph{binary reweighting} at the target threshold $c'=c^\ast+\eta$: on the null slice near $x$, the density of the data is multiplied by $1-\Upsilon(\nu)/F_\nu(c')$ where $T\le c'$ and by $1+\Upsilon(\nu)/S_\nu(c')$ where $T>c'$, with the conical height $\Upsilon(\nu)=(\bar\Delta(x)+\zeta-\varsigma\|\nu-x\|)_+$, so that the conditional law of the data given $T$ is unchanged. The perturbed model stays in $\Pcl^{\mathrm{glob}}(L)$, and it is violated at $x$ on the event $\{\chat\le c'\}$; lifting the rejection probability at the same threshold that defines success is what makes a density assumption unnecessary. A transportation inequality for adaptive sampling \citep{kaufmann2016,garivier2019} forces about $c_{\alpha,\omega}\log(1/\beta)(\bar\Delta(x)+\zeta)^{-2}$ calls near $x$. The perturbations overlap and their radii vary with $x$; a covering lemma for balls of variable radius (\cref{lem:K} in \cref{app:lower}) turns the pointwise requirements into the integral.

\begin{corollary}[Shapes]\label{cor:LBshapes}
Under the assumptions of \cref{thm:LB}, suppose $\Prob_{\thnu}\{c^\ast<T\le c^\ast+\eta\}\le f_{\max}\eta$ wherever $\Delta(\nu)<(1+L_\Delta/\varsigma)m_0$, where $\Delta$ is $L_\Delta$-Lipschitz with $L_\Delta<\varsigma$, and let $\bar c:=c_{\alpha,\omega}\log(1/(4\beta))(\varsigma/2)^d/V_{d,L_\Delta/\varsigma}$.
\begin{enumerate}
\item[(i)] \emph{Flat instances} ($\Delta\equiv0$, which includes pivotal statistics): if $f_{\max}\eta<m_0$ and $f_{\max}\eta<(\bar c/B)^{1/(d+2)}$, then $\Prob_{P_0}\{\chat>c^\ast+\eta\}>1/2$.
\item[(ii)] \emph{Quadratic peak}: if $\Delta(x)\le a_\Delta\|x-x^\ast\|^2$ on $B(x^\ast,r_0)$ for some $x^\ast\in\Nset$ with $r_0:=(f_{\max}\eta/a_\Delta)^{1/2}\le1$ and $2f_{\max}\eta<m_0$, then $\Prob_{P_0}\{\chat\le c^\ast+\eta\}\ge1/2$ forces
\[
f_{\max}\eta\ge\bigl(2^{-(d+2)}\bar c/(a_\Delta^{d/2}B)\bigr)^{2/(d+4)}.
\]
\end{enumerate}
\end{corollary}

Part (i) says that an honest procedure cannot discover that no correction is needed: on a flat instance, in particular a pivotal one, where the oracle critical value is known from a single simulation point, it still pays accuracy of order $B^{-1/(d+2)}$; this is the calibration counterpart of the constant-function example of \citet{bachoc2021}. It is the opposite of the naive method, which on a flat instance is conservative (\cref{sec:exact}, the limit $\Lambda\to0$) but not honest. Part (ii) shows that the price is much smaller when the least favourable point is sharp. The integral also decides whether any finite budget suffices.

\begin{proposition}[Finite budget if and only if $\Delta_\eta$ has no zero]\label{prop:finite}
Let $\alpha\le1/2$, $\beta<1/4$, $P_0\in\Pcl^{\mathrm{glob}}(L_F)$ with $L_F<L$, and $\eta\ge0$.
(i) If $g_\eta=0$, every procedure with a finite budget that is honest over $\Pcl^{\mathrm{glob}}(L)$ satisfies $\Prob_{P_0}\{\chat\le c^\ast+\eta\}\le\beta$.
(ii) If $g_\eta>0$, the procedure $\mathcal A^+$ of \cref{sec:adaptive}, for any $c_n\ge1/2$, is honest over $\Pcl^{\mathrm{glob}}(L)$, and with a finite budget $B\ge B_{\mathrm{UB}}(\eta)$ depending on $P_0$ it satisfies $\Prob_{P_0}\{c^\ast\le\chat^+\le c^\ast+\eta\}\ge1-1.02\beta$.
\end{proposition}

If every $F_\nu$ is continuous at $c^\ast$, then $g_0=0$, so an honest procedure outputs a critical value strictly above $c^\ast$ with probability at least $1-\beta$, whatever its budget. For lattice statistics, whose values lie in a common locally finite set, $\Delta_\eta=\Delta$ for small $\eta$, and $g_0$ is the discreteness slack at the least favourable point; if it is positive, $\mathcal A^+$ outputs exactly the oracle critical value with probability at least $1-1.02\beta$, at a budget of order $\alpha(1-\alpha)\log(1/\beta)L^d\int\Delta^{-(d+2)}$ when $L_\Delta<\varsigma$ (\cref{rem:lattice} in \cref{app:lower}).

\subsection{An adaptive procedure}\label{sec:adaptive}

The procedure is the certified optimistic tree search of \citet{bachoc2021} and \citet{demontbrun2024}, transposed to calibration: the role of an upper confidence bound on a function value is played by an order statistic of simulations at a cell centre with an inflated rank.

\paragraph{Tree and levels.}
Depth-$h$ cells are the dyadic cubes of side $2^{-h}$, with centres $\nu_{h,i}$ and sup-norm radius $r_h:=2^{-h-1}$. Fix $c_n>0$. For a candidate first depth $h'$ and $h\ge h'$ let
\[
\beta_h:=\frac{6\beta}{\pi^2(h-h'+1)^2},\qquad
n_h:=\Bigl\lceil c_n\,2\alpha(1-\alpha)\,\frac{\log(1/\beta_h)}{(Lr_h)^2}\Bigr\rceil,\qquad
\hat p_h:=1-\alpha+Lr_h ,
\]
and let $m_h$ be the smallest $m$ with $\Prob\{\Bin(n_h,\hat p_h)\ge m\}\le\beta_h$. The first sampled depth $h_0$ is the smallest $h'$ with $\hat p_{h'}<1$ and $m_{h'}\le n_{h'}$; the levels are then fixed with $h'=h_0$, so that $\sum_{h\ge h_0}\beta_h=\beta$. All these quantities depend only on $(L,\alpha,\beta,c_n,d)$.

\paragraph{Algorithm $\mathcal A^+$.}
Evaluating a cell $(h,i)$ means simulating $n_h$ fresh draws at its centre and recording the $m_h$-th order statistic $U_{h,i}$.
\begin{enumerate}
\item Evaluate all $2^{dh_0}$ cells of depth $h_0$; if the budget does not allow this, output $\chat^+=+\infty$.
\item While the remaining budget is at least $2^dn_{h+1}$ for the active cell $(h,i)$ with the largest $U$ (ties broken lexicographically): split it and evaluate all $2^d$ children.
\item Let $M_t$ be the largest $U$ over the active cells after the $t$-th split, $t=0,1,\dots$. Output $\chat^+:=\min_tM_t$.
\end{enumerate}

\begin{theorem}[Path union]\label{thm:AC1}
If $P\in\Pcl^{\mathrm{loc}}(L,r)$ with $r\ge r_{h_0}$, then for every budget $\Prob_P\{\Smax(\chat^+)>\alpha\}\le\beta$.
\end{theorem}

At every time, the active cell that contains a least favourable point lies on the fixed path of dyadic cells containing it, so a failure is contained in the union of the bad events \emph{along this one path}; the failure probability is split across depths, not across cells, and the running-minimum output remains valid (\cref{app:upper}; the general form of the path union is in the companion paper).

\begin{assumption}[Instances for the upper bound]\label{ass:ub}
$P\in\Pcl^{\mathrm{loc}}(L,r)$ with $r\ge r_{h_0}$; $\alpha\le1/2$, $c_n\ge1/2$ and $\beta\le1/4$; $\eta\ge0$ and $g_\eta>0$.
\end{assumption}

Let $C_2:=1+(c_n(1-\alpha))^{-1/2}+(c_n(1-\alpha))^{-1}$, $\chi_a:=c_n(1-\alpha)a^2C_2^2/(1+aC_2/3)$ and $\ell_\beta:=\log(1/(0.61\beta))$; let $a\ge1$ be the smallest number with $\chi_a\ge1+(d+8)\log2/\ell_\beta$, and put $\vartheta:=(1+a)C_2$, $h_\eta:=\min\{h\ge h_0:\vartheta Lr_h\le g_\eta\}$ and $J^+_\eta:=\int_\Nset\Delta_\eta(x)^{-(d+2)}dx\le g_\eta^{-(d+2)}$.

\begin{theorem}[Adaptive upper bound]\label{thm:UB}
Under \cref{ass:ub}, let $\mathcal N$ be the set of cells $v$ with $h_0\le h(v)<h_\eta$ and $\Delta_\eta(\nu_v)<\vartheta Lr_{h(v)}$, and let
\[
M_{\det}:=2^{dh_0}n_{h_0}+\sum_{v\in\mathcal N}2^dn_{h(v)+1},\qquad
B_{\mathrm{UB}}(\eta):=C_{d,a}\,c_n\alpha(1-\alpha)\,\bar\ell_\eta\,L^dJ^+_\eta+3\cdot2^{dh_0}n_{h_0+1},
\]
where $\bar\ell_\eta:=\log(1/\beta)+2\log(h_\eta-h_0+1)+1$ and $C_{d,a}:=2^{3d+9}(\vartheta+1)^{d+2}$. Then $M_{\det}\le B_{\mathrm{UB}}(\eta)/2$ and, for every budget $B>M_{\det}$,
\[
\Prob_P\{\chat^+>c^\ast+\eta\}\ \le\ \frac{0.02\,\beta\,M_{\det}}{B-M_{\det}} .
\]
In particular $B\ge B_{\mathrm{UB}}(\eta)$ implies $\Prob_P\{c^\ast\le\chat^+\le c^\ast+\eta\}\ge1-1.02\beta$.
\end{theorem}

On the event $\{\chat^+>c^\ast+\eta\}$, every split cell belongs to a random set of \emph{passing} cells, whose order statistic exceeds $c^\ast+\eta$; the near-least-favourable cells $\mathcal N$ are charged in full, and their layer sums convert into the integral $J^+_\eta$; a cell outside $\mathcal N$ passes with probability proportional to $\beta$, because the inflated rank that makes its order statistic a valid bound also makes it unlikely to exceed the target when the cell is far from least favourable; and the expected cost of the subtrees rooted at such cells is controlled by a far-subtree lemma (\cref{lem:farII}). The event $\{U_v>c^\ast+\eta\}$ is governed by $F_\nu(c^\ast+\eta)=1-\alpha+\Delta_\eta(\nu)$ itself, so atoms cause no difficulty.

\paragraph{Matching.}
The two bounds combine as follows.

\begin{theorem}[Price of honest calibration]\label{thm:calib}
Let $\alpha\le1/2$, $\beta<1/4$, $P_0\in\Pcl^{\mathrm{glob}}(L_F)$ and $\eta\ge0$, and let $\omega\in(0,1/4]$ satisfy $L>L_F(2-2\omega)/(1-2\omega)$; put $\varsigma:=L-L_F/(1-2\omega)$, $\bar\lambda:=L_F/\varsigma<1$ and $m_0:=\min(\omega\alpha,\varsigma)$.
\begin{enumerate}
\item[(a)] If a procedure with budget $B$ is honest over $\Pcl^{\mathrm{glob}}(L)$ at levels $(\alpha,\beta)$ and $\Prob_{P_0}\{\chat\le c^\ast+\eta\}\ge1/2$, then
\[
B\ \ge\ \frac{3\alpha(1-\alpha)}{16}\Bigl(\frac{\varsigma(1-\bar\lambda)}{4(1+\bar\lambda)}\Bigr)^d\log\frac1{4\beta}\int_{\{\Delta_\eta<m_0\}}\frac{d\nu}{\Delta_\eta(\nu)^{d+2}} .
\]
\item[(b)] $\mathcal A^+$ with $c_n=1$ depends only on $(L,\alpha,\beta,d)$ and is honest over $\Pcl^{\mathrm{loc}}(L,r_{h_0})\supset\Pcl^{\mathrm{glob}}(L)$ for every budget. If $g_\eta>0$ and $h_0\ge1$, there is $C^{\mathrm{cal}}_d$, depending only on $d$, such that every budget
\[
B\ \ge\ C^{\mathrm{cal}}_d\,\alpha(1-\alpha)\,\bar\ell_\eta\,L^d\int_\Nset\frac{d\nu}{\Delta_\eta(\nu)^{d+2}},\qquad\bar\ell_\eta=\log\frac1\beta+O\Bigl(1+\log\log\frac L{g_\eta}\Bigr),
\]
gives $\Prob_{P_0}\{c^\ast\le\chat^+\le c^\ast+\eta\}\ge1-1.02\beta$.
\end{enumerate}
\end{theorem}

The two sides have the same integrand and the same factor $\alpha(1-\alpha)$; neither uses a density bound, and atoms of $T$, including atoms at $c^\ast$ and at $c^\ast+\eta$, are allowed. Their ratio depends only on $d$, $\alpha$, $\omega$, $L/\varsigma$, $\bar\lambda$, on $\bar\ell_\eta/\log(1/(4\beta))$, which is $1+O((1+\log\log(L/g_\eta))/\log(1/\beta))$ for $\beta\le1/16$, and on the share of the integral outside $\{\Delta_\eta<m_0\}$, which is negligible when $g_\eta$ is small. The same procedure, which depends only on $(L,\alpha,\beta,d)$, achieves this on every such instance simultaneously. The qualifications are: the first sampled depth $h_0\ge1$; the declared modulus must exceed that of the instance; and the constants grow exponentially in $d$ and are not useful as numerical predictions (for $d=1$, $C^{\mathrm{cal}}_1\le1.1\cdot10^7$; at $\alpha=\beta=0.05$ the factor in the proof is $2C_{1,1}\approx3.0\cdot10^6$, consistent with the crossover in \cref{sec:exp-sep}). For accuracies reached with probability $1-\delta$ with $\delta<0.02\beta$ the two bounds do not match: the upper bound decays only as $1/B$ beyond the required budget (\cref{app:upper}). The upper bound is the calibration counterpart of the noisy-evaluation bound of \citet[Proposition~4.1]{demontbrun2024}, whose authors leave an instance-dependent lower bound in the stochastic setting open; \cref{thm:LB} provides one for calibration.

\subsection{Non-adaptive designs and a declared curvature}\label{sec:na}

\paragraph{First-order classes: non-adaptive designs pay the flat rate.}
Consider the Gaussian location family $P^{(u)}$: $T\mid\nu\sim N(-b\|\nu-u\|^2,1)$, $u\in[0,1]^d$, $b>0$, $\alpha\le1/2$. Each $P^{(u)}$ has a quadratic least favourable point at $u$, $c^\ast=z_{1-\alpha}$ does not depend on $u$, and $P^{(u)}\in\Pcl^{\mathrm{glob}}(2b\varphi(0))$.

\begin{theorem}[Non-adaptive designs]\label{thm:NA}
Let $\beta<1/4$, $\omega\in(0,1/4]$, $L>2b\varphi(0)/(1-2\omega)$ and $\varsigma:=L-2b\varphi(0)/(1-2\omega)$, and let $\eta>0$ and $h$ satisfy
\[
\frac{\varphi(0)\eta}{1-\omega}<h\le\min\Bigl\{\omega\alpha,\ \frac \varsigma2,\ \varsigma\Bigl(\frac{2\omega\alpha}{b\varphi(z_{1-\alpha})}\Bigr)^{1/2}\Bigr\} .
\]
Put $\rho:=h/\varsigma$ and let $u_1,\dots,u_M$, $M:=\lfloor1/(2\rho)\rfloor^d$, be grid points whose open balls of radius $\rho$ are disjoint. If a non-adaptive procedure is honest over $\Pcl^{\mathrm{glob}}(L)$ and $B<M\,c_{\alpha,\omega}\log(1/(4\beta))\,h^{-2}$, then $\Prob_{P^{(u_i)}}\{\chat\le c^\ast+\eta\}<1/2$ for some $i$. Since $M\ge(\varsigma/(4h))^d$, a non-adaptive honest procedure cannot achieve accuracy $\eta\lesssim(\varsigma^d\log(1/\beta)/B)^{1/(d+2)}$ uniformly over the family.
\end{theorem}

\begin{corollary}[Value of adaptivity]\label{cor:SEP}
On the family $\{P^{(u)}\}$ with $L>2b\varphi(0)$, $\alpha\le1/2$ and $h_0\ge1$:
\begin{enumerate}
\item[(i)] if moreover $\beta<1/4$ and $c_n\ge1/2$, then $\mathcal A^+$ is honest for every $u$, and for $\eta\in(0,1]$ and $B\ge B_{\mathrm{UB}}(\eta)$, where $B_{\mathrm{UB}}(\eta)\le C\bar\ell_\eta L^d\eta^{-(d+4)/2}$ with $C$ independent of $u$, $\Prob_{P^{(u)}}\{c^\ast\le\chat^+\le c^\ast+\eta\}\ge1-1.02\beta$; that is, $\mathcal A^+$ reaches $\eta\lesssim(\bar\ell_\eta L^d/B)^{2/(d+4)}$;
\item[(ii)] for every $\omega\in(0,1/4]$ with $L>2b\varphi(0)/(1-2\omega)$ and $\varsigma:=L-2b\varphi(0)/(1-2\omega)$, every non-adaptive honest procedure fails to achieve $\eta\lesssim(\varsigma^d\log(1/\beta)/B)^{1/(d+2)}$ for some $u$, once $B$ is so large that these accuracies lie in the range of \cref{thm:NA}.
\end{enumerate}
\end{corollary}

Since $2/(d+4)>1/(d+2)$, adaptivity improves the rate on peaked instances; the separation is a statement about rates, and the constants are large (\cref{sec:exp-sep}). Grids, amortized nearest-neighbour libraries and uniform designs are all non-adaptive. The question is then whether a non-adaptive design can recover the faster rate with more prior information. It can, if a bound on the curvature is declared.

\paragraph{A declared curvature: the bias-aware rank.}
Let the nuisance space be covered by closed cells $\Nset_g$, each with a neighbour set $J_g$ of design points $\nu_j\in\Nset$ (repeated simulations at one point count separately), $k_g:=|J_g|$, and let $\chat_g$ be the $m_g$-th order statistic of $\{T_j:j\in J_g\}$ ($+\infty$ if $m_g=k_g+1$) and $\chat:=\max_g\chat_g$; the design, the cells, the neighbour sets and the ranks are fixed before the responses. For $\nu\in\Nset$ let $I(\nu):=\{i:\nu_i\in\{0,1\}\}$ and, for $j\in J_g$,
\[
f_j(\nu):=L\|\nu_j-\nu\|_1,\qquad g_j(\nu):=L\sum_{i\in I(\nu)}|\nu_{j,i}-\nu_i|+\frac H2\|\nu_j-\nu\|_2^2,
\]
\[
\bar p_{g,j}:=\min\Bigl\{1,\ 1-\alpha+\min\Bigl\{\sup_{\nu\in\Nset_g}f_j(\nu),\ \sup_{\nu\in\Nset_g}g_j(\nu)\Bigr\}\Bigr\},\qquad m_g:=\min\{m:\mathrm{PB}(m;(\bar p_{g,j})_{j\in J_g})\le\beta\},
\]
where $\mathrm{PB}(m;(q_j)):=\Prob\{\sum_j\xi_j\ge m\}$ for independent $\xi_j\sim\mathrm{Bernoulli}(q_j)$ ($m_g:=k_g+1$ if no $m\le k_g$ qualifies). For box-shaped cells both suprema are computed coordinate by coordinate. With $H=\infty$ this is the first-order rank correction, $\bar p_{g,j}=1-\alpha+L\sup_{\Nset_g}\|\nu_j-\nu\|_1$.

\begin{theorem}[Finite-budget honesty]\label{thm:B1}
For every model in $\Pcl(L,H;\underline t)$, conditionally on the design, $\Prob\{\Smax(\chat)>\alpha\}\le\beta$. The level $\beta$ is not split across cells, and the rule does not need to know the location of the least favourable point.
\end{theorem}

The proof (\cref{app:nonadaptive}) uses only the cell that contains a minimizer $\nu^\circ$ of $\varphi_{c^\ast}$; such a minimizer satisfies $\varphi_{c^\ast}(\nu^\circ)\le1-\alpha$ (by a Dini argument when the supremum defining $c^\ast$ is not attained), and its gradient vanishes in the directions in which $\nu^\circ$ is interior. So along the segment to any design point only the second-order term $\frac H2\|\nu_j-\nu^\circ\|_2^2$ and the first-order terms in the normal directions of the face that contains $\nu^\circ$ remain. That only the cell of a least favourable point must be correct is the intersection--union principle \citep{berger1982,bergerhsu1996}: the violation event $\{\chat<c^\ast\}=\bigcap_g\{\chat_g<c^\ast\}$ is an intersection, so the maximum over cells needs no multiplicity correction. When the neighbour sets are disjoint, the cells can also be bounded jointly, with the interior cells at a level above $\beta$; this saves a factor of $2.19$ to $2.82$ in budget in our one-dimensional computations when the curvature bound is correct, but is much less robust when it is not (\cref{rem:joint} in \cref{app:nonadaptive}).

Under a linear lower bound $F_\nu(c^\ast+\eta)\ge1-\alpha+f_{\min}\eta$ for small $\eta$ ((P2) in \cref{app:further-grid}), a product grid whose cells are tuned to the declared curvature reaches with this rule, for large $B$ and with probability $1-\beta'$, an accuracy of order $f_{\min}^{-1}(H^{d/2}\bar\ell/B)^{2/(d+4)}$, where $\bar\ell:=\log(1/\beta)+\log(B/\beta')$; and on a flat instance no procedure that is honest over the declared class with (P2) has a median accuracy of smaller order than $B^{-2/(d+4)}$; so the grid with the bias-aware rank is rate-optimal over the class with (P2) up to a logarithmic factor, although the constants of the two bounds are far apart (\cref{thm:B2,thm:B6} in \cref{app:further-grid}). With only a first-order declaration the same argument gives the exponent $1/(d+2)$ of \cref{thm:NA}, so declaring the curvature lets a non-adaptive grid recover the rate $B^{-2/(d+4)}$ that, under a declared modulus, only adaptive procedures achieve on peaked instances; the classes differ, so this is a comparison of rates. The instance-dependent price over the second-order class is the subject of \cref{sec:curv-price}.

In the critical regime of \cref{thm:U}(ii) the bias-aware rank is the naive critical value shifted by a constant in the units of the noise; it needs only the curvature bound and the design density, has the same power of $\log(1/\beta)$ as the undersmoothed naive method of \cref{cor:Sbeta} without its factor $\sqrt{2\log\log(1/\beta)}$, and its best bandwidth oversmooths as $\beta\to0$ (\cref{thm:B3,cor:B4} in \cref{app:further}); this compares the two rules only, in an iterated limit.

\subsection{The price under a declared curvature}\label{sec:curv-price}

Under a declared modulus the adaptive procedure pays $L^d\int\Delta_\eta^{-(d+2)}$ (\cref{thm:calib}). Under a declared curvature the corresponding quantity is
\[
J^H_\eta:=\int_\Nset\Delta_\eta(\nu)^{-(d+4)/2}\,d\nu,
\]
which on a non-degenerate peak is of order $\eta^{-2}$. It is paid by the tree of \cref{sec:adaptive} with three changes. First, cells of depth $h\ge1$ are half-open dyadic cubes (the last interval in each coordinate closed), and a cell $v$ is simulated at the point $e(v)$ whose $i$-th coordinate is $0$ if the cell touches the face $\{\nu_i=0\}$, $1$ if it touches $\{\nu_i=1\}$, and the centre coordinate otherwise. Second, the rank is inflated by the curvature term $b_h:=2dHr_h^2$ instead of $Lr_h$: $\hat p_h:=1-\alpha+b_h$ and $n_h:=\lceil c_n2\alpha(1-\alpha)\log(1/\beta_h)/b_h^2\rceil$, with $\beta_h$ and $m_h$ as in \cref{sec:adaptive}. Third, the first depth $h_0$ is defined as in \cref{sec:adaptive} but over $h'\ge1$: a cell of depth $0$ touches both faces in every coordinate, so $e(v)$ would not be defined. As in \cref{sec:adaptive}, the output is $+\infty$ if the budget does not allow the first depth to be completed. Call the procedure $\mathcal A^H$ and its output $\chat^H$; it depends only on $(H,\alpha,\beta,c_n,d)$. At a minimizer of $\varphi_{c^\ast}$ the first-order term vanishes in the interior directions, and the choice of $e(v)$ removes it in the normal ones, so no modulus is needed. The upper bound needs a regularity of the instance:
\begin{itemize}
\item[(SR)] $\|\nabla\Delta_\eta(\nu)\|_2^2\le2H_1\Delta_\eta(\nu)$ for all $\nu\in\Nset$.
\end{itemize}
It is a condition on the whole of $\Nset$. Its inequality holds, with $H_1$ equal to the curvature of the instance, at every point whose descent segment stays in $\Nset$, in particular at points far enough from the boundary; it fails where $\Delta_\eta$ is small compared with $\|\nabla\Delta_\eta\|_2^2/(2H_1)$, for instance, once $\eta$ is small, near a boundary point where $\Delta$ vanishes with a non-zero normal derivative (\cref{app:curv}). So part (b) of \cref{thm:Hprice} below does not cover least favourable points on a face or at a vertex, where a bandwidth tuned for the interior makes the naive method fail (\cref{cor:face,cor:safe}). An exploratory run at a boundary point in $d=1$, that is, at a vertex (no instance on a face was run; \cref{app:numerics}), suggests that the median accuracy of $\mathcal A^H$ again decreases like $B^{-1/2}$, with a constant up to five times that of $\mathcal A^+$. In $d=1$, (SR) can be dropped (\cref{thm:Hd1} below).

\begin{theorem}[The price under a declared curvature]\label{thm:Hprice}
Let $\alpha\le1/2$, $\beta<1/4$, $c_n\ge1/2$ and $H>0$.
\begin{enumerate}
\item[(a)] For every model in $\Pcl(\infty,H;\underline t)$ and every budget, $\Prob\{\Smax(\chat^H)>\alpha\}\le\beta$.
\item[(b)] If the model is in $\Pcl(\infty,H;\underline t)$, satisfies (SR) and has $g_\eta>0$, every budget
\[
B\ \ge\ B^H_{\mathrm{UB}}(\eta):=2\bigl[C^H_d\,c_n\alpha(1-\alpha)\,\bar\ell^H_\eta\,H^{d/2}J^H_\eta+2^{dh_0}n_{h_0}\bigr],
\]
gives $\Prob\{c^\ast\le\chat^H\le c^\ast+\eta\}\ge1-1.02\beta$. Here $\bar\ell^H_\eta:=\log(1/\beta)+2\log(h^H_\eta-h_0+1)+1\le\log(1/\beta)+1+2\log(2+\log_4(\vartheta_H\alpha/g_\eta)_+)$, and $h^H_\eta$, $\vartheta_H$ and $C^H_d$ are defined in \cref{app:curv-ub}; $C^H_d$ depends only on $d$, $c_n$, $\alpha$, $\beta$ and $H_1/H$, and the last term is absorbed in the first, at the cost of a factor depending only on $d$, if $h_0\ge2$.
\item[(c)] Let $P_0\in\Pcl(L_0,H_0;\underline t)$, $L_0<\infty$, satisfy (SR), and let $L\in(L_0,\infty]$, $H>H_0$, $H'\in(4H_1,H-H_0)$ and $\omega\in(0,1/4]$. There is $h_\star>0$, depending only on $(\alpha,\omega,d,L_0,H_0,L,H,H')$, such that every procedure that is honest over $\Pcl(L,H;\underline t)$ and has $\Prob_{P_0}\{\chat\le c^\ast+\eta\}\ge1/2$ uses
\[
B\ \ge\ c_{\alpha,\omega}\log\frac1{4\beta}\,\frac{(H'/8)^{d/2}}{v_dV^\circ_{d,\lambda}}\int_{\{\Delta_\eta<h_\star\}}\frac{d\nu}{\Delta_\eta(\nu)^{(d+4)/2}},\qquad\lambda:=2\sqrt{H_1/H'},
\]
where $v_d$ is the volume of the Euclidean unit ball and $V^\circ_{d,\lambda}:=v_dd^{d/2}((1+\lambda)/(1-\lambda))^d$.
\end{enumerate}
\end{theorem}

The two sides have the same integrand and the same factor $\alpha(1-\alpha)\log(1/\beta)$, and neither uses a density bound. The lower bound is for accuracy reached with probability one half and the upper bound for probability $1-1.02\beta$; as for \cref{thm:calib}, the bounds do not match for accuracies required with probability $1-\delta$, $\delta<0.02\beta$. Their ratio depends on $d$, $\omega$, $H/H'$ and $H_1/H$, on $\bar\ell^H_\eta/\log(1/(4\beta))$, on the region $\{\Delta_\eta\ge h_\star\}$, and on the first-depth term, which for $h_0=1$ does not depend on $\eta$ but can be large when $H$ is small compared with $\alpha$. Matching needs $H>H_0+4H_1$; if $H_1=H_0$ this is $H>5H_0$, the counterpart of $L>2L_F$ in \cref{thm:calib}. When (SR) fails, (c) still holds with $\Delta_\eta$ replaced by the majorant $\psi_\lambda$ of \cref{cor:QLBcases}(b), for any $\lambda\in[0,1)$ and without the condition $H'>4H_1$, but in general the upper bound need not match (\cref{sec:discussion}); in $d=1$ the bounds match once a term for each vertex is added (\cref{thm:Hd1}).

On a non-degenerate peak $J^H_\eta$ is of order $\eta^{-2}$, so, for instances that satisfy (SR) and whose response density near $c^\ast$ is bounded above and below, $\mathcal A^H$ reaches the parametric rate $B^{-1/2}$, with a constant that grows with the ratio of the declared curvature to that of the instance; a lower bound of the same order holds for honest procedures when the declared curvature is large enough, and non-adaptive procedures remain at $B^{-2/(d+4)}$ on the Gaussian peak family (\cref{cor:Hrates} in \cref{app:further-rates}). The rates themselves are not new: for zeroth-order optimization of smooth functions with Gaussian noise, \citet{wang2019smooth} obtain local minimax rates that agree with the integral $J^H_\eta$ up to a logarithmic factor, including $n^{-1/2}$ at strongly convex minima and $n^{-2/(d+4)}$ for passive designs; their error is that of an optimizer, without a certificate, their upper bound assumes a covering condition on the level sets and their lower bound a packing condition, and their risk is local minimax around a known reference function, so their results are not comparable in strength with \cref{thm:Hprice}(c). What \cref{thm:Hprice} adds is the honest version: validity with probability $1-\beta$ over the whole declared class, lower and upper bounds in integral form with the same integrand and the same factor $\alpha(1-\alpha)\log(1/\beta)$, a non-adaptive lower bound for arbitrary designs, and a simulation point that makes honesty independent of any modulus; \cref{app:further-rates} compares it with further work on optimization and bandits. The proofs are in \cref{app:curv}.

\paragraph{Boundary least favourable points in one dimension.}
In $d=1$ the condition (SR) can be dropped. Let
\[
J^\partial_\eta:=H^{1/2}\int_0^1\Delta_\eta(\nu)^{-5/2}\,d\nu+\Delta_\eta(0)^{-2}+\Delta_\eta(1)^{-2},
\]
the integral of \cref{thm:Hprice} plus one term for each vertex, and $\bar\ell^\partial_\eta:=\log(1/\beta)+2\log(h^\partial_\eta-h_0+1)+1$, with the depth $h^\partial_\eta$ of \cref{app:curv-d1}.

\begin{theorem}[Stratified price in one dimension]\label{thm:Hd1}
Let $d=1$, $\alpha\le1/2$, $\beta<1/4$, $c_n\ge1/2$ and $H>0$.
\begin{enumerate}
\item[(a)] If the model is in $\Pcl(\infty,H;\underline t)$ and has $g_\eta>0$, every budget $B\ge2[C^\partial c_n\alpha(1-\alpha)\bar\ell^\partial_\eta J^\partial_\eta+2^{h_0}n_{h_0}]$ gives $\Prob\{c^\ast\le\chat^H\le c^\ast+\eta\}\ge1-1.02\beta$. Here $C^\partial$ depends only on $c_n$, $\alpha$ and $\beta$, and $\bar\ell^\partial_\eta\le\log(1/\beta)+1+2\log(2+\log_4(\vartheta_1\alpha/g_\eta)_+)$, with $\vartheta_1$ of \cref{app:curv-d1}.
\item[(b)] Let $P_0\in\Pcl(L_0,H_0;\underline t)$ with $L_0<\infty$, and let $L\in(L_0,\infty]$, $H>5H_0$, $H'\in(4H_0,H-H_0)$ and $\omega\in(0,1/4]$; then $P_0\in\Pcl(\infty,H;\underline t)$, so (a) applies to it. Every procedure that is honest over $\Pcl(L,H;\underline t)$ and has $\Prob_{P_0}\{\chat\le c^\ast+\eta\}\ge1/2$ uses
\[
B\ \ge\ c^\partial\log\frac1{4\beta}\,\bigl(J^\partial_\eta-R^\partial\bigr),
\]
where $c^\partial>0$ depends only on $\alpha$, $\omega$, $H/H'$ and $H/H_0$, and $R^\partial$, which does not depend on $\eta$, is given in \cref{app:curv-d1}.
\end{enumerate}
\end{theorem}

Neither part uses (SR). Away from the ends of the interval the inequality of (SR) holds automatically in one dimension, by a one-sided version of the descent lemma (\cref{lem:glaeser1}); the vertex terms are the cost of the one cell per depth that touches each end, the cost of a parametric problem. Under (SR) each vertex term is at most $\max\{3.1(H_1/H)^{1/2},32(\alpha/H)^{1/2}\}H^{1/2}\int_0^1\Delta_\eta^{-5/2}$, so part (a) implies a version of \cref{thm:Hprice}(b) for $d=1$ whose constant also depends on $\alpha/H$; part (b) does not imply \cref{thm:Hprice}(c), because of the term $R^\partial$ and because the hypotheses differ. \Cref{thm:Hd1} is the case $d=1$ of the stratified price that \cref{sec:discussion} proposes, as an open problem, for $d\ge2$.

\begin{corollary}[A vertex with a non-zero derivative]\label{cor:Hd1}
Let $d=1$, $\alpha\le1/2$, $\beta<1/4$, $c_n\ge1/2$, and $P_0\in\Pcl(L_0,H_0;\underline t)$ with $L_0<\infty$. Suppose that $\Delta$ vanishes only at $0$, that $\Delta(\nu)\ge g\nu$ on $[0,\delta_0]$ and $\Delta\ge g\delta_0$ on $[\delta_0,1]$ for some $g>0$ and $\delta_0\in(0,1]$, and that $f_{\min}\eta\le\Prob_\nu\{c^\ast<T\le c^\ast+\eta\}\le f_{\max}\eta$ for every $\nu$, with $f_{\min}>0$.
\begin{enumerate}
\item[(i)] For $H\ge H_0$, $J^\partial_\eta\le(f_{\min}\eta)^{-2}[1+\frac23H^{1/2}g^{-1}(f_{\min}\eta)^{1/2}]+H^{1/2}(g\delta_0)^{-5/2}+(g\delta_0)^{-2}$; so for small $\eta$ the budget in \cref{thm:Hd1}(a) is of order $\bar\ell^\partial_\eta(f_{\min}\eta)^{-2}$, up to the first-depth term, that is, $\mathcal A^H$ reaches an accuracy of order $(\bar\ell^\partial_\eta/B)^{1/2}/f_{\min}$, up to the first-depth term.
\item[(ii)] Let $L>L_0$, $H>H_0$, $H'\in(0,H-H_0)$, $\omega\in(0,1/4]$, and let $\eta$ satisfy, with $h_\star$ of \cref{thm:Hprice}(c), $f_{\max}\eta<h_\star$ and $f_{\max}\eta+L_0(8f_{\max}\eta/H')^{1/2}<4h_\star$. Every procedure that is honest over $\Pcl(L,H;\underline t)$ and has $\Prob_{P_0}\{\chat\le c^\ast+\eta\}\ge1/2$ uses $B\ge c_{\alpha,\omega}\log(1/(4\beta))(f_{\max}\eta)^{-2}$.
\end{enumerate}
\end{corollary}

So at such a vertex honest calibration under a declared curvature reaches the parametric rate, up to $\bar\ell^\partial_\eta/\log(1/(4\beta))$, $(f_{\max}/f_{\min})^2$ and constants, and no condition such as (SR) is needed. Under a declared modulus the quantity $L\int_0^1\Delta_\eta^{-3}$ that governs \cref{thm:calib} is at most $(L/(2g))(f_{\min}\eta)^{-2}+L(g\delta_0)^{-3}$ there, the same rate, so at such a vertex the curvature declaration neither gains nor loses the rate; in the exploratory run of \cref{app:numerics} its constant was up to five times worse. The proofs are in \cref{app:curv-d1}.

\section{Experiments}\label{sec:experiments}

All three simulations in this section were \emph{pre-specified}: the code, the predicted or oracle quantities and the reading rules were fixed, and their SHA-256 hashes recorded in a manifest, before any response of the main run was generated. The protocols, with the amendments made before freezing and the rules that failed, are in \cref{app:protocol,app:protocol-face,app:protocol-lf2i}; the hashes have no third-party timestamp. Numbers that bound a quantity are rounded outward, upper bounds up and lower bounds down; estimates are rounded to the nearest.

\subsection{A frozen test of the exact asymptotics}\label{sec:exp-frozen}

The limit theorems of \cref{sec:exact} predict, before any calibration response is seen, the probability that a naive calibration violates the level and the mean of the standardized size excess. We tested these predictions on a model with a learned continuous statistic, under a protocol in which all predictions, tolerances and reading rules were computed and frozen (with SHA-256 hashes of the code, the trained statistic and the predictions) before the main run; the protocol is in \cref{app:protocol}.

\paragraph{Model and statistic.}
The simulator draws $S_1\sim N(\mu+\sin(\pi\nu),1/10)$ and $S_2\sim N(\sin(\pi\nu),1/10)$, $\nu\in[0,1]$: $S_2$ is an auxiliary channel that measures a systematic offset. A WALDO-type statistic \citep{masserano2023waldo} is learned from $10^5$ prior simulations ($\mu\sim U[-2,2]$, $\nu\sim U[0,1]$): the least-squares posterior mean $\widehat m=w_0+w_1S_1+w_2S_2$ and $T=(\widehat m-\mu_0)^2/\widehat v$, with $\widehat v$ the residual variance and $\mu_0=-1$. The learned estimator cancels the offset only partly, so the null distribution of $T$ depends on $\nu$. It is available in closed form: $\widehat m-\mu_0\sim N(\delta(\nu),\sigma_m^2)$ with $\delta(\nu)=d_0+(w_1+w_2)\sin(\pi\nu)$, and $F$ is even and strictly decreasing in $|\delta|$ for every $t>0$, so $F_\nu(t)$ is minimized at $\nu^\ast=1/2$ for every $t$ and the violation event is exactly $\{\chat<c^\ast\}$. The truth is $c^\ast=4.6983$, $A=\Delta''(1/2)=1.4659$ and $f^\ast=0.02768$; the least favourable point is interior and non-degenerate, as \cref{thm:U} requires.

\paragraph{Configurations.}
Each replication draws $B$ i.i.d.\ uniform design points and responses, shared by all configurations, so comparisons are paired. Evaluation points are a fixed grid with spacing $sr$, so the offset $U$ is determined by the grid. The estimators are sup-norm $k$-nearest neighbours with $k$ a multiple of $20$ (rank excess zero), the Epanechnikov-weighted quantile, and Epanechnikov local linear quantile regression maximized over $X_0=[0.1,0.9]$; for (N), $\Lambda'\in\{0.1,0.3,0.75,1.28,1.5,3.0\}$ at $s=0.25$, and for the comparison of profiles each estimator at its own oracle bandwidth ($\Lambda'=3/2$ and $5/2$) at $s=0.05$. $B\in\{10^5,10^6\}$, $1000$ replications each.

\paragraph{Results.}
\Cref{tab:e7} lists the main violation probabilities. Every point prediction for the violation rate and for the mean standardized excess fell within its frozen tolerance (for local linear regression the mean excess was to be reported only, and it also fell within the tolerance); counting the configurations whose critical values coincide in every replication once, these are $44$ distinct checks, and the configurations share their data, so the checks are strongly correlated (the average pairwise correlation of the violation indicators is $0.56$--$0.57$). The tolerances are $0.043$--$0.064$ for the violation rates and $0.125$--$0.145$, or $4.77$--$5.94$ standard errors, for the mean standardized excess, so the second layer excludes only deviations of about $0.13$--$0.15$; the violation rates are the more informative layer.
\begin{itemize}
\item The probability of violation follows the limit from about $0.05$ at $\Lambda'=0.1$ to about $0.8$ at $\Lambda'=3$, and the mean standardized excess changes sign between $\Lambda'=0.75$ and $1.5$, consistent with $\Lambda'^\ast\approx1.28$--$1.30$ for this lattice (paired difference $+0.425\pm0.011$ and $+0.431\pm0.011$ against a predicted $+0.43$).
\item At their oracle bandwidths, the Epanechnikov-weighted quantile violates the level more often than nearest neighbours by $0.134\pm0.011$ ($B=10^5$; predicted $0.139$) and $0.142\pm0.011$ ($B=10^6$; predicted $0.135$), and its mean excess has the opposite sign; this is a direct test of the kernel dependence in \cref{tab:kernels}.
\item Local linear quantile regression and the Epanechnikov-weighted quantile with the same kernel differ in violation rate by $-0.016$ and $-0.017$ at $B=10^5$ and $-0.006$ and $-0.005$ at $B=10^6$, as \cref{prop:LL} predicts (its positivity condition on the response density is not met by this non-negative statistic, which the test therefore also probes); the difference in mean excess shrinks from about $-0.03$ to about $-0.01$, close to the rate $\kappa^{-1/2}$. (Outside the frozen reading, the average deviation of the two local linear configurations from their predicted violation rates is $-0.033\pm0.015$ at $B=10^5$ and $+0.026\pm0.015$ at $B=10^6$; compare the post-hoc pattern below, which the confirmation run did not reproduce.)
\end{itemize}

\begin{table}[tp]
\centering\small
\caption{Frozen test (\cref{sec:exp-frozen}): violation rates and frozen predictions. Main run: $1000$ replications (standard errors at most $0.016$). Confirmation run: new seed, $B=10^6$, $2000$ replications (standard errors at most $0.012$); its predictions are those of the main run at $B=10^6$.}
\label{tab:e7}
\begin{tabular}{@{}lcccccc@{}}
\toprule
& & \multicolumn{2}{c}{$B=10^5$} & \multicolumn{2}{c}{$B=10^6$} & confirmation \\
Configuration & $\Lambda'$ & rate & pred. & rate & pred. & rate \\
\midrule
$k$-NN, $s=0.25$ & $0.1$ & $0.0490$ & $0.0442$ & $0.0460$ & $0.0444$ & $0.0475$ \\
& $0.3$ & $0.1860$ & $0.1755$ & $0.1890$ & $0.1750$ & $0.1830$ \\
& $0.75$ & $0.3470$ & $0.3630$ & $0.4020$ & $0.3631$ & $0.3705$ \\
& $1.28$ & $0.4970$ & $0.5030$ & $0.5480$ & $0.5031$ & $0.4925$ \\
& $1.5$ & $0.5380$ & $0.5494$ & $0.5750$ & $0.5491$ & $0.5535$ \\
& $3.0$ & $0.7750$ & $0.7870$ & $0.8050$ & $0.7857$ & $0.7725$ \\
$k$-NN, $s=0.05$, oracle & $1.5$ & $0.4710$ & $0.4756$ & $0.5050$ & $0.4781$ & $0.4790$ \\
Epanechnikov, $s=0.05$, oracle & $2.5$ & $0.6050$ & $0.6143$ & $0.6470$ & $0.6135$ & $0.6100$ \\
\bottomrule
\end{tabular}
\end{table}

\paragraph{A post-hoc pattern and its confirmation.}
From $B=10^5$ to $10^6$ the absolute deviation of the violation rate from its prediction grew in nine of the twelve distinct configurations, for nearest neighbours at $\Lambda'=1.28$ from $0.006$ to $0.045$, and at $B=10^6$ all fourteen standardized residuals of the violation rates were positive. A post-hoc analysis, which averages over the ten distinct configurations within each replication so that the correlation between configurations enters the standard error, gave a common excess of $+0.027\pm0.011$; at $B=10^5$ it was $-0.008\pm0.012$. We pre-specified a confirmation run before generating it, with a new seed, the same frozen code and predictions, $B=10^6$ and $2000$ replications, and the rule that the common excess would be reported as a chance fluctuation if its $95\%$ interval contains zero. The confirmation gave $-0.0017\pm0.0082$, interval $[-0.018,0.015]$, with residuals of both signs (\cref{tab:e7}). The pattern was therefore a chance fluctuation, of a size that the correlation of about $0.57$ between configurations makes unremarkable; systematic deviations between $-0.018$ and $+0.015$ cannot be excluded.

\paragraph{Scope.}
One model, $d=1$, an interior least favourable point, a closed-form null distribution, and two budgets. The test does not cover several dimensions, a boundary least favourable point, a data-driven bandwidth, or a full SBI pipeline with a tree-based or neural quantile regressor; \cref{sec:exp-face} treats a boundary least favourable point in $d=2$ for nearest neighbours.

\subsection{A pre-specified simulation on a face}\label{sec:exp-face}

The face results of \cref{sec:face} are limits, and the Gaussian model of \cref{app:numerics} indicates that they are approached slowly. Before generating any response we pre-specified a direct simulation of nearest-neighbour calibration at a least favourable point on a face, with all predictions, tolerances and reading rules frozen as in \cref{sec:exp-frozen} (\cref{app:protocol-face}).

\paragraph{Model and configurations.}
The null distribution is $T\mid\nu\sim N(-\mu(\nu),1)$ on $[0,1]^2$ with $\mu(\nu)=5\nu_N+5(\nu_T-\frac12)^2$, so that $c^\ast=z_{1-\alpha}$, $\alpha=0.05$, and the least favourable point $(0,\frac12)$ lies on the face $\{\nu_N=0\}$ and satisfies (F1). For each $B\in\{2\cdot10^5,2\cdot10^6,2\cdot10^7\}$ we drew two i.i.d.\ uniform designs. Evaluation points form a grid with fixed absolute positions and spacing $s_0h(k_{\mathrm{ref}})$, $s_0\in\{1,0.5,0.25\}$, where $h(k)=(k/B)^{1/2}$ and $\lambda_B(k_{\mathrm{ref}})\approx e^{-\gamma}$ on a separate design; twelve numbers of neighbours from $0.15k_{\mathrm{ref}}$ to $2.1k_{\mathrm{ref}}$ cover probabilities of violation from about $0$ to $1$, so that the relative spacing ranges over $[0.69s_0,2.59s_0]$. The estimator is the sup-norm $k$-nearest-neighbour quantile with rank $\lceil(1-\alpha)k\rceil$, and each design has $2000$ replications, the three grids sharing the responses. Before any response we computed, for every configuration, the bounds of \cref{prop:sandwich} with the exact Poisson-binomial exceedance probabilities $p_g$, the mean $\lambda_B$, and two Gaussian approximations with the exact covariances of the windows: $P_G$, with the Gaussian marginals of \cref{thm:face}, and $P_{GC}$, with the exact marginals $p_g$.

\paragraph{Results.}
In all $216$ configurations the probability of violation lay between the two bounds of \cref{prop:sandwich} up to three standard errors. On the coarse grids ($s_0=1$) it exceeded $\prod_g(1-p_g)$ by at most $0.025$. On the grids with $s_0=0.5$ and $0.25$ it exceeded it by up to $0.141$ and $0.375$, and on average over the configurations with $0.05\le\prod_g(1-p_g)\le0.95$ by $0.08$ to $0.09$ and $0.20$ to $0.24$, at all three budgets (\cref{tab:e8}). $P_{GC}$ predicted every probability of violation to within $0.029$; $P_G$ was off by up to $0.103$ at $B=2\cdot10^5$ and $0.021$ at $2\cdot10^7$. Where the average size excess $\E\Smax(\chat)-\alpha$ changed sign (in this model $\E\Smax(\chat)=\sup_\nu\E S_\nu(\chat)$, so this is the threshold of marginal validity), the probability of violation was $0.51$ to $0.53$, and the number of neighbours there was $1.9$ to $5.1$ times the number at which the probability of violation reached $0.05$; the limits of \cref{cor:face} are $0.570$ and $1$. These thresholds were pre-specified as a description, without a pass criterion. Near $k_{\mathrm{PAC}}$ consecutive numbers of neighbours differed by factors $1.33$ to $1.50$, across which $\hat P$ jumped, for instance from $0.040$ to $0.213$; the ratios therefore indicate orders of magnitude, and their bootstrap errors do not include the interpolation error.

\begin{table}[tp]
\centering\small
\caption{Pre-specified simulation on a face (\cref{sec:exp-face}): mean excess of the probability of violation $\hat P$ over $\prod_g(1-p_g)$ on the configurations with $0.05\le\prod_g(1-p_g)\le0.95$; largest deviation of $\hat P$ from the Gaussian approximation $P_{GC}$; and, where the mean size excess changes sign ($k_{\mathrm{marg}}$), $\hat P$ and the ratio to the number of neighbours $k_{\mathrm{PAC}}$ at which $\hat P=0.05$ (limits $0.570$ and $1$). Two designs per budget, $2000$ replications each; standard errors over the responses. In the last two columns the curves of the two designs are averaged before interpolation in $\log k$.}
\label{tab:e8}
\begin{tabular}{@{}llcccc@{}}
\toprule
$B$ & $s_0$ & excess over $\prod_g(1-p_g)$ & $\max|\hat P-P_{GC}|$ & $\hat P$ at $k_{\mathrm{marg}}$ & $k_{\mathrm{marg}}/k_{\mathrm{PAC}}$ \\
\midrule
$2\cdot10^5$ & $1$ & $+0.005\pm0.004$ & $0.026$ & $0.511\pm0.004$ & $4.46\pm0.04$ \\
& $0.5$ & $+0.092\pm0.004$ & $0.019$ & $0.506\pm0.004$ & $1.98\pm0.03$ \\
& $0.25$ & $+0.224\pm0.004$ & $0.029$ & $0.510\pm0.004$ & $2.03\pm0.03$ \\
$2\cdot10^6$ & $1$ & $+0.004\pm0.004$ & $0.018$ & $0.520\pm0.004$ & $5.08\pm0.15$ \\
& $0.5$ & $+0.089\pm0.005$ & $0.023$ & $0.514\pm0.005$ & $2.43\pm0.03$ \\
& $0.25$ & $+0.198\pm0.004$ & $0.027$ & $0.513\pm0.004$ & $1.98\pm0.03$ \\
$2\cdot10^7$ & $1$ & $-0.001\pm0.004$ & $0.014$ & $0.519\pm0.004$ & $3.07\pm0.09$ \\
& $0.5$ & $+0.077\pm0.005$ & $0.008$ & $0.528\pm0.004$ & $2.08\pm0.01$ \\
& $0.25$ & $+0.237\pm0.005$ & $0.013$ & $0.523\pm0.004$ & $1.87\pm0.01$ \\
\bottomrule
\end{tabular}
\end{table}

\paragraph{Reading.}
As a check of the code, the bounds of \cref{prop:sandwich}, which hold at every budget, were never violated. On coarse grids the product $\prod_g(1-p_g)$ with the exact $p_g$, the finite-budget form of \cref{thm:face}(i), predicted the probability of violation to within $0.025$, while $\exp(-\lambda_B)$, with the Gaussian marginals of \cref{thm:face}(i), was off by up to $0.068$, $0.030$ and $0.021$ at the three budgets. The limit constants of \cref{thm:face}(ii) and \cref{cor:face} are not reached at these budgets. The finer grids have relative spacings within the range of \cref{thm:face}, whose Poisson regime is therefore not visible there at these budgets; the excess over the Poisson prediction is accounted for by the correlation of overlapping windows, as the Gaussian approximation with the exact covariances shows; between $B=2\cdot10^5$ and $2\cdot10^7$ it decreased for $s_0=0.5$, by $0.014\pm0.006$, and no change was detected for $s_0=0.25$. $P_{GC}$, like $\lambda_B$, depends on $c^\ast$ and is not a diagnostic that a user can compute. One pre-specified rule failed in part: an upper bound on the exceedance probabilities of the cells left out of the simulation, at most $5.8\cdot10^{-5}$ at the two smallest numbers of neighbours for $B=2\cdot10^5$, exceeded the pre-specified $10^{-6}$; omitting cells can only raise $\hat P$, so the true probability of violation lies in $[\hat P-\text{bound},\hat P]$. The simulation covers one model, $d=2$, i.i.d.\ designs and sup-norm neighbours.

\subsection{Estimate-then-maximize with the quantile regressor of LF2I on its benchmark}\label{sec:exp-lf2i}

The limit theorems cover kernel-weighted and nearest-neighbour quantiles. LF2I \citep{dalmasso2024lf2i} estimates critical values by quantile regression, with gradient-boosted trees in its experiments and by default in its package; for a nuisance parameter it states the extremum of the estimated quantile over the nuisance as the principle that guarantees coverage, with a consistent critical value as the simulation budget grows (their Theorem~8; see \cref{sec:lattice}), and, because computing it is numerically unwieldy, uses two approximations in its experiments, one that profiles the nuisance (h-ACORE) and one that marginalizes over it (h-BFF). We tested the principle itself, the estimate-then-maximize rule, with the quantile regressor of LF2I: the estimator and the default cross-validated search of the package \texttt{lf2i} (version 0.3.1), which are those of scikit-learn, called directly with the settings of the package, on the on/off counting experiment distributed with the package, under a pre-specified design (\cref{app:protocol-lf2i}). The two approximations used by LF2I were not tested. The marginalizing approximation targets a different quantity, the $(1-\alpha)$-quantile of the law of $T$ at $\mu_0$ averaged over the distribution of $\nu$ in the training sample; since $S_\nu(c^\ast)\le\alpha$ for every $\nu$, this quantile is at most $c^\ast$, and where it is smaller a calibration that estimates it consistently violates the level with probability tending to one (\cref{lem:pac}), in line with the under-coverage that \citet[Section~6.2]{dalmasso2024lf2i} report for it on this benchmark, with their own statistic rather than WALDO; the comparison is qualitative. The rule tested here targets $c^\ast$ itself.

\paragraph{Setting.}
The data are $n_{\mathrm{on}}\sim\mathrm{Pois}(\nu b+\mu s)$ and $n_{\mathrm{off}}\sim\mathrm{Pois}(\nu b)$ with $s=15$, $b=70$, $\mu\in[0,5]$ and $\nu\in[0.6,1.4]$, with uniform priors as in the package. The statistic is WALDO \citep{masserano2023waldo}, $(\E[\mu\mid x]-\mu_0)^2/\mathrm{Var}[\mu\mid x]$, with the posterior moments computed exactly rather than learned, so that only the calibration step is tested. At $\mu_0=1$ and $\mu_0=2$ the oracle critical value is attained at $\nu=1.4$, at the boundary of the nuisance space. The calibrations are: the default of the package, boosted quantile regression on $(\mu,\nu)$ with a cross-validated random search over the number of trees and the depth (A0); the same regressor with fixed tuning and minimum leaf sizes $1$, $B/100$ and $B/20$ (A1--A3); and, on the slice $\mu=\mu_0$, sup-norm nearest neighbours with $k=B^{0.3},B^{0.5},B^{0.7}$, the same regressor with leaf size $B/100$ on $\nu$ alone (N4), and the curvature tree $\mathcal A^H$ with twice the true curvature declared. The maximum over $\nu$ is taken over $81$ equally spaced points; $B\in\{10^3,10^4,10^5\}$, and $10^6$ for $\mathcal A^H$; $400$ replications ($200$ and $100$ for A0, which was not run at $B=10^5$).

\paragraph{Results.}
All $22$ boosted calibrations (A0--A3) violated the level with probability well above $\beta=0.05$, between $0.215$ and $1.000$ (\cref{tab:e9}); with the default tuning the probability was $0.56$ to $0.72$. Their average size excess $\E\Smax(\chat)-\alpha$ was between $-0.015$ and $+0.022$: on average the calibration is nearly valid, with high probability it is not. With large leaves the probability of violation tended to one as $B$ grew ($0.995$ and $1.000$ at $B=10^5$), as in the bias regime; the minimum leaf size is not a monotone smoothing parameter, since at $B\le10^4$ leaves of size $B/100$ gave lower probabilities than leaves of size $1$. Nearest neighbours were monotone in $k$ in all six settings. With $k=B^{0.7}$, above the critical order $B^{2/3}$ at a vertex in $d=1$, the probability of violation increased with $B$, to $0.885$ and $0.908$ at $B=10^5$, as \cref{thm:corner,cor:safe} predict; with $k=B^{0.3}$ it was zero; with $k=B^{0.5}$, below the critical order, it increased slowly with $B$, to about $0.10$ at $\mu_0=1$; the prediction that it tends to zero is asymptotic, $k/B^{2/3}=B^{-1/6}$ is only $0.32$ to $0.15$ over these budgets and the constant of the critical order was not computed, so this does not contradict it, and whether the discreteness of $T$ plays a role was not tested. The same regressor fitted on the slice alone (N4) violated the level less often than when fitted over $(\mu,\nu)$, with probability $0.002$ to $0.41$, increasing with $B$. The curvature tree never violated the level; it returned a finite critical value only from $B=10^6$ at $\mu_0=1$ and $10^4$ at $\mu_0=2$, with median error $0.18$ and $0.42$ at $B=10^6$.

\begin{table}[tp]
\centering\small
\caption{Estimate-then-maximize with the boosted quantile regressor of LF2I on the on/off benchmark (\cref{sec:exp-lf2i}): probability of violation, with standard errors at most $0.050$ (A0) and $0.025$ (others). A0: default cross-validated boosted quantile regression; A1--A3: fixed tuning with minimum leaf size $1$, $B/100$, $B/20$; all on $(\mu,\nu)$, maximized over $81$ values of $\nu$. Level $\alpha=\beta=0.05$.}
\label{tab:e9}
\begin{tabular}{@{}lcccccc@{}}
\toprule
& \multicolumn{3}{c}{$\mu_0=1$} & \multicolumn{3}{c}{$\mu_0=2$} \\
Calibration & $B=10^3$ & $10^4$ & $10^5$ & $10^3$ & $10^4$ & $10^5$ \\
\midrule
A0 (default) & $0.600$ & $0.560$ & -- & $0.720$ & $0.710$ & -- \\
A1 & $0.520$ & $0.550$ & $0.570$ & $0.698$ & $0.745$ & $0.713$ \\
A2 & $0.215$ & $0.488$ & $0.675$ & $0.290$ & $0.493$ & $0.728$ \\
A3 & $0.578$ & $0.868$ & $0.995$ & $0.583$ & $0.920$ & $1.000$ \\
\bottomrule
\end{tabular}
\end{table}

\paragraph{Reading.}
With the default tuning the critical value was too small in $56\%$ to $72\%$ of the calibrations, and every boosted calibration was too small with probability at least $0.21$, while the average size excess stayed within $0.022$ of zero: nearly right on average and too small with high probability, the pattern that \cref{sec:exact} proves for kernel-weighted and nearest-neighbour quantiles. Rates near one half are what an estimate with median $c^\ast$ would give; the rates of $0.87$ to $1$ with the largest leaves at $B\ge10^4$ indicate a downward bias. The maximum over $\nu$ cannot have caused these violations: the grid of $\nu$ contains $\nu^\ast=1.4$, so $\chat\ge\widehat C(\mu_0,\nu^\ast)$, the estimated quantile at the least favourable point, and every violation is also a violation of $\widehat C(\mu_0,\nu^\ast)$; the maximum may have removed some violations of this point estimate, whose rate was not recorded. At $B=10^4$, the number of simulations with which LF2I fits the quantile regressions of its approximations on this model \citep[Section~6.2]{dalmasso2024lf2i}, the default tuning violated the level with probability $0.56$ and $0.71$. These are statements about the estimate-then-maximize rule, not about the approximations that LF2I uses in practice. The nearest-neighbour results can be compared with \cref{thm:corner,cor:safe} only qualitatively: $T$ is discrete, with an atom of probability $1.6\cdot10^{-4}$ and $4.2\cdot10^{-5}$ at $c^\ast$ under $\nu^\ast$ for $\mu_0=1$ and $2$, so (A1) fails, and $t_0$ has a second local maximum at the other end, $t_0(0.6)=4.26$ and $5.50$ against $c^\ast=4.95$ and $5.77$. One benchmark with a one-dimensional nuisance was run, with the statistic idealized; boosted quantile regression is not covered by the theorems.

\subsection{Further computations}\label{sec:exp-further}

Two numerical studies are in \cref{app:numerics}: the budget beyond which the adaptive procedure beats a grid (\cref{sec:exp-sep}), and exact computations showing that the boundary term of the bias-aware rank is tight (\cref{sec:exp-bias}).

\section{Discussion}\label{sec:discussion}

\paragraph{What the results say for practice.}
Maximizing a locally estimated quantile over the nuisance space makes an error of the right order near the bandwidth that is best for estimating the quantile, but it does not control the probability of violating the level unless the bandwidth is undersmoothed in order (\cref{cor:trichotomy}), and whether it is valid even on average depends on the kernel and the evaluation grid (\cref{cor:oracle}). The danger is greatest at the boundary of the nuisance space: on a face, a bandwidth of the interior mean-squared-error order violates the level with probability tending to one (\cref{cor:face}), and if the least favourable point may be an interior point, a vertex or a point on a face of the types treated here, only $k=o(B^{2/(d+2)})$ neighbours are safe in all three cases (\cref{cor:safe}). Statistics that are nearly pivotal reduce the curvature $A$ and protect the naive method. An honest calibration needs a declared modulus or curvature; with a declared curvature, a grid with the bias-aware rank is honest for every budget and, under a density condition, rate-optimal over the declared class up to a logarithmic factor, and an adaptive design pays the instance-dependent price, which on non-degenerate peaks and, in one dimension, at vertices where the gap has a non-zero derivative is the parametric rate.

\paragraph{Open problems.}
\begin{enumerate}
\item \emph{A usable finite-budget approximation.} \Cref{thm:R} has no numerical value at practical budgets and does not cover the Gaussian approximation with exact marginals, which predicted the pre-specified simulation of \cref{sec:exp-face} to within $0.03$ on all grids. A bound with useful constants, and a version that a user can compute, with $\chat$ and estimated $F_\nu$ in place of $c^\ast$ and $F_\nu$ and a bootstrap, are open.
\item \emph{Beyond \cref{thm:face}.} With a vanishing relative spacing or a continuous index, neighbouring cells on a face become perfectly correlated and exceedances cluster; a compound Poisson approximation would be needed. Kernel-weighted windows at a face, faces where some normal component of the gradient vanishes or the curvature along the face is degenerate, and, for evaluation points that move with the bandwidth, the existence of sequences with $\lambda_B\to e^{-x}$ are open.
\item \emph{Boundary least favourable points under a declared curvature, $d\ge2$.} In one dimension \cref{thm:Hd1} removes (SR): the price is the interior integral plus $\Delta_\eta(\text{vertex})^{-2}$ for each vertex. For $d\ge2$, where $\Delta$ vanishes at a point of a $k$-dimensional face with a non-zero normal derivative, (SR) fails near that point once $\eta$ is small, and \cref{thm:Hprice}(b) does not apply. Bumps attached to the face suggest a stratified price, $\sum_kH^{k/2}\sum_F\int_F\Delta_\eta^{-(k+4)/2}d\sigma_k$ over the faces $F$ of dimension $k$, with the interior term for $k=d$ and $\Delta_\eta(\text{vertex})^{-2}$ for $k=0$, which $\mathcal A^H$, simulating on the face, should attain. The one-dimensional proof uses that at each depth only one cell touches each end; in $d$ dimensions about $r_h^{-k}$ cells touch a $k$-dimensional face, and a one-sided descent lemma is needed in the normal directions. On a quadratic peak the parametric rate is consistent with sequential estimation of the size of a maximum \citep{belitser2012}.
\item \emph{Learned quantile regressors.} The limit theorems cover kernel-weighted and nearest-neighbour quantiles and local linear quantile regression, and the finite-budget results of \cref{sec:finite} cover any weights fixed before the responses, including the weights of a forest grown, by one split, on a separate part of a library on the null slice. Forests grown on the whole library or with a split per tree, and gradient-boosted and neural quantile regression, as used by LF2I-type methods, are not covered, nor, by \cref{thm:R}, are libraries amortized over $(\mu,\nu)$; on one benchmark, estimate-then-maximize with boosted quantile regression violated the level with high probability (\cref{sec:exp-lf2i}), but its tuning parameters are not monotone in the bias, and a theory for them, and for the profiling and marginalizing approximations that LF2I uses, is open.
\item \emph{Certifying the modulus or the curvature for a black-box simulator.} In our experiments the declared constants are computed from the exact null distribution. Without quantitative information nothing is possible (\cref{sec:setup}); with additional structure, such as a known bound on a higher derivative or monotonicity in the nuisance, partial certification may be possible, but it moves the declaration to a higher order.
\item \emph{Remaining gaps.} The marginal transition for local linear quantile regression needs tail bounds for the intercept (\cref{thm:transfer}); for the cube with a continuous index the limit field is not differentiable, and numerically its continuous-index threshold keeps increasing as the lattice is refined; \cref{thm:calib} needs a declared modulus above about twice that of the instance; and for accuracies required with probability $1-\delta$, $\delta<0.02\beta$, the bounds do not match (\cref{app:upper}).
\end{enumerate}

\paragraph{Scope.}
The statistic is fixed throughout; the question of training a statistic whose calibration is easy (small curvature at the least favourable point) is related but separate. All results are for a single tested value; uniformity over a confidence set, which uses one calibration for many tested values, strengthens the case for PAC validity but is not analysed.

\section*{Use of AI tools}
AI assistants took part in discussing the choice of research direction; the author decided the main line of the work and carried it forward. AI assistants, mainly Claude (Anthropic), with DeepSeek and Codex (OpenAI) for review, carried out much of the mathematical derivation, wrote and checked the code, drafted and revised the text, and reviewed the proofs and analyses. The author has personally checked the proofs and results and takes full responsibility for the content.

\section*{Code availability}
Code and stored outputs for all numbers, tables and figures, including the three pre-specified experiments and their frozen designs, are in the directory \texttt{paper2} of the repository \url{https://github.com/Zrq23/simulation-calibration-nuisance}. The header of each script gives its usage.

\clearpage
\bibliographystyle{plainnat}
\bibliography{refs}

\appendix
\crefalias{section}{appendix}
\crefalias{subsection}{subappendix}
\section{Further results}\label{app:further}

The results in this appendix complement \cref{sec:exact,sec:price}; their proofs are in the appendices indicated.

\subsection{Continuous index}

This subsection treats the first extension announced in \cref{sec:bandwidth}. \Cref{thm:U} maximizes over a lattice whose spacing is a fixed fraction of the bandwidth. Learned quantile regressions are maximized over the whole nuisance space, which corresponds to $s\to0$ at fixed $\Lambda$, outside the range of \cref{thm:U}(ii). For Lipschitz profiles the critical regime extends to a continuous index. Let $\Nset_r:=\{x:x+r[-1,1]^d\subset\Nset\}$, let $\widehat q(x)$ be the kernel-weighted quantile (W) at $x\in\Nset_r$ with a lower semicontinuous rank excess $e:\Nset_r\to[0,\bar e]$, and $\chat:=\sup_{x\in\Nset_r}\widehat q(x)$. Let $Z_K$ now be the stationary centred Gaussian field on $\R^d$ with covariance $\rho_K(u-u')$ (it has a continuous version), $M^c_\Lambda:=\sup_{u\in\R^d}[Z_K(u)-\Lambda b_K(u)]$, $\psi^c_K:=\E M^c_\Lambda$ and $p^c_K(\Lambda):=\Prob\{M^c_\Lambda<0\}$.

\begin{theorem}[Continuous index]\label{thm:Uc}
Assume (A1), (A2), (D) with $L_0=4$, $r\to0$ and $\Lambda_B\to\Lambda\in(0,\infty)$, and let $K$ be Lipschitz. Then, conditionally on the design:
\begin{enumerate}
\item[(i)] $f^\ast\sqrt\kappa(\chat-c^\ast)/\sa\Rightarrow M^c_\Lambda$, $\sqrt\kappa(\Smax(\chat)-\alpha)\Rightarrow-\sa M^c_\Lambda$ and $\sqrt\kappa(\E\Smax(\chat)-\alpha)\to-\sa\psi^c_K(\Lambda)$;
\item[(ii)] $\sqrt\kappa(\sup_\nu\E S_\nu(\chat)-\alpha)\to-\sa\psi^c_K(\Lambda)$ and $\Prob\{\Smax(\chat)>\alpha\}\to p^c_K(\Lambda)$;
\item[(iii)] $\psi^c_K$ and $p^c_K$ have the properties of $\psi_K$ and $p_K$ in \cref{thm:U}(iii)--(iv) (with slope at most $-b_K(0)$, and constants depending on $(d,A,K)$); in particular $p^c_K(\Lambda^\ast_{K,c})>1/2$ at the zero $\Lambda^\ast_{K,c}$ of $\psi^c_K$;
\item[(iv)] \emph{Lattice approximation.} For every $U$, $D_s(\Lambda):=\psi^c_K(\Lambda)-\psi_K(\Lambda;s,U)\ge0$, $0\le\Lambda^\ast_{K,c}-\Lambda^\ast_K(s,U)\le D_s(\Lambda^\ast_K(s,U))/b_K(0)$ and $p^c_K\le p_K(\cdot;s,U)$. Uniformly in $U$ and in $\Lambda$ in compact subsets of $(0,\infty)$, $D_s(\Lambda)\le Cs\sqrt{\log(1/s)}$; and if each weak partial derivative of $K$ satisfies $\int|\partial_iK(w+h)-\partial_iK(w)|^2dw\le C_K\|h\|$, then $D_s(\Lambda)\le C_\gamma s^{1+\gamma}$ for every $\gamma<1/2$.
\end{enumerate}
The statement for random designs is as in \cref{thm:U}.
\end{theorem}

The proof is in \cref{app:continuous}. The faster rate in (iv) is the order of the error at the maximum of a $C^1$ field, where the gradient vanishes; numerically, the lattice error decays like $s^{1.5}$ for the Epanechnikov and triangular kernels (\cref{app:numerics}). Product Epanechnikov and triangular kernels satisfy the condition of the second bound. A practical algorithm that maximizes over an evaluation grid with spacing $o(r)$ has the same limit (\cref{app:continuous}).

\subsection{Local linear quantile regression}\label{sec:LL}

The kernel-weighted quantile and the nearest-neighbour quantile are characterized by an exact event identity, $\{\widehat q(x)\le t\}=\{\sum_jw_j(x)[\ind\{T_j\le t\}-(1-\alpha)]\ge e(x)\}$. Local polynomial quantile regression is a minimizer of a check loss and has no such identity. The following transfer principle reduces it to a linearization. Let $V(x):=f^\ast\sqrt\kappa(\widehat q(x)-c^\ast)/\sa$ and let
\[
V_0(x):=-\Lambda_Bb_K(u)-G(x),\quad G(x):=\frac{\sum_jK((\nu_j-x)/r)\,[\ind\{T_j\le c^\ast\}-F_{\nu_j}(c^\ast)]}{\sa\sqrt{V^\ast}},\quad u=\frac{x-\nu^\ast}r,
\]
with $V^\ast:=Bq^\ast r^d\int K^2$,
be the linearization of the kernel-weighted quantile; let $\mathcal X_B$ be either a lattice as in \cref{thm:U} or an evaluation grid with spacing $o(r)$ in a fixed compact $X_0$ in the interior of $\Nset$ with $\nu^\ast$ in its interior, and $\chat:=\max_{x\in\mathcal X_B}\widehat q(x)$; write $M_\Lambda$ for the lattice or the continuous-index limit accordingly.

\begin{theorem}[Transfer principle]\label{thm:transfer}
Assume (A1), (A2), (D), $\Lambda_B\to\Lambda\in(0,\infty)$, and $K$ Lipschitz in the grid case. Suppose that (T1) $\sup_{x\in\mathcal X_B,\|u\|\le R}|V(x)-V_0(x)|\to0$ in probability for every $R$, and (T2) $\lim_{R\to\infty}\limsup_B\Prob\{\sup_{x\in\mathcal X_B,\|u\|>R}V(x)>x_0\}=0$ for every $x_0$. Then $f^\ast\sqrt\kappa(\chat-c^\ast)/\sa\Rightarrow M_\Lambda$ and $\Prob\{\Smax(\chat)>\alpha\}\to\Prob\{M_\Lambda<0\}$; in particular PAC validity at level $\beta$ holds asymptotically if and only if $\Lambda\le\Lambda_{K,\beta}$, and $\Lambda_{K,\beta}<\Lambda^\ast_K$ for $\beta\le1/2$. If moreover $\sqrt\kappa\Prob\{|\chat-c^\ast|>\delta\}\to0$ for some $\delta>0$ and the standardized error has a tail bound $\Prob\{|f^\ast\sqrt\kappa(\chat-c^\ast)/\sa|>y\}\le Cy^{-1-\epsilon}$ for $1\le y\le c_0\sqrt\kappa$, the marginal transition of \cref{thm:U}(iii) also holds.
\end{theorem}

Only the upper tail (T2) outside the local region is needed for the distributional statements; this is what makes the principle applicable to estimators that are only known to be uniformly close to their linearization.

\begin{proposition}[Local linear quantile regression]\label{prop:LL}
Let the design be i.i.d.\ with a density $q$ that is positive and continuously differentiable on a neighbourhood of $\Nset$; let each $F_\nu$ have a density that is positive on all of $\R$, with $\partial F_\nu(t)/\partial\nu$ continuous and the density Lipschitz in $(\nu,t)$; let $\nu\mapsto F_\nu^{-1}(1-\alpha)$ be $C^{1,1}$ with a unique maximum over $\Nset$, attained at $\nu^\ast\in\mathrm{int}\,X_0$, at which it is twice differentiable with a negative definite Hessian; let $K$ be non-negative, Lipschitz, supported in $[-1,1]^d$, unconditional, with $K(0)>0$; and let $r\to0$ and $\Lambda_B\to\Lambda\in(0,\infty)$. Then the local linear estimator (LL) satisfies (T1) and (T2), so the distributional conclusions of \cref{thm:transfer} hold jointly over the design and the responses, with the constants $(b_K,\rho_K)$ of the profile $K$ itself.
\end{proposition}

The proof (\cref{app:transfer}) uses the uniform Bahadur representation of \citet{guerresabbah2012} and the fact that at an interior point the equivalent kernel of local linear quantile regression with a symmetric profile is the profile itself \citep{yujones1998}. Consequently the PAC thresholds and probabilities of violation of the kernel-weighted quantile carry over: with the Epanechnikov kernel at the oracle bandwidth, the probability that a single calibration exceeds the level tends to about $0.61$. The marginal transition for (LL) is open: it needs tail bounds for the intercept, which is an extrapolation and need not have moments. Three restrictions should be kept in mind: the supremum is over a fixed interior compact $X_0$; the response density must be positive on the whole line, which excludes bounded statistics; and the statement is for i.i.d.\ designs, jointly over design and responses.

\subsection{Existence of the thresholds on a face}\label{app:face-exist-stmt}

Whether, for a given design, there are numbers of neighbours at which $\lambda_B$ converges to a prescribed value is a question about the discrete family $k\mapsto\lambda_B(k)$. For evaluation points with fixed absolute positions it has a positive answer.

\begin{proposition}[Existence of the thresholds]\label{prop:face-exist}
In the setting of \cref{thm:face}, suppose that the evaluation points have fixed absolute positions $c_g\in\varsigma_B(\mathbb Z^d+U')\cap\Nset$ with $\varsigma_B:=s_0h(k^\circ_B)$, where $s_0>0$ and $k^\circ_B:=(Bq^\ast)^{2/(d+2)}(\log B)^{d/(d+2)}$, that ties among neighbours are broken by a fixed order of the design points, so that the neighbour sets increase with $k$, that the rank is $\lceil(1-\alpha)k\rceil$, and that (D) holds at the scale $h(k^\circ_B)$ with a suitably enlarged constant $L_0$. Then for every $x\in\R$ there are $k_B$ with $\lambda_B(k_B)\to e^{-x}$, and along them the conclusions of \cref{thm:face}(ii) and \cref{cor:face}(a) hold; in particular the probability of violation tends to $\exp(-e^{-\gamma})$ along a sequence on which the first-order marginal error vanishes.
\end{proposition}

The numbers $k_B$ depend on the design and on the model, so this is an existence statement, not a tuning rule. The proof shows that one more neighbour changes $\lambda_B$ by a factor $e^{\pm Ck^{-5/14}}$, up to an additive term $\tau_B\to0$, uniformly in a window of numbers of neighbours of the order $k^\circ_B$ at whose ends $\lambda_B$ tends to $\infty$ and to $0$. This is asymptotic: in the simulation of \cref{app:numerics}, single steps at which the rank excess returns to zero still changed $\lambda_B$ by factors of up to $2.1$ at $B=2\cdot10^5$ and $1.6$ at $B=2\cdot10^6$.

\subsection{The bias-aware rank in the critical regime}\label{sec:critical-rule}

The bias-aware rank with a fixed declared curvature can be analysed with the limit theory of \cref{sec:exact}. Take the setting of \cref{thm:U}(ii) with sup-norm $k$-nearest-neighbour windows, cells $\Nset_g:=(\nu_g+rs[-\frac12,\frac12]^d)\cap\Nset$ (completed by the cells whose box meets $\Nset$ although the centre does not, so that the cells cover $\Nset$ and \cref{thm:B1} applies), $\beta\in(0,1/2)$ and fixed $0<L<\infty$, $H<\infty$. Write $\chat^H$ for the critical value with the bias-aware ranks, $b_K$, $Z_K$, $M_\Lambda$ and $b_{K,\min}$ for the drift, the field, the limit and the minimal drift of \cref{thm:U} for the cubic profile, and
\[
c_\gamma:=\E\sum_i\bigl(|w_i|+s/2\bigr)^2=d\Bigl(\frac13+\frac s2+\frac{s^2}4\Bigr),\qquad\gamma_H:=\frac H2c_\gamma,
\]
with $w$ uniform on $[-1,1]^d$.

\begin{theorem}[The bias-aware rank in the critical regime]\label{thm:B3}
In this setting:
\begin{enumerate}
\item[(i)] $f^\ast\sqrt k(\chat^H-c^\ast)/\sa\Rightarrow M_\Lambda+\Lambda\gamma_H+z_\beta$, where $z_\beta:=\Phi^{-1}(1-\beta)$;
\item[(ii)] $\Prob\{\Smax(\chat^H)>\alpha\}\to p^H(\Lambda):=\Prob\{M_\Lambda<-\Lambda\gamma_H-z_\beta\}$, and $p^H(\Lambda)\le\beta$ if $A\preceq HI$;
\item[(iii)] \emph{misspecified curvature}: the formulas in (i)--(ii) hold for every $H\in[0,\infty)$. If $\gamma_H<b_{K,\min}$, then $p^H(\Lambda)\to1$ as $\Lambda\to\infty$; if $\gamma_H>b_{K,\min}$, $p^H(\Lambda)\to0$; if $\gamma_H=b_{K,\min}$, $p^H(\Lambda)\to\Prob\{\max_{u:b_K(u)=b_{K,\min}}Z_K(u)<-z_\beta\}\le\beta$; and $p^H(\Lambda)\to0$ as $\Lambda\to0$ for every $H$;
\item[(iv)] with $\Omega_\Lambda$ of \cref{cor:Sbeta} for the cube,
\[
B^{2/(d+4)}\,\mathrm{med}(\chat^H-c^\ast)\to \Omega_\Lambda[\mathrm{med}(M_\Lambda)+\Lambda\gamma_H+z_\beta].
\]
\end{enumerate}
\end{theorem}

In the critical regime the bias-aware rank is therefore the naive critical value shifted by the constant $\Lambda\gamma_H+z_\beta$ in the units of the noise. An underestimated curvature is harmless when undersmoothing, where the naive method is valid by itself, and harmful when oversmoothing, and the probability of violation is an explicit function of $\Lambda$. The proof (\cref{app:nonadaptive}) extends \cref{thm:U} to rank excesses of order $\sqrt k$.

\begin{corollary}[Accuracy as $\beta\to0$]\label{cor:B4}
Assume $A\preceq HI$ and let $\delta\gamma:=\gamma_H-b_{K,\min}$, which satisfies $\delta\gamma\ge Hds/4>0$. As $\beta\to0$:
(a) $\inf_{\Lambda>0}\Omega_\Lambda[\mathrm{med}(M_\Lambda)+\Lambda\gamma_H+z_\beta]\asymp(\log(1/\beta))^{2/(d+4)}\delta\gamma^{d/(d+4)}$, attained at $\Lambda\asymp z_\beta/\delta\gamma\to\infty$;
(b) the choice $\Lambda=c\,z_\beta/\gamma_H$, $c>0$ fixed, which does not use $A$, gives the same power of $\log(1/\beta)$, with $\gamma_H$ in place of $\delta\gamma$ in the constant.
\end{corollary}

Compare \cref{cor:Sbeta}: the naive critical value undersmoothed to $\Lambda\le\Lambda_{K,\beta}$, which needs the curvature $A$, has median accuracy of order $(\log(1/\beta))^{2/(d+4)}\sqrt{2\log\log(1/\beta)}$. The honest bias-aware rank, which needs only an upper bound $H$ (and $q^\ast$ to set $\Lambda$), has the same power of $\log(1/\beta)$ without the factor $\sqrt{2\log\log(1/\beta)}$, and its best bandwidth oversmooths ($\Lambda\to\infty$) where the naive method must undersmooth ($\Lambda\to0$). The reason is that the bias-aware rank does not rely on the maximum over many windows to cover the bias: it adds the declared bias to every window, so a single window suffices, and a single window has no $\sqrt{\log}$ factor. This compares two specific rules; it does not say that no honest rule pays the factor. The limits are iterated, first $B\to\infty$ at fixed $\Lambda$, then $\beta\to0$.

\subsection{Rate of the bias-aware grid and a matching lower bound}\label{app:further-grid}

This subsection continues \cref{sec:na}, with the cells, neighbour sets and bias-aware ranks defined before \cref{thm:B1}.

Assume in addition
\begin{itemize}
\item[(P2)] there are $\varepsilon_0,f_{\min}>0$ such that $F_\nu(c^\ast+\eta)\ge1-\alpha+f_{\min}\eta$ for all $\nu$ and $\eta\in[0,\varepsilon_0]$.
\end{itemize}

\begin{theorem}[Rate of a non-adaptive grid]\label{thm:B2}
Let $\alpha\le1/2$, take a half-width $\rho\in(0,1/4]$ and $\rho_\partial:=\min\{\rho,H\rho^2/(2L)\}$, split each coordinate into $[0,2\rho_\partial]$, $[1-2\rho_\partial,1]$ and middle intervals of length at most $2\rho$, take the product cells ($G\le(1/\rho+3)^d$ of them), and simulate $k:=\lfloor B/G\rfloor$ times at each cell centre. For every model in $\Pcl(L,H;\underline t)$ that satisfies (P2) and every $\beta'\in(0,1)$,
\[
\Prob\{\chat-c^\ast>\eta\}\le\beta',\qquad\eta:=\frac{dH\rho^2+2\sqrt{\alpha(1-\alpha)\ell/k}+2\ell/k}{f_{\min}},\quad\ell:=\log\frac1\beta+\log\frac G{\beta'},
\]
provided $B\ge G$, $\eta\le\varepsilon_0$ and $\ell\ge3$. With $\rho\asymp(\ell/(BH^2))^{1/(d+4)}$ and $B$ large, $\eta\le C_df_{\min}^{-1}(H^{d/2}\bar\ell/B)^{2/(d+4)}$ with $\bar\ell:=\log(1/\beta)+\log(B/\beta')$.
\end{theorem}

With only a first-order declaration ($H=\infty$) the same argument gives $(L^d\ell/B)^{1/(d+2)}$, the exponent of \cref{thm:NA}. This is a comparison of rates only: $\Pcl(L,\infty;\underline t)$ and $\Pcl^{\mathrm{glob}}(L)$ are different classes (a componentwise gradient bound for $t\ge\underline t$ against a sup-norm modulus for all $t$), and the conical perturbations behind \cref{thm:NA} are not $C^1$. With this proviso, declaring the curvature lets a non-adaptive grid recover the rate $B^{-2/(d+4)}$ that, under a declared modulus, only adaptive procedures achieve on peaked instances. This rate cannot be improved by any procedure over the second-order class.

\begin{theorem}[Lower bound under a declared curvature]\label{thm:B6}
Let $\alpha\le1/2$, $\beta<1/4$, $L,H,\varepsilon_0,f_{\min}>0$. Let $F$ be a distribution function, $z:=\inf\{t:F(t)\ge1-\alpha\}$, with $F$ continuous at $z$ and absolutely continuous on $[z,z+2\varepsilon_0]$ with density $f\ge f_{\min}$, and $\underline t<z$; let $P_0$ be the flat model in which $T\sim F$ for every $\nu$. Let $c_h:=(\alpha-h)(1-\alpha-h)/2$, $\bar h:=\min\{\alpha/4,f_{\min}\varepsilon_0,27L^2/(8H),H/32\}$ and, for $\eta\in(0,\varepsilon_0]$, $\Delta_\eta:=F(z+\eta)-(1-\alpha)$. If a procedure with budget $B$ is honest over $\Pcl(L,H;\underline t)\cap$(P2) and $\Prob_{P_0}\{\chat\le c^\ast+\eta\}\ge1/2$, then for every $h\in(\Delta_\eta,\bar h]$
\[
B\ \ge\ c_h\log\frac1{4\beta}\Bigl(\frac H{128}\Bigr)^{d/2}h^{-(d+4)/2}.
\]
Consequently, with $\bar f:=\sup_{[z,z+\varepsilon_0]}f$ and $C_6:=c_{\bar h}\log(1/(4\beta))(H/128)^{d/2}$, the median of $\chat-c^\ast$ under $P_0$ is at least $\bar f^{-1}\min\{\bar h,(C_6/B)^{2/(d+4)}\}$ for every such procedure.
\end{theorem}

The proof (\cref{app:nonadaptive}) is the binary reweighting of \cref{thm:LB} with $C^{1,1}$ bumps of height $h$ and width $\sqrt{8h/H}$ on a grid; because the base model does not depend on $\nu$, the smoothness of the perturbed model in $\nu$ comes from the bump alone, and because all perturbations are of one base model, the transportation bounds add up over disjoint bumps without any restriction to non-adaptive procedures. On the flat instance with $f\equiv f_{\min}$ on $[z,z+2\varepsilon_0]$, \cref{thm:B2} with $\beta'=1/2$ bounds the median of $\chat-c^\ast$ above by $C_df_{\min}^{-1}(H^{d/2}(\log(1/\beta)+\log(2B))/B)^{2/(d+4)}$ and \cref{thm:B6} bounds it below by $f_{\min}^{-1}(C_6/B)^{2/(d+4)}$. So the non-adaptive grid with the bias-aware rank is rate-optimal over $\Pcl(L,H;\underline t)\cap$(P2), up to a logarithmic factor; whether the factor $\log B$ is needed is open. The constants are far apart: on a flat Gaussian instance the lower bound on the median accuracy is about $3\%$ of the upper bound for $d=1$ and about $0.4\%$ for $d=2$, and the budget form of the lower bound is empty when $B$ is too small for $\Delta_\eta<\bar h$ (\cref{app:bias-numerics}). Both bounds are uniform over the class; the instance-dependent price over the second-order class is the subject of \cref{sec:curv-price}.

\subsection{Rates under a declared curvature}\label{app:further-rates}

This subsection states the rates that \cref{thm:Hprice} gives on a non-degenerate peak, with the notation of \cref{sec:curv-price}.

\begin{corollary}[Rates under a declared curvature]\label{cor:Hrates}
\begin{enumerate}
\item[(i)] Let $H\ge H_0$ be the declared curvature and let $P_0\in\Pcl(L_0,H_0;\underline t)$, $L_0<L\le\infty$, satisfy (SR), with $f_{\min}\eta\le\Prob_\nu\{c^\ast<T\le c^\ast+\eta\}\le f_{\max}\eta$ for every $\nu$ and $a'\|\nu-\nu^\ast\|_2^2\le\Delta(\nu)\le a\|\nu-\nu^\ast\|_2^2$. Then $\mathcal A^H$ reaches, with probability $1-1.02\beta$, $\eta\le C(H/a')^{d/4}(\bar\ell^H_\eta/B)^{1/2}/f_{\min}$, up to the first-depth term, with $C$ depending only on $d$, $c_n$, $\alpha$, $\beta$ and $H_1/H$. If $H>H_0+8a$ and $H'\in(8a,H-H_0)$, then for $\eta$ small no procedure honest over $\Pcl(L,H;\underline t)$ reaches, with probability one half, $\eta\le c(H'/a)^{d/4}(\log(1/(4\beta))/B)^{1/2}/f_{\max}$, with $c>0$ depending only on $d$, $\alpha$, $\omega$ and $H'/a$, and tending to zero as $H'\downarrow8a$.
\item[(ii)] On the Gaussian family of \cref{sec:na}, with $L_0$ and $H_0$ as in \cref{prop:QNA} and $H\ge H_0$, $\mathcal A^H$ reaches $\eta\lesssim(\bar\ell^H_\eta/B)^{1/2}$ for $\eta\le1$, uniformly in $u$. For $L>L_0$, $H'\in(0,H-H_0)$ and $\omega\in(0,1/4]$, every non-adaptive procedure that is honest over $\Pcl(L,H;\underline t)$ with $\underline t\le z_{1-\alpha}$ fails, for $B$ large, to achieve $\eta\le c(H'^{d/2}\log(1/(4\beta))/B)^{2/(d+4)}$ with probability one half for some $u$ (\cref{prop:QNA}).
\end{enumerate}
\end{corollary}

So on a non-degenerate peak, honest calibration under a declared curvature reaches the parametric rate $B^{-1/2}$, and the factor $(H/a)^{d/4}$ is the price of declaring only an upper bound on the curvature. On peaked instances the rates of honest procedures are of the order $B^{-2/(d+4)}$ adaptively and $B^{-1/(d+2)}$ non-adaptively under a declared modulus (\cref{thm:UB,thm:NA}), and $B^{-1/2}$ adaptively and $B^{-2/(d+4)}$ non-adaptively under a declared curvature (\cref{cor:Hrates,thm:B2}); the non-adaptive lower bounds are on the Gaussian peak family, the upper bounds for grids are over the class (\cref{thm:B2}), and the classes differ, so these are comparisons of rates. The rates themselves are not new: for zeroth-order optimization of smooth functions with Gaussian noise, \citet{wang2019smooth} obtain local minimax rates governed by $\epsilon^{-(d+4)/2}$ times the volume of the $\epsilon$-level set for twice differentiable functions, which agrees with the integral $J^H_\eta$ up to a logarithmic factor, including $n^{-1/2}$ at strongly convex minima and $n^{-2/(d+4)}$ for passive designs, whose queries are i.i.d.\ uniform, with a lower-bound construction of the same type as ours. Their framework differs: the error is that of an optimizer, without a certificate; the upper bound assumes a covering condition on the level sets and the lower bound a packing condition; and the risk is local minimax around a known reference function, without an honesty constraint, so it is not comparable in strength with \cref{thm:Hprice}(c). What \cref{thm:Hprice} adds is the honest version: validity with probability $1-\beta$ over the whole declared class, lower and upper bounds in integral form with the same integrand and the same factor $\alpha(1-\alpha)\log(1/\beta)$, a non-adaptive lower bound for arbitrary designs, and a simulation point that makes honesty independent of any modulus. \citet{torossian2019} bound the simple regret of an optimistic tree search for quantiles of a noisy black box with known smoothness, using Kullback--Leibler confidence bounds inside the algorithm, and \citet{minsker2013} estimates the maximum value of a regression function by selective sampling, with an accuracy guarantee at a fixed confidence that adapts to unknown smoothness once the accuracy is small compared with constants of the class; honest calibration asks instead for a one-sided bound that is valid with probability $1-\beta$ at every budget, uniformly over a declared class. For the cumulative regret of a continuum-armed bandit, \citet{locatelli2018} show that no strategy adapts optimally to unknown smoothness without extra information, while, as they recall, adaptive strategies exist for the simple regret; the obstruction in \cref{thm:LB} comes from the certificate, as for honest confidence sets. The proofs are in \cref{app:curv}.

\section{Proofs for \texorpdfstring{\cref{sec:setup}}{Section 2}}\label{app:setup}

\paragraph{Proof of \cref{lem:t0}.}
$S_\nu$ is non-increasing and right-continuous with limits $1$ and $0$ at $\mp\infty$, so $\{t:S_\nu(t)\le\alpha\}=[t_0(\nu),\infty)$, which gives finiteness, $S_\nu(t_0(\nu))\le\alpha$ and the last statement. For $t<t_0(\nu)$, $S_\nu(t)>\alpha$; letting $t\uparrow t_0(\nu)$ gives $\Prob_{\thnu}\{T\ge t_0(\nu)\}\ge\alpha$, that is $\Fm_\nu(t_0(\nu))\le1-\alpha$. \qed

\paragraph{Proof of \cref{lem:pac}.}
If $c\ge c^\ast$, then $c\ge t_0(\nu)$ for every $\nu$, and $S_\nu(c)\le\alpha$ by \cref{lem:t0}; so $\Smax(c)\le\alpha$. If $c<c^\ast$, there is $\nu$ with $t_0(\nu)>c$, and $S_\nu(c)>\alpha$ by the definition of $t_0(\nu)$ as an infimum. \qed

\paragraph{Impossibility without a quantitative modulus.}
Let $\Pcl_{\mathrm{cont}}$ be the class of models for which $\nu\mapsto P_{\thnu}$ is continuous in total variation on $\Nset$, and let $T(\cdot;\mu_0)$ be fixed and unbounded above. Consider any procedure in the sense of \cref{def:procedure}.

\begin{proposition}\label{prop:impossible}
For every such procedure, every $P\in\Pcl_{\mathrm{cont}}$ and every $\eta>0$ there is $P'\in\Pcl_{\mathrm{cont}}$, which differs from $P$ only on an arbitrarily small ball of nuisance values, such that $P'\{\Smax[P'](\chat)>\alpha\}\ge P\{\chat<\infty\}-\eta$ and $\sup_\nu\E'S'_\nu(\chat)\ge P\{\chat<\infty\}-\eta$, where $P\{\cdot\}$ denotes probabilities of the output when the model is $P$. Consequently, a procedure that is uniformly PAC valid for every model in $\Pcl_{\mathrm{cont}}$ has $P\{\chat<\infty\}\le\beta$ for every $P$, and power at most $\beta$; one that is uniformly marginally valid has power at most $\alpha$.
\end{proposition}

\begin{proof}
\emph{Step 1.} Choose $c^\dagger<\infty$ with $P\{\chat<c^\dagger\}\ge P\{\chat<\infty\}-\eta/2$.
\emph{Step 2.} For $q\le B$ let $\pi_q$ be the sub-probability law of the nuisance component of the $q$-th call on the event that it lies on the null slice, and $\pi:=\sum_q\pi_q$, a finite measure. It has at most countably many atoms, so there is $\nu^\dagger\in\mathrm{int}\,\Nset$ with $\pi(\{\nu^\dagger\})=0$; choose $\varepsilon>0$ with $\overline{\mathbb B}(\nu^\dagger,\varepsilon)\subset\Nset$ and $\pi(\mathbb B(\nu^\dagger,\varepsilon))\le\eta/2$.
\emph{Step 3.} Pick $x^\ast$ with $T(x^\ast;\mu_0)>c^\dagger$, let $w(\nu):=\max\{0,1-\|\nu-\nu^\dagger\|/\varepsilon\}$ and $P'_{\thnu}:=(1-w(\nu))P_{\thnu}+w(\nu)\delta_{x^\ast}$, $P'_\theta:=P_\theta$ elsewhere. Then $\dtv(P'_{\thnu},P'_{\theta_{\nu'}})\le|w(\nu)-w(\nu')|+\dtv(P_{\thnu},P_{\theta_{\nu'}})$, so $P'\in\Pcl_{\mathrm{cont}}$, and $S'_{\nu^\dagger}(c)=1$ for every $c<T(x^\ast;\mu_0)$.
\emph{Step 4.} Realize the simulator of $P'$ with the randomness of that of $P$, plus an independent uniform per call that replaces the output by $x^\ast$ with probability $w(\nu)$ when the call lies in $\{\mu_0\}\times\mathbb B(\nu^\dagger,\varepsilon)$, and use the same internal randomness of the procedure. On the event $E$ that no call of the $P$-run lies in $\{\mu_0\}\times\mathbb B(\nu^\dagger,\varepsilon)$, the two runs make identical calls and receive identical outputs, by induction over the calls; and $P(E^c)\le\eta/2$.
\emph{Step 5.} On $E\cap\{\chat<c^\dagger\}$ the output of the $P'$-run is below $T(x^\ast;\mu_0)$, so $S'_{\nu^\dagger}=1>\alpha$ there; both quantities are at least $P\{\chat<c^\dagger\}-P(E^c)\ge P\{\chat<\infty\}-\eta$. The consequences follow because rejection requires $\chat<\infty$.
\end{proof}

The idea is that of \citet{bahadursavage1956} and \citet{donoho1988}; we do not regard it as a contribution. If $T$ is bounded above, the same holds with $\{\chat<\infty\}$ replaced by $\{\chat<\sup_xT(x;\mu_0)\}$.

\subsection{Designs: proof of \texorpdfstring{\cref{lem:designs}}{the design lemma}}\label{app:designs}

Here $\kappa\asymp Br^d$ and $r^{-d}\le CB$.
(a) Take a grid of mesh $\varepsilon'r$ with $\varepsilon':=c\min(\varepsilon,\eta)$ and sandwich every box between boxes with corners on the grid. There are at most $(1/(\varepsilon'r))^{2d}\le C\varepsilon'^{-2d}B^2$ grid boxes. The count of a grid box is $\Bin(B,p_C)$ with $Bp_C\le q_{\max}(L_0r)^dB\asymp\kappa$, and Bernstein's inequality gives $\Prob\{|\text{count}-Bp_C|>\varepsilon Br^d/2\}\le2e^{-c\varepsilon^2\kappa}$; the sandwiching error is at most $2d\varepsilon'L_0^{d-1}q_{\max}Br^d$. The Poisson case is the same with the Bernstein inequality for Poisson counts.
(b) Along each coordinate the number of grid points in a box is within one of its length times $m$, so the error is at most $C(L_0rm+2)^{d-1}$, while $Br^d=(rm)^d$; the ratio is at most $C(rm)^{-1}\asymp\kappa^{-1/d}$.
(c) The counting error of any box is at most $2^dBD^\ast_B$. \qed

\section{Proof of \texorpdfstring{\cref{thm:U}}{the exact-asymptotics theorem}}\label{app:thm1}

Throughout, the design is fixed and satisfies (D); probabilities and expectations are over the responses. For the evaluation point $\nu_g$ of cell $g$ write $w_{gj}:=w_j(\nu_g)$, $W_g:=\sum_jw_{gj}$, $V_g:=\sum_jw_{gj}^2$, $e_g:=e(\nu_g)$,
\[
W^\ast:=Bq^\ast r^d\textstyle\int K,\qquad V^\ast:=Bq^\ast r^d\int K^2,\qquad\text{so that }W^{\ast2}/V^\ast=\kappa .
\]
For (N), $K:=\ind_{B_1}$, $w_{gj}\in\{0,1\}$ and $W_g=V_g=k=\kappa$. $\delta_\varepsilon:=\inf_{\|\nu-\nu^\ast\|\ge\varepsilon}\Delta>0$ by (A2).

\subsection{Design lemmas}

\begin{lemma}[Riemann sums at the scale of a window]\label{lem:UB}
Assume (D).
(a) Let $\Phi$ be a family of functions $\varphi:\R^d\to[-M,M]$ supported in $[-L_0/2,L_0/2]^d$ and uniformly Riemann integrable: $\int\mathrm{osc}_\delta\varphi\le\theta(\delta)$ for all $\varphi\in\Phi$, with $\theta(\delta)\to0$. Then
\[
\sup_{x\in\Nset,\varphi\in\Phi}\Bigl|(Br^d)^{-1}\sum_j\varphi\bigl((\nu_j-x)/r\bigr)-\int\varphi(w)q(x+rw)\ind_\Nset(x+rw)\,dw\Bigr|\to0 .
\]
(b) For (N), let $R_g$ be the $k$-th nearest-neighbour distance of $\nu_g$ and $\rho_g:=R_g/r$. For $B$ large, $\underline\rho\le\rho_g\le\bar\rho$ for all cells, with $\underline\rho:=\frac12(q^\ast/q_{\max})^{1/d}$ and $\bar\rho:=2(2q^\ast/q_{\min})^{1/d}$, and $\sup_g|\rho_g-1|\to0$ over the cells with $\|u_g\|\le R$, for every $R$.
(c) $\sup_{x,\rho\in[\underline\rho,\bar\rho]}\#\{j:(1-\delta)\rho r\le\|\nu_j-x\|\le(1+\delta)\rho r\}/(Br^d)\le C\delta+o(1)$.
\end{lemma}

\begin{proof}
(a) Take $\eta=L_0/m$ and cut $[-L_0/2,L_0/2]^d$ into $m^d$ half-open boxes $Q_i$ of side $\eta$; $x+rQ_i$ is a box of (D), whose count includes its intersection with $\Nset$. On $Q_i$, $\varphi$ lies between $\sup_{Q_i}\varphi$ and $\inf_{Q_i}\varphi$; the counting error is at most $(L_0/\eta)^dM\delta_B(\eta)Br^d$ and the difference of upper and lower sums at most $q_{\max}Br^d\theta(\eta\sqrt d)$. Take $\eta$ small, then $B\to\infty$.
(b) For a centre $x\in\Nset$, $(\Nset-x)/r$ contains a box of side at least $1/(2r)$ in some orthant; by unconditionality the ball $\{\|w\|\le\rho\}$ has a fraction $2^{-d}$ of its volume in each orthant, so the count of the ball of radius $\bar\rho r$ is at least $(2-o(1))k>k$, and that of radius $\underline\rho r$ at most $(2^{-d}+o(1))k<k$, by (a). For local cells, $q(\nu_g+rw)\to q^\ast$ uniformly, so $\rho\mapsto$ count$/(Br^d)$ converges uniformly to $q^\ast\mathrm{vol}(B_1)\rho^d$, which equals $k/(Br^d)$ at $\rho=1$ and is strictly increasing; hence $\rho_g\to1$.
(c) Shell indicators form a uniformly Riemann integrable family with $\int\mathrm{osc}\le C\delta$, and their integrals are at most $C\delta$. \qed
\end{proof}

\begin{lemma}[Local window functionals]\label{lem:UC}
Assume (D) and (A1), (A2), and fix $R$. Uniformly over cells with $\|u_g\|,\|u_{g'}\|\le R$:
(a) $W_g=W^\ast(1+o(1))$ and $V_g=V^\ast(1+o(1))$;
(b) $\sum_jw_{gj}\Delta(\nu_j)=W^\ast r^2[b_K(u_g)+o(1)]$;
(c) $\sum_jw_{gj}[F_{\nu_j}(c^\ast+y)-F_{\nu_j}(c^\ast)]=W^\ast f^\ast y(1+o(1))$ uniformly in $|y|\le y_B\to0$;
(d) $\sum_jw_{gj}w_{g'j}=V^\ast[\rho_K(u_g,u_{g'})+o(1)]$.
\end{lemma}

\begin{proof}
For (W), apply \cref{lem:UB}(a) at $x=\nu_g$ to the families $K$, $K^2$, $K(\cdot)K(\cdot-(u_{g'}-u_g))$; to $w\mapsto K(w)\Delta(\nu^\ast+r(u+w))/r^2$, $\|u\|\le R$, which converges uniformly to $\frac12(u+w)^\top A(u+w)K(w)$ by the expansion in (A2), since $\|r(u+w)\|\le Cr$; and to $K(w)[F_{\nu_g+rw}(c^\ast+y)-F_{\nu_g+rw}(c^\ast)]/y$, which converges uniformly to $f^\ast K(w)$ by (A1). Local windows lie in $\Nset$ because $\nu^\ast$ is interior, and $q(\nu_g+rw)\to q^\ast$; by unconditionality the cross terms of $(u+w)^\top A(u+w)$ integrate to zero. For (N), $J_g$ is the set of design points in the closed ball of radius $\rho_gr$, with ties resolved by the design; by \cref{lem:UB}(b), $|\rho_g-1|\le\delta$ for large $B$, so the symmetric difference between $J_g$ and the design points of the nominal ball lies in a shell and has at most $(C\delta+o(1))k$ points by \cref{lem:UB}(c). Each sum differs from that of the nominal ball by at most this number times the bound of its summand ($O(1)$, $O(r^2)$ for the drift); let $B\to\infty$ and then $\delta\to0$. \qed
\end{proof}

\begin{lemma}[Intermediate and far cells]\label{lem:UD}
Assume (D). There are $c,c_1,\varepsilon_1>0$ such that for $B$ large:
(a) $cW^\ast\le W_g\le CW^\ast$ and $V_g\le K_{\max}W_g$ for all cells;
(b) if $\|\nu_g-\nu^\ast\|\le\varepsilon_1$ and $\|u_g\|_\infty\ge R_0:=2\bar\rho$, then $\sum_jw_{gj}\Delta(\nu_j)\ge c_1W_gr^2\|u_g\|^2$;
(c) for every $\varepsilon>0$, if $\|\nu_g-\nu^\ast\|\ge\varepsilon$, then $\sum_jw_{gj}\Delta(\nu_j)\ge\delta_{\varepsilon/2}W_g$ for $B\ge B(\varepsilon)$.
\end{lemma}

\begin{proof}
(a) For (W), \cref{lem:UB}(a) and the orthant argument: $K$ has mass $2^{-d}\int K$ in the orthant pointing into $\Nset$, so $W_g\ge(q_{\min}/q^\ast)2^{-d}W^\ast(1-o(1))$. (b) Points with non-zero weight satisfy $\|\nu_j-\nu_g\|_\infty\le\bar\rho r$, hence $\|\nu_j-\nu^\ast\|_\infty\ge\|u_g\|_\infty r/2$, and $\Delta\ge c_A\|\nu-\nu^\ast\|^2$ near $\nu^\ast$ by (A2). (c) Every point with non-zero weight satisfies $\|\nu_j-\nu^\ast\|\ge\varepsilon/2$. \qed
\end{proof}

\subsection{Reduction and tail bounds}

Given the design, let $D_g(t):=\sum_jw_{gj}[\ind\{T_j\le t\}-(1-\alpha)]-e_g$. Since $t\mapsto\sum_jw_{gj}\ind\{T_j\le t\}$ is right-continuous and non-decreasing,
\[
\{\chat_g\le t\}=\{D_g(t)\ge0\}
\]
exactly, including the convention $\chat_g=+\infty$, so $\{\chat\le t\}=\bigcap_g\{D_g(t)\ge0\}$. $D_g(t)$ is a sum of independent terms whose centred versions are bounded by $K_{\max}$; its mean is $\mu_g(t)=\sum_jw_{gj}[\Delta(\nu_j)+F_{\nu_j}(t)-F_{\nu_j}(c^\ast)]-e_g$, its variance is at most $V_g/4$, and Bernstein's inequality $\Prob\{D_g-\mu_g\le-\lambda\}\le\exp(-\lambda^2/(2(V_g+K_{\max}\lambda/3)))$ holds, as does its upper version. For a threshold $t=c^\ast+x\sa/(f^\ast\sqrt\kappa)$ with $|x|\le M$, \cref{lem:UC} gives, uniformly over local cells,
\begin{equation}\label{eq:mean}
\frac{\mu_g(t)}{\sa\sqrt{V^\ast}}=\Lambda_Bb_K(u_g)(1+o(1))+x(1+o(1))+o(1),
\end{equation}
because $W^\ast/\sqrt{V^\ast}=\sqrt\kappa$, the error $o(W^\ast r^2)$ in \cref{lem:UC}(b) is $o(\Lambda_B)$ after standardization and is absorbed into a relative error since $b_K\ge\frac12\lambda_{\min}(A)\mathrm{tr}(\Sigma_K)>0$, and $e_g/\sqrt{V^\ast}\le\bar e/\sqrt{V^\ast}\to0$.

\begin{lemma}[Localization and tails, conditional on the design]\label{lem:SD}
For $B$ large:
(a) for every $\varepsilon>0$ there are $\delta,c_\varepsilon>0$ with $\Prob\{\max_{\|\nu_g-\nu^\ast\|\ge\varepsilon}\chat_g>c^\ast-\delta\}\le Cs_B^{-d}Be^{-c_\varepsilon\kappa}$;
(b) for cells with $\|\nu_g-\nu^\ast\|<\varepsilon_1$ and $0\le|x|\le c_0\sqrt\kappa$,
$\Prob\{\chat_g>c^\ast+x\sa/(f^\ast\sqrt\kappa)\}\le\exp(-c\min\{(\Lambda_B\bar b_g+c'x)_+^2,\kappa\})$,
where $\bar b_g=b_K(u_g)(1+o(1))$ for $\|u_g\|\le R$, $\bar b_g\ge c_1\|u_g\|^2$ for $\|u_g\|_\infty\ge R_0$, and $c'>0$ takes one value for $x\ge0$ and another for $x<0$;
(c) for a local cell $g_0$ with $r^2b_K(u_{g_0})=O(1)$ and $1\le x\le c\sqrt\kappa$,
$\Prob\{\chat_{g_0}\le c^\ast-(\Lambda_Bb_K(u_{g_0})+x)\sa(1+o(1))/(f^\ast\sqrt\kappa)\}\le\exp(-c\min\{x^2,\kappa\})$.
\end{lemma}

\begin{proof}
(a) Take $\delta:=\delta_{\varepsilon/2}/(2f_{\max})\wedge\varepsilon_0$. By \cref{lem:UD}(c),(a), $\mu_g(c^\ast-\delta)\ge W_g\delta_{\varepsilon/2}/2-\bar e\ge cW^\ast\asymp\kappa$ and $V_g\le CW^\ast$, so Bernstein gives $\Prob\{D_g(c^\ast-\delta)<0\}\le e^{-c_\varepsilon\kappa}$; there are at most $(2/(s_Br)+1)^d\le Cs_B^{-d}B$ cells.
(b) The first part of $\mu_g(t)$ is estimated by \cref{lem:UC}(b) for local cells and by \cref{lem:UD}(b) for intermediate ones. The second part lies between $W_gf_{\min}y$ and $W_gf_{\max}y$ for $0\le y\le\varepsilon_0$, with the sign reversed for $y<0$; with \cref{lem:UD}(a) this gives $c'$. Bernstein's inequality with variance at most $CV^\ast$, at the standardized mean $\bar\mu_g:=\Lambda_B\bar b_g+c'x$, gives the exponent $c\min\{\bar\mu_g^2,\sqrt\kappa\,\bar\mu_g\}\ge c\min\{\bar\mu_g^2,\kappa\}$.
(c) As in (b), with \cref{lem:UC}(b) and the sandwich of the density. \qed
\end{proof}

Summing (b) over dyadic shells $2^j\le\|u_g\|_\infty<2^{j+1}$, each with at most $(2^{j+2}/s_B)^d$ cells, the terms in which the minimum equals $\kappa$ add up to at most $Cs_B^{-d}Be^{-c\kappa}\to0$, because there are at most $Cs_B^{-d}B$ cells in all, and the remaining terms form a series that converges faster than geometrically; when $\Lambda_B\ge\Lambda_{\mathrm{lo}}>0$ its tail beyond $R$ tends to zero uniformly in $B$ as $R\to\infty$, and when $s_B\to0$ the series $\sum_j(2^{j+2}/s_B)^d\exp(-c\Lambda_B^216^j)$ tends to zero under $\Lambda_B^2\gg\log(1/s_B)$. Note that $\kappa/\log B\to\infty$ makes $s_B^{-d}Be^{-c\kappa}\to0$ for fixed $s$, and in (i) with $s_B\to0$ this follows from $\kappa\ge\sa^2\Lambda_B^2$ and $\Lambda_B^2/\log(2+1/s_B)\to\infty$.

\begin{lemma}[Linearization]\label{lem:SC}
Under (A1), (A2), $\Smax(c^\ast-y)=\alpha+f^\ast y+o(|y|)$ as $y\to0$, for $y$ of either sign; the same expansion holds for $S_{\nu^\ast}(c^\ast-y)$.
\end{lemma}

\begin{proof}
$S_\nu(c^\ast-y)=\alpha-\Delta(\nu)+[F_\nu(c^\ast)-F_\nu(c^\ast-y)]$. At $\nu^\ast$ this gives $\alpha+f^\ast y+o(|y|)$ and hence the lower bound. Near $\nu^\ast$, let $d_\nu:=\|\nu-\nu^\ast\|\le\varepsilon$, and let $\omega_f$ be the modulus of continuity of $(\nu,t)\mapsto f_\nu(t)$ on $\Nset\times[c^\ast-\varepsilon_0,c^\ast+\varepsilon_0]$, which is jointly continuous by (A1); the bracket differs from $f^\ast y$ by at most $\omega_f(d_\nu+|y|)|y|$, while $-\Delta\le-c_Ad_\nu^2$. For $d_\nu\le|y|^{1/2}$ the excess over $\alpha+f^\ast y$ is at most $\omega_f(2|y|^{1/2})|y|=o(|y|)$; for $|y|^{1/2}\le d_\nu\le\varepsilon$ we have $|y|\le d_\nu^2$ and $d_\nu+|y|\le2\varepsilon$, so it is at most $\omega_f(2\varepsilon)d_\nu^2-c_Ad_\nu^2<0$ once $\varepsilon$ is so small that $\omega_f(2\varepsilon)<c_A$ (and $|y|\le1$). Away from $\nu^\ast$, $S_\nu(c^\ast-y)\le\alpha-\delta_\varepsilon+f_{\max}|y|$. \qed
\end{proof}

\subsection{Proof of (i)--(iii\texorpdfstring{$'$}{'})}\label{app:thm1-proof}

\emph{(i).} Fix $\eta\in(0,b_{K,\min}/2)$ and $y_\pm:=r^2(b_{K,\min}\pm\eta)/f^\ast$. For a cell $g_0$ with $b_K(u_{g_0})\le b_{K,\min}+\eta/2$ (it exists for $B$ large: if $s_\infty>0$ because $U_B\to U$, and if $s_\infty=0$ because $\min_{\mathbb L_B}b_K\to b_K(0)$, uniformly in $U_B$, since the nearest lattice point $u$ satisfies $b_K(u)-b_K(0)=\frac12u^\top Au\le Cs_B^2$), $\mu_{g_0}(c^\ast-y_+)\le-W^\ast r^2\eta(1+o(1))/2$, so $\Prob\{\chat\le c^\ast-y_+\}\le\Prob\{\chat_{g_0}\le c^\ast-y_+\}\to0$ by Bernstein, since $W^{\ast2}r^4/V^\ast=\sa^2\Lambda_B^2\to\infty$. For local cells ($\|u_g\|_\infty\le R$, with $R\ge R_0$ so that the other cells near $\nu^\ast$ are intermediate in the sense of \cref{lem:SD}(b)), $\mu_g(c^\ast-y_-)\ge W^\ast r^2\eta/2$, and there are at most $(2R/s_B+1)^d$ of them, so $\Lambda_B^2/\log(2+1/s_B)\to\infty$ makes the union vanish; shells beyond $R$ and far cells are handled by \cref{lem:SD} and the shell sum. Hence $\chat\in(c^\ast-y_+,c^\ast-y_-]$ with probability tending to one, and \cref{lem:SC} gives convergence in probability. For $L^1$, $X_B:=(\Smax(\chat)-\alpha)/r^2$ satisfies $|X_B|\le C|\chat-c^\ast|/r^2$ on $\{|\chat-c^\ast|\le\delta\}$; outside, $|X_B|\le r^{-2}\le CB^{2/d}$ and the probability is at most $Cs_B^{-d}Be^{-c\kappa}$. Inside, let $V_B:=f^\ast(c^\ast-\chat)/r^2$. For $v\ge b_{K,\min}+\eta+\Lambda_B^{-1}$, \cref{lem:SD}(c) for the single cell $g_0$ gives $\Prob\{V_B>v\}\le\Prob\{\chat_{g_0}<c^\ast-r^2v/f^\ast\}\le\exp(-c\min\{\Lambda_B^2(v-b_{K,\min}-\eta)^2,\kappa\})$; for $v\ge0$, $\Prob\{V_B<-v\}\le\Prob\{\exists g:\chat_g>c^\ast+r^2v/f^\ast\}$ is at most $N_{\mathrm{loc}}\exp(-c\min\{\Lambda_B^2(b_{K,\min}+v)^2,\kappa\})$ for the $N_{\mathrm{loc}}\le(2R/s_B+1)^d$ local cells, by \cref{lem:SD}(b), plus the shell sum, with $\log N_{\mathrm{loc}}\lesssim\log(2+1/s_B)\ll\Lambda_B^2$. Integrating the two tails gives uniform integrability of $V_B$, and hence of $X_B$, by \cref{lem:SC}.

\emph{(ii), finite-dimensional limits.} Fix $R\ge R_0$ (outside the countable set $\{\|u\|:u\in\mathbb L\}$) and the finite set $G_R:=\{g:\|u_g\|\le R\}$, which for $B$ large is in one-to-one correspondence with $\{u\in\mathbb L:\|u\|\le R\}$. For thresholds $t_g:=c^\ast+x_g\sa/(f^\ast\sqrt\kappa)$ and a vector $\lambda\in\R^{G_R}$ let $\zeta_j:=\sum_g\lambda_gw_{gj}\xi_{gj}/(\sa\sqrt{V^\ast})$, $\xi_{gj}:=\ind\{T_j\le t_g\}-F_{\nu_j}(t_g)$. The $\zeta_j$ are independent and centred, $|\zeta_j|\le\|\lambda\|_1K_{\max}/(\sa\sqrt{V^\ast})\to0$ uniformly in $j$, and
\[
\sum_j\mathrm{Var}\,\zeta_j=\sum_{g,g'}\lambda_g\lambda_{g'}\frac{\sum_jw_{gj}w_{g'j}\,\mathrm{Cov}(\xi_{gj},\xi_{g'j})}{\sa^2V^\ast}\to\lambda^\top\rho_K\lambda,
\]
because on local windows $F_{\nu_j}(t_g)\to1-\alpha$ uniformly and the thresholds differ by $O(\kappa^{-1/2})$, and by \cref{lem:UC}(d). Hence the Lindeberg condition holds (the sum of $\E[\zeta_j^2;|\zeta_j|>\epsilon]$ vanishes for $B$ large), $\sum_j\zeta_j\Rightarrow N(0,\lambda^\top\rho_K\lambda)$ by the Lindeberg--Feller theorem, and by Cram\'er--Wold the standardized vector $((D_g(t_g)-\mu_g(t_g))/(\sa\sqrt{V^\ast}))_{g\in G_R}$ converges to a centred Gaussian vector $\zeta$ with covariance $\rho_K$ restricted to $G_R$; if $\lambda^\top\rho_K\lambda=0$, Chebyshev's inequality gives $\sum_j\zeta_j\to0$, so a positive semi-definite limit covariance is allowed. Let $Z_K:=-\zeta$. With \eqref{eq:mean},
\[
\Prob\{\chat_g\le t_g\ \forall g\in G_R\}=\Prob\{D_g(t_g)\ge0\ \forall g\in G_R\}\to\Prob\{Z_K(u_g)-\Lambda b_K(u_g)\le x_g\ \forall g\in G_R\}
\]
by the portmanteau theorem: the boundary of the limit event is contained in $\bigcup_g\{Z_K(u_g)=x_g+\Lambda b_K(u_g)\}$, a finite union of events of probability zero because each $Z_K(u_g)$ has variance one. Positive definiteness of $\rho_K$ is not needed here.

\emph{(ii), localization and convergence of expectations.} $\Prob\{\max_{\mathbb L_B}\chat_g\le t\}$ lies between $\Prob\{\max_{G_R}\chat_g\le t\}$ and this minus $\Prob\{\exists g\notin G_R:\chat_g>t\}$, which by \cref{lem:SD} and the shell sum tends to zero as $R\to\infty$ uniformly in $B$. Since $b_K(u)\ge\frac12\lambda_{\min}(A)\|u\|_2^2$, $\Prob\{Z_K(u)>\Lambda b_K(u)/2\}$ is summable over the lattice, so $M_\Lambda$ is almost surely finite; it is integrable because $M_\Lambda\ge Z_K(u_0)-\Lambda b_K(u_0)$ for a fixed $u_0$ and $\E M_\Lambda^+\le\sum_u\E(Z_K(u)-\Lambda b_K(u))^+<\infty$; and the maxima over $G_R$ increase to it. Hence $f^\ast\sqrt\kappa(\chat-c^\ast)/\sa\Rightarrow M_\Lambda$ (the limit has no atoms by \cref{lem:SE}(b) below), and \cref{lem:SC} transfers this to $\Smax(\chat)$. Uniform integrability of $\sqrt\kappa(\Smax(\chat)-\alpha)$ follows from the upper tail (local cells and shells), the lower tail of \cref{lem:SD}(c), and $\sqrt\kappa s^{-d}Be^{-c\kappa}\to0$.

\emph{(iii).} Pathwise, $\max_u[Z-\Lambda_2b_K]\le\max_u[Z-\Lambda_1b_K]-(\Lambda_2-\Lambda_1)b_{K,\min}$ for $\Lambda_1<\Lambda_2$, and $\max_u[Z-\Lambda_2b_K]\ge\max_u[Z-\Lambda_1b_K]-(\Lambda_2-\Lambda_1)b_K(u_{\Lambda_1})$ at a maximizer $u_{\Lambda_1}$, which exists because $Z_K/b_K\to0$ (\cref{lem:SE}(a)) and whose drift is integrable, uniformly for $\Lambda_1$ in compact subsets of $(0,\infty)$, because $\Prob\{u_{\Lambda_1}=u\}\le\Prob\{Z_K(u)-Z_K(u_0)\ge\Lambda_1(b_K(u)-b_K(u_0))\}\le\exp(-\Lambda_1^2(b_K(u)-b_K(u_0))_+^2/4)$ and $b_K$ grows quadratically; so $\psi_K$ is continuous, strictly decreasing with slope at most $-b_{K,\min}$, and tends to $-\infty$. On a sublattice of mutually independent points (\cref{lem:fieldK}(4) below) the field is i.i.d.\ standard normal, so $\psi_K(\Lambda)\ge\sqrt{2\log n_R}(1-o(1))-\Lambda CR^2$ with $n_R\asymp R^d$ points in $\|u\|\le R$, which tends to $+\infty$ as $\Lambda\to0$ and then $R\to\infty$.

\emph{The marginal transition.} $\E S_{\nu^\ast}(\chat)\le\sup_\nu\E S_\nu(\chat)\le\E\Smax(\chat)$. By \cref{lem:SC} for both functions, the deterministic modulus $\varpi(t):=\sup_{0<|y|\le t}|\Smax(c^\ast-y)-S_{\nu^\ast}(c^\ast-y)|/|y|$ satisfies $\varpi(0+)=0$ and $\bar\varpi:=\sup_{(0,\delta]}\varpi<\infty$. Outside $\{|\chat-c^\ast|\le\delta\}$ the difference is at most one and the probability is at most $Cs^{-d}Be^{-c\kappa}$. Inside, with $X_B:=\sqrt\kappa|\chat-c^\ast|\ind\{|\chat-c^\ast|\le\delta\}$ and any $M>0$, $\sqrt\kappa\E[|\Smax(\chat)-S_{\nu^\ast}(\chat)|;|\chat-c^\ast|\le\delta]\le\bar\varpi\E[X_B;X_B>M]+M\E[\varpi(|\chat-c^\ast|)\wedge\bar\varpi]$; the first term is small uniformly in $B$ for large $M$ by uniform integrability, and the second tends to zero because $\chat-c^\ast=O_p(\kappa^{-1/2})$. Hence $\sqrt\kappa\E[\Smax(\chat)-S_{\nu^\ast}(\chat)]\to0$, and (ii) gives the limit.

\emph{The PAC transition.} By \cref{lem:pac}, $\{\Smax(\chat)>\alpha\}=\{f^\ast\sqrt\kappa(\chat-c^\ast)/\sa<0\}$, whose probability converges to $\Prob\{M_\Lambda<0\}$ because $M_\Lambda$ has no atoms. By \cref{lem:SE}(a), $\{M_\Lambda<0\}=\{\hat\Lambda<\Lambda\}$ almost surely, so $p_K$ is the distribution function of $\hat\Lambda$; it is continuous and strictly increasing by \cref{lem:SE}(b); $p_K(\Lambda)\le\Phi(\Lambda CR^2)^{n_R}\to0$ when $\Lambda\to0$ and then $R\to\infty$ on the independent sublattice, and $1-p_K(\Lambda)\le\sum_u\Prob\{Z_K(u)\ge\Lambda b_K(u)\}\to0$ as $\Lambda\to\infty$. Since $p_K$ is a continuous increasing bijection of $(0,\infty)$ onto $(0,1)$, $\lim\Prob\{\Smax(\chat)>\alpha\}=p_K(\Lambda)\le\beta$ if and only if $\Lambda\le\Lambda_{K,\beta}$. The formula for $\kappa$: from $\kappa=c_Kq^\ast Br^d$ and $\Lambda_B=\sqrt\kappa r^2/\sa$, $\sa\Lambda_B=\kappa^{(d+4)/(2d)}(c_Kq^\ast B)^{-2/d}$.

\emph{(iii$'$), $\Lambda_B\to0$.} Let $\chat_{\mathrm{loc}}:=\max_{G_R}\chat_g\le\chat$, so $\{\chat<c^\ast\}\subset\{\chat_{\mathrm{loc}}\le c^\ast\}=\bigcap_{G_R}\{D_g(c^\ast)\ge0\}$. The finite-dimensional limit above holds with zero drift (\eqref{eq:mean} with $\Lambda_B\to0$, which only uses $\kappa\to\infty$), and the event is closed; by the portmanteau theorem and the variance-one argument, $\limsup\Prob\{\chat<c^\ast\}\le\Prob\{\zeta_g\ge0\ \forall g\in G_R\}=\Prob\{\max_{G_R}Z_K\le0\}\le2^{-n_R}$, with $n_R$ the number of points of the independent sublattice in $G_R$; let $R\to\infty$. For the marginal statement, $\sup_\nu\E S_\nu(\chat)\le\E\Smax(\chat)$ and, since $\Smax$ is non-increasing, $\alpha-\Smax(\chat)\ge Y:=\alpha-\Smax(\chat_{\mathrm{loc}})$. On $\{|\chat_{\mathrm{loc}}-c^\ast|\le\delta\}$, $\sqrt\kappa Y=\sqrt\kappa f^\ast(\chat_{\mathrm{loc}}-c^\ast)(1+o(1))$ by \cref{lem:SC}; on $\{\chat_{\mathrm{loc}}>c^\ast+\delta\}$, $Y\ge f_{\min}\delta>0$; and $\{\chat_{\mathrm{loc}}<c^\ast-\delta\}$ has probability at most $e^{-c\kappa}$. The negative part of $\sqrt\kappa Y$ is uniformly integrable by \cref{lem:SD}(c), so its mean converges, and Fatou's lemma for the positive part gives $\liminf\sqrt\kappa\E Y\ge\sa\E\max_{G_R}Z_K$, which tends to $+\infty$ with $R$.

\emph{(iii$'$), $\Lambda_B\to\infty$.} With $s$ fixed, $\Lambda_B^2/\log(2+1/s)\to\infty$ and (i) applies: $(\Smax(\chat)-\alpha)/r^2\to b_{K,\min}>0$ in probability, so $\Prob\{\Smax(\chat)>\alpha\}\to1$. For the marginal statement, $\E S_{\nu^\ast}(\chat)\le\sup_\nu\E S_\nu(\chat)\le\E\Smax(\chat)$; the two outer quantities differ by $o(|\chat-c^\ast|)$ on $\{|\chat-c^\ast|\le\delta\}$ by \cref{lem:SC}, $\E|\chat-c^\ast|/r^2$ is bounded by the uniform integrability in (i), and the far region contributes $Cs^{-d}Be^{-c\kappa}r^{-2}\to0$; so both, divided by $r^2$, tend to $b_{K,\min}$.

\subsection{The limit field and the order of the thresholds}\label{app:fieldK}

\begin{lemma}[Properties of $(Z_K,b_K)$]\label{lem:fieldK}
(1) The covariance $\rho_K$ is non-negative. (2) $\rho_K(u,u)=1$; $b_K(u)\ge\frac12\lambda_{\min}(A)(\|u\|_2^2+\mathrm{tr}(\Sigma_K))$, so $b_{K,\min}>0$ and $\sum_ue^{-\varepsilon^2b_K(u)^2/2}<\infty$ for every $\varepsilon>0$. (3) For $u\ne u'$, $\rho_K(u,u')<1$. (4) Points of the sublattice $s(m\mathbb Z^d+U)$, $m:=\lceil2/s\rceil$, are pairwise independent, being at sup-distance at least $2$; there are at least $c_sR^d$ of them in $\|u\|_\infty\le R$. (5) $b_K(u)\le C_bR^2$ for $\|u\|_\infty\le R$. (6) For distinct lattice points the covariance matrix is positive definite.
\end{lemma}

\begin{proof}
(1) $K\ge0$. (2) Unconditionality kills the cross terms; $\Sigma_K$ is positive definite because $\{K>0\}$ has positive measure and cannot lie in a hyperplane. (3) $K(\cdot-u)$ and $K(\cdot-u')$ are not proportional (otherwise $K(w)=cK(w+u-u')$, which iterated contradicts the compact support), so Cauchy--Schwarz is strict. (4), (5) Immediate. (6) If $\sum_ia_iK(\cdot-u_i)=0$ almost everywhere with distinct $u_i$, the Fourier transform gives $\hat K(\xi)\sum_ia_ie^{-i\langle\xi,u_i\rangle}\equiv0$; $\hat K$ is entire, real and $\hat K(0)=\int K>0$, so it vanishes only on a null set, the trigonometric polynomial vanishes on a dense set and hence everywhere, and all $a_i=0$. \qed
\end{proof}

Properties (3) and (6) are not used below; they only show that the limit is non-degenerate in the interior. At a corner (\cref{thm:corner}) cells share windows and the analogues of (3) and (6) fail, which is why the structure lemma assumes only (S1)--(S4).

\begin{lemma}[Structure of the limit]\label{lem:SE}
Let $(Z,b)$ be a centred Gaussian field and a drift on a countable set $\mathbb L$ such that (S1) all covariances are non-negative; (S2) all variances are one, $b_{\min}:=\inf b>0$, and $\sum_ue^{-\varepsilon^2b(u)^2/2}<\infty$ for every $\varepsilon>0$; (S3) some two points have correlation less than one; (S4) some infinite family of points is mutually independent. By \cref{lem:fieldK}, $(Z_K,b_K)$ satisfies (S1)--(S4). Let $M_\Lambda:=\sup_u[Z(u)-\Lambda b(u)]$, $\hat\Lambda:=\sup_uZ(u)/b(u)$ and $\Xi(x,\Lambda):=\Phi^{-1}(\Prob\{M_\Lambda\le x\})$.
(a) $0<\hat\Lambda<\infty$ almost surely, and $\{M_\Lambda<0\}=\{\hat\Lambda<\Lambda\}$ almost surely for every $\Lambda>0$.
(b) $\Xi$ is finite and jointly concave on $\R\times(0,\infty)$; $x\mapsto \Xi(x,\Lambda)$ is continuous and strictly increasing from $-\infty$ to $+\infty$, so $M_\Lambda$ has no atoms; $\Lambda\mapsto\Phi^{-1}(\Prob\{M_\Lambda<0\})$ is concave, continuous and strictly increasing.
(c) $\mathrm{med}(M_\Lambda)<\E M_\Lambda$ for every $\Lambda>0$.
\end{lemma}

\begin{proof}
(a) For $\varepsilon>0$, $\sum_u\Prob\{Z(u)>\varepsilon b(u)\}\le\sum_ue^{-\varepsilon^2b(u)^2/2}<\infty$, so $Z(u)/b(u)\to0$ almost surely and $\hat\Lambda<\infty$; $\hat\Lambda\le0$ would require infinitely many independent standard normal values to be non-positive, so $\hat\Lambda>0$, and both suprema are attained. Hence $M_\Lambda<0$ if and only if $\hat\Lambda<\Lambda$.

(b) Let $G_n\uparrow\mathbb L$ be finite and $F_n(x,\Lambda):=\Prob\{Z(u)\le x+\Lambda b(u),\ u\in G_n\}=\gamma_n(\mathcal K_{x,\Lambda})$, where $\gamma_n$ is the law of $(Z(u))_{u\in G_n}$ and $\mathcal K_{x,\Lambda}:=\{z:z_u\le x+\Lambda b(u),\ u\in G_n\}$. First, $0<F_n<1$: by \citet{pitt1982}, a Gaussian vector with non-negative covariances is associated (for a singular covariance matrix, add $\epsilon I$ and let $\epsilon\downarrow0$; association is preserved under weak limits), so $F_n\ge\prod_{u\in G_n}\Phi(x+\Lambda b(u))>0$, and $F_n\le\Phi(x+\Lambda b(u_0))<1$ because $Z(u_0)$ has variance one. Second, write $\gamma_n=\Pi_\#\gamma_m$ with $\gamma_m$ standard Gaussian and $\Pi$ linear, not necessarily invertible. The sets $\mathcal K_{x,\Lambda}$ are closed and convex, $\theta \mathcal K_{x_1,\Lambda_1}+(1-\theta)\mathcal K_{x_2,\Lambda_2}\subset \mathcal K_{\theta x_1+(1-\theta)x_2,\theta\Lambda_1+(1-\theta)\Lambda_2}$, the preimages $\Pi^{-1}\mathcal K$ are closed and convex, and $\Pi^{-1}(\theta \mathcal K_1+(1-\theta)\mathcal K_2)\supseteq\theta \Pi^{-1}\mathcal K_1+(1-\theta)\Pi^{-1}\mathcal K_2$; so Ehrhard's inequality for convex sets \citep{ehrhard1983} gives that $\Phi^{-1}\circ F_n$ is jointly concave. As $n\to\infty$, $F_n$ decreases to $F(x,\Lambda):=\Prob\{M_\Lambda\le x\}$, and $\prod_u\Phi(x+\Lambda b(u))>0$ because $\sum_u\bar\Phi(x+\Lambda b(u))<\infty$; so $\Xi$ is a finite pointwise limit of concave functions, hence concave and continuous. $\Xi(\cdot,\Lambda)$ is non-decreasing and tends to $\pm\infty$; if it took the same value at $a<b$, concavity would give $\Xi(x,\Lambda)\le \Xi(b,\Lambda)$ for $x>b$, which is impossible; so it is strictly increasing. Since $M_\Lambda$ has no atoms, $\Prob\{M_\Lambda<0\}=F(0,\Lambda)$; $\Lambda\mapsto\Xi(0,\Lambda)$ is concave, non-decreasing because $M_\Lambda$ is pathwise non-increasing in $\Lambda$, and tends to $+\infty$ because $1-\Prob\{M_\Lambda<0\}\le\sum_u\bar\Phi(\Lambda b(u))\to0$ as $\Lambda\to\infty$, by dominated convergence, since $\bar\Phi(\Lambda b(u))\le e^{-b(u)^2/2}$ for $\Lambda\ge1$ and (S2); the argument used for $x$ gives the last statement.

(c) $\Xi(\cdot,\Lambda)$ has a convex, strictly increasing inverse and $M_\Lambda$ has the law of $\Xi^{-1}(N,\Lambda)$ with $N\sim N(0,1)$; by Jensen's inequality $\E M_\Lambda\ge \Xi^{-1}(0,\Lambda)=\mathrm{med}(M_\Lambda)$, with equality only if $M_\Lambda$ is Gaussian. It is not: if $M_\Lambda\sim N(m,\tau^2)$, then $\Prob\{M_\Lambda>x\}\ge\bar\Phi(x+\Lambda b(u_0))$ forces $\tau\ge1$, while for two points with $\rho_1:=\mathrm{Cov}(Z(u_0),Z(u_1))<1$, $\Prob\{M_\Lambda\le x\}\le\Prob\{Z(u_0)+Z(u_1)\le2x+\Lambda(b(u_0)+b(u_1))\}=\exp(-x^2(1+o(1))/(1+\rho_1))$ as $x\to-\infty$, which decays faster than the Gaussian left tail $\exp(-x^2(1+o(1))/(2\tau^2))$. \qed
\end{proof}

\emph{Proof of (iv).} By \cref{lem:SE}(b),(c),
\[
p_K(\Lambda^\ast_K)=F(0,\Lambda^\ast_K)=F(\psi_K(\Lambda^\ast_K),\Lambda^\ast_K)>F(\mathrm{med}(M_{\Lambda^\ast_K}),\Lambda^\ast_K)=1/2,
\]
so $\Lambda_{K,\beta}<\Lambda^\ast_K$ for $\beta\le1/2$. For small $\Lambda$, let $\lambda_{\min}:=\lambda_{\min}(A)$, so that $b_K(u)\ge\frac12\lambda_{\min}\|u\|_2^2$ and $b_K(u)\le C_bR^2$ for $\|u\|_\infty\le R$.
\begin{itemize}
\item Upper bound on $p_K$: with $R=\Lambda^{-1/2}$, $p_K(\Lambda)\le\Phi(C_b)^{n_R}$ over the independent sublattice, so $\log p_K(\Lambda)\le-c\Lambda^{-d/2}$.
\item Lower bound on $p_K$: by association $p_K(\Lambda)\ge\prod_u\Phi(\Lambda b_K(u))$; at most $C\Lambda^{-d/2}$ lattice points have $\Lambda b_K(u)\le1$, each contributing at least $-\log2$, and for the others $\log\Phi\ge-2\bar\Phi$ with $\sum_u\bar\Phi(\frac12\lambda_{\min}\Lambda\|u\|_2^2)\le C\Lambda^{-d/2}$. So $\log p_K(\Lambda)\ge-C\Lambda^{-d/2}$.
\item Upper bound on $\psi_K$ and the median: $\bar\Phi(x+y)\le e^{-y^2/2}\bar\Phi(x)$ for $x,y\ge0$ gives $\Prob\{M_\Lambda>x\}\le N(\Lambda)\bar\Phi(x)$ with $N(\Lambda):=\sum_ue^{-\Lambda^2b_K(u)^2/2}\le C\Lambda^{-d/2}$; with $x_0:=\sqrt{2\log N(\Lambda)}$ and $\int_t^\infty\bar\Phi=\varphi(t)-t\bar\Phi(t)\le\varphi(t)/t^2$,
\[
\psi_K(\Lambda)\le x_0+N(\Lambda)\varphi(x_0)/x_0^2=\sqrt{d\log(1/\Lambda)}\,(1+o(1)),
\]
and the median is smaller by \cref{lem:SE}(c).
\item Lower bound: with $R:=\Lambda^{-1/2}/\log(1/\Lambda)$, $M_\Lambda\ge\max Z(u)-\Lambda C_bR^2$ over the $n_R$ independent points, with $\Lambda R^2\to0$ and $\log n_R=\frac d2\log(1/\Lambda)(1+o(1))$; the maximum of $n_R$ independent standard normal variables is $\sqrt{2\log n_R}\,(1+o(1))$ in probability and in mean, which bounds $\psi_K$ and the median from below.
\end{itemize}
$p_K$ is continuous and strictly increasing with $p_K(0+)=0$, so the two bounds on $\log p_K$ give $\Lambda_{K,\beta}\asymp(\log(1/\beta))^{-2/d}$. \qed

\subsection{Random designs}\label{app:random-design}

Take $\eta_B,\varepsilon_B\downarrow0$ and let $\mathcal G_B:=\{\delta_B(\eta_B)\le\varepsilon_B\}$. For every fixed $\eta$, eventually $\eta\ge\eta_B$ and $\delta_B(\eta)\le\delta_B(\eta_B)\le\varepsilon_B\to0$ by monotonicity, so every sequence of designs in $\mathcal G_B$, along any subsequence, satisfies (D). Let $X_B(D)$ be the deviation of one of the conclusions under a deterministic design $D$ (for instance the $L^1$ distance in (i), the Kolmogorov distance to the limit law in (ii), or the difference of expectations in (ii)). Then $\limsup_B\sup_{D\in\mathcal G_B}X_B(D)=0$: otherwise there are $\varepsilon>0$, a subsequence $B_n$ and designs $D_n\in\mathcal G_{B_n}$ with $X_{B_n}(D_n)>\varepsilon$; completing the subsequence by arbitrary designs in $\mathcal G_B$ (non-empty for large $B$) gives a sequence that satisfies (D), and the deterministic theorem gives $X_{B_n}(D_n)\to0$, a contradiction. By \cref{lem:designs}(a), $\varepsilon_B=\eta_B\to0$ slowly enough gives $\Prob\{\mathcal G_B^c\}=o(B^{-m})$ for every $m$. Conditional probabilities lie in $[0,1]$, so conditional laws converge in probability and unconditional laws converge by bounded convergence; for expectations, on bad designs $|\Smax(\chat)-\alpha|/r^2\le CB^{2/d}$ and $|\sqrt\kappa(\Smax(\chat)-\alpha)|\le C\sqrt B$, which multiplied by $o(B^{-m})$ vanish. For the unconditional $\sup_\nu\E S_\nu(\chat)$, which averages over the design, the sandwich $\E S_{\nu^\ast}(\chat)\le\sup_\nu\E S_\nu(\chat)\le\E\Smax(\chat)$ still holds. \qed

\section{Proof of \texorpdfstring{\cref{thm:Uc}}{the continuous-index theorem}}\label{app:continuous}

Notation is that of \cref{app:thm1}, with $L_0=4$ and, for $x\in\Nset_r$, $\mathcal S(x,t):=\sum_jK((\nu_j-x)/r)[\ind\{T_j\le t\}-(1-\alpha)]$, $D(x;t):=\mathcal S(x,t)-e(x)$, $\mu(x;t):=\E D(x;t)$, $G(x;t):=(\mathcal S(x,t)-\E \mathcal S(x,t))/(\sa\sqrt{V^\ast})$ and $Q(x_0,a):=x_0+r[-a,a]^d$. $\ell_K$ is the Lipschitz constant of $K$ in the sup norm.

\paragraph{Measurability.}
As in \cref{app:thm1}, $\{\widehat q(x)\le t\}=\{D(x;t)\ge0\}$, so $\{\chat\le t\}=\{D(x;t)\ge0\ \forall x\in\Nset_r\}$. $x\mapsto \mathcal S(x,t)$ is continuous and $e$ is lower semicontinuous, so $D$ is upper semicontinuous and $\{x:D(x;t)<0\}$ is relatively open in $\Nset_r$; if non-empty it meets a countable dense set $\mathcal Q\subset\Nset_r$. Hence $\{\chat\le t\}=\bigcap_{x\in\mathcal Q}\{D(x;t)\ge0\}$ is measurable. The rank excess satisfies $e(x)/(\sa\sqrt{V^\ast})\le\bar e/(\sa\sqrt{V^\ast})\to0$ uniformly and is absorbed in $o(1)$ below.

\begin{lemma}[Moment modulus]\label{lem:U2A}
Assume (D) and $K$ Lipschitz, $p\ge2$. There is $C_p$ such that for $B$ large, every threshold $t$ and all $x,x'\in\Nset_r$, $\E|G(x;t)|^p\le C_p$ and $\E|G(x;t)-G(x';t)|^p\le C_p(\|x-x'\|_\infty/r)^p$.
\end{lemma}

\begin{proof}
Let $\xi_j:=\ind\{T_j\le t\}-F_{\nu_j}(t)$; given the design they are independent, centred and bounded by one. If $\delta:=\|x-x'\|_\infty/r\le1$, the non-zero terms of $\mathcal S(x)-\mathcal S(x')$ come from design points in $x+r(-2,2)^d$, a box of side $4r=L_0r$ whose count is at most $\bar N:=(4^dq_{\max}+1)Br^d$ for $B$ large by (D); the union of the two supports has fixed side $4r$ whatever $\delta$. With $X_j:=[K((\nu_j-x)/r)-K((\nu_j-x')/r)]\xi_j$, $|X_j|\le\ell_K\delta$, Rosenthal's inequality gives $\E|\sum_jX_j|^p\le C_p[(\bar N\ell_K^2\delta^2)^{p/2}+\bar N(\ell_K\delta)^p]$; dividing by $(\sa\sqrt{V^\ast})^p\ge(cBr^d)^{p/2}$, both terms are at most $C\delta^p$, the second because $Br^d\asymp\kappa\ge1$ and $p\ge2$. The same argument with $|K|\le K_{\max}$ bounds $\E|G(x)|^p$; for $\delta>1$ use the triangle inequality. \qed
\end{proof}

\begin{lemma}[Uniform H\"older modulus]\label{lem:U2B}
Let $p>d$, $0<\gamma<(p-d)/p$ and $a\ge1$. For $B$ large, every $t$ and every $Q(x_0,a)\subset\Nset_r$, $H_Q:=\sup_{x\ne x'\in Q}|G(x;t)-G(x';t)|/(\|x-x'\|_\infty/r)^\gamma$ satisfies $\E H_Q^p\le C(p,\gamma,d,a)C_p$. Hence (a) $\sup_B\Prob\{\mathrm{osc}_\delta(G;Q)>\eta\}\le C\delta^{\gamma p}/\eta^p$, where $\mathrm{osc}_\delta$ is the oscillation over pairs at distance at most $\delta r$; (b) $A_Q:=\sup_{x\in Q}|G(x)-G(x_0)|$ satisfies $\E A_Q^p\le C$; (c) $\E\sup_Q|G|^p\le C$.
\end{lemma}

\begin{proof}
$f(v):=G(x_0+rv;t)$, $v\in Q':=[-a,a]^d$, is a finite sum of Lipschitz functions and hence continuous. Take $\sigma\in(\gamma+d/p,1)$. For continuous functions the fractional Sobolev embedding $W^{\sigma,p}(Q')\subset C^{0,\sigma-d/p}(Q')$ \citep[Theorem~8.2]{dinezza2012} gives $\sup_{v\ne v'}|f(v)-f(v')|/\|v-v'\|^{\sigma-d/p}\le C(\|f\|_{L^p(Q')}+[f]_{\sigma,p})$, with $[f]^p_{\sigma,p}:=\iint|f(v)-f(v')|^p\|v-v'\|^{-d-\sigma p}$. By \cref{lem:U2A}, $\E[f]^p_{\sigma,p}\le C_p\iint\|v-v'\|^{p-d-\sigma p}<\infty$ and $\E\|f\|^p_{L^p}\le C_p(2a)^d$; the constant is linear in $C_p$ and hence uniform in $B$, $t$ and $x_0$. The $\gamma$-H\"older constant is at most $(2a)^{\sigma-d/p-\gamma}$ times the $(\sigma-d/p)$-H\"older constant. \qed
\end{proof}

We fix $p:=d+3$, so that $p\ge2$, $p>d$ and $p-d/2>1$. The polynomial tails of \cref{lem:U2A,lem:U2B} serve the local and intermediate regions; the far region, where the margin is of order $\kappa$, uses a deterministic oscillation bound and Bernstein's inequality.

\paragraph{Local region: sandwich by lattices.}
Fix $x_0\in\R$ and $t:=c^\ast+x_0\sa/(f^\ast\sqrt\kappa)$. For $n\in\mathbb N$ let $\mathbb L_n:=2^{-n}\mathbb Z^d$ and $\chat_n:=\max\{\widehat q(x):x=\nu^\ast+ru,\ u\in\mathbb L_n,\ x\in\Nset_r\}$.

\emph{Upper bound.} $\chat_n\le\chat$, so $\{\chat\le t\}\subset\{\chat_n\le t\}$. The proof of \cref{thm:U}(ii) applies to $\chat_n$ (the far and intermediate estimates are union bounds, the local limit uses only local cells), so $\limsup_B\Prob\{\chat\le t\}\le\Prob\{M_{\mathbb L_n}\le x_0\}$ for every $n$, with $M_{\mathbb L_n}:=\sup_{u\in\mathbb L_n}[Z_K(u)-\Lambda b_K(u)]$. The lattices increase, their union is dense and $Z_K$ is continuous, so $M_{\mathbb L_n}\uparrow M^c_\Lambda$ almost surely and $\limsup_B\Prob\{\chat\le t\}\le\Prob\{M^c_\Lambda\le x_0\}$.

\emph{Lower bound.} $\{\chat>t\}\subset E_{\mathrm{loc}}\cup E_{\mathrm{mid}}\cup E_{\mathrm{far}}$, with $E_{\mathrm{loc}}:=\{\exists x\in\Nset_r,\|u\|_\infty\le R:D(x;t)<0\}$. Fix $R\ge1$, $n$, $\eta>0$, $s:=2^{-n}$; for $B$ large, $Q(\nu^\ast,R+1)\subset\Nset_r$. For $\|u\|_\infty\le R$ let $x':=\nu^\ast+r\pi_n(u)$ with $\pi_n(u)$ the nearest point of $\mathbb L_n$. By \cref{lem:UC}, used at every centre, $\mu(x;t)/(\sa\sqrt{V^\ast})=\Lambda_Bb_K(u)(1+o(1))+x_0(1+o(1))+o(1)$ uniformly in $\|u\|_\infty\le R+1$, so $|\mu(x)-\mu(x')|/(\sa\sqrt{V^\ast})\le\Lambda C_Rs+o_B$, with $C_R$ the Lipschitz constant of $b_K$ on $[-R-1,R+1]^d$. For $B$ large ($|o_B|\le\eta/2$), if $D(x;t)<0$ and $\mathrm{osc}_s(G;Q(\nu^\ast,R+1))\le\eta/2$, then $D(x';t)/(\sa\sqrt{V^\ast})<\eta+\Lambda C_Rs$. The probability of this event at some of the finitely many lattice points converges, by the finite-dimensional limit of \cref{app:thm1}, to at most $\Prob\{M^c_\Lambda>x_0-\eta-\Lambda C_Rs\}$, and $\sup_B\Prob\{\mathrm{osc}_s>\eta/2\}\le C(R)s^{\gamma p}(\eta/2)^{-p}$ by \cref{lem:U2B}(a). Let $B\to\infty$, then $n\to\infty$, then $\eta\downarrow0$; since $M^c_\Lambda$ has no atoms (\cref{lem:U2field} below, whose proof does not use this paragraph), $\lim_\eta\lim_n\limsup_B\Prob(E_{\mathrm{loc}}(R))\le\Prob\{M^c_\Lambda>x_0\}$. With the intermediate and far regions below, $\liminf_B\Prob\{\chat\le t\}\ge\Prob\{M^c_\Lambda\le x_0\}$, and \cref{lem:SC} gives $\sqrt\kappa(\Smax(\chat)-\alpha)\Rightarrow-\sa M^c_\Lambda$.

\paragraph{Intermediate and far regions.}
\emph{Intermediate.} $E_{\mathrm{mid}}:=\{\exists x:\|u\|_\infty\ge R,\|x-\nu^\ast\|_\infty\le\varepsilon_1,D(x;t)<0\}$. Cover by unit cubes $Q_g:=Q(\nu^\ast+ru_g,\frac12)$, $u_g\in\mathbb Z^d$. \Cref{lem:UD}(b) holds at every centre, so on $Q_g$ with $\|u_g\|_\infty\in[2^j,2^{j+1})$, $\mu(x;t)/(\sa\sqrt{V^\ast})\ge c_2\Lambda4^j-C|x_0|-o(1)\ge2\lambda_j$, $\lambda_j:=c_2\Lambda4^j/4$, for $j\ge j_0(x_0,\Lambda)$. Then $\Prob\{\exists x\in Q_g:D(x;t)<0\}\le\Prob\{|G(\nu^\ast+ru_g)|>\lambda_j\}+\Prob\{A_{Q_g}>\lambda_j\}\le C\lambda_j^{-p}$, and with at most $(2^{j+2})^d$ cubes in layer $j$, $\Prob(E_{\mathrm{mid}})\le C\sum_{j\ge\log_2R-1}2^{j(d-2p)}$, uniformly in $B$ and vanishing as $R\to\infty$.

\emph{Far.} $E_{\mathrm{far}}:=\{\exists x:\|x-\nu^\ast\|_\infty\ge\varepsilon_1,\widehat q(x)>c^\ast-\delta\}$ with $\delta:=\delta_{\varepsilon_1/4}/(2f_{\max})\wedge\varepsilon_0$. Take $\vartheta\in(0,1]$ and the grid $(\vartheta r\mathbb Z^d)\cap\Nset$, of at most $CB$ points; every far $x$ has a grid point $x'$ with $\|x-x'\|_\infty\le\vartheta r$ and $\|x'-\nu^\ast\|_\infty\ge\varepsilon_1/2$. By \cref{lem:UD}(c),(a), $\E \mathcal S(x';c^\ast-\delta)\ge W(x')\delta_{\varepsilon_1/4}/2\ge c_3\kappa$, and deterministically $|\mathcal S(x,t)-\mathcal S(x',t)|\le\ell_K\vartheta\#\{j:\nu_j\in x+r(-2,2)^d\}\le C_4\vartheta\kappa$. If $\widehat q(x)>c^\ast-\delta$, then $\mathcal S(x;c^\ast-\delta)<\bar e$ and $\mathcal S(x';c^\ast-\delta)-\E \mathcal S(x';c^\ast-\delta)<\bar e+C_4\vartheta\kappa-c_3\kappa\le-c_3\kappa/2$ for $C_4\vartheta\le c_3/4$ and $B$ large. Bernstein's inequality bounds this by $e^{-c\kappa}$ at each grid point, so $\Prob(E_{\mathrm{far}})\le CBe^{-c\kappa}\to0$.

\paragraph{Uniform integrability, expectations and evaluation grids.}
The lower tail follows from $\chat\ge\widehat q(\nu^\ast)$ and \cref{lem:SD}(c). For the upper tail, with $x_0=y\in[1,c_0\sqrt\kappa]$: in the local region $D(x)/(\sa\sqrt{V^\ast})\ge G(x)+c'y-o(1)$ and $\Prob(E_{\mathrm{loc}}(y))\le C(R)y^{-p}$ by \cref{lem:U2B}(c); in the intermediate region $\Prob(E_{\mathrm{mid}}(y))\le C\sum_j2^{jd}(c_2\Lambda4^j+c'y)^{-p}\le Cy^{d/2-p}$; the far region and $\{\chat>c^\ast+\delta'\}$ contribute at most $CBe^{-c\kappa}$. So $\Prob\{f^\ast\sqrt\kappa(\chat-c^\ast)/\sa>y\}\le Cy^{-(p-d/2)}$ uniformly, and $p-d/2>1$ gives uniform integrability of $\sqrt\kappa(\Smax(\chat)-\alpha)$; (i) and (ii) follow as in \cref{app:thm1}. If $\chat_{\mathrm{grid}}:=\max_{x\in\mathcal X_B}\widehat q(x)$ over a grid of spacing $h_{\mathrm{grid}}=o(r)$ in $\Nset_r$, then $\chat_{\mathrm{grid}}\le\chat$ gives one direction; for the other, the grid point nearest to each point of $\nu^\ast+r(\mathbb L_n\cap[-R,R]^d)$ is within $h_{\mathrm{grid}}$, and $D(\nu^\ast+ru';t)/(\sa\sqrt{V^\ast})\ge-\mathrm{osc}_{h_{\mathrm{grid}}/r}(G;Q(\nu^\ast,R+1))-\Lambda C_Rh_{\mathrm{grid}}/r-o_B$ on $\{\chat_{\mathrm{grid}}\le t\}$, where the right side tends to zero in probability by \cref{lem:U2B}(a); the lower tail uses the grid point nearest to $\nu^\ast$. So $\chat_{\mathrm{grid}}$ has the same limit.

\begin{lemma}[The continuous limit field]\label{lem:U2field}
Let $Q_v:=v+[0,1]^d$, $v\in\mathbb Z^d$, and $m:=\E\sup_{Q_0}Z_K<\infty$.
(a) $0<\hat\Lambda^c<\infty$ and $\{M^c_\Lambda<0\}=\{\hat\Lambda^c<\Lambda\}$ almost surely; $M^c_\Lambda$ has moments of all orders, and a maximizer $u^\ast$ satisfies $\Prob\{\|u^\ast\|_\infty>R\}\le Ce^{-c\Lambda^2R^4}$, uniformly for $\Lambda$ in compact subsets of $(0,\infty)$.
(b) $\Phi^{-1}(\Prob\{M^c_\Lambda\le x\})$ is finite and jointly concave; $M^c_\Lambda$ has no atoms; $\Phi^{-1}\circ p^c_K$ is concave and $p^c_K$ is continuous and strictly increasing.
(c) $\mathrm{med}(M^c_\Lambda)<\psi^c_K(\Lambda)$, so $p^c_K(\Lambda^\ast_{K,c})>1/2$.
(d) $\psi^c_K$ is continuous and strictly decreasing with slope at most $-b_K(0)$, from $+\infty$ to $-\infty$, and $p^c_K$ increases from $0$ to $1$.
(e) As $\Lambda\to0$, $\log p^c_K(\Lambda)\asymp-\Lambda^{-d/2}$, and $\psi^c_K(\Lambda)$ and the median of $M^c_\Lambda$ equal $\sqrt{d\log(1/\Lambda)}\,(1+o(1))$; hence the solution $\Lambda_{K,\beta,c}$ of $p^c_K(\Lambda)=\beta$ satisfies $\Lambda_{K,\beta,c}\asymp(\log(1/\beta))^{-2/d}$ as $\beta\to0$. The constants depend on $(d,A,K)$.
\end{lemma}

\begin{proof}
By stationarity every $Q_v$ has expected supremum $m$, and the Borell--TIS inequality gives $\Prob\{\sup_{Q_v}Z_K>m+y\}\le e^{-y^2/2}$; also $\inf_{Q_v}b_K\ge c\|v\|^2-C$.
(a) $\sum_v\Prob\{\sup_{Q_v}Z_K>\varepsilon\inf_{Q_v}b_K\}<\infty$, so $\limsup Z_K/b_K\le0$ at infinity; independent values at points two apart give $\hat\Lambda^c>0$; suprema over compacts are attained. The upper tail of $M^c_\Lambda$ is controlled by the same sum and the lower tail by $Z_K(0)-\Lambda b_K(0)$. With $F:=Z_K-\Lambda b_K$ and $y:=c\Lambda R^2/2$, $\Prob\{\|u^\ast\|_\infty>R\}\le\Prob\{F(0)<-y\}+\Prob\{\sup_{\|u\|_\infty>R}F\ge-y\}\le Ce^{-c\Lambda^2R^4}$.
(b) On a countable dense set of dyadic points and finite sets $G_n$ increasing to it, $F_n(x,\Lambda):=\Prob\{Z_K(u)\le x+\Lambda b_K(u),u\in G_n\}$ satisfies the joint concavity of $\Phi^{-1}\circ F_n$ by Ehrhard's inequality, exactly as in \cref{lem:SE}(b), and $F_n\downarrow F(x,\Lambda):=\Prob\{M^c_\Lambda\le x\}$ by continuity. $F<1$ because $F\le\Prob\{Z_K(0)\le x+\Lambda b_K(0)\}$. For $F>0$, the product of \cref{lem:SE} diverges over a dense index set, so we use cubes: $A_v:=\{\sup_{Q_v}(Z_K-\Lambda b_K)\le x\}$ are decreasing events, so by \citet{pitt1982} and monotone limits $\Prob\{\bigcap_vA_v\}\ge\prod_v\Prob(A_v)$. $A_v\supset\{\sup_{Q_v}Z_K\le y_v\}$ with $y_v:=x+\Lambda\inf_{Q_v}b_K$, so $\sum_v\Prob(A_v^c)<\infty$ by Borell--TIS, and only finitely many factors can be at most $1/2$. Each factor is positive: take $c>0$ so large that $\Prob\{\sup_{Q_v}Z_K\le y_v+c\}>0$, which is possible because $\sup_{Q_v}Z_K<\infty$ almost surely (the height $c$ of the shift below is arbitrary), and, in the white-noise representation $Z_K(u)=c_K'\int K(w-u)W(dw)$ with $c_K':=(\int K^2)^{-1/2}$, the shift $\phi:=c(c_K'\int K)^{-1}\ind_{Q_v+[-1,1]^d}$; since $\mathrm{supp}\,K\subset[-1,1]^d$, the induced shift $h_\phi(u):=c_K'\int K(w-u)\phi(w)\,dw$ equals $c$ on $Q_v$, so $\{\sup_{Q_v}Z_K\le y_v\}=\{Z_K+h_\phi\in E\}$ with $E:=\{g:\sup_{Q_v}g\le y_v+c\}$; by the Cameron--Martin theorem the law of $Z_K+h_\phi$ is equivalent to that of $Z_K$, so the event has positive probability. The remaining statements follow as in \cref{lem:SE}(b).
(c) As in \cref{lem:SE}(c), with two points at which $\rho_K<1$.
(d) Pathwise $M^c_{\Lambda_2}\le M^c_{\Lambda_1}-(\Lambda_2-\Lambda_1)b_K(0)$ and $M^c_{\Lambda_2}\ge M^c_{\Lambda_1}-(\Lambda_2-\Lambda_1)b_K(u^\ast_{\Lambda_1})$ with $\E b_K(u^\ast)<\infty$ by (a). As $\Lambda\to0$, $\psi^c_K\ge\psi_K(\cdot;1,0)\to\infty$ and $p^c_K\le p_K(\cdot;1,0)\to0$ by \cref{thm:U}; as $\Lambda\to\infty$, $1-p^c_K(\Lambda)\le\sum_v\Prob\{\sup_{Q_v}Z_K\ge\Lambda\inf_{Q_v}b_K\}\to0$.
(e) Write $\underline b_v:=\inf_{Q_v}b_K$, so that $\underline b_v\ge b_K(0)>0$ and $\underline b_v\ge c\|v\|^2-C$, and let $\Lambda\le1$. \emph{Comparison with a lattice.} $\mathbb Z^d\subset\R^d$, so $M^c_\Lambda\ge M_\Lambda(\cdot;1,0)$ pathwise; hence $p^c_K\le p_K(\cdot;1,0)$, $\psi^c_K\ge\psi_K(\cdot;1,0)$, the median of $M^c_\Lambda$ is at least that of $M_\Lambda(\cdot;1,0)$, and \cref{thm:U}(iv) for the lattice $\mathbb Z^d$ ($s=1$, $U=0$, so that the constants depend only on $(d,A,K)$) gives $\log p^c_K(\Lambda)\le-c\Lambda^{-d/2}$ and the lower bound $\sqrt{d\log(1/\Lambda)}(1+o(1))$ for $\psi^c_K$ and the median. \emph{Lower bound on $p^c_K$.} By (a), $M^c_\Lambda$ is attained, so $\{M^c_\Lambda<0\}\supset\bigcap_v\{\sup_{Q_v}Z_K<\Lambda\underline b_v\}$. These events are decreasing; the field has non-negative covariances ($\rho_K\ge0$ because $K\ge0$), so by Pitt's theorem on finite nets of finitely many cubes and monotone limits, as in (b), they are positively correlated, and with stationarity $p^c_K(\Lambda)\ge\prod_v\pi(\Lambda\underline b_v)$ with $\pi(y):=\Prob\{\sup_{Q_0}Z_K<y\}$, and $\pi(y)\ge\pi(0)\ge\Prob\{\sup_{Q_0}Z_K\le-1\}>0$ for $y\ge0$, because the Cameron--Martin argument of (b) gives $\Prob\{\sup_{Q_0}Z_K\le y'\}>0$ for every real $y'$. At most $C\Lambda^{-d/2}$ cubes have $\Lambda\underline b_v\le m+2$, and each contributes at least $\log\pi(0)$. For the others, Borell--TIS gives $1-\pi(\Lambda\underline b_v)\le e^{-(\Lambda\underline b_v-m)^2/2}\le e^{-2}$, so, since $\log(1-t)\ge-2t$ for $0\le t\le\frac12$, $\log\pi(\Lambda\underline b_v)\ge-2e^{-(\Lambda\underline b_v-m)^2/2}\ge-2e^me^{-\Lambda\underline b_v}$, because $y^2/2\ge y$ for $y\ge2$; and $\sum_ve^{-\Lambda\underline b_v}\le e^{C}\sum_ve^{-c\Lambda\|v\|^2}\le C\Lambda^{-d/2}$. Hence $\log p^c_K(\Lambda)\ge-C\Lambda^{-d/2}$. \emph{Upper bound on $\psi^c_K$.} For $x\ge m$, Borell--TIS and $(a+b)^2\ge a^2+b^2$ for $a,b\ge0$ give $\Prob\{M^c_\Lambda>x\}\le\sum_v\Prob\{\sup_{Q_0}Z_K>x+\Lambda\underline b_v\}\le N^c(\Lambda)e^{-(x-m)^2/2}$ with $N^c(\Lambda):=\sum_ve^{-\Lambda^2\underline b_v^2/2}\le C\Lambda^{-d/2}$ (at most $C\Lambda^{-d/2}$ cubes have $\Lambda\underline b_v\le1$, and $e^{-y^2/2}\le e^{-y/2}$ for $y\ge1$). For $\Lambda$ small, $N^c(\Lambda)\ge2$; with $x_0:=m+\sqrt{2\log N^c(\Lambda)}$, $\E(M^c_\Lambda)^+\le x_0+N^c(\Lambda)\int_{x_0}^\infty e^{-(x-m)^2/2}dx\le x_0+(2\log N^c(\Lambda))^{-1/2}$, and $\E(M^c_\Lambda)^-\le\E|Z_K(0)|+\Lambda b_K(0)$; so $\psi^c_K(\Lambda)\le\sqrt{d\log(1/\Lambda)}\,(1+o(1))$, and the median is smaller by (c). Since $p^c_K$ is continuous and strictly increasing from $0$, by (b) and (d), the two bounds on $\log p^c_K$ give the order of $\Lambda_{K,\beta,c}$, as in \cref{thm:U}(iv). \qed
\end{proof}

\paragraph{Lattice approximation, part (iv).}
$s(\mathbb Z^d+U)\subset\R^d$, so $M_{s,U}\le M^c$ pathwise, whence $D_s\ge0$ and $p^c\le p_s$; and $\psi^c(\Lambda^\ast_s)\ge0$ with slope at most $-b_K(0)$ gives $0\le\Lambda^\ast_c-\Lambda^\ast_s\le D_s(\Lambda^\ast_s)/b_K(0)$. Let $u^\ast$ maximize $F:=Z_K-\Lambda b_K$ and $\pi$ be the lattice point nearest to it, $\|u^\ast-\pi\|_\infty\le s/2$, so $0\le M^c-M_{s,U}\le F(u^\ast)-F(\pi)$. On $\{\|u^\ast\|_\infty\le R\}$ this is at most a global oscillation $T_R(s)$ on $[-R-1,R+1]^d$; on the complement, $M^c-M_{s,U}\le|M^c|+|Z_K(\pi_0)|+\Lambda b_K(\pi_0)$ with $\pi_0$ the lattice point nearest to $0$, whose expectation is at most $Ce^{-c\Lambda^2R^4/2}$ by (a) and Cauchy--Schwarz. With $R:=(C'\log(1/s)/\Lambda^2)^{1/4}$, $D_s\le\E T_R(s)+Cs^2$.
(iv-a) $T_R(s)\le\mathrm{osc}_s(Z_K;[-R-1,R+1]^d)+\Lambda\|A\|(R+1)\sqrt d\,s$, and by Dudley's bound for the modulus of continuity \citep[Theorem~1.3.3]{adlertaylor2007} with the standard-deviation metric $d(u,u')\le C\|u-u'\|$, $\E\,\mathrm{osc}_s\le Cs\sqrt{\log(R/s)}$; so $D_s\le Cs\sqrt{\log(1/s)}$.
(iv-b) Let $Y_i(u):=-c_K'\int\partial_iK(w-u)W(dw)$. Then $\E|Y_i(u)-Y_i(u')|^2\le C\|u-u'\|$, and by Gaussianity and the fractional Sobolev argument of \cref{lem:U2B} with exponent $q/2$ ($q>2d$ arbitrary), $Y_i$ has a continuous version that is $\gamma$-H\"older on cubes of side $3$ for every $\gamma<1/2$, with H\"older constants whose $q$-th moments are uniformly bounded. $K\in W^{1,\infty}$, and for each fixed $(u,h)$, $Z_K(u+he_i)-Z_K(u)=\int_0^hY_i(u+\tau e_i)\,d\tau$ almost surely (the $L^2(dw)$-valued Bochner integral of the translates of $\partial_iK$ and the white-noise isometry; no stochastic Fubini theorem is needed); both sides are continuous in $(u,h)$, so outside a common null set the identity holds for all $(u,h)$, and $Z_K\in C^1$ with $\nabla Z_K=Y$. At the maximizer $\nabla F(u^\ast)=0$, so along the segment from $u^\ast$ to $\pi$, $|\nabla F(v_\tau)|\le H_\gamma\|v_\tau-u^\ast\|^\gamma+\Lambda\|A\|\|v_\tau-u^\ast\|$ and $T_R(s)\le C(H_\gamma+\Lambda)s^{1+\gamma}$, with $\E H_\gamma\le C(R+1)^{d/q}$. Hence $D_s\le C_\gamma s^{1+\gamma}(\log(1/s))^{d/(4q)}+Cs^2$, and since $\gamma<1/2$ and $q$ are arbitrary, $D_s\le C_\gamma s^{1+\gamma}$ for every $\gamma<1/2$. \qed

\section{Proofs for \texorpdfstring{\cref{sec:bandwidth}}{the bandwidth}}\label{app:bandwidth}

\paragraph{Proof of \cref{cor:trichotomy}.}
\Cref{thm:U} applies to any sequence that satisfies its assumptions, and $r$, $k$, $U_B$ and $\Lambda_B$ are functions of $B$, so it applies along subsequences. The lattice $s(\mathbb Z^d+U)$ is $1$-periodic in $U$, so $U_B$ can be read on the compact torus $\mathbb T^d:=\R^d/\mathbb Z^d$ and every subsequence has a further subsequence along which $U_B$ converges.
(a) Along any subsequence take a further one with $U_B\to U$; \cref{thm:U}(iii$'$) with $\Lambda_B\to0$ gives the two statements along it, hence along the whole sequence.
(b) Along any subsequence take a further one with $\Lambda_B\to\Lambda\in[\Lambda(\vartheta_1),\Lambda(\vartheta_2)]\subset(0,\infty)$ and $U_B\to U$; by \cref{thm:U}(iii), the probability tends to $p_K(\Lambda;s,U)$, which lies in $(0,1)$ because $p_K(\cdot;s,U)$ is continuous and strictly increasing from $0$ to $1$. The $\liminf$ and the $\limsup$ of a bounded sequence are limit points, so both lie in $(0,1)$; no uniformity in $(\Lambda,U)$ is needed.
(c) With $s$ fixed, $\Lambda_B\to\infty$ implies $\Lambda_B^2/\log(2+1/s)\to\infty$; along subsequences with $U_B\to U$, \cref{thm:U}(i) gives $(\Smax(\chat)-\alpha)/r^2\to b_{K,\min}(U)>0$ in probability.
The equivalence: if $\vartheta_B\not\to0$, a subsequence has $\vartheta_B\ge\vartheta_0>0$, and a further subsequence has either $\vartheta_B$ bounded, with $\Lambda_B\to\Lambda\ge\Lambda(\vartheta_0)$ and probability tending to $p_K(\Lambda;s,U)>0$, or $\vartheta_B\to\infty$ and probability tending to one. For (N), $r^d=k/(Bq^\ast\mathrm{vol}(B_1))$, so $\vartheta_B\propto k^{(d+4)/d}B^{-4/d}$. \qed

\paragraph{Finer evaluation grids.}
For (W) with a Lipschitz profile, split the lattice into the centres in $\Nset_r$ and the others, and let $\chat_{\mathrm{cont}}:=\sup_{\Nset_r}\widehat q$ be the continuous-index estimator of \cref{thm:Uc} with the constant rank excess $\bar e$. A larger rank excess can only increase the window quantile, so the lattice estimator, with excess $e_g\le\bar e$, is at most $\chat_{\mathrm{cont}}$ at every centre in $\Nset_r$. The other centres lie within distance $r$ of $\partial\Nset$, hence at distance at least $\varepsilon:=\mathrm{dist}(\nu^\ast,\partial\Nset)/2$ from $\nu^\ast$ for $B$ large, and by \cref{lem:SD}(a), which applies because $L_0=4=2\bar\rho+2$ for (W), their maximum is below $c^\ast-\delta$ with probability at least $1-Cs_B^{-d}Be^{-c\kappa}$. Hence $\Prob\{\chat_{\mathrm{lattice}}<c^\ast\}\ge\Prob\{\chat_{\mathrm{cont}}<c^\ast\}-Cs_B^{-d}Be^{-c\kappa}$. The error vanishes when $\log(1/s_B)=O(\log B)$, that is, when the number of evaluation points, of order $s_B^{-d}r^{-d}$, grows at most polynomially in $B$, because $\kappa/\log B\to\infty$; and in the setting of \cref{cor:trichotomy}(b), along subsequences with $\Lambda_B\to\Lambda\ge\Lambda(\vartheta_1)$, \cref{thm:Uc} gives the limit $p^c_K(\Lambda)\ge p^c_K(\Lambda(\vartheta_1))>0$ for the first term. So $\liminf\Prob\{\Smax(\chat)>\alpha\}>0$ for every such $s_B$, including $s_B\to0$.

\paragraph{Data-driven bandwidths (sketch).}
Let $\widehat r$ be chosen from a pilot sample independent of the calibration design and responses, with $\Prob\{B\widehat r^{\,d+4}\in[\vartheta_1,\vartheta_2]\}\to1$, and let the evaluation grid have spacing $s\widehat r$ with $s>0$ fixed. Let $\mathcal R_B:=\{r:Br^{d+4}\in[\vartheta_1,\vartheta_2]\}$. Then $\liminf_B\inf_{r\in\mathcal R_B,U\in\mathbb T^d}\Prob_{r,U}\{\Smax(\chat)>\alpha\}>0$: otherwise a subsequence and $(r_B,U_B)$ with probabilities tending to zero, completed by arbitrary points of $\mathcal R_B\times\mathbb T^d$, would contradict (b). The ratios of the elements of $\mathcal R_B$ are bounded by $(\vartheta_2/\vartheta_1)^{1/(d+4)}$, so the boxes of (D) for all $r\in\mathcal R_B$ have sides in $[\eta r_1,L_0(\vartheta_2/\vartheta_1)^{1/(d+4)}r_1]$, $r_1:=\min\mathcal R_B$, and \cref{lem:designs} holds for this fixed range: (D) holds uniformly over $\mathcal R_B$ with probability tending to one for i.i.d.\ and Poisson designs. Conditioning on the pilot sample and integrating gives $\liminf\Prob\{\Smax(\chat)>\alpha\}>0$.

\paragraph{Proof of \cref{cor:oracle}.}
At the centre cell the window quantile has first-order bias $-r^2b_K(0)/f^\ast$ and first-order variance $\sa^2V^\ast/(f^{\ast2}W^{\ast2})=\sa^2/(f^{\ast2}\kappa)$ (the Bahadur representation of a weighted quantile; for (N) the randomness of the radius contributes only to higher order, by \cref{lem:UB}(b)). The first-order pointwise mean squared error $r^4b_K(0)^2/f^{\ast2}+\sa^2/(f^{\ast2}\kappa)$ with $\kappa\propto r^d$ is minimized where $4r^4b_K(0)^2\kappa=d\sa^2$, that is $\Lambda_Bb_K(0)=\sqrt d/2$. For $d=1$, $b_K(0)=A\mu_2(K)/2$, so $\Lambda'_{\mathrm{MSE}}=1/(2\mu_2(K))$. Since $\Lambda\propto r^{(d+4)/2}$, $\Lambda(cr_{\mathrm{MSE}})=c^{(d+4)/2}\Lambda_{\mathrm{MSE}}$, and \cref{thm:U}(iii) or \cref{thm:Uc}(ii) gives the criterion. \qed

\paragraph{Proof of \cref{cor:Sbeta}.}
From $\kappa=c_Kq^\ast Br^d$ and $\Lambda_B=\sqrt\kappa r^2/\sa$,
\[
\sqrt\kappa=(\sa\Lambda_B)^{d/(d+4)}(c_Kq^\ast B)^{2/(d+4)}.
\] By \cref{thm:U}(ii), $f^\ast\sqrt\kappa(\chat-c^\ast)/\sa\Rightarrow M_\Lambda$, so $B^{2/(d+4)}(\chat-c^\ast)\Rightarrow \Omega_\Lambda M_\Lambda$; the limit distribution function is continuous and strictly increasing (\cref{lem:SE}(b)), so medians converge. For $\Lambda\le\Lambda_{K,\beta}$, $\Prob\{M_\Lambda<0\}\le\beta<1/2$, so $\mathrm{med}(M_\Lambda)>0$; the median is non-increasing in $\Lambda$ because $M_\Lambda$ is pathwise non-increasing, and $\Omega_\Lambda$ is strictly decreasing, so the product is smallest at $\Lambda_{K,\beta}$. As $\beta\to0$, $\Omega_{\Lambda_{K,\beta}}\propto\Lambda_{K,\beta}^{-d/(d+4)}\asymp(\log(1/\beta))^{2/(d+4)}$ and $\mathrm{med}(M_{\Lambda_{K,\beta}})=\sqrt{d\log(1/\Lambda_{K,\beta})}(1+o(1))=\sqrt{2\log\log(1/\beta)}(1+o(1))$ by \cref{thm:U}(iv). \qed

\section{Proofs for \texorpdfstring{\cref{sec:LL}}{local linear quantile regression}}\label{app:transfer}

\subsection{Proof of \texorpdfstring{\cref{thm:transfer}}{the transfer principle}}

Let $A_R:=\sup_{x\in\mathcal X_B,\|u\|_\infty\le R}V(x)$ and $O_R:=\sup_{x\in\mathcal X_B,\|u\|_\infty>R}V(x)$, so that $f^\ast\sqrt\kappa(\chat-c^\ast)/\sa=\max(A_R,O_R)$. For a lattice, $R$ is chosen outside the countable set $\{\|u\|_\infty:u\in\mathbb L\}$.

\emph{Local region.} By (T1), $A_R=\sup_{x\in\mathcal X_B,\|u\|\le R}V_0(x)+o_P(1)$. For a lattice, the finite-dimensional limit of \cref{app:thm1} at the threshold $c^\ast$ gives $(G(x_g))_g\Rightarrow(-Z_K(u))_u$, and $\Lambda_Bb_K\to\Lambda b_K$, so $A_R\Rightarrow M_R:=\max_{u\in\mathbb L,\|u\|\le R}[Z_K(u)-\Lambda b_K(u)]$. For a grid of spacing $h_{\mathrm{grid}}=o(r)$, the supremum of $V_0$ over the grid differs from that over the continuum by at most $\mathrm{osc}_{h_{\mathrm{grid}}/r}(G;Q(\nu^\ast,R+1))+\Lambda C_Rh_{\mathrm{grid}}/r+o(1)$, which tends to zero in probability by \cref{lem:U2B}(a) (its constants are uniform in the threshold); and $u\mapsto G(\nu^\ast+ru)$ converges in $C([-R,R]^d)$ to $-Z_K$ by the finite-dimensional limits and the equicontinuity of \cref{lem:U2B}(a). So $A_R\Rightarrow M_R:=\sup_{\|u\|\le R}[Z_K(u)-\Lambda b_K(u)]$.

\emph{Combination.} Upper bound: $\Prob\{\max(A_R,O_R)\le x_0\}\le\Prob\{A_R\le x_0\}$, and the portmanteau theorem for closed sets gives $\limsup_B\Prob\{A_R\le x_0\}\le\Prob\{M_R\le x_0\}$, which decreases to $\Prob\{M_\Lambda\le x_0\}$ as $R\to\infty$. Lower bound: $\Prob\{\max(A_R,O_R)\le x_0\}\ge\Prob\{A_R\le x_0\}-\Prob\{O_R>x_0\}$, $\liminf_B\Prob\{A_R\le x_0\}\ge\Prob\{M_R<x_0\}\ge\Prob\{M_\Lambda<x_0\}$, and (T2) removes the second term as $R\to\infty$. $M_\Lambda$ has no atoms (\cref{lem:SE,lem:U2field}), so the two bounds agree. By \cref{lem:pac}, $\Prob\{\Smax(\chat)>\alpha\}=\Prob\{f^\ast\sqrt\kappa(\chat-c^\ast)/\sa<0\}\to\Prob\{M_\Lambda<0\}$, and the properties of $p$ and the order $p(\Lambda^\ast)>1/2$ are those of \cref{thm:U,thm:Uc}.

\emph{Expectations.} Under the two additional conditions, $f^\ast\sqrt\kappa(\chat-c^\ast)/\sa$ is uniformly integrable on $\{|\chat-c^\ast|\le c_0\sigma_\alpha/f^\ast\}$, and $\{|\chat-c^\ast|>\delta\}$ contributes at most $\sqrt\kappa\Prob\{\cdot\}\to0$ because $\Smax\in[0,1]$; no moments of $\chat$ are needed. The deterministic modulus of \cref{lem:SC} and the sandwich $\E S_{\nu^\ast}(\chat)\le\sup_\nu\E S_\nu(\chat)\le\E\Smax(\chat)$ give the marginal statements. \qed

\subsection{Proof of \texorpdfstring{\cref{prop:LL}}{the proposition on local linear quantile regression}}

Let $\tau:=1-\alpha$, $q_\tau(\nu):=F_\nu^{-1}(\tau)$, and let $(a^\ast(x),b^\ast(x))$ minimize the population criterion $\E[\rho_\tau(T-a-b^\top(\nu-x))K((\nu-x)/r)]$ over the i.i.d.\ design and the responses, with $\ell^\ast_x(\nu):=a^\ast(x)+b^\ast(x)^\top(\nu-x)$ and $Q^\ast_r(x):=a^\ast(x)$.

\emph{Step 0 ((A1) and (A2)).} The response densities are positive and continuous on the compact set $\Nset\times[\min q_\tau,c^\ast+1]$, hence bounded above and below there, which gives (A1) with $\varepsilon_0=1$. Since $F_\nu(q_\tau(\nu))=\tau$, $\Delta(\nu)=F_\nu(c^\ast)-F_\nu(q_\tau(\nu))=f_\nu(\xi_\nu)(c^\ast-q_\tau(\nu))$ with $\xi_\nu$ between $q_\tau(\nu)$ and $c^\ast$. So $\Delta$ vanishes only at $\nu^\ast$; $\inf_{\|\nu-\nu^\ast\|\ge\varepsilon}\Delta>0$ because $q_\tau$ is continuous on the compact $\Nset$ with a unique maximum; and, with $-H$ the Hessian of $q_\tau$ at $\nu^\ast$, $\Delta(\nu)=\frac12(\nu-\nu^\ast)^\top A(\nu-\nu^\ast)+o(\|\nu-\nu^\ast\|^2)$ with $A:=f^\ast H\succ0$, because $f_\nu(\xi_\nu)\to f^\ast$. This is (A2).

\emph{Step 1 (uniform Bahadur representation).} Theorem~2 of \citet{guerresabbah2012} and the statement that follows it give, for one bandwidth, $\sup_{x\in X_0}|\widehat q(x)-Q^\ast_r(x)-\mathcal L(x)|=O_P((\log B/(Br^d))^{3/4})$, where $\mathcal L(x):=-e_0^\top J_B(x)^{-1}(Br^d)^{-1}\sum_i\mathbf s_i(x)$ is the linear term built from the scores $\mathbf s_i(x)$ and the Hessian $J_B(x)$ of the local criterion. In their notation the error $E_n$ of their (3.9) is already on the scale $\sqrt{nh^d}$, and the intercept statement is their main bound divided by $\sqrt{nh^d}$. On the scale of $V$ the remainder is $(f^\ast\sqrt\kappa/\sa)O_P((\log B/(Br^d))^{3/4})=O_P((\log^3B/\kappa)^{1/4})\to0$, uniformly on $X_0$. Their assumptions are met: the design density is positive and continuously differentiable on the support; the conditional density is positive on $\R$, with the required continuity; the kernel is non-negative, Lipschitz and compactly supported, and their condition that it be bounded below on the unit ball is met after rescaling ($K(0)>0$ and continuity give a ball of radius $c$ on which $K\ge K(0)/2$; with $\tilde K(z):=K(cz)/\int K(c\cdot)$ and $\tilde h:=r/c$ the weights change by a positive constant, which does not change the minimizer, and $b_K$, $\rho_K$ are invariant); and $\log B/(Br^d)\to0$ because $\kappa\asymp B^{4/(d+4)}$.

\emph{Step 2 (the leading bias).} Uniformly in $\|u\|_\infty\le R$, $Q^\ast_r(x)=c^\ast-r^2b_K(u)/f^\ast+o(r^2)$ and $rb^\ast(x)=-r^2Hu+o(r^2)$, $H:=A/f^\ast$. Indeed, $\ell^\ast_x(x+rw)\to c^\ast$ uniformly on local windows (Lemma~A.1 of \citet{guerresabbah2012}), $q_\tau(\nu)=c^\ast-\frac12(\nu-\nu^\ast)^\top H(\nu-\nu^\ast)+o(\|\nu-\nu^\ast\|^2)$, and the population first-order condition $\int K(w)q(x+rw)[F_{x+rw}(\ell^\ast_x(x+rw))-\tau](1,w)\,dw=0$ becomes, by the mean value theorem, $\int K\rho_x[\ell^\ast_x(x+rw)-q_\tau(x+rw)](1,w)\,dw=0$ with a positive weight $\rho_x=1+o(1)$. So $(a^\ast,rb^\ast)$ are exactly the coefficients of the $L^2(K\rho_x)$ projection of $q_\tau(x+r\cdot)$ on affine functions of $w$. The affine part of $q_\tau(x+rw)$ is reproduced; the projection of $-\frac12r^2w^\top Hw$ has intercept $-\frac12r^2\mathrm{tr}(H\Sigma_K)+o(r^2)$ and slope $o(r^2)$, because unconditionality makes $\int Kw$, the odd moments $\int Kw\,(w^\top Hw)$ and the off-diagonal entries of $\Sigma_K$ vanish. Away from $\nu^\ast$, $\sup_{X_0}|Q^\ast_r-q_\tau|\le Cr^2$ by their Theorem~1, so the standardized drift is at most $-c\Lambda_B(\|u\|^2-C)$ in the intermediate region and at most $-c\sqrt\kappa$ in the far region.

\emph{Step 3 (the linear term).} On local windows $f_{\nu_i}(\ell^\ast_x(\nu_i))=f^\ast+o(1)$ and, with $U(w):=(1,w)$,
\[
(Br^d)^{-1}\sum_iU(w_i)U(w_i)^\top K_i(x)\to q^\ast\mathrm{diag}\Bigl(\int K,\int ww^\top K\Bigr),
\]
so $e_0^\top J_B(x)^{-1}=(1/(2f^\ast q^\ast\int K),0)+o_P(1)$ uniformly. In the i.i.d.\ design $\E \mathbf s_i(x)=0$, and with the local envelope $C\ind\{\nu\in\nu^\ast+r[-R-2,R+2]^d\}$, whose $L^2$ norm is of order $r^{d/2}$, the classes of translates of the Lipschitz kernel, of the bounded linear functions $U$ and of the half-space indicators have uniform entropy integrals that do not depend on $r$; the uniform-entropy maximal inequality \citep[Theorem~2.14.1]{vandervaartwellner1996} gives $\E\sup_{\mathrm{local}}\|\sum_i\mathbf s_i\|\lesssim\sqrt{Br^d}\asymp\sqrt\kappa$, with no logarithmic factor. Hence $\mathcal L(x)=-(f^\ast W(x))^{-1}\sum_iK_i(x)[\ind\{T_i\le\ell^\ast_x(\nu_i)\}-\tau]+o_P(\kappa^{-1/2})$, $W(x):=\sum_iK_i(x)$.

\emph{Step 4 (replacing the threshold).} Write $\sum_iK_i[\ind\{T_i\le\ell^\ast_x(\nu_i)\}-\tau]=\sa\sqrt{V^\ast}G(x;c^\ast)+\mathcal E(x)+\mathcal M(x)$, with the conditionally centred $\mathcal E(x):=\sum_iK_i[\ind\{T_i\le\ell^\ast_x(\nu_i)\}-\ind\{T_i\le c^\ast\}-(F_{\nu_i}(\ell^\ast_x(\nu_i))-F_{\nu_i}(c^\ast))]$ and the design-only $\mathcal M(x):=\sum_iK_i[F_{\nu_i}(\ell^\ast_x(\nu_i))-\tau]$. On local windows $|\ell^\ast_x(\nu_i)-c^\ast|\le C_Rr^2$, so $\mathcal E(x)$ has conditional variance at most $C\kappa r^2\asymp\sqrt\kappa$. Let $\ell^0_x(w):=c^\ast-\frac12r^2[u^\top Hu+2u^\top Hw+\mathrm{tr}(H\Sigma_K)]$ be the quadratic approximation of Step~2: $|\ell^\ast_x(x+rw)-\ell^0_x(w)|\le\epsilon_Br^2$ on local windows with $\epsilon_B\to0$, at no specified rate, and $\ell^0_x$ is $C_Rr^2$-Lipschitz in $u$. Take a grid $\{u_k\}$ of mesh $\eta_B:=\kappa^{-1}$ in $\|u\|_\infty\le R$, with at most $(2R\kappa)^d$ points. All counts below are controlled by Bernstein's inequality in the form $\Prob\{\text{count}>\text{mean}+\eta\sqrt\kappa\}\le\exp(-c\eta^2\kappa/(\text{mean}+\eta\sqrt\kappa))$, which for a mean of order at most $\sqrt\kappa$ is $\exp(-c'\eta^2\sqrt\kappa/(1+\eta))$ and survives the union over the grid; it does not need a rate for $\epsilon_B$. For $\|u-u_k\|_\infty\le\eta_B$: (i) $|\ell^\ast_x(\nu_i)-\ell^0_{x_k}(w_i)|\le\bar\epsilon_Br^2$ with $\bar\epsilon_B:=C_R\eta_B+\epsilon_B$, so by monotonicity $K_i(x_k)\ind\{T_i\le\ell^\ast_x(\nu_i)\}$ lies between the same weights times $\ind\{T_i\le\ell^0_{x_k}(w_i)\mp\bar\epsilon_Br^2\}$; the number of responses of a window in the band of width $2\bar\epsilon_Br^2$ has mean at most $C\kappa\bar\epsilon_Br^2=C\bar\epsilon_B\sqrt\kappa\cdot\sqrt\kappa r^2=o(\sqrt\kappa)$, and the compensators differ by at most $C\bar\epsilon_B\kappa r^2=o(\sqrt\kappa)$; (ii) $|K_i(x)-K_i(x_k)|\le\ell_K\eta_B$, and the factor it multiplies is at most the indicator of the band $(c^\ast-C_Rr^2,c^\ast+C_Rr^2]$ plus $2f_{\max}C_Rr^2$; the band contains $O(\sqrt\kappa)$ responses of a box of side $4r$ with probability tending to one, uniformly, so this term is $O(\eta_B\sqrt\kappa)=o(\sqrt\kappa)$. At the grid points, $\mathcal E(x_k)$ and its versions with $\ell^0_{x_k}\pm\bar\epsilon_Br^2$ in place of $\ell^\ast_{x_k}$ are sums of independent bounded terms with conditional variance at most $C\sqrt\kappa$, so Bernstein's inequality and the union over the grid bound all of them by $\eta\sqrt\kappa$ with probability tending to one. Hence $\limsup_B\Prob\{\sup_{\mathrm{local}}|\mathcal E|>3\eta\sqrt\kappa\}=0$ for every $\eta>0$. For $\mathcal M$, $\E\mathcal M(x)=0$ exactly by the population first-order condition; replacing $\ell^\ast_x$ by its quadratic approximation costs $o(\sqrt\kappa)$, and the remaining i.i.d.\ sum has standard deviation $O(\sqrt\kappa r^2)$ and is Lipschitz in $u$, so $\sup_{\mathrm{local}}|\mathcal M|/\sqrt\kappa\to0$. Since $W(x)^2/V^\ast\to\kappa$ and $\sup_{\mathrm{local}}|G|=O_P(1)$, Steps 1--4 give $V(x)=-\Lambda_Bb_K(u)-G(x;c^\ast)+o_P(1)$ uniformly in $\|u\|_\infty\le R$, which is (T1). Pointwise, $\mathcal E$ is of order $\kappa^{1/4}$, so the difference between local linear regression and the weighted quantile is of order $\kappa^{-1/4}$ on the scale of $V$.

\emph{Step 5 (T2).} By Lemma~A.2 of \citet{guerresabbah2012}, the smallest eigenvalue of $J_B$ is bounded below on $X_0$ with probability tending to one, so $|f^\ast\sqrt\kappa\mathcal L(x)/\sa|\le C\kappa^{-1/2}\|\sum_i\mathbf s_i(x)\|$. Cover $X_0$ by cubes $Q_g$ of side $r$; by Step~3, $\E\sup_{Q_g}\|\sum_i\mathbf s_i\|\le C\sqrt\kappa$ uniformly in $g$, and Bousquet's inequality gives $\Prob\{\sup_{Q_g}\|\sum_i\mathbf s_i\|>(C+\lambda)\sqrt\kappa\}\le\exp(-c\min\{\lambda^2,\lambda\sqrt\kappa\})$. In layer $j$ of the intermediate region there are at most $C2^{jd}$ cubes and the drift is at least $c\Lambda4^{j-1}$; with $\lambda_j\asymp\Lambda4^j\le\sqrt\kappa$ (for $\varepsilon_1$ small), the layer sums $\sum_jC2^{jd}\exp(-c(\Lambda4^j)^2)$ vanish as $R\to\infty$. Here each cube must be $O_P(1)$ uniformly in $B$; a factor $\sqrt{\log B}$ per cube would break this route. In the far region there are at most $CB$ cubes, the drift is at least $c\sqrt\kappa$, and with $\lambda\asymp\sqrt\kappa$ the union is at most $CBe^{-c\kappa}\to0$. \qed

\section{Proof of \texorpdfstring{\cref{thm:corner}}{the corner theorem}}\label{app:corner}

\paragraph{Limit geometry.}
In units of $h$, let $O:=\R^d_{\ge0}$, $v_1:=\mathrm{vol}(B_1)$ and $\lambda_u(\rho):=\mathrm{vol}((u+\rho B_1)\cap O)$ for $u\in O$. Since $u+O\subset O$ and $B_1$ is unconditional, $2^{-d}v_1\rho^d\le\lambda_u(\rho)\le v_1\rho^d$, so $\rho_u:=\lambda_u^{-1}(1)$ lies in $[\rho_\angle,\bar\rho_\angle]:=[v_1^{-1/d},2v_1^{-1/d}]$ ($[\frac12,1]$ for the sup norm). For $\varepsilon>0$, $\lambda_u(\rho+\varepsilon)-\lambda_u(\rho)\ge2^{-d}v_1((\rho+\varepsilon)^d-\rho^d)$, so $\lambda_u$ is strictly increasing with slope at least $c_\lambda>0$ on $[\rho_\angle/2,2\bar\rho_\angle]$, uniformly in $u$, and $\lambda_u^{-1}$ is Lipschitz; $\lambda_u(\rho)$ is continuous in $(u,\rho)$. For the sup norm, $\lambda_u(\rho)=\prod_i(\min(\rho,u_i)+\rho)$; $\rho_u=\frac12$ if and only if $\min_iu_i\ge\frac12$; and $W_u=[0,1]^d$ if and only if $u=c\mathbf 1$ with $0\le c\le\frac12$, in which case $\rho_u=1-c$. Throughout, (D) is used with $L_0:=2\bar\rho+4\bar\rho_\angle+2$, where $\bar\rho$ bounds the nearest-neighbour radii of all cells in units of $h$ and depends only on $(d,\|\cdot\|,q_{\min}/q_0,q_{\max}/q_0)$.

\paragraph{Window lemmas.}
(B) Uniformly over cells with $\|u_g\|_\infty\le R$: the nearest-neighbour radius is $R_g=h(\rho_{u_g}+o(1))$, and $J_g$ differs from the design points in $hW_{u_g}$ by $o(k)$ points. Indeed, by \cref{lem:UB}(a) applied to the indicators of the convex sets $\{\|w\|\le\rho\}\cap(O-u_g)$, which are uniformly Riemann integrable (by the Steiner formula, the $\delta$-neighbourhood of the boundary of a convex set in a fixed box has volume at most $C\delta$), $n_g(\rho):=\#\{j:\|\nu_j-c_g\|\le\rho h\}=k\lambda_{u_g}(\rho)+o(k)$ uniformly. At $\rho=2\bar\rho_\angle$ the count exceeds $2^dk>k$ and at $\rho=\rho_\angle/2$ it is below $2^{-d}k<k$, so $R_g/h$ lies in between; since $n_g(R_g/h)\ge k$ and $n_g(\rho)\le k-1$ for $\rho<R_g/h$, $\lambda_{u_g}(R_g/h)=1+o(1)$, and the Lipschitz inverse gives the radius. The symmetric difference lies in a shell of relative width $\delta$ around $c_g$, intersected with $\Nset$, which contains at most $(C\delta+o(1))k$ points by \cref{lem:UB}(c).
(C) Uniformly over $\|u_g\|_\infty,\|u_{g'}\|_\infty\le R$: $W_g=V_g=k$; $\sum_{J_g}\Delta(\nu_j)=k\bar gh[b_\angle(u_g)+o(1)]$, from $\Delta(\nu)=g^\top\nu+o(h)$ on $[0,Ch]^d$ and \cref{lem:UB}(a) applied to $(u+w)_i\ind\{u+w\in W_u\}$; $\sum_{J_g}[F_{\nu_j}(c^\ast+y)-F_{\nu_j}(c^\ast)]=kf^\ast y(1+o(1))$; and $|J_g\cap J_{g'}|=k\,\mathrm{vol}(W_{u_g}\cap W_{u_{g'}})+o(k)$.
(D) For $B$ large: all cells have $R_g/h\in[\underline\rho,\bar\rho]$; if $c_g\in[0,\varepsilon_1]^d$ and $\|u_g\|_\infty\ge2\bar\rho$, then $\sum_{J_g}\Delta\ge kg_{\min}h\|u_g\|_\infty/4$, because every neighbour has the coordinate of the largest entry of $u_g$ at least $\|u_g\|_\infty h/2$ and $\Delta(\nu)\ge\frac12g_{\min}\|\nu\|_1$ near the corner; and if $\|c_g\|_\infty\ge\varepsilon$, then $\sum_{J_g}\Delta\ge k\inf_{\|\nu\|_\infty\ge\varepsilon/2}\Delta$.

\paragraph{Linearization.}
$S_\nu(c^\ast-y)=\alpha-\Delta(\nu)+[F_\nu(c^\ast)-F_\nu(c^\ast-y)]$. At $\nu=0$ this gives $\alpha+f^\ast y+o(|y|)$. On $[0,\varepsilon]^d$, $-\Delta\le-\frac12g_{\min}\|\nu\|_1$ and the bracket differs from $f^\ast y$ by at most $\omega_f(\|\nu\|_1+|y|)|y|$, with $\omega_f$ the joint modulus of continuity of the density as in \cref{lem:SC} and $\|\nu\|_1\le d\varepsilon$; for $\|\nu\|_1\le|y|$ the excess is at most $\omega_f(2|y|)|y|=o(|y|)$, and for $\|\nu\|_1\ge|y|$ it is at most $(\omega_f(2d\varepsilon)-\frac12g_{\min})\|\nu\|_1<0$ for $\varepsilon$ small. This holds for $y$ of either sign, and outside $[0,\varepsilon]^d$, $S_\nu(c^\ast-y)\le\alpha-\inf_{\|\nu\|_\infty\ge\varepsilon}\Delta+f_{\max}|y|$. So $\Smax(c^\ast-y)=\alpha+f^\ast y+o(|y|)$.

\paragraph{Assembly.}
The proof of \cref{thm:U} in \cref{app:thm1} applies with $\kappa=k$, the standardized mean $\Lambda_\angle b_\angle(u_g)(1+o(1))+x(1+o(1))+o(1)$ for local cells, the number of cells at most $Cs_B^{-d}B$, linear rather than quadratic growth of the drift in the shell sums, and $L^1$ factors $h^{-1}\le CB^{1/d}$. In (ii), the limit covariance can be degenerate (cells $u=c\mathbf 1$, $c\le\frac12$, share the window $[0,1]^d$); the Lindeberg--Cram\'er--Wold argument of \cref{app:thm1} allows this, and the portmanteau step uses only that each coordinate has variance one. In (i) with $s_B\to0$, $\min_{\mathbb L_B}b_\angle\to\inf_Ob_\angle$ uniformly in $U_B$, by uniform continuity of $b_\angle$ on compacts and its linear growth. (iii$'$) is as in \cref{app:thm1}. From $\Lambda_\angle=\sqrt k\bar gh/\sa$ and $h=(k/(Bq_0))^{1/d}$, $\sa\Lambda_\angle/\bar g=k^{(d+2)/(2d)}(Bq_0)^{-1/d}$, which gives the threshold.

\paragraph{The limit field.}
$(Z_\angle,b_\angle)$ has the properties required by \cref{lem:SE}: covariances $\mathrm{vol}(W_u\cap W_{u'})\ge0$ and variances one; $b_\angle\ge m_{\mathrm{lo}}:=1/(2(2\bar\rho_\angle)^{d-1})>0$, because $W_u$ lies in a box of width $2\bar\rho_\angle$ in every coordinate, so $\mathrm{vol}\{w\in W_u:w_i\le t\}\le t(2\bar\rho_\angle)^{d-1}$; linear growth $b_\angle(u)\ge \tilde g_{\min}(\|u\|_\infty-\bar\rho_\angle)$, which gives summability over the lattice; independence of cells more than $2\bar\rho_\angle$ apart, so the sublattice $s(m\mathbb Z^d_{\ge0}+U)$ with $m:=\lceil(2\bar\rho_\angle+1)/s\rceil$ is independent; and two cells deep inside $O$ whose windows are distinct translates of $\rho_\angle B_1$, so correlation less than one. Positive definiteness is not needed (\cref{lem:SE}). This gives (iii) and $p_\angle(\Lambda^\ast_\angle)>1/2$.

\paragraph{Part (iv).}
As in \cref{app:thm1}, with linear growth: with $R=\Lambda^{-1}$, $p_\angle(\Lambda)\le\Phi(2)^{n_R}$ on the independent sublattice, $n_R\ge c_sR^d$, so $\log p_\angle\le-c\Lambda^{-d}$; by association $p_\angle(\Lambda)\ge\prod_u\Phi(\Lambda b_\angle(u))$, where at most $(s^{-1}(\bar\rho_\angle+1/(\Lambda \tilde g_{\min}))+1)^d\le C\Lambda^{-d}$ points have $\Lambda b_\angle\le1$, so $\log p_\angle\ge-C\Lambda^{-d}$; $N(\Lambda):=\sum_ue^{-\Lambda^2b_\angle(u)^2/2}\le C\Lambda^{-d}$ gives $\psi_\angle\le\sqrt{2d\log(1/\Lambda)}(1+o(1))$, and $R:=\Lambda^{-1}/\log(1/\Lambda)$ gives the matching lower bound. The factor $\sqrt2$ relative to the interior comes only from the power of $N(\Lambda)$. \qed

\paragraph{The bias constant for the sup norm.}
Here $W_u=\prod_i[l_i,r_i]$ with $l_i=\max(u_i-\rho_u,0)$, $r_i=u_i+\rho_u$ and $\prod_iL_i=1$, $L_i:=r_i-l_i$. The centroid satisfies $m_i=l_i+L_i/2\ge L_i/2$, with equality if and only if $l_i=0$, and by the arithmetic--geometric mean inequality $\sum_i\tilde g_iL_i/2\ge\frac d2(\prod_i\tilde g_i)^{1/d}$, with equality if and only if all $\tilde g_iL_i$ are equal. If $u_i>\rho_u$, lowering $u_i$ to $\rho_u$ leaves $\lambda_u$, hence $\rho_u$ and the side lengths, unchanged and strictly decreases $b_\angle$; so the infimum is over windows attached to the corner, whose side lengths $L_i=u_i+\rho\in[\rho,2\rho]$ form exactly the set $\{\prod L_i=1,\max L\le2\min L\}$ (given such $L$, take $\rho:=\max L/2$ and $u_i:=L_i-\rho\in[0,\rho]$). Hence $\inf_Ob_\angle=\frac12\min\{\sum_i\tilde g_iL_i:\prod_iL_i=1,\max L/\min L\le2\}$, which equals $\frac d2(\prod_i\tilde g_i)^{1/d}$ if and only if $\max_i\tilde g_i/\min_i\tilde g_i\le2$; for $d=2$ and $\tilde g_2/\tilde g_1>2$ the minimum is at the end $L=(\sqrt2,1/\sqrt2)$ of the interval and equals $(2\tilde g_{\min}+\tilde g_{\max})/(2\sqrt2)$.

\section{Proofs for \texorpdfstring{\cref{sec:face}}{the face}}\label{app:face}

Throughout, the setting is that of \cref{sec:face}, probabilities and expectations are conditional on the design, $\sigma:=\sa$, $\bar\Phi:=1-\Phi$, and $c,C$ denote positive constants that do not depend on $B$ or on the cell and may change from line to line. In the lemmas, $s$ stands for the relative spacing $s_B$; how the constants depend on it is explained at the start of \cref{app:face-more}. Write $\lambda_A:=\lambda_{\min}(A)$, $g_{\min}:=\min_ig_i$, $\tilde g_{\min}:=g_{\min}/\bar g$, and $r_F>0$ for the sup-distance from $\nu^\ast_T$ to $\partial[0,1]^{d_F}$. Condition (D) is used in units of $h$ with $L_0:=2\bar\rho+4\bar\rho_F+2$, where $\bar\rho$ bounds the nearest-neighbour radii of all cells in units of $h$ (\cref{app:corner}) and $\bar\rho_F$ is defined in \cref{lem:face-geom}; the cells are those with $c_g\in\Nset$, that is, near $\nu^\ast$, $u_g\in O_F$.

\paragraph{Consequences of (F1).} Let $\mathrm{main}(\nu):=g^\top\nu_N+\frac12(\nu_T-\nu^\ast_T)^\top A(\nu_T-\nu^\ast_T)$, so that $\mathrm{main}(\nu)\ge g_{\min}\|\nu_N\|_\infty+\frac12\lambda_A\|\nu_T-\nu^\ast_T\|_2^2$. There are $\varepsilon_1\in(0,r_F/2)$ and $c_\Delta>0$ such that on $\Nset\cap\{\|\nu-\nu^\ast\|_\infty\le2\varepsilon_1\}$, $\Delta=\mathrm{main}\cdot(1+r)$ with $|r(\nu)|\le\omega_\Delta(\|\nu-\nu^\ast\|)\to0$ and $\Delta\ge\mathrm{main}/2\ge c_\Delta\|\nu-\nu^\ast\|_2^2$, the last because $\|\nu_N\|_\infty\ge\|\nu_N\|_\infty^2$ on $[0,1]^{d_N}$; and $\Delta(\nu)\ge c_\Delta\min\{\|\nu_N\|_\infty,1\}$ on all of $\Nset$, by the second part of (F1) away from $\nu^\ast$.

\paragraph{Event identity.} For a threshold $t$ let $F_j(t):=F_{\nu_j}(t)$, $v_g(t):=\sum_{J_g}F_j(t)(1-F_j(t))$,
\[
S_g(t):=\frac{\sum_{J_g}[F_j(t)-\ind\{T_j\le t\}]}{v_g(t)^{1/2}},\qquad m_g(t):=\frac{\sum_{J_g}[F_j(t)-(1-\alpha)]-e_g}{v_g(t)^{1/2}},
\]
so that $m_g=m_g(c^\ast)$, $v_g=v_g(c^\ast)$, and $\mu_g:=\sum_{J_g}\Delta(\nu_j)-e_g$ is the numerator of $m_g$. As in \cref{app:thm1}, $\{\chat_g\le t\}=\{S_g(t)\le m_g(t)\}$ exactly, hence
\begin{equation}\label{eq:face-event}
\Prob\{\chat\le t\}=\Prob\{S_g(t)\le m_g(t)\ \forall g\},\qquad\Prob\{\Smax(\chat)>\alpha\}=\Prob\{\chat\le c^\ast\},
\end{equation}
the second by \cref{lem:pac} and because, by (A1), $T$ has no atom at $c^\ast$. $S_g(t)$ is a function of $(T_j)_{j\in J_g}$, so cells with pairwise disjoint windows are independent. Write $p_g(t):=\Prob\{\chat_g>t\}$ and $p_g:=p_g(c^\ast)$.

\subsection{Window geometry}

In units of $h$, let $O_F:=\R^{d_N}_{\ge0}\times\R^{d_F}$, $\lambda_u(\rho):=\mathrm{vol}((u+\rho B_1)\cap O_F)$, $\rho_u:=\lambda_u^{-1}(1)$, $W_u:=(u+\rho_uB_1)\cap O_F$ and $m_N(u):=\int_{W_u}w_N\,dw$, so that $b_F=\tilde g^\top m_N$.

\begin{lemma}[Windows on a face]\label{lem:face-geom}
(a) $\rho_u\in[\rho_F,\bar\rho_F]:=[v_1^{-1/d},2^{d_N/d}v_1^{-1/d}]$; $\lambda_u(\rho)$ is continuous in $(u,\rho)$ and strictly increasing in $\rho$, with slope at least $c_\lambda>0$ on $[\rho_F/2,2\bar\rho_F]$ uniformly in $u$; $\rho_u$ is continuous; and $W_{(u_N,u_T)}=W_{(u_N,0)}+(0,u_T)$, so $\rho_u$, $m_N$ and $b_F$ depend on $u_N$ only.
(b) $b_F$ is continuous, $b_F\ge m_{\mathrm{lo}}:=1/(2(2\bar\rho_F)^{d-1})$ and $b_F(u_N)\ge\tilde g_{\min}\|u_N\|_\infty-\bar\rho_F$. With $m^\sharp:=\max_{[0,s]^{d_N}}b_F$, $m_\flat\in[m_{\mathrm{lo}},m^\sharp]$ for every offset, and it is attained at some $u_N^\flat$ with $\|u_N^\flat\|_\infty\le R_\flat:=(m^\sharp+\bar\rho_F)/\tilde g_{\min}$.
(c) If $u\ne u'$, then $W_u\ne W_{u'}$ and $\mathrm{vol}(W_u\cap W_{u'})<1$.
(d) For every $R$, $\bar\rho(R):=\sup\{\mathrm{vol}(W_u\cap W_{u'}):\|u_N\|_\infty,\|u'_N\|_\infty\le R,\ \|u-u'\|_\infty\ge s\}<1$.
\end{lemma}

\begin{proof}
(a) Since $O_F$ is a convex cone containing $u$, $u+(\rho B_1\cap O_F)\subset(u+\rho B_1)\cap O_F$, and $\rho B_1\cap O_F$ has volume $2^{-d_N}v_1\rho^d$ by unconditionality; this gives the bounds on $\rho_u$, and applied to $((\rho+\epsilon)B_1\setminus\rho B_1)\cap O_F$ it gives the slope. Continuity of $\lambda_u(\rho)$ is as in \cref{app:corner}, and a jointly continuous family that is strictly increasing in $\rho$, uniformly in $u$, has a continuous inverse. Translations along the face preserve $O_F$.
(b) As in \cref{app:corner}: $W_u$ lies in a box of side $2\bar\rho_F$, so $\mathrm{vol}\{w\in W_u:w_i\le t\}\le t(2\bar\rho_F)^{d-1}$ for a normal coordinate $i$, which gives $m_{N,i}\ge m_{\mathrm{lo}}$, and $b_F$ is a convex combination of the $m_{N,i}$; every point of $W_u$ has $w_i\ge u_i-\bar\rho_F$; and every lattice $s(\mathbb Z^{d_N}+U_N)$ meets $[0,s)^{d_N}$.
(c) For a coordinate $i$ along the face, the reflection $w_{d_N+i}\mapsto2u_{d_N+i}-w_{d_N+i}$ preserves $u+\rho_uB_1$ and $O_F$, so $W_u$ is symmetric about $\{w_{d_N+i}=u_{d_N+i}\}$; a bounded set is symmetric about at most one such hyperplane, so $W_u$ determines $u_T$. For $\tau\in\R^{d_N}$ let $\Sigma(\tau):=\{w_T:(\tau,w_T)\in B_1\}$; averaging over the sign changes of the entries of $\tau$ and using convexity, $\Sigma(\tau)\subset\Sigma(0)$. So the section of $W_u$ at a normal position $t\in\R^{d_N}_{\ge0}$, which is $u_T+\rho_u\Sigma((t-u_N)/\rho_u)$, has $d_F$-dimensional volume at most $\rho_u^{d_F}\mathrm{vol}_{d_F}(\Sigma(0))$, with equality at $t=u_N$; since $\mathrm{vol}_{d_F}(\Sigma(0))>0$, $W_u$ determines $\rho_u$. For a normal coordinate $i$ let $\omega_i:=\max_{B_1}w_i$; the same averaging gives $\omega_ie_i\in B_1$, so $\sup_{W_u}w_i=u_i+\rho_u\omega_i$, and $W_u$ determines $u_i$. Finally, if $\mathrm{vol}(W_u\cap W_{u'})=1$, then $\mathrm{int}\,W_u\setminus W_{u'}$ is an open null set, hence empty, and $W_u\subset W_{u'}$; two compact convex sets of equal volume, one inside the other, coincide.
(d) By (a), $\mathrm{vol}(W_u\cap W_{u'})=\mathrm{ov}(u_N,u'_N,u'_T-u_T)$. The function $\mathrm{ov}$ is continuous: as $u\to u_0$, $\rho_u\to\rho_{u_0}$, so for $w$ outside the null set $\partial(u_0+\rho_{u_0}B_1)\cup\partial O_F$ the indicator of $W_u$ at $w$ converges to that of $W_{u_0}$, and dominated convergence applies. $\mathrm{ov}=0$ when $\|u_T-u'_T\|_\infty>2\bar\rho_F$, and on the remaining compact set $\mathrm{ov}<1$ by (c).
\end{proof}

At a vertex ($d_F=0$) part (c) fails: for the sup norm, $W_u=[0,1]^d$ for every $u=c\mathbf1$ with $0\le c\le\frac12$ (\cref{app:corner}). This is why the corner has a Gaussian-field limit and the face a Poisson one.

\subsection{Windows at a finite budget}

Let $\xi_B:=(\log B/k)^{1/8}$; a cell is \emph{local} if $\|c_g-\nu^\ast\|_\infty\le\xi_B$ and \emph{far} otherwise, and $\mathcal G'_B$ is the set of local cells. Any exponent in $(0,\frac14)$ instead of $\frac18$ would do: what is used is that $\xi_B/h\to\infty$, that $k\xi_B^4\gg\log B$, and that the cells with $m_g\le Ca_B$ lie within $O(\sqrt h)$ of $\nu^\ast$. Write $u_{g,T}:=(c_{g,T}-\nu^\ast_T)/h$, $N_B$ for the number of cells and $D$ for the largest number of cells whose windows meet the window of a given cell. Then $N_B\le Cs^{-d}h^{-d}\le CB/k$ and, since $J_g\subset c_g+\bar\rho h[-1,1]^d$ (item (D) of the window lemmas in \cref{app:corner}), $D\le(4\bar\rho/s+1)^d$.

\begin{lemma}[Drifts on a face]\label{lem:face-win}
(a) For every cell, $m_g\ge c\Lambda_B-C/\sqrt k$.
Assume in (b)--(d) that $\Lambda_B\le C\sqrt{\log B}$; then $h\le C(\log B/B)^{1/(d+2)}$, $k\le CB^{2/(d+2)}(\log B)^{d/(d+2)}$ and $h/\xi_B\to0$ at a polynomial rate. Uniformly over local cells with $\|u_{g,N}\|_\infty\le R$, for fixed $R$:
(b) the window lemma (B) of \cref{app:corner} holds with $O$ replaced by $O_F$, $\sum_{J_g}\nu_{j,N}=kh(m_N(u_{g,N})+o(1))$, $\sum_{J_g}(\nu_{j,T}-c_{g,T})=o(kh)$ and $|J_g\cap J_{g'}|=k\,\mathrm{vol}(W_{u_g}\cap W_{u_{g'}})+o(k)$; moreover, over all local cells, $\sum_{J_g}[F_j(c^\ast+y)-F_j(c^\ast)]=kf^\ast y(1+o(1))$ uniformly in $|y|\le y_B\to0$;
(c) $m_g=(1+o(1))\bigl[\Lambda_Bb_F(u_{g,N})+\varepsilon_Bu_{g,T}^\top Au_{g,T}\bigr]+O(k^{-1/2})$.
For all local cells:
(d) $m_g\ge c\Lambda_B\|u_{g,N}\|_\infty-C/\sqrt k$ if $\|u_{g,N}\|_\infty\ge R_0:=2\bar\rho$, and $m_g\ge c\varepsilon_B(\|u_{g,T}\|_2-C)_+^2-C/\sqrt k$.
For far cells:
(e) $m_g\ge c\sqrt k\,\xi_B^2$ and $p_g\le\exp(-ck\xi_B^4)$.
\end{lemma}

\begin{proof}
(a) For a normal coordinate $i$, the points of $J_g$ with $\nu_{j,i}\le\eta h$ lie in a box with one side $\eta h$ and the others $2\bar\rho h$, which by (D) contains at most $(C\eta+o(1))k$ design points. For $\eta$ small, at least $k/3$ points of $J_g$ therefore have $\|\nu_{j,N}\|_\infty>\eta h$, and $\sum_{J_g}\Delta\ge ckh$ by the consequences of (F1). With $v_g\le k/4$ and $\sqrt kh=\sigma\Lambda_B/\bar g$ this gives (a). The rates follow from $\Lambda_B=(\bar g/\sigma)(Bq^\ast)^{1/2}h^{(d+2)/2}$.
(b) The proofs in \cref{app:corner} use only \cref{lem:UB}, which is uniform in the centre, the uniform convergence $q(c_g+hw)\to q^\ast$, and the fact that $\Nset$ coincides with $\nu^\ast+O_F$ near $c_g$; all three hold uniformly over local cells, because $\xi_B\to0$ and $\xi_B+Ch<r_F$. The normal sum is the first-moment computation of (C) in \cref{app:corner}, applied to $w\mapsto w_{N,i}\ind\{w\in W_u\}$; the sum along the face uses $\int_{W_u}(w_T-u_T)\,dw=0$, by the symmetry in \cref{lem:face-geom}(c); the last statement uses only the joint continuity of the density in (A1) and the fact that local windows lie within $2\xi_B$ of $\nu^\ast$.
(c) Local windows lie in $\{\|\nu-\nu^\ast\|_\infty\le2\xi_B\}$, so $\sum_{J_g}\Delta=(1+o(1))\sum_{J_g}\mathrm{main}(\nu_j)$. With $x_T:=c_{g,T}-\nu^\ast_T$ and $w_j:=\nu_{j,T}-c_{g,T}$,
\[
\sum_{J_g}\mathrm{main}(\nu_j)=g^\top\sum_{J_g}\nu_{j,N}+\frac k2x_T^\top Ax_T+x_T^\top A\sum_{J_g}w_j+\frac12\sum_{J_g}w_j^\top Aw_j .
\]
By (b) the first term is $k\bar gh(b_F(u_{g,N})+o(1))$ and the third is $o(kh\|x_T\|_2)$, and since $\|w_j\|_2\le\sqrt{d_F}\bar\rho h$ the last is $O(kh^2)$; $o(h\|x_T\|_2)\le o(h^2+\|x_T\|_2^2)$ is absorbed by $b_F\ge m_{\mathrm{lo}}$ and by $A\succ0$. On local windows $F_j\to1-\alpha$, so $v_g=k\sigma^2(1+o(1))$, and $e_g\le\bar e$.
(d) For the first bound, every point of $J_g$ has $\nu_{j,i}\ge\|u_{g,N}\|_\infty h/2$ for the largest normal coordinate $i$ of $u_g$; for the second, $\mathrm{main}(\nu_j)\ge\frac12\lambda_A(\|x_T\|_2-\sqrt{d_F}\bar\rho h)_+^2$. In both cases $v_g=k\sigma^2(1+o(1))$.
(e) Every point of a far window has $\|\nu_j-\nu^\ast\|_\infty\ge\xi_B/2$, so $\Delta(\nu_j)\ge c\xi_B^2$ and $\mu_g\ge ck\xi_B^2$; Bernstein's inequality with the variance bound $k/4$ gives the tail.
\end{proof}

Consequently, if $\Lambda_B\le C\sqrt{\log B}$, then for $t\ge1$
\begin{equation}\label{eq:face-count}
\#\{g\in\mathcal G'_B:m_g\le t\}\le C\bigl(1+t/\Lambda_B\bigr)^{d_N}\bigl(1+(t/\varepsilon_B)^{1/2}\bigr)^{d_F} .
\end{equation}
Colouring the cells greedily into $D+1$ classes with pairwise disjoint windows, for every class $I$ and every threshold $t$,
\begin{equation}\label{eq:face-colour}
\Prob\{\chat\le t\}\le\prod_{g\in I}(1-p_g(t))\le\exp\Bigl(-\sum_{g\in I}p_g(t)\Bigr),
\end{equation}
and some class carries at least a fraction $1/(D+1)$ of $\sum_gp_g(t)$.

\subsection{Poisson approximation}

\begin{lemma}[Poisson approximation]\label{lem:face-P}
Fix a threshold $t$ with $|t-c^\ast|\le\varepsilon_0$ and a set $\mathcal G'$ of cells; let $\lambda':=\sum_{\mathcal G'}\bar\Phi(m_g(t))$ and $m'_0:=\min_{\mathcal G'}m_g(t)$. Assume, for $B$ large:
(P0) $v_g(t)\ge c_0k$ on $\mathcal G'$ and $\log\#\mathcal G'=o(k^{2/7})$;
(P1) $m'_0\to\infty$, $m'_0=o(k^{1/2})$ and $\lambda'=O(1)$;
(P2) $\sum\{\bar\Phi(m_g(t)):g\in\mathcal G',\ m_g(t)>2m'_0\}\to0$;
(P3) there is $\bar\rho_P<1$ such that $\mathrm{Corr}(S_g(t),S_{g'}(t))\le\bar\rho_P$ whenever $g\ne g'\in\mathcal G'$ have overlapping windows and $m_g(t),m_{g'}(t)\le2m'_0$.
Then $\Prob\{\chat_g\le t\ \forall g\in\mathcal G'\}-e^{-\lambda'}\to0$ and $\sum_{\mathcal G'}p_g(t)-\lambda'\to0$.
\end{lemma}

\begin{proof}
$S_g(t)$ is a sum of independent centred terms bounded by $\delta_k:=(c_0k)^{-1/2}$, with variance one.

\emph{One cell.} By the moderate deviation bound of \citet[Proposition~4.5]{chenfangshao2013} (for independent centred $\xi_i$ with $\sum_i\E\xi_i^2=1$, $W:=\sum_i\xi_i$ and $\E e^{t_n|\xi_i|}<\infty$, $\Prob(W\ge x)/\bar\Phi(x)=1+O(1)(1+x^3)\gamma e^{4x^3\gamma}$ for $0\le x\le t_n$, where $\gamma:=\sum_i\E|\xi_i|^3e^{x|\xi_i|}$ and $O(1)$ is bounded by an absolute constant; proof in their Section~6.4), applied with their third-moment quantity at most $\delta_ke^{x\delta_k}$, $\Prob\{S_g(t)\ge x\}=\bar\Phi(x)(1+O((1+x^3)\delta_k))$ uniformly in $0\le x\le\delta_k^{-1/3}$. Since $\{S_g(t)>x\}$ is the increasing union of the events $\{S_g(t)\ge x+1/n\}$ and $\bar\Phi$ is continuous, the same holds for $\Prob\{S_g(t)>x\}$ when $x<\delta_k^{-1/3}$. Hence $p_g(t)=\bar\Phi(m_g(t))(1+O(k^{-1/14}))$, from above and from below, uniformly over the cells with $0\le m_g(t)\le k^{1/7}$. Bernstein's inequality gives $p_g(t)\le\exp(-m_g(t)^2/(2+2\delta_km_g(t)/3))\le\exp(-\min\{m_g(t)^2/4,3m_g(t)/(4\delta_k)\})$, which is at most $\exp(-k^{2/7}/4)$ when $m_g(t)\ge k^{1/7}$, and $\#\mathcal G'e^{-k^{2/7}/4}\to0$. So $\lambda^\natural:=\sum_{\mathcal G'}p_g(t)=\lambda'+o(1)$ and $\max_{\mathcal G'}p_g(t)\to0$.

\emph{Chen--Stein.} Drop the cells with $p_g(t)=0$, which never exceed. Let $I_g:=\ind\{\chat_g>t\}$ and let $\mathcal V_g$ be the set of cells of $\mathcal G'$ whose window meets that of $g$, including $g$. $I_g$ is independent of $(I_{g'})_{g'\notin \mathcal V_g}$, so $b_3=0$ in Theorem~1 of \citet{arratia1989}, which gives $|\Prob\{\sum_{\mathcal G'}I_g=0\}-e^{-\lambda^\natural}|\le b_1+b_2$. First, $b_1:=\sum_g\sum_{g'\in \mathcal V_g}p_g(t)p_{g'}(t)\le(D+1)\max_gp_g(t)\,\lambda^\natural\to0$. Second, split $b_2:=\sum_g\sum_{g'\in \mathcal V_g\setminus\{g\}}\Prob\{I_gI_{g'}=1\}$ into two parts.
If $m_g(t),m_{g'}(t)\le2m'_0$, let $\tau:=m_g(t)+m_{g'}(t)\le4m'_0$ and $\underline m:=\min\{m_g(t),m_{g'}(t)\}$, so that $\tau\ge2\underline m$. Then $\Prob\{I_gI_{g'}=1\}\le\Prob\{S_g(t)+S_{g'}(t)>\tau\}$, where $S_g(t)+S_{g'}(t)$ is a sum of independent centred terms bounded by $2\delta_k$, with variance at most $2(1+\bar\rho_P)$; since $\delta_k\tau\to0$, Bernstein's inequality bounds this probability by $\exp(-\tau^2/(4(1+\bar\rho_P)+o(1)))\le\exp(-\theta_\rho\underline m^2/2)$ for $B$ large, with $\theta_\rho:=2/(1+\bar\rho'')>1$ for a fixed $\bar\rho''\in(\bar\rho_P,1)$, and by Mills' ratio this is at most $\iota(\underline m)\bar\Phi(\underline m)$ with $\iota(\underline m):=2\sqrt{2\pi}\,\underline m\,e^{-(\theta_\rho-1)\underline m^2/2}\to0$. Charging each pair to the cell with the smaller drift, which is charged at most $2D$ times, these terms add up to at most $2D\sup_{\underline m\ge m'_0}\iota(\underline m)\,\lambda'\to0$.
If $\max\{m_g(t),m_{g'}(t)\}>2m'_0$, charge the pair to the cell with the larger drift; these terms add up to at most $2D\sum\{p_g(t):m_g(t)>2m'_0\}\to0$, by (P2) and the one-cell bounds.
Hence $\Prob\{\chat_g\le t\ \forall g\in\mathcal G'\}=e^{-\lambda^\natural}+o(1)=e^{-\lambda'}+o(1)$.
\end{proof}

\subsection{Scaling}

\begin{lemma}[Scaling]\label{lem:face-scale}
Suppose that $\lambda_B\in[c_\lambda,C_\lambda]\subset(0,\infty)$ for $B$ large, and let $m_0:=\min_gm_g$. Then:
(a) $\Lambda_B\le C\sqrt{\log B}$, $m_0\to\infty$, $m_0=(1+o(1))a_B$, and $m_g\ge(1-o(1))a_B$ for every cell;
(b) $\Lambda_B\to\infty$, $k/B^{2/(d+2)}\to\infty$, $a_B/\sqrt k\to0$, $\varepsilon_B\to0$, and $\log(1/\varepsilon_B)=\log(1/h)(1+o(1))\asymp\log B$;
(c) $a_B^2=d_F\log(1/h)\,(1+o(1))$;
(d) $\sum\{\bar\Phi(m_g):m_g>(1+\eta)a_B\}\to0$ for every $\eta>0$;
(e) the assumptions of \cref{lem:face-P} hold with $t=c^\ast$ and $\mathcal G'=\mathcal G'_B$.
\end{lemma}

\begin{proof}
(a) $c_\lambda\le\lambda_B\le N_B\bar\Phi(m_0)$ and $N_B\le CB$ give $m_0\le C\sqrt{\log B}$, so $\Lambda_B\le C\sqrt{\log B}$ by \cref{lem:face-win}(a). If $m_0\le C$ along a subsequence, then $\Lambda_B\le C$ and $\varepsilon_B\to0$, and the cells of the first normal layer, $u_{g,N}=u^\flat_N$, with $\|u_{g,T}\|_\infty\le T_B:=\min\{\varepsilon_B^{-1/2},\xi_B/(2h)\}\to\infty$ are local and have $m_g\le C$ by \cref{lem:face-win}(c); there are at least $(T_B/s)^{d_F}\to\infty$ of them, so $\lambda_B\to\infty$, a contradiction. A first-layer cell with $\|u_{g,T}\|_\infty\le s$ has $m_g\le(1+o(1))(a_B+d_F\varepsilon_Bs^2\|A\|)+o(1)$. Conversely, local cells with $\|u_{g,N}\|_\infty\le R$ have $m_g\ge(1-o(1))\Lambda_Bb_F(u_{g,N})-o(1)\ge(1-o(1))a_B-o(1)$; local cells with $\|u_{g,N}\|_\infty>R$ have $m_g\ge2a_B$ for $R$ large, by \cref{lem:face-win}(d) and $a_B\le m^\sharp\Lambda_B$; and far cells have $m_g\ge ck^{1/4}(\log B)^{1/4}\gg\sqrt{\log B}$. So $m_0=(1+o(1))a_B+o(1)$, and $m_0\to\infty$ gives the rest.
(b) $\Lambda_B=a_B/m_\flat\to\infty$ means $(Bq^\ast)^{1/2}h^{(d+2)/2}\to\infty$, that is $k\gg B^{2/(d+2)}$; then $a_B/\sqrt k\le C(\log B)^{1/2}B^{-1/(d+2)}$. Further, $\varepsilon_B=\Lambda_Bh/(2\bar g)$ lies between $ch$ and $CB^{-1/(d+2)}(\log B)^C$, and $\log\Lambda_B=O(\log\log B)$.
(c) Lower bound: the first-layer cells with $\|u_{g,T}\|_\infty\le\rho_B:=(a_B\varepsilon_B)^{-1/2}$ are local, because $\rho_Bh\le C\sqrt h\ll\xi_B$; they have $m_g\le a_B(1+o(1))$, and there are at least $c(\rho_B/s)^{d_F}$ of them. So $C_\lambda\ge\lambda_B\ge\exp\{\frac{d_F}2\log(1/\varepsilon_B)(1+o(1))-\frac12a_B^2(1+o(1))\}$. Upper bound: by \eqref{eq:face-count} and $\bar\Phi(t_0+l)\le\bar\Phi(t_0)e^{-lt_0}$, for $t_0\ge1$,
\begin{equation}\label{eq:face-tail}
\sum\{\bar\Phi(m_g):g\in\mathcal G'_B,\ m_g>t_0\}\le\sum_{l\ge0}\#\{g\in\mathcal G'_B:m_g\le t_0+l+1\}\,\bar\Phi(t_0+l)\le C\varepsilon_B^{-d_F/2}(1+t_0)^C\bar\Phi(t_0),
\end{equation}
while far cells contribute at most $N_Be^{-c(k\log B)^{1/2}}\to0$. With $t_0:=m_0-1$ the left-hand side is the sum over all local cells, so $c_\lambda\le C\varepsilon_B^{-d_F/2}m_0^C\exp(-m_0^2/2+m_0)+o(1)$, and $m_0=(1+o(1))a_B$ gives $a_B^2\le d_F\log(1/\varepsilon_B)(1+o(1))$. Conclude with (b).
(d) Take $t_0=(1+\eta)a_B$ in \eqref{eq:face-tail}; by (c) the bound is $\exp\{\frac12a_B^2(1+o(1)-(1+\eta)^2)\}\to0$.
(e) (P0): local cells have $v_g=k\sigma^2(1+o(1))$, and $\log N_B\le\log B=o(k^{2/7})$ by (b). (P1): $m'_0=m_0$ by (a), $m_0=O(\sqrt{\log B})=o(\sqrt k)$, and $\lambda'\le\lambda_B$. (P2) is (d) with $\eta=\frac12$. (P3): local cells with $m_g\le2m_0$ have $\|u_{g,N}\|_\infty\le R_2$ for a constant $R_2$, by \cref{lem:face-win}(d) and $m_0\le(1+o(1))m^\sharp\Lambda_B$; for two such cells with overlapping windows, $\mathrm{Corr}(S_g,S_{g'})=\sum_{J_g\cap J_{g'}}F_j(1-F_j)/(v_gv_{g'})^{1/2}=|J_g\cap J_{g'}|/k+o(1)=\mathrm{vol}(W_{u_g}\cap W_{u_{g'}})+o(1)$ by \cref{lem:face-win}(b), and this is at most $\bar\rho(R_2)+o(1)$ by \cref{lem:face-geom}(d), since distinct lattice points are at sup-distance at least $s$. So (P3) holds with $\bar\rho_P:=(1+\bar\rho(R_2))/2$.
\end{proof}

\subsection{Proof of \texorpdfstring{\cref{thm:face}}{the face theorem}(i)}

It suffices that every subsequence has a further subsequence along which $\Prob\{\chat\le c^\ast\}-e^{-\lambda_B}\to0$. Take one along which $\lambda_B\to\lambda_\infty\in[0,\infty]$, $m_0\to m_\infty\in[0,\infty]$ (note $m_0\ge-C/\sqrt k$) and one of the two cases below holds throughout. Let $c_v:=\sigma^2/2$ and $C_1:=2(1+1/(3c_v))^{1/2}+1$.

\emph{Case $m_0\ge C_1\sqrt{\log B}$.} The variance of a window can be much smaller than $k$ (where $\Delta$ is close to $\alpha$), and then the standardized terms are not small, so two Bernstein bounds are used. Since $F_j\ge1-\alpha$ and $1-F_j=\alpha-\Delta(\nu_j)$, $v_g\ge(1-\alpha)\sum_{J_g}(\alpha-\Delta(\nu_j))$; so $v_g<c_vk$ forces $\sum_{J_g}\Delta>\alpha k/2$ and $\mu_g\ge\alpha k/2-\bar e$, and Bernstein's inequality with the variance bound $k/4$ gives $p_g\le e^{-ck}$. If $v_g\ge c_vk$, then $m_g/\sqrt{v_g}=\mu_g/v_g\le1/c_v$ and Bernstein's inequality gives $p_g\le\exp(-m_g^2/(2+2/(3c_v)))\le B^{-2}$. So $\Prob\{\exists g:\chat_g>c^\ast\}\le N_B(B^{-2}+e^{-ck})\to0$, that is $\Prob\{\chat\le c^\ast\}\to1$, while $\lambda_B\le N_B\bar\Phi(C_1\sqrt{\log B})\to0$.

\emph{Case $m_0<C_1\sqrt{\log B}$.} Then $\Lambda_B\le C\sqrt{\log B}$ by \cref{lem:face-win}(a).
If $\lambda_\infty\in(0,\infty)$, \cref{lem:face-scale}(e) and \cref{lem:face-P} give $\Prob\{\chat_g\le c^\ast\ \forall g\in\mathcal G'_B\}-e^{-\lambda'_B}\to0$; far cells exceed with probability at most $N_Be^{-c(k\log B)^{1/2}}\to0$ and contribute $o(1)$ to $\lambda_B$, so $\lambda'_B=\lambda_B+o(1)$.
If $\lambda_\infty=\infty$ and $m_\infty<\infty$, then $\Lambda_B$ is bounded and $\varepsilon_B\to0$, and, as in the proof of \cref{lem:face-scale}(a), $n_B\to\infty$ local cells have $m_g\le C$; by the Berry--Esseen theorem their exceedance probabilities are at least $\bar\Phi(C)-C/\sqrt k\ge c$, and \eqref{eq:face-colour} on a colour class containing at least $n_B/(D+1)$ of them gives $\Prob\{\chat\le c^\ast\}\le(1-c)^{n_B/(D+1)}\to0$.
If $\lambda_\infty=\infty$ and $m_\infty=\infty$, then $\Lambda_B\to\infty$, because a first-layer cell has $m_g\le(1+o(1))m^\sharp\Lambda_B+o(1)$; so $k\gg B^{2/(d+2)}$, and by the one-cell bounds in the proof of \cref{lem:face-P}, $\sum_{\mathcal G'_B}p_g\ge(1-o(1))(\lambda_B-o(1))\to\infty$. Then \eqref{eq:face-colour} gives $\Prob\{\chat\le c^\ast\}\to0$.
If $\lambda_\infty=0$, then $m_\infty=\infty$ (otherwise $\lambda_B\ge\bar\Phi(C)$), so $k\gg B^{2/(d+2)}$ as before, and $\Prob\{\exists g:\chat_g>c^\ast\}\le\sum_gp_g\le(1+o(1))\lambda_B+o(1)\to0$.
In every case $\Prob\{\chat\le c^\ast\}-e^{-\lambda_B}\to0$, and \eqref{eq:face-event} concludes. \qed

\subsection{Proof of \texorpdfstring{\cref{thm:face}}{the face theorem}(ii)}

Let $\lambda_B\to e^{-x}$, so that \cref{lem:face-scale} applies. For $z\in\R$ let $y_z:=z\sigma/(a_Bf^\ast\sqrt k)$, $t_z:=c^\ast+y_z$ and $X_B:=a_Bf^\ast\sqrt k(\chat-c^\ast)/\sigma$, so that $\{X_B\le z\}=\{\chat\le t_z\}$.

\emph{Drifts at $t_z$.} For local cells, $v_g(t_z)=v_g(1+O(|y_z|))$ and $\sum_{J_g}[F_j(t_z)-F_j(c^\ast)]=kf^\ast y_z(1+o(1))$ (\cref{lem:face-win}(b)), so
\begin{equation}\label{eq:face-shift}
m_g(t_z)=m_g+\frac z{a_B}+o\Bigl(\frac1{a_B}\Bigr)+O\Bigl(\frac{m_g}{a_B\sqrt k}\Bigr),
\end{equation}
which is $m_g+z/a_B+o(1/a_B)$ when $m_g\le2a_B$, because $a_B/\sqrt k\to0$; far cells keep $\mu_g(t_z)\ge ck\xi_B^2$. The assumptions of \cref{lem:face-P} hold at $t=t_z$: (P0) and (P3) as in \cref{lem:face-scale}(e), with $F_j(t_z)$ in place of $F_j(c^\ast)$; $m'_0(t_z)=m_0+O((1+|z|)/a_B)\to\infty$; a cell with $m_g(t_z)>2m'_0(t_z)$ has $m_g>(2-o(1))a_B$, by \eqref{eq:face-shift}; and $\bar\Phi(m_g(t_z))\le\bar\Phi(m_g)\exp\{C(1+|z|)m_g/a_B+Cm_g^2|y_z|\}$ with $m_g^2|y_z|=o(m_g^2)$, so inserting this factor in \eqref{eq:face-tail} changes the exponent only by $O((1+|z|)(t_0+l)/a_B)+o((t_0+l)^2)$, which gives (P2) and the boundedness of $\lambda'$. Hence $\Prob\{X_B\le z\}-\exp(-\lambda_B(z))\to0$ with $\lambda_B(z):=\sum_g\bar\Phi(m_g(t_z))$.

\emph{The limit of $\lambda_B(z)$.} For $m\in[(1-o(1))a_B,(1+\eta)a_B]$ and $y=(z+o(1))/a_B$, $\bar\Phi(m+y)/\bar\Phi(m)=e^{-my-y^2/2}(1+O(y/m)+O(m^{-2}))$, which lies in $e^{-z}[e^{-|z|\eta},e^{|z|\eta}](1+o(1))$; the cells with $m_g>(1+\eta)a_B$ contribute $o(1)$ before and after the shift, by \cref{lem:face-scale}(d) and the modified \eqref{eq:face-tail}. Letting $B\to\infty$ and then $\eta\to0$, $\lambda_B(z)\to e^{-x-z}$, so $\Prob\{X_B\le z\}\to\exp(-e^{-(x+z)})=\Prob\{G-x\le z\}$ and $\Prob\{\Smax(\chat)>\alpha\}=\Prob\{X_B\le0\}\to\exp(-e^{-x})$.

\emph{Uniform integrability on $E_0:=\{|\chat-c^\ast|\le y_0\}$}, for a small $y_0\in(0,\varepsilon_0]$. Let $g^\ast$ be a first-layer cell with $\|u_{g^\ast,T}\|_\infty\le s$. First, $\Prob(E_0^c)\le\Prob\{\chat_{g^\ast}<c^\ast-y_0\}+\sum_g\Prob\{\chat_g>c^\ast+y_0\}\le(N_B+1)e^{-ck}$, and $a_B\sqrt kN_Be^{-ck}\to0$.
Upper tail, $0\le z\le z_{\max}:=y_0a_Bf^\ast\sqrt k/\sigma$: with $c_f:=f_{\min}/(2f^\ast)$ and $c_6>0$ small, $m_g(t_z)\ge m_g+c_fz/a_B$ for the local cells with $m_g\le c_6\sqrt k$, because the increment of the numerator is at least $kf_{\min}y_z$ and the change of the variance costs at most $Cm_gy_z\le(c_f/2)z/a_B$. By the one-cell bounds, $p_g(t_z)\le2\bar\Phi(m_g)e^{-c_fz/2}$ for those of them with $m_g(t_z)\le k^{1/7}$ (recall $m_g\ge a_B/2$), and $p_g(t_z)\le e^{-k^{2/7}/4}$ for the others; local cells with $m_g>c_6\sqrt k$ have $p_g(t_z)\le p_g\le e^{-ck}$, and far cells $p_g(t_z)\le p_g\le e^{-c(k\log B)^{1/2}}$. Hence $\Prob\{X_B>z\}\le\sum_gp_g(t_z)\le2\lambda_Be^{-c_fz/2}+N_B(e^{-k^{2/7}/4}+e^{-ck}+e^{-c(k\log B)^{1/2}})$, and the last term times $z_{\max}\le Ca_B\sqrt k$ tends to zero.
Lower tail: for $0\le z\le a_B^2/C$, the cells with $m_g\le2a_B$ have $a_B/4\le m_g(t_{-z})\le m_g-c'z/a_B$, so $p_g(t_{-z})\ge\frac12\bar\Phi(m_g)e^{c'z/4}$, and on a colour class $I$ with $\sum\{\bar\Phi(m_g):g\in I,\ m_g\le2a_B\}\ge c$, which exists by \cref{lem:face-scale}(d), \eqref{eq:face-colour} gives $\Prob\{X_B<-z\}\le\exp(-ce^{c'z/4})$. For $a_B^2/C\le z\le Ca_B^2$, monotonicity gives $\Prob\{X_B<-z\}\le\exp(-ce^{c'a_B^2/(4C)})$, which times the length $Ca_B^2$ tends to zero. For $z\ge Ca_B^2$, $m_{g^\ast}(t_{-z})\le(1+o(1))a_B-cz/a_B\le-cz/(2a_B)$, and Bernstein's lower tail for $g^\ast$ alone gives $\Prob\{X_B<-z\}\le\exp(-c(z/a_B)^2)$, whose integral over $[Ca_B^2,\infty)$ tends to zero.
So $X_B\ind_{E_0}$ is uniformly integrable and $\E[X_B;E_0]\to\E(G-x)=\gamma-x$. The expectation of $X_B$ itself is not needed, and need not exist when $T$ is unbounded.

\emph{The marginal statement.} The linearization of \cref{lem:SC} holds at the face, $\Smax(c^\ast-y)=\alpha+f^\ast y+o(|y|)$ and $S_{\nu^\ast}(c^\ast-y)=\alpha+f^\ast y+o(|y|)$ for $y$ of either sign: its proof, with the supremum over $\Nset$, uses only $\Delta\ge c_\Delta\|\nu-\nu^\ast\|_2^2$ near $\nu^\ast$ within $\Nset$ and a positive lower bound on $\Delta$ away from $\nu^\ast$, which here follow from (F1). On $E_0$, therefore, $a_B\sqrt k(S_{\nu^\ast}(\chat)-\alpha)=-\sigma X_B(1+r)$ with $|r|\le C$ and $r\to0$ in probability, so its expectation over $E_0$ tends to $-\sigma(\gamma-x)$; on $E_0^c$, $|S_{\nu^\ast}(\chat)-\alpha|\le1$ and $a_B\sqrt k\Prob(E_0^c)\to0$. The same holds for $\Smax$, and $\E S_{\nu^\ast}(\chat)\le\sup_\nu\E S_\nu(\chat)\le\E\Smax(\chat)$. \qed

\subsection{Proof of \texorpdfstring{\cref{thm:face}}{the face theorem}(iii) and of \texorpdfstring{\cref{cor:face}}{the corollary}}

\emph{$\theta<1$.} For $B$ large, $a_B^2\le d_F\log(1/h)\le\log B$, so $\Lambda_B=a_B/m_\flat\le C\sqrt{\log B}$. If $a_B$ is bounded along a subsequence, the argument in the proof of \cref{lem:face-scale}(a) gives $\lambda_B\to\infty$. If $a_B\to\infty$, the lower bound in the proof of \cref{lem:face-scale}(c) gives $\lambda_B\ge\exp\{\frac{d_F}2\log(1/\varepsilon_B)(1+o(1))-\frac12a_B^2(1+o(1))\}$; here $\log(1/\varepsilon_B)=\log(1/h)-\log\Lambda_B+\log(2\bar g)$ and $\Lambda_B\le C\sqrt{\log(1/h)}$, so $\log(1/\varepsilon_B)=\log(1/h)(1+o(1))$ and $\lambda_B\ge\exp\{\frac{d_F}2\log(1/h)(1-\theta+o(1))\}\to\infty$. In both cases (i) gives $\Prob\{\Smax(\chat)>\alpha\}\to0$.

\emph{$\theta>1$.} If $m_0\ge C_1\sqrt{\log B}$, the first case of the proof of (i) applies. Otherwise $\Lambda_B\le C\sqrt{\log B}$ and $a_B\to\infty$, and the lower bounds on $m_g$ in the proof of \cref{lem:face-scale}(a), which do not use the bounds on $\lambda_B$, give $m_0\ge(1-o(1))a_B$; \eqref{eq:face-tail} with $t_0=m_0-1$ and $\log(1/\varepsilon_B)\le\log(1/h)+C$ then give $\lambda_B\le\exp\{\frac{d_F}2\log(1/h)(1-\theta+o(1))\}+o(1)\to0$ (for $\theta=\infty$ the exponent tends to $-\infty$ as well), and (i) gives $\Prob\{\Smax(\chat)>\alpha\}\to1$. If $\Lambda_B$ is bounded, $a_B$ is bounded and $\theta=0$.

\emph{The corollary.} By (ii), the limit probability of violation is $\exp(-e^{-x})$, which is at most $\beta$ if and only if $x\le-\log\log(1/\beta)$; at $x=-\log\log(1/\beta)$ the limit equals $\beta$, which is PAC validity in the sense of \cref{thm:U}(iii). The limit of $a_B\sqrt k(\sup_\nu\E S_\nu(\chat)-\alpha)$ is $\sigma(x-\gamma)$, and $\exp(-e^{-\gamma})=0.5704\ldots$. For (b), note that $a_B^2=kh^2\bar g^2m_\flat^2/\sigma^2=k^{(d+2)/d}(Bq^\ast)^{-2/d}\bar g^2m_\flat^2/\sigma^2$, which equals $d_F\log B/(d+2)$ at $k=k^\ast_B$. If $k\le(1-\eta)k^\ast_B$, then $a_B^2\le(1-\eta)^{(d+2)/d}d_F\log B/(d+2)$, while $h\le C(B^{-1}(\log B)^C)^{1/(d+2)}$ gives $\log(1/h)\ge\frac1{d+2}\log B\,(1-o(1))$; so every limit point of $a_B^2/(d_F\log(1/h))$ is at most $(1-\eta)^{(d+2)/d}<1$, and (iii) along subsequences gives $\Prob\{\Smax(\chat)>\alpha\}\to0$. If $k\ge(1+\eta)k^\ast_B$, then $a_B^2\ge(1+\eta)^{(d+2)/d}d_F\log B/(d+2)$ and $h\ge cB^{-1/(d+2)}$, so $\log(1/h)\le\frac1{d+2}\log B+C$, every limit point of the ratio is at least $(1+\eta)^{(d+2)/d}>1$, and the probability of violation tends to one. For (c), the window quantile of a first-layer cell next to $\nu^\ast$ has, as in \cref{cor:oracle}, first-order bias $-h\bar gb_F(u^\flat_N)(1+o(1))/f^\ast$, by \cref{lem:face-win}(c), and first-order variance $\sigma^2/(f^{\ast2}k)$; with $h^d=k/(Bq^\ast)$, the minimizing $k$ satisfies $\Lambda_Bb_F(u^\flat_N)\to\sqrt{d/2}$, so it is of order $B^{2/(d+2)}$, and every $k$ of this order has $\Lambda_B$ bounded, so $a_B$ is bounded and (iii) applies with $\theta=0$. If $k\asymp B^{4/(d+4)}$, then $a_B^2\asymp k^{(d+2)/d}B^{-2/d}\asymp B^{2/(d+4)}$, while $\log(1/h)\le\log B$, so $\theta=\infty$. \qed

\paragraph{Random designs.} The conclusions above are statements about deterministic designs that satisfy (D), uniform over such designs in the sense of \cref{app:random-design}, and the argument there applies: in (i) the deviation $|\Prob\{\Smax(\chat)>\alpha\mid\text{design}\}-\exp(-\lambda_B)|$ tends to zero uniformly over good designs, and in (ii) the same holds over good designs with $|\lambda_B-e^{-x}|\le\zeta_B$ for a sequence $\zeta_B\to0$, chosen so slowly that these designs have probability tending to one.

\subsection{The relative spacing, finite budgets, existence and a safe number of neighbours}\label{app:face-more}

\paragraph{Relative spacings in a compact interval.} In the proofs above the relative spacing enters at nine places, each of which holds uniformly for $s_B\in[s_1,s_2]$: the overlap degree $D\le(4\bar\rho/s+1)^d$ and the count $N_B\le Cs^{-d}h^{-d}$ (use $s_1$); $\bar\rho(R)$ in \cref{lem:face-geom}(d), a supremum over pairs at sup-distance at least $s$, which does not increase with $s$ (use $s_1$); $m^\sharp=\max_{[0,s]^{d_N}}b_F$ and $R_\flat$ in \cref{lem:face-geom}(b), and the constant $R_2$ in \cref{lem:face-scale}(e), which depends on $s$ through $m^\sharp$ (use $s_2$); the constant in \eqref{eq:face-count} and \eqref{eq:face-tail} (use $s_1$); the numbers $(T_B/s)^{d_F}$ and $c(\rho_B/s)^{d_F}$ of first-layer cells and the bound $m_g\le(1+o(1))(a_B+d_F\varepsilon_Bs^2\|A\|)+o(1)$ for first-layer cells with $\|u_{g,T}\|_\infty\le s$ in \cref{lem:face-scale}, and the cell $g^\ast$ in the proof of (ii) (use $s_2$). No other step involves $s$, and $m_\flat$ stays in $[m_{\mathrm{lo}},m^\sharp(s_2)]$. Since all arguments are along sequences, the conclusions hold for every sequence with $s_B\in[s_1,s_2]$.

\begin{proof}[Proof of \cref{prop:sandwich}]
Given the design, the indicators $X_j:=\ind\{T_j\le t\}$ are independent, and by the event identity of \cref{app:thm1}, $\{\chat_g\le t\}=\{\sum_jw_{gj}X_j\ge(1-\alpha)\sum_jw_{gj}+e_g\}$ with $w_{gj}\ge0$, an increasing event of $X\in\{0,1\}^B$. By Harris' inequality \citep{harris1960}, a special case of the FKG inequality \citep{fkg1971}, finitely many increasing events of independent coordinates are positively correlated, so $\Prob\{\chat\le t\}\ge\prod_g\Prob\{\chat_g\le t\}$. The upper bound is \eqref{eq:face-colour}: here a window is the support of $j\mapsto w_{gj}$, and cells with disjoint windows are independent. At $t=c^\ast$, since $\chat\in\{T_1,\dots,T_B,+\infty\}$, \cref{lem:pac} and the absence of atoms at $c^\ast$ give $\Prob\{\Smax(\chat)>\alpha\}=\Prob\{\chat<c^\ast\}=\Prob\{\chat\le c^\ast\}$ and $\Prob\{\chat_g\le c^\ast\}=1-p_g$.
\end{proof}

\paragraph{The exact form of \cref{thm:face}(i).} Along the subsequences of the proof of (i): if $m_0\ge C_1\sqrt{\log B}$, the two Bernstein bounds of the first case apply to every cell, since $m_0$ is the minimum over all cells, so $\sum_gp_g\le N_B(B^{-2}+e^{-ck})\to0$. If $\lambda_\infty\in(0,\infty)$, \cref{lem:face-P} and the far-cell bound give $\sum_gp_g\to\lambda_\infty$, and $\max_gp_g\to0$ (local cells by the one-cell bounds, far cells by \cref{lem:face-win}(e)), so $\log\prod_g(1-p_g)=-\sum_gp_g(1+O(\max_gp_g))\to-\lambda_\infty$ and $|\prod_g(1-p_g)-e^{-\sum_gp_g}|\le\frac12\sum_gp_g^2\to0$. If $\lambda_\infty=\infty$, then $\sum_gp_g\to\infty$ in both sub-cases of the proof of (i): if $m_\infty<\infty$, $n_B\to\infty$ cells have $p_g\ge c$, and if $m_\infty=\infty$, $\sum_{\mathcal G'_B}p_g\ge(1-o(1))(\lambda_B-o(1))$; and $\prod_g(1-p_g)\le e^{-\sum_gp_g}\to0$. If $\lambda_\infty=0$, it gives $\sum_gp_g\to0$. In every case the three quantities have the same limit as the probability of violation.

\paragraph{The interior.} In the setting of \cref{thm:U}(ii), with $U_B\to U$ and the limit lattice $\mathbb L=s(\mathbb Z^d+U)$, $p_g\to\bar\Phi(\Lambda b_K(u_g))$ for local cells, by the finite-dimensional limit in \cref{app:thm1} and the portmanteau theorem, the remaining cells contribute uniformly little to $\sum_gp_g$ by the shell sums of \cref{lem:SD}, and $\sum_{u\in\mathbb L}\bar\Phi(\Lambda b_K(u))<\infty$; so $\prod_g(1-p_g)\to\prod_{u\in\mathbb L}\Phi(\Lambda b_K(u))>0$. If $u_0\ne u_1\in\mathbb L$ have $\rho_K(u_0,u_1)>0$, let $a_i:=\Lambda b_K(u_i)$ and $A_0:=\{Z_K(u_0)\le a_0,Z_K(u_1)\le a_1\}$. By Plackett's identity \citep{plackett1954}, the derivative of $\Prob(A_0)$ in the correlation is a bivariate normal density, so $\Prob(A_0)>\Phi(a_0)\Phi(a_1)$. A Gaussian vector with non-negative covariances is associated \citep{pitt1982}; applied to finite truncations of $\{Z_K(u)\le\Lambda b_K(u)\ \forall u\ne u_0,u_1\}$ and passing to the limit, $p_K(\Lambda)\ge\Prob(A_0)\prod_{u\ne u_0,u_1}\Phi(\Lambda b_K(u))>\prod_{u\in\mathbb L}\Phi(\Lambda b_K(u))$.

\begin{proof}[Proof of \cref{prop:face-exist}]
Write $h(k):=(k/(Bq^\ast))^{1/d}$, $\vartheta:=k/k^\circ_B$, $s_B(k)=\varsigma_B/h(k)=s_0\vartheta^{-1/d}$; the offset relative to $\nu^\ast$ does not depend on $k$, and the set of cells does not either.

\emph{One more neighbour.} By the tie-breaking rule, $J_g(k+1)=J_g(k)\cup\{j_{\mathrm{new}}\}$. The numerator of $m_g$ changes by $\Delta(\nu_{j_{\mathrm{new}}})-(e_g(k+1)-e_g(k))$, at most $\alpha+1$ in absolute value because $\Delta\in[0,\alpha]$ and $e_g(k)\in[0,1)$, and $v_g$ increases by at most $\frac14$; so $|m_g(k+1)-m_g(k)|\le(\alpha+1)v_g^{-1/2}+|m_g(k)|/(8v_g)$. If $m_g(k)\le k^{1/7}$, then $v_g(k)\ge\frac12\sigma^2k$ for $B$ large: otherwise, since $F_j\ge1-\alpha$, $v_g\ge(1-\alpha)\sum_{J_g}(\alpha-\Delta(\nu_j))$ forces $\sum_{J_g}\Delta>\alpha k/2$ and $m_g\ge c\sqrt k$. Since $\Delta\ge0$, the numerator of $m_g(k)$ is at least $-e_g(k)>-1$, so $m_g(k)\ge-1$ for $B$ large; then $|m_g(k+1)-m_g(k)|\le Ck^{-1/2}$, so $m_g(k+1)\ge-2$, and since the Gaussian hazard rate is at most $|\xi|+2$ on $[-2,\infty)$, $|\log\bar\Phi(m_g(k+1))-\log\bar\Phi(m_g(k))|\le Ck^{-5/14}$. If $m_g(k)>k^{1/7}$, then $m_g(k+1)\ge k^{1/7}/2$: by the same bound when $v_g(k)\ge\frac12\sigma^2k$; and when $v_g(k)<\frac12\sigma^2k$, because then $\sum_{J_g}\Delta>\alpha k/2$ also at $k+1$, as $\Delta\ge0$, while $v_g(k+1)\le(k+1)/4$, so that $m_g(k+1)\ge c\sqrt k$. Cells with $v_g=0$, that is $m_g=+\infty$, belong to this case. These cells contribute at most $\tau_B:=\sup_kN_B\bar\Phi(k^{1/7}/2)$ to $\lambda_B(k)$ and to $\lambda_B(k+1)$, the supremum being over the window of $k$ below; there $k\ge B^{2/(d+2)}$, so $\log N_B\le\log B\ll k^{2/7}$ and $\tau_B\to0$. Hence, uniformly in that window,
\begin{equation}\label{eq:face-step}
e^{-Ck^{-5/14}}(\lambda_B(k)-\tau_B)\le\lambda_B(k+1)\le e^{Ck^{-5/14}}\lambda_B(k)+\tau_B .
\end{equation}

\emph{The ends of the window.} At $k=\vartheta k^\circ_B$, $a_B^2=kh^2\bar g^2m_\flat^2/\sigma^2=\vartheta^{(d+2)/d}(\bar gm_\flat/\sigma)^2\log B$ and $\log(1/h)=\frac1{d+2}\log B\,(1+o(1))$, uniformly for $\vartheta$ in compact sets. Since $m_\flat\ge m_{\mathrm{lo}}$, there is $\vartheta_{\mathrm{hi}}$ with $\liminf a_B^2/(d_F\log(1/h))>1$ at $\vartheta_{\mathrm{hi}}$; since $m_\flat\le s_B+\bar\rho_F$, every limit point of the ratio at $\vartheta$ is at most $\vartheta(s_0+\bar\rho_F\vartheta^{1/d})^2(\bar g/\sigma)^2(d+2)/d_F$, which is below one for a small $\vartheta_{\mathrm{lo}}$. For $\vartheta\in[\vartheta_{\mathrm{lo}},\vartheta_{\mathrm{hi}}]$, $s_B(k)\in[s_0\vartheta_{\mathrm{hi}}^{-1/d},s_0\vartheta_{\mathrm{lo}}^{-1/d}]$, and boxes with sides in $[\eta h(k),L_0h(k)]$ have sides in $[\eta\vartheta_{\mathrm{lo}}^{1/d}h(k^\circ_B),L_0\vartheta_{\mathrm{hi}}^{1/d}h(k^\circ_B)]$, so (D) at the scale $h(k^\circ_B)$, with $L_0$ replaced by $\vartheta_{\mathrm{hi}}^{1/d}L_0$, gives (D) at the scale $h(k)$ uniformly in the window: with $\delta^\circ_B$ the quantity of (D) at the scale $h(k^\circ_B)$, the count error normalized at the scale $h(k)$ is at most $(k^\circ_B/k)\,\delta^\circ_B(\eta\vartheta_{\mathrm{lo}}^{1/d})\le\vartheta_{\mathrm{lo}}^{-1}\delta^\circ_B(\eta\vartheta_{\mathrm{lo}}^{1/d})\to0$, and the radius bounds $\bar\rho$ and $\bar\rho_F$, in units of $h(k)$, follow in the same way. Applying \cref{thm:face}(iii) along sub-subsequences on which the ratio converges, $\Prob\{\Smax(\chat)>\alpha\}\to0$ at $k_{\mathrm{lo}}:=\lfloor\vartheta_{\mathrm{lo}}k^\circ_B\rfloor$ and $\to1$ at $k_{\mathrm{hi}}:=\lceil\vartheta_{\mathrm{hi}}k^\circ_B\rceil$, so $\lambda_B(k_{\mathrm{lo}})\to\infty$ and $\lambda_B(k_{\mathrm{hi}})\to0$ by \cref{thm:face}(i).

\emph{Discrete intermediate values.} For $B$ large, $\lambda_B(k_{\mathrm{lo}})>e^{-x}\ge\lambda_B(k_{\mathrm{hi}})$. Let $k_B$ be the smallest $k\in(k_{\mathrm{lo}},k_{\mathrm{hi}}]$ with $\lambda_B(k)\le e^{-x}$. Then $\lambda_B(k_B-1)>e^{-x}$, and \eqref{eq:face-step} gives $e^{-Ck^{-5/14}}(e^{-x}-\tau_B)\le\lambda_B(k_B)\le e^{-x}$, so $\lambda_B(k_B)\to e^{-x}$. The numbers $k_B$ lie in the window, where $k\to\infty$, $k/\log B\to\infty$, $h\to0$, (D) and $s_B\in[s_1,s_2]$ hold, so the assumptions of \cref{thm:face} are met, and (ii) and \cref{cor:face}(a) apply; by (ii) itself, $a_B\to\infty$ and $k_B/B^{2/(d+2)}\to\infty$ along them.
\end{proof}

Without fixed absolute positions, the cell centres $\nu^\ast+hu_g$ move when $k$ changes, the windows change in shells much thinner than $\eta h$, which (D) does not control, and the argument fails; we do not know whether the conclusion holds then. A randomized rank, $m$ or $m+1$ with a probability independent of the responses, makes $\lambda_B$ continuous in that probability, but it defines a different, randomized estimator; for the deterministic rank the step from $k$ to $k+1$ needs \eqref{eq:face-step} in either case.

\begin{proof}[Proof of \cref{cor:safe}]
In the interior, $\Lambda_B^2\propto\kappa^{(d+4)/d}B^{-4/d}$ tends to zero because $k=o(B^{2/(d+2)})$ and $2/(d+2)<4/(d+4)$, and \cref{cor:trichotomy}(a), which allows an arbitrary offset, gives the claim. At a vertex $\Lambda_\angle^2\propto k^{(d+2)/d}B^{-2/d}\to0$; along a subsequence on which the offset converges on the torus, \cref{thm:corner}(iii) gives a probability of violation tending to zero, and every subsequence has such a further subsequence. On a face $\Lambda_B$ has the same expression, so $a_B\le m^\sharp\Lambda_B\to0$ and \cref{thm:face}(iii) applies with $\theta=0$. At $k\asymp B^{2/(d+2)}$, $\Lambda_\angle$ stays bounded away from $0$ and $\infty$ and \cref{thm:corner}(ii)--(iii) gives limit points in $(0,1)$ along subsequences; the face and interior thresholds are \cref{cor:face}(b) and \cref{cor:trichotomy}(b).
\end{proof}

\section{Proof of \texorpdfstring{\cref{thm:R}}{the Gaussian approximation at a finite budget}}\label{app:gauss}

Write $\sigma:=\sa$, $\xi_j:=F_j-\ind\{T_j\le c^\ast\}$, $Q_g:=\sum_jw_{gj}^2$ and $\kappa_g:=Q_g/\bar w_g^2\ge\kappa_{\mathcal G}$.

\emph{The event.} The weighted empirical distribution function at $g$ is right-continuous and jumps only at the $T_j$ with $w_{gj}>0$, so $\chat_g\in\{T_j:w_{gj}>0\}\cup\{+\infty\}$ and $\{\chat_g\le c^\ast\}=\{\sum_jw_{gj}\ind\{T_j\le c^\ast\}\ge(1-\alpha)W_g+e_g\}=\{\sum_jw_{gj}\xi_j\le\mu_g\}$. Since $\{\chat_g=c^\ast\}\subset\bigcup_{j:w_{gj}>0}\{T_j=c^\ast\}$ has probability zero, \cref{lem:pac} gives $\Prob\{\Smax(\chat)>\alpha\}=\Prob\{\chat<c^\ast\}=\Prob(\bigcap_g\{\sum_jw_{gj}\xi_j\le\mu_g\})$. The vectors $V_j:=\xi_j(w_{gj})_{g\in\mathcal G}$ are independent and centred, and the event is that their sum lies in a hyperrectangle.

\emph{Cells of small variance.} Let $\mathcal G_-:=\{g:v_g<\sigma^2Q_g/2\}$. Since the design points lie in $\Nset$ and $c^\ast\ge t_0(\nu_j)$, \cref{lem:t0}(iii) gives $F_j\ge1-\alpha$; hence $F_j(1-F_j)\ge(1-\alpha)(\alpha-\Delta_j)$, so for $g\in\mathcal G_-$, $\sum_jw_{gj}^2\Delta_j>\alpha Q_g/2$, hence $\sum_jw_{gj}\Delta_j\ge\sum_jw_{gj}^2\Delta_j/\bar w_g>\alpha\kappa_g\bar w_g/2$; with $\bar e\le\alpha\kappa_g\bar w_g/4$ this gives $\mu_g\ge\alpha\kappa_g\bar w_g/4$. The summands $w_{gj}\xi_j$ are bounded by $\bar w_g$ and have total variance $v_g<\sigma^2\kappa_g\bar w_g^2/2$, so Bernstein's inequality gives $\Prob\{\sum_jw_{gj}\xi_j>\mu_g\}\le\exp\{-\alpha\kappa_g/(16(1-\alpha)+8/3)\}\le e^{-\alpha\kappa_g/19}$ (the event is empty if $v_g=0$), and for $v_g>0$, $\Prob\{Z_g>m_g\}\le e^{-m_g^2/2}\le e^{-\alpha\kappa_g/(16(1-\alpha))}\le e^{-\alpha\kappa_g/19}$. Removing the constraints of the cells in $\mathcal G_-$ from both events therefore changes each probability by at most $Ne^{-\alpha\kappa_{\mathcal G}/19}$. These cells are removed not because the variance condition of the central limit theorem fails, but because their standardized summands need not satisfy its moment conditions with the scale used below: a window of $k$ equal weights with $F_j=1-1/k$ has a nearly Poisson sum.

\emph{The other cells.} Let $\mathcal G_0:=\mathcal G\setminus\mathcal G_-$; if it is empty the proof is complete, and coordinates may be repeated so that $p:=|\mathcal G_0|\ge2$. If $B\le2$, then $\kappa_{\mathcal G}\le2$ and the second term of the bound exceeds one. Otherwise let $X_{ig}:=\sqrt B\,w_{gi}\xi_i/\sqrt{v_g}$ for $g\in\mathcal G_0$; these vectors are independent and centred, $B^{-1/2}\sum_iX_i$ has coordinates $\sum_jw_{gj}\xi_j/\sqrt{v_g}$, and the Gaussian vector with the same covariance is $Z$ restricted to $\mathcal G_0$. Then $B^{-1}\sum_i\E X_{ig}^2=1$; since $|\xi_i|\le1$ and $v_g\ge\sigma^2\kappa_g\bar w_g^2/2$, $|X_{ig}|\le L:=(2B/(\sigma^2\kappa_{\mathcal G}))^{1/2}$ and $B^{-1}\sum_i\E X_{ig}^4\le L^2$; and with $B_n:=2L\ge1$, $\E\exp(|X_{ig}|/B_n)\le e^{1/2}<2$. These are Conditions~E and M of \citet{cckk2022} with $b_1=b_2=1$, and their Theorem~2.1, in the equivalent form for hyperrectangles stated after it, bounds the difference of the probabilities of $\{x:x_g\le m_g,\ g\in\mathcal G_0\}$ by $C(B_n^2\log^5(pB)/B)^{1/4}=C(8\log^5(pB)/(\sigma^2\kappa_{\mathcal G}))^{1/4}$, with $C$ absolute. Combining the two steps proves the theorem. \qed

With Proposition~2.1 of \citet{cck2017} in place of \citet{cckk2022}, which assumes $n\ge4$ and $p\ge3$ (if $B\le3$, then $\kappa_{\mathcal G}\le3$ and the second term exceeds $2e^{-3/19}>1$), the same argument gives the first term $C_0(\log^7(\max(N,3)B)/(\sigma^2\kappa_{\mathcal G}))^{1/6}$. Neither result restricts the correlation matrix, which is why overlapping windows need no separate treatment: for two nearest-neighbour windows that share $k-1$ of their $k$ responses, with $\alpha=1/2$, $F_j=1/2$, $e_g=0$ and $k$ even, the difference is exactly $\frac14\binom{k}{k/2}2^{-k}+\arccos(1-1/k)/(2\pi)=O(k^{-1/2})$.

\emph{Kernel weights.} Let $w_{gj}=K((\nu_j-x_g)/r)$ with $x_g\in\Nset$, let $K\ge k_0>0$ on $c_1[-1,1]^d$ for some $c_1\in(0,1]$, and assume (D) with $L_0\ge1$. If $c_1r\le1/2$, then $(x_g+c_1r[-1,1]^d)\cap\Nset$ contains a half-open cube $C_g$ of side $c_1r$, which by (D) contains at least $Br^d(q_{\min}c_1^d-\delta_B(c_1))$ design points, each with $w_{gj}\ge k_0$. Hence, once $\delta_B(c_1)\le q_{\min}c_1^d/2$, every $g$ has $\bar w_g\ge k_0$ and $\kappa_g\ge(k_0/K_{\max})^2q_{\min}c_1^dBr^d/2$, so $\kappa_{\mathcal G}\ge c_2\kappa$ with $c_2$ depending only on $K$, $q_{\min}$, $q^\ast$ and $d$, and the condition $\kappa_{\mathcal G}\ge4\bar e/(\alpha\min_g\bar w_g)$ of \cref{thm:R} holds for large $B$.

\section{Proofs for \texorpdfstring{\cref{sec:lb}}{the lower bound}}\label{app:lower}

This appendix collects the tools, the covering lemma, the choices of the majorant and the proofs of \cref{lem:cstar,thm:LB,cor:LBshapes,prop:finite}.

\subsection{Tools for the proofs}\label{app:caltools}

Throughout, $\|\cdot\|$ is the sup norm on $\Nset=[0,1]^d$; sup-norm balls satisfy $\rho^d\le\mathrm{vol}(B(x,\rho)\cap\Nset)\le(2\rho)^d$ for $\rho\le1$. We use two facts about the binary relative entropy $\mathrm{kl}$: $\mathrm{kl}(p,q)\ge p\log(1/q)-\log2$, and $\mathrm{kl}(p,q)$ is non-decreasing in $p$ and non-increasing in $q$ for $p\ge q$ \citep{garivier2019}. The \emph{transportation inequality} for adaptive sampling states that, for any event $E$ determined by the first $B$ outputs and the internal randomness,
\[
\mathrm{kl}\bigl(\Prob_{P}(E),\Prob_{P'}(E)\bigr)\le\sum_{q=1}^B\E_P\bigl[\mathrm{KL}\bigl(P_{\theta^{(q)}}\,\|\,P'_{\theta^{(q)}}\bigr)\bigr]
\]
\citep[Lemma~1]{kaufmann2016}; the right-hand side is the chain rule for the joint law of the run, and the left-hand side is the data-processing inequality.

\begin{lemma}[Variable-radius covering]\label{lem:K}
Let $\rho:\Nset\to(0,\infty)$ be $\lambda$-Lipschitz with $\lambda<1$, let $B_x:=\{\nu:\|\nu-x\|<\rho_x\}$, $w(x):=1/\mathrm{vol}(B_x\cap\Nset)$ and $D_\rho:=\{x:\rho_x\le1\}$. Then for every $\nu\in\Nset$,
\[
\int_{\{x\in D_\rho:\ \nu\in B_x\}}w(x)\,dx\ \le\ V_{d,\lambda}=\Bigl(\frac{2(1+\lambda)}{1-\lambda}\Bigr)^d .
\]
\end{lemma}

Integrating the lemma over the call points shows that every call is shared by perturbations of total weight at most $V_{d,\lambda}$; this is the only place where the slope $\lambda<1$ of the majorant is used. The constant is not sharp: for $d=1$ and a radius function with a single vertex the left-hand side equals $\lambda^{-1}\log(1/(1-\lambda))$.

\subsection{Proof of \texorpdfstring{\cref{lem:K}}{the covering lemma}}\label{app:lemK}

Fix $\nu$ and let $A(\nu):=\{x:\nu\in B_x\}$. For $x\in A(\nu)$, $\|x-\nu\|<\rho_x\le\rho_\nu+\lambda\|x-\nu\|$, so $\|x-\nu\|<\rho_\nu/(1-\lambda)$ and $\mathrm{vol}(A(\nu))\le(2\rho_\nu/(1-\lambda))^d$. Also $\rho_x>\|x-\nu\|=:a$ and $\rho_x\ge\rho_\nu-\lambda a$, so $\rho_x\ge\max\{a,\rho_\nu-\lambda a\}\ge\rho_\nu/(1+\lambda)$. For $x\in D_\rho$ we have $\rho_x\le1$, hence $w(x)\le\rho_x^{-d}\le((1+\lambda)/\rho_\nu)^d$. Multiplying the two bounds proves the lemma. For any finite sequence of points $\nu^{(1)},\dots,\nu^{(n)}$ it follows that
\begin{equation}\label{eq:doublecount}
\int_{D_\rho}w(x)\,\#\{q:\nu^{(q)}\in B_x\}\,dx=\sum_{q=1}^n\int_{A(\nu^{(q)})\cap D_\rho}w\le V_{d,\lambda}\,n .
\end{equation}

\subsection{Proof of \texorpdfstring{\cref{lem:cstar}}{the lemma on the least favourable critical value}}\label{app:cstar}

Recall $c^\ast=\sup_\nu t_0(\nu)$, and that $S_\nu(c)\le\alpha$ if and only if $c\ge t_0(\nu)$.

(i) Given $\epsilon'>0$, take a finite net $\{\nu_j\}$ of $\Nset$ with mesh $\delta$ such that $L_F\delta\le\epsilon'/2$, and $c_0$ with $S_{\nu_j}(c_0)\le\epsilon'/2$ for all $j$; then $S_\nu(c_0)\le\epsilon'$ for every $\nu$. So $\Smax(c)\to0$ as $c\to\infty$, while $\Smax(c)\ge S_{\nu}(c)\to1$ as $c\to-\infty$ for any fixed $\nu$, because $T$ is real-valued; hence $c^\ast\in\R$. Each $S_\nu$ is right-continuous and non-increasing. If $c_k\downarrow c$, then $\Smax(c_k)\le\Smax(c)$ and $\lim_k\Smax(c_k)\ge\lim_kS_\nu(c_k)=S_\nu(c)$ for every $\nu$, so $\Smax$ is right-continuous; monotonicity is used here, since a supremum of right-continuous functions need not be right-continuous. Hence $\Smax(c^\ast)\le\alpha$ and $\Delta\ge0$. Finally $\nu\mapsto S_\nu(c)$ is $L_F$-Lipschitz for every $c$, so $\Delta$ and $\Delta_\eta$ are $L_F$-Lipschitz and $\Delta$ attains its minimum on the compact set $\Nset$.

(ii) Let $r':=\min(r,\alpha/(2L))$, so that $Lr'<\alpha$. For $\bar\nu\in\Nset$ choose $\bar t$ with $F_{\bar\nu}(\bar t)\ge1-\alpha+Lr'$, which is possible because $1-\alpha+Lr'<1$. Then $\bar t\in R(\bar\nu)$, so the class condition applies at $\bar t$ to every $\nu$ with $\|\nu-\bar\nu\|\le r'\le r$: $F_\nu(\bar t)\ge F_{\bar\nu}(\bar t)-Lr'\ge1-\alpha$, that is $t_0(\nu)\le\bar t$. Covering the compact set $\Nset$ by finitely many balls of radius $r'$ gives $c^\ast=\sup_\nu t_0(\nu)<\infty$. Then $S_\nu(c^\ast)\le\alpha$, so $F_\nu(c')\ge F_\nu(c^\ast)\ge1-\alpha$ and $c'\in R(\nu)$ for every $\nu$; the class condition at $t=c'$ gives the local Lipschitz bound, so $\Delta_\eta$ is continuous, continuity being a local property, and attains its minimum on the compact set $\Nset$; and $\Delta_\eta\ge\Delta\ge0$. \qed

\subsection{Choices of the majorant and the constant}

\begin{corollary}[Choices of the majorant]\label{cor:LBcases}
Under the assumptions of \cref{thm:LB}:
\begin{enumerate}
\item[(a)] if $L_\eta<\varsigma$, then $\bar\Delta=\Delta_\eta$ is admissible with $\lambda=L_\eta/\varsigma$, and the bound is $\int_{\{\Delta_\eta<m_0\}}\Delta_\eta^{-(d+2)}$ up to the displayed factor; it is infinite if $\Delta_\eta$ has a zero;
\item[(b)] for every $\lambda\in[0,1)$, $\bar\Delta_\lambda(x):=\sup_y[\Delta_\eta(y)-\lambda \varsigma\|x-y\|]$, the smallest $\lambda \varsigma$-Lipschitz majorant of $\Delta_\eta$, is admissible; $\bar\Delta_\lambda=\Delta_\eta$ if and only if $L_\eta\le\lambda \varsigma$;
\item[(c)] if $\Prob_{\theta_x}\{c^\ast<T\le c'\}\le f_{\max}\eta$ for every $x$ with $\Delta(x)<(1+L_\Delta/\varsigma)m_0$ and $\Delta$ is $L_\Delta$-Lipschitz with $L_\Delta<\varsigma$, then $\bar\Delta=\Delta+f_{\max}\eta$ is admissible with $\lambda=L_\Delta/\varsigma$.
\end{enumerate}
\end{corollary}

By (b), the lower bound applies to every instance with $\varsigma>0$, that is, whenever the declared modulus exceeds that of the instance by the factor $1/(1-2\omega)$; no relation between $\varsigma$ and the slopes of $\Delta$ or $\Delta_\eta$ is required. Part (c) is the form that uses a bound on the mass of $T$ just above $c^\ast$; its region cannot be reduced to $\{\Delta<m_0\}$, because the perturbations reach points with $m_0\le\bar\Delta<(1+\lambda)m_0$.

\begin{remark}[On the assumptions and the constant]\label{rem:LB}
(i) No density bound and no continuity of $T$ are assumed; atoms, including atoms at $c^\ast$ and at $c'$, are allowed.
(ii) $c_{\alpha,\omega}=\frac12\alpha(1-\alpha)\cdot(1-2\omega)(1-\alpha-\omega\alpha)/(1-\alpha)\ge\frac3{16}\alpha(1-\alpha)$, the same $\alpha(1-\alpha)$ form as in the upper bound of \cref{sec:adaptive}. At a single point this form cannot be improved: an alternative that raises $S_x(c')$ from $p$ to $p+h$ has relative entropy at least $\mathrm{kl}(p,p+h)$ per call at $x$, by data processing applied to $\ind\{T>c'\}$, and the binary reweighting attains it. The factor $(\varsigma/2)^d/V_{d,\lambda}$, which comes from the conical shape and the covering, is not covered by this remark.
\end{remark}

\subsection{Proof of \texorpdfstring{\cref{thm:LB}}{the lower bound}}\label{app:lb}

Fix $\zeta>0$, let $h_x:=\bar\Delta(x)+\zeta$ and $D:=\{x:h_x<m_0\}$, and put $\rho_x:=h_x/\varsigma$ and $\alpha':=\alpha(1-2\omega)$. By \cref{lem:cstar}(i), $F_\nu(c')\ge F_\nu(c^\ast)\ge1-\alpha$ for every $\nu$.

\emph{Step 1 (binary reweighting at $c'$).} For $x\in D$ let $\Upsilon_x(\nu):=(h_x-\varsigma\|\nu-x\|)_+$, which is supported on $B_x:=\{\nu:\|\nu-x\|<\rho_x\}$, where $\rho_x<m_0/\varsigma\le1$. Define $P^{(x)}$ on the null slice through the density ratio, a function of $T$,
\[
r_\nu(T):=\Bigl(1-\frac{\Upsilon_x(\nu)}{F_\nu(c')}\Bigr)\ind\{T\le c'\}+\Bigl(1+\frac{\Upsilon_x(\nu)}{S_\nu(c')}\Bigr)\ind\{T>c'\}\qquad\text{if }\Upsilon_x(\nu)>0,
\]
and $r_\nu\equiv1$ if $\Upsilon_x(\nu)=0$; the model off the null slice is unchanged. For $\nu\in B_x$, $\bar\Delta(\nu)\le\bar\Delta(x)+\lambda \varsigma\|\nu-x\|<\bar\Delta(x)+\lambda h_x<(1+\lambda)h_x<(1+\lambda)m_0$, so $\nu\in\{\bar\Delta<(1+\lambda)m_0\}$ and $\Delta_\eta(\nu)\le\bar\Delta(\nu)<2\omega\alpha$, that is $S_\nu(c')>\alpha'>0$; and $F_\nu(c')\ge1/2>\omega\alpha\ge \Upsilon_x(\nu)$, so $r_\nu>0$. Hence $\E r_\nu(T)=1$, $P_0$ and $P^{(x)}$ are mutually absolutely continuous, and the conditional law of the data given $T$ is unchanged, so the relative entropy of one call equals that of $T$. Under $P^{(x)}$ the distribution function of $T$ at $\nu\in B_x$ is $F^{(x)}_\nu(t)=F_\nu(t)-\Upsilon_x(\nu)R_\nu(t)$, with $R_\nu(t):=F_\nu(t)/F_\nu(c')$ for $t<c'$ and $R_\nu(t):=S_\nu(t)/S_\nu(c')$ for $t\ge c'$, so $0\le R_\nu\le1$. The function $F^{(x)}_\nu$ is non-decreasing on both sides of $c'$ (for $t\ge c'$ it equals $F_\nu(t)(1+\Upsilon_x(\nu)/S_\nu(c'))-\Upsilon_x(\nu)/S_\nu(c')$, although $R_\nu$ itself is non-increasing there), its jump at $c'$ is $[F_\nu(c')-F_\nu(c'-)](1-\Upsilon_x(\nu)/F_\nu(c'))\ge0$, and it is right-continuous with limit $1$. The split point is a fixed constant: an atom at $c'$ lies in $\{T\le c'\}$ and is rescaled by the same factor, so atoms at $c^\ast$, at $c'$ or elsewhere are allowed.

\emph{Membership in $\mathcal P^{\mathrm{glob}}(L)$.} Fix $\nu,\nu'$ and $t$; the two points lie on the same side of $c'$. If $\Upsilon_x(\nu)=\Upsilon_x(\nu')=0$, $F^{(x)}_\nu(t)-F^{(x)}_{\nu'}(t)$ is the difference under $P_0$, at most $L_F\|\nu-\nu'\|$ in absolute value. If $\Upsilon_x(\nu)>0=\Upsilon_x(\nu')$, it is $[F_\nu(t)-F_{\nu'}(t)]-\Upsilon_x(\nu)R_\nu(t)$, and $\Upsilon_x(\nu)=\Upsilon_x(\nu)-\Upsilon_x(\nu')\le \varsigma\|\nu-\nu'\|$, so it is at most $(L_F+\varsigma)\|\nu-\nu'\|\le L\|\nu-\nu'\|$; the symmetric case is the same. If both are positive,
\[
F^{(x)}_\nu-F^{(x)}_{\nu'}=[F_\nu-F_{\nu'}]-[\Upsilon_x(\nu)-\Upsilon_x(\nu')]R_\nu-\Upsilon_x(\nu')[R_\nu-R_{\nu'}] .
\]
The first two terms are at most $L_F\|\nu-\nu'\|$ and $\varsigma\|\nu-\nu'\|$. For $0\le a\le b$, $0\le a'\le b'$ and $b,b'>0$, $|a/b-a'/b'|\le(|a-a'|+|b-b'|)/b'$. Applied with $a=S_\nu(t)$, $b=S_\nu(c')$ for $t\ge c'$, where $b'=S_{\nu'}(c')>\alpha'$, and with $F$ in place of $S$ for $t<c'$, where $b'\ge1-\alpha\ge\alpha'$, this gives $|R_\nu-R_{\nu'}|\le2L_F\|\nu-\nu'\|/\alpha'$; with $\Upsilon_x(\nu')\le\omega\alpha$ the third term is at most $\frac{2\omega}{1-2\omega}L_F\|\nu-\nu'\|$. In total the modulus is at most $L_F/(1-2\omega)+\varsigma=L$.

\emph{Step 2 (conflict).} Let $E:=\{\chat\le c'\}$ and $x\in D$. Since $D\subset\{\bar\Delta<m_0\}\subset\{\bar\Delta<(1+\lambda)m_0\}$, $\Delta_\eta(x)\le\bar\Delta(x)$, and
\[
S^{(x)}_x(c')=S_x(c')\Bigl(1+\frac{h_x}{S_x(c')}\Bigr)=\alpha-\Delta_\eta(x)+\bar\Delta(x)+\zeta\ge\alpha+\zeta>\alpha .
\]
As $S^{(x)}_x$ is non-increasing, $P^{(x)}$ is violated on $E$, and honesty gives $\Prob_{P^{(x)}}(E)\le\beta$.

\emph{Step 3 (transportation).} For $\nu\in B_x$ let $p:=S_\nu(c')\in(\alpha',\alpha]$ and $q:=p+\Upsilon_x(\nu)\in(\alpha',\alpha+\omega\alpha]$. The relative entropy of one call is binary: $\mathrm{kl}(p,q)\le\chi^2(\mathrm{Ber}(p)\,\|\,\mathrm{Ber}(q))=\Upsilon_x(\nu)^2/(q(1-q))\le h_x^2/(2c_{\alpha,\omega})$, because $q(1-q)$ is concave and at least $\alpha'(1-\alpha-\omega\alpha)$ at both ends of the interval. Calls outside $B_x$ and calls off the null slice contribute zero. Since $\Prob_{P_0}(E)\ge1/2\ge\beta\ge\Prob_{P^{(x)}}(E)$, the transportation inequality gives $\E_{P_0}N(B_x)\,h_x^2\ge c_{\alpha,\omega}\log\frac1{4\beta}$, where $N(B_x)$ is the number of calls on the null slice in $B_x$.

\emph{Step 4 (double counting).} $\rho_x=(\bar\Delta(x)+\zeta)/\varsigma$ is positive and $\lambda$-Lipschitz on $\Nset$, and $D\subset\{\rho<1\}$ because $m_0\le \varsigma$. By \eqref{eq:doublecount}, $\int_Dw(x)\E_{P_0}N(B_x)\,dx\le V_{d,\lambda}B$ with $w(x)\ge(2\rho_x)^{-d}=(\varsigma/(2h_x))^d$, so by Step~3
\[
V_{d,\lambda}B\ge\Bigl(\frac \varsigma2\Bigr)^dc_{\alpha,\omega}\log\frac1{4\beta}\int_Dh_x^{-(d+2)}dx .
\]
Let $\zeta\downarrow0$: $D$ increases to $\{\bar\Delta<m_0\}$ and the integrand increases, so monotone convergence gives the claim. \qed

\paragraph{Proof of \cref{cor:LBcases}.}
(a) $\Delta_\eta$ is $L_\eta$-Lipschitz and majorizes itself. If $\Delta_\eta(x_0)=0$, then $\Delta_\eta(x)\le L_\eta\|x-x_0\|$ and $\int\|x-x_0\|^{-(d+2)}$ diverges near $x_0$, also when $x_0$ is on the boundary. (b) $\bar\Delta_\lambda$ is a supremum of $\lambda \varsigma$-Lipschitz functions, hence $\lambda \varsigma$-Lipschitz; $y=x$ gives $\bar\Delta_\lambda\ge\Delta_\eta$; any $\lambda \varsigma$-Lipschitz majorant $\phi$ satisfies $\phi(x)\ge\phi(y)-\lambda \varsigma\|x-y\|\ge\Delta_\eta(y)-\lambda \varsigma\|x-y\|$, so $\phi\ge\bar\Delta_\lambda$; and $\bar\Delta_\lambda=\Delta_\eta$ if and only if $\Delta_\eta$ is $\lambda \varsigma$-Lipschitz. (c) $\bar\Delta:=\Delta+f_{\max}\eta$ is $L_\Delta$-Lipschitz, $\{\bar\Delta<(1+\lambda)m_0\}\subset\{\Delta<(1+\lambda)m_0\}$ with $\lambda=L_\Delta/\varsigma$, and there $\Delta_\eta=\Delta+\Prob_{\theta_x}\{c^\ast<T\le c'\}\le\bar\Delta$. \qed

\paragraph{Proof of \cref{cor:LBshapes}.}
Use \cref{cor:LBcases}(c). (i) With $\Delta\equiv0$, $\lambda=0$, $\bar\Delta\equiv f_{\max}\eta<m_0$, the domain is $\Nset$ and the integral is $(f_{\max}\eta)^{-(d+2)}$; take the contrapositive of \cref{thm:LB}. (ii) On $B(x^\ast,r_0)$, $\Delta\le f_{\max}\eta$, so $\bar\Delta\le2f_{\max}\eta<m_0$: the ball lies in the domain, the integrand is at least $(2f_{\max}\eta)^{-(d+2)}$, and the ball has volume at least $r_0^d$ in $\Nset$ because $r_0\le1$. Hence the integral is at least $2^{-(d+2)}a_\Delta^{-d/2}(f_{\max}\eta)^{-(d+4)/2}$; insert this in \cref{thm:LB}. \qed

\begin{remark}[Lattice statistics]\label{rem:lattice}
If all $T_\nu$ take values in a common locally finite set $\mathcal V$, then $c^\ast\in\mathcal V$, and for $\eta$ smaller than the distance from $c^\ast$ to the next point of $\mathcal V$ (any $\eta$ if there is none), $\Delta_\eta=\Delta$ and $g_\eta=\Delta_{\min}$, the discreteness slack at the least favourable point. If $\Delta_{\min}=0$, no honest procedure reproduces the oracle test with probability larger than $\beta$: \cref{prop:finite}(i) applies to every $\eta$ below the distance to the next point of $\mathcal V$, and the events $\{\chat\le c^\ast+\eta\}$ increase, as $\eta$ increases to that distance, to an event that contains the reproduction of the oracle test. If $\Delta_{\min}>0$, then $\chat^+\in\mathcal V$, so on the event of \cref{prop:finite}(ii) $\chat^+=c^\ast$: $\mathcal A^+$ outputs exactly the oracle critical value with probability at least $1-1.02\beta$, at a budget of the order of $\alpha(1-\alpha)\log(1/\beta)L^d\int\Delta^{-(d+2)}$ when $L_\Delta<\varsigma$, which grows like $\Delta_{\min}^{-(d+4)/2}$ when $\Delta-\Delta_{\min}$ grows quadratically away from the least favourable point. The proof is in \cref{app:finite}.
\end{remark}

\subsection{Proof of \texorpdfstring{\cref{prop:finite}}{the finiteness criterion}}\label{app:finite}

(i) Take $x_0$ with $\Delta_\eta(x_0)=0$, that is $S_{x_0}(c')=\alpha$, choose $\omega\in(0,1/4]$ with $L_F/(1-2\omega)<L$, and put $\varsigma:=L-L_F/(1-2\omega)$. For $0<\zeta\le\omega\alpha$ with $\zeta\le2\omega\alpha \varsigma/\max(L_\eta,\varsigma)$, let $\Upsilon(\nu):=(\zeta-\varsigma\|\nu-x_0\|)_+$ and let $P^\zeta$ be the binary reweighting of Step~1 of \cref{app:lb} with this $\Upsilon$. On the support of $\Upsilon$, $\Delta_\eta(\nu)\le L_\eta\zeta/\varsigma\le2\omega\alpha$, so $S_\nu(c')\ge\alpha'$, and the three-case argument gives $P^\zeta\in\mathcal P^{\mathrm{glob}}(L)$; with a single target point no slope condition and no covering are needed, and the support may leave $\Nset$. Since $S^\zeta_{x_0}(c')=\alpha+\zeta>\alpha$, $\Prob_{P^\zeta}(E)\le\beta$ for $E:=\{\chat\le c'\}$. Each call has relative entropy at most $\zeta^2/(2c_{\alpha,\omega})$, so by Pinsker's inequality $|\Prob_{P_0}(E)-\Prob_{P^\zeta}(E)|\le(B\zeta^2/(4c_{\alpha,\omega}))^{1/2}$. Let $\zeta\downarrow0$.

(ii) $P_0\in\mathcal P^{\mathrm{glob}}(L_F)\subset\mathcal P^{\mathrm{glob}}(L)\subset\mathcal P^{\mathrm{loc}}(L,r_{h_0})$; $h_0$ depends only on $(L,\alpha,\beta,c_n,d)$ and exists; \cref{thm:AC1} gives honesty and \cref{thm:UB} the probability bound; $B_{\mathrm{UB}}(\eta)<\infty$ because $J^+_\eta\le g_\eta^{-(d+2)}$ and $h_\eta<\infty$. Finally $1-1.02\beta>\beta$ because $\beta<1/4$. \qed

\emph{Continuity at $c^\ast$.} Suppose every $F_\nu$ is continuous at $c^\ast$ and $\Smax(c^\ast)<\alpha$. For $c_k\uparrow c^\ast$ with $c_k<c^\ast$, $\Smax(c_k)>\alpha$ by the definition of $c^\ast$, so there are $\nu_k$ with $S_{\nu_k}(c_k)>\alpha$; along a subsequence $\nu_k\to\bar\nu$. For $j\le k$, $S_{\bar\nu}(c_j)\ge S_{\bar\nu}(c_k)\ge S_{\nu_k}(c_k)-L_F\|\nu_k-\bar\nu\|>\alpha-L_F\|\nu_k-\bar\nu\|$; letting $k\to\infty$ and then $j\to\infty$ gives $S_{\bar\nu}(c^\ast-)\ge\alpha$, and continuity gives $S_{\bar\nu}(c^\ast)\ge\alpha$, a contradiction. So $\Smax(c^\ast)=\alpha$, attained by \cref{lem:cstar}(i), and $g_0=\Delta_{\min}=0$.

\emph{Lattice statistics.} If all $T_\nu$ take values in a common locally finite set $\mathcal V$, each $S_\nu$ is right-continuous and constant on every interval that contains no point of $\mathcal V$, so $t_0(\nu)$, the left end of $\{t:S_\nu(t)\le\alpha\}$, lies in $\mathcal V$. These values lie in a locally finite set and are bounded above by $c^\ast<\infty$, so their supremum is attained and $c^\ast\in\mathcal V$; for $\eta$ below the distance to the next point (any $\eta$ if there is none), $\Prob_{\theta_\nu}\{c^\ast<T\le c'\}=0$ and $\Delta_\eta=\Delta$. The output $\chat^+$ is an order statistic of simulated values, hence in $\mathcal V\cup\{+\infty\}$, and $\mathcal V\cap[c^\ast,c']=\{c^\ast\}$. \qed

\section{Proofs for \texorpdfstring{\cref{sec:adaptive}}{the adaptive procedure}}\label{app:upper}

The path union and the far-subtree bound below are also used, in a general form for certified optimization, in the companion paper \citep{companionTheory}; we state and prove the form of the second that we need.

\begin{lemma}[Far subtrees]\label{lem:farII}
Let $h_0\ge0$, let $n_h>0$ for $h\ge h_0$, and let the cost of a cell $v$ be $c(v):=2^dn_{h(v)+1}$. Let $\mathcal N$ be a set of cells of depth at least $h_0$ that contains the parent of each of its cells of depth larger than $h_0$, and such that no child of a cell outside $\mathcal N$ is in $\mathcal N$. Let each cell $v\notin\mathcal N$ of depth at least $h_0$ carry an event $\mathrm{Pass}_v$, these events being independent, with $\Prob(\mathrm{Pass}_v)\le q$. The \emph{far root} of such a cell is the shallowest cell outside $\mathcal N$ among the cell and its ancestors of depth at least $h_0$, and the cell is \emph{reached} if $\mathrm{Pass}_u$ holds for every cell $u$ on the path from its far root to it. Let $\mathcal R$ be the set of far roots.
\begin{enumerate}
\item[(a)] If $n_{h+1}\le8n_h$ for all $h\ge h_0$ and $x:=8\cdot2^dq<1$, then $\E\sum_{v\text{ reached}}c(v)\le\frac q{1-x}\sum_{u\in\mathcal R}c(u)$.
\item[(b)] Under the same condition, $\sum_{u\in\mathcal R}c(u)\le8\cdot2^d\bigl[\iota\,2^{dh_0}n_{h_0}+\sum_{v\in\mathcal N}c(v)\bigr]$, where $\iota=1$ if some cell of depth $h_0$ is outside $\mathcal N$ and $\iota=0$ otherwise. Hence $\E\sum_{v\text{ reached}}c(v)\le\frac x{1-x}\bigl[\iota\,2^{dh_0}n_{h_0}+\sum_{v\in\mathcal N}c(v)\bigr]$.
\end{enumerate}
\end{lemma}

\begin{proof}
Every cell outside $\mathcal N$ of depth at least $h_0$ has a unique far root, and since no child of a cell outside $\mathcal N$ is in $\mathcal N$, all cells on the path from the far root to the cell are outside $\mathcal N$. (a) Let $u\in\mathcal R$ have depth $j$. It has at most $2^{di}$ descendants $i$ levels below it, each of cost $2^dn_{j+i+1}\le8^ic(u)$, and such a descendant is reached only if the $i+1$ independent events $\mathrm{Pass}$ on the path from $u$ to it hold, which has probability at most $q^{i+1}$. Hence the expected cost of the reached cells with far root $u$ is at most $\sum_{i\ge0}2^{di}8^iq^{i+1}c(u)=qc(u)/(1-x)$; sum over $u$. (b) A far root of depth $h_0$ exists only if $\iota=1$; there are at most $2^{dh_0}$ of them, each of cost $2^dn_{h_0+1}\le8\cdot2^dn_{h_0}$. A far root of depth $j>h_0$ has its parent in $\mathcal N$, so there are at most $2^d|\mathcal N_{j-1}|$ of them, $\mathcal N_{j-1}$ being the cells of $\mathcal N$ of depth $j-1$, each of cost $2^dn_{j+1}\le8\cdot2^dn_j$. Summing, $\sum_{u\in\mathcal R}c(u)\le8\cdot2^d[\iota2^{dh_0}n_{h_0}+\sum_j2^d|\mathcal N_{j-1}|n_j]$, and $\sum_j2^d|\mathcal N_{j-1}|n_j=\sum_{v\in\mathcal N}c(v)$.
The condition that $\mathcal N$ contains the parent of each of its cells of depth larger than $h_0$ is not used in this proof; that a far root of depth $j>h_0$ has its parent in $\mathcal N$ follows from the minimality of the far root. It holds in the application (Step~3 of \cref{app:ub}).
\end{proof}

\subsection{Proof of \texorpdfstring{\cref{thm:AC1}}{the path-union theorem}}\label{app:ac1}

\emph{Coupling.} Give every cell $v=(h,i)$ of the dyadic tree its own stream of independent simulations at its centre $\nu_v$, the streams being independent across cells. When $\mathcal A^+$ evaluates $v$ it uses the first $n_h$ draws of the stream. This does not change the law of the output, because each call depends only on its parameter and is independent of earlier calls. Under the coupling, $U_v$ is defined for every cell, evaluated or not.

\emph{Bad events.} Let $\bar t_v:=\sup_{\nu\in\Nset_v}t_0(\nu)$ and $E_v:=\{U_v<\bar t_v\}$; $E_v$ depends only on the stream of $v$. $\bar t_v$ is finite by \cref{lem:cstar}(ii). For $\nu\in\Nset_v$ and $t\in[t_0(\nu_v),t_0(\nu))$ we have $t\in R(\nu_v)$ and $F_\nu(t)<1-\alpha$, so the class condition on pairs at distance at most $r_h$ gives $F_{\nu_v}(t)\le F_\nu(t)+Lr_h<\hat p_h$; letting $t\uparrow t_0(\nu)$ gives $\Fm_{\nu_v}(t_0(\nu))\le\hat p_h$, which holds trivially, by \cref{lem:t0}(ii), when $t_0(\nu)\le t_0(\nu_v)$. Taking the supremum over $\nu\in\Nset_v$ through an increasing sequence and using left continuity, $\Fm_{\nu_v}(\bar t_v)\le\hat p_h$, so $\Prob(E_v)=\Prob\{\Bin(n_h,\Fm_{\nu_v}(\bar t_v))\ge m_h\}\le\Prob\{\Bin(n_h,\hat p_h)\ge m_h\}\le\beta_h$. (The design of $\mathcal A^+$ depends on the responses; only this single-cell comparison is used.)

\emph{Path.} Here $c^\ast=\sup_\nu t_0(\nu)$ is finite by \cref{lem:cstar}(ii). Suppose first that it is attained, at $\nu^\ast$, and let $v_h(\nu^\ast)$ be the depth-$h$ cell containing it (boundary points are assigned by a fixed rule). This path is determined by the geometry, not by the simulations. At every time $t$ the active cells partition $\Nset$, so the active cell containing $\nu^\ast$ is $v_h(\nu^\ast)$ for some $h\ge h_0$; if $M_t<c^\ast$, then $U_{v_h(\nu^\ast)}<c^\ast\le\bar t_{v_h(\nu^\ast)}$, i.e.\ $E_{v_h(\nu^\ast)}$ occurs. Hence
\[
\{\chat^+<c^\ast\}=\bigcup_t\{M_t<c^\ast\}\subset\bigcup_{h\ge h_0}E_{v_h(\nu^\ast)},
\]
a union that does not depend on $t$. Since $\{\Smax[P](\chat^+)>\alpha\}\subset\{\chat^+<c^\ast\}$ by \cref{lem:t0}(iii), $\Prob\{\Smax[P](\chat^+)>\alpha\}\le\sum_{h\ge h_0}\beta_h=\beta$. Otherwise, apply the argument to $\nu_\varepsilon$ with $t_0(\nu_\varepsilon)>c^\ast-\varepsilon$ to get $\Prob\{\chat^+<c^\ast-\varepsilon\}\le\beta$ for every $\varepsilon>0$, and let $\varepsilon\downarrow0$. \qed

\subsection{Proof of \texorpdfstring{\cref{thm:UB}}{the adaptive upper bound}}\label{app:ub}

\begin{lemma}[Ranks]\label{lem:R}
Under \cref{ass:ub}, write $\ell_h:=\log(1/\beta_h)$.
(a) $m_h/n_h\le1-\alpha+C_2Lr_h$ for every $h\ge h_0$.
(b) If $v$ is a depth-$h$ cell with centre $\nu$ and $t$ satisfies $F_\nu(t)\ge1-\alpha$ and $F_\nu(t)-m_h/n_h\ge aC_2Lr_h$, then $\Prob\{U_v>t\}\le\beta_h^{\chi_a}$.
(c) $\hat p_h<1$ and $m_h\le n_h$ for every $h\ge h_0$.
(d) $\ell_{k+1}/\ell_k\le1.74$ and $n_{k+1}\le8n_k$ for every $k\ge h_0$.
\end{lemma}

\begin{proof}
The definition of $h_0$ gives $Lr_{h_0}<\alpha$, and $r_h$ decreases, so $Lr_h<\alpha$ for all $h\ge h_0$.
(a) By Bernstein's inequality, $\Prob\{\Bin(n,\hat p)\ge n\hat p+\sqrt{2n\hat p(1-\hat p)\ell}+2\ell/3\}\le e^{-\ell}$, so $m_h\le n\hat p_h+\sqrt{2n\alpha\ell}+2\ell/3+1$, using $\hat p(1-\hat p)\le\alpha$. With $n_h\ge c_n2\alpha(1-\alpha)\ell/(Lr_h)^2$, $Lr_h<\alpha$ and $\ell\ge1$: $\sqrt{2\alpha\ell/n}\le Lr_h/\sqrt{c_n(1-\alpha)}$ and $(2\ell/3+1)/n\le(5/6)(Lr_h)^2/(c_n\alpha(1-\alpha))\le Lr_h/(c_n(1-\alpha))$.
(b) $\{U_v>t\}=\{\#\{j:T_j\le t\}<m_h\}$ with $\#\{T_j\le t\}\sim\Bin(n_h,p)$, $p:=F_\nu(t)\ge1-\alpha$, so $p(1-p)\le\alpha$ ($\alpha\le1/2$). With the left limit $\Fm_\nu(t)$ and the event $\{U_v\ge t\}$ instead, an atom at $t$ could bring the success probability below $1-\alpha$; this is why the passing condition below is $U_v>c'$ at all depths. Bernstein's lower tail with $\tau:=aC_2Lr_h\le aC_2\alpha$ gives the exponent $n\tau^2/(2(\alpha+\tau/3))\ge\chi_a\ell_h$.
(c) $m_h\le n_h$ iff $\hat p_h^{n_h}\le\beta_h$, which holds if $\phi_h:=n_h\log(1/\hat p_h)/\ell_h\ge1$; $\phi_{h_0}\ge1$ by the definition of $h_0$. With $x_h:=c_n2\alpha(1-\alpha)\ell_h/(Lr_h)^2\ge\ell_h\ge\log(\pi^2/(6\beta))\ge1.88$, $x_{h+1}\ge4x_h$ gives $n_{h+1}/n_h\ge4x_h/(x_h+1)\ge2.6$, while $\ell_{h+1}/\ell_h\le1.74$ by (d) and $\log(1/\hat p_{h+1})\ge\log(1/\hat p_h)$. So $\phi_{h+1}\ge1.3\phi_h$.
(d) Write $A_\beta:=\log(\pi^2/(6\beta))$ and $u:=k-h_0+1\ge1$, so that $\ell_k=A_\beta+2\log u$. The ratio $(A_\beta+2\log(u+1))/(A_\beta+2\log u)$ decreases in $u$ and in $A_\beta$, and $\beta\le1/4$ gives $A_\beta\ge\log(2\pi^2/3)$; its maximum, at $u=1$ and $\beta=1/4$, is $1.73583$. With $x_k:=c_n2\alpha(1-\alpha)\ell_k/(Lr_k)^2$, $x_{k+1}=4x_k\ell_{k+1}/\ell_k\le6.96x_k$, and $x_k\le n_k$ and $n_k\ge1$ give $n_{k+1}\le x_{k+1}+1\le6.96n_k+1\le8n_k$.
\end{proof}

\emph{Step 1 (a random set of cells).} Under the coupling of \cref{app:ac1}, call a cell $v$ of depth $h\ge h_0$ \emph{passing} if $U_v>c'$, and let $\mathcal W$ be the set of cells $v$ of depth at least $h_0$ such that $v$ and all its ancestors of depth at least $h_0$ are passing. $\mathcal W$ is a function of the streams only.

\emph{Step 2 (the bad event exhausts the budget on $\mathcal W$).} Suppose $\chat^+>c'$. Then $M_t>c'$ for every $t$. A cell split after time $t$ has $U=M_t>c'$, so it is passing, and so are its ancestors of depth $\ge h_0$, which were split earlier; the final maximizing active cell $\ell$ has $U_\ell=M_{\mathrm{final}}>c'$ and all its ancestors were split. The procedure stops only for lack of budget. Hence
\[
B<2^{dh_0}n_{h_0}+\sum_{v\in\mathcal W}2^dn_{h(v)+1}=:\mathrm{cost}(\mathcal W),
\]
which also holds if the first depth cannot be completed. Therefore $\Prob\{\chat^+>c'\}\le\Prob\{\mathrm{cost}(\mathcal W)>B\}$. This step is pathwise and does not use the validity event of \cref{thm:AC1}.

\emph{Step 3 (near-optimal subtree).} By \cref{lem:cstar}(ii), $|\Delta_\eta(\nu)-\Delta_\eta(\nu')|\le L\|\nu-\nu'\|$ whenever $\|\nu-\nu'\|\le r$. If $v\in\mathcal N$ has depth $h>h_0$, the centre of its parent is at distance $r_h\le r_{h_0}\le r$ from $\nu_v$, so $\Delta_\eta(\text{parent})<\vartheta Lr_h+Lr_h=(\vartheta+1)Lr_h\le\vartheta Lr_{h-1}$ because $\vartheta\ge1$: $\mathcal N$ is closed under taking parents.

\emph{Step 4 (far cells rarely pass).} Let $v\notin\mathcal N$ have depth $h$. If $h<h_\eta$, then $\Delta_\eta(\nu_v)\ge\vartheta Lr_h$ by definition; if $h\ge h_\eta$, then $\Delta_\eta(\nu_v)\ge g_\eta\ge\vartheta Lr_{h_\eta}\ge\vartheta Lr_h$. In both cases $F_{\nu_v}(c')=1-\alpha+\Delta_\eta(\nu_v)$, and \cref{lem:R}(a) gives $F_{\nu_v}(c')-m_h/n_h\ge(\vartheta-C_2)Lr_h=aC_2Lr_h$; by \cref{lem:R}(b), $\Prob\{U_v>c'\}\le\beta_h^{\chi_a}$. Since $\beta_h\le\beta_{h_0}=6\beta/\pi^2\le0.61\beta$, $\ell_h\ge\ell_\beta$, and by the choice of $a$, $\beta_h^{\chi_a}=\beta_he^{-(\chi_a-1)\ell_h}\le\beta_h2^{-(d+8)}\le0.61\beta\,2^{-(d+8)}=:q$.

\emph{Step 5 (far subtrees).} Call the cells of depth at least $h_0$ that are not in $\mathcal N$ \emph{far}. If a parent of depth $h<h_\eta$ is far, its children have $\Delta_\eta\ge\vartheta Lr_h-Lr_{h+1}=(2\vartheta-1)Lr_{h+1}\ge\vartheta Lr_{h+1}$, and cells of depth at least $h_\eta$ are far by definition: children of far cells are far. The passing events of distinct cells are independent, since they depend on disjoint streams; far cells pass with probability at most $q$ (Step~4); $\mathcal N$ satisfies the conditions of \cref{lem:farII} (Step~3 and the above); and a far cell of $\mathcal W$ is reached in the sense of that lemma. Let $\mathrm{Far}:=\sum_{v\in\mathcal W\text{ far}}2^dn_{h(v)+1}$, so that $\mathrm{cost}(\mathcal W)\le M_{\det}+\mathrm{Far}$. By \cref{lem:R}(d), $n_{k+1}\le8n_k$ for $k\ge h_0$; with $x:=8\cdot2^dq=0.61\beta/32\le0.0048$, part (b) of \cref{lem:farII}, with $\iota\le1$ so that the bracket is at most $M_{\det}$, gives $\E\,\mathrm{Far}\le\frac x{1-x}M_{\det}\le0.0192\,\beta\,M_{\det}$.

\emph{Step 6 (failure probability).} By Step~2 and Markov's inequality, for $B>M_{\det}$,
\[
\Prob\{\chat^+>c'\}\le\Prob\{\mathrm{cost}(\mathcal W)>B\}\le\Prob\{\mathrm{Far}>B-M_{\det}\}\le\frac{0.02\beta M_{\det}}{B-M_{\det}} .
\]

\emph{Step 7 (layer sums to the integral).} Every point of a cell of $\mathcal N_h$ satisfies $\Delta_\eta\le(\vartheta+1)Lr_h=:\sigma_h$ (Step~3), and the cells are disjoint, so $|\mathcal N_h|\le(2r_h)^{-d}\mathrm{vol}\{\Delta_\eta\le \sigma_h\}$. With $n_{h+1}\le1+c_n2\alpha(1-\alpha)\bar\ell_\eta(Lr_{h+1})^{-2}\le9c_n\alpha(1-\alpha)\bar\ell_\eta(Lr_h)^{-2}$ for $h<h_\eta$ (the term $1$ is at most $c_n\alpha(1-\alpha)\bar\ell_\eta(Lr_h)^{-2}$, because $Lr_h<\alpha\le1-\alpha$ and $c_n\bar\ell_\eta\ge1$),
\[
|\mathcal N_h|\,2^dn_{h+1}\le2^{d+4}c_n\alpha(1-\alpha)\bar\ell_\eta(\vartheta+1)^{d+2}L^d\,\mathrm{vol}\{\Delta_\eta\le \sigma_h\}\,\sigma_h^{-(d+2)} .
\]
For fixed $x$, the depths with $\Delta_\eta(x)\le \sigma_h$ are $h_0\le h\le h^\ast$ for some $h^\ast$, and $\sigma_h$ halves with each level, so $\sum_{h<h_\eta}\ind\{\Delta_\eta(x)\le \sigma_h\}\sigma_h^{-(d+2)}\le \sigma_{h^\ast}^{-(d+2)}/(1-2^{-(d+2)})\le\frac87\Delta_\eta(x)^{-(d+2)}$. Integrating over $x$,
\[
\sum_{v\in\mathcal N}2^dn_{h(v)+1}\le\tfrac87\,2^{d+4}(\vartheta+1)^{d+2}c_n\alpha(1-\alpha)\bar\ell_\eta L^dJ^+_\eta\le\frac{T_1}{6\cdot2^d},
\]
where $T_1:=C_{d,a}c_n\alpha(1-\alpha)\bar\ell_\eta L^dJ^+_\eta$ and $T_2:=3\cdot2^{dh_0}n_{h_0+1}$ are the two terms of $B_{\mathrm{UB}}(\eta)$. Since $\ell_h$ increases and $r_h$ decreases, $n_{h_0}\le n_{h_0+1}$ and $2^{dh_0}n_{h_0}\le T_2/3$. Hence $M_{\det}\le T_1/12+T_2/3\le B_{\mathrm{UB}}(\eta)/2$.

\emph{The first-depth term.} If $h_0\ge1$, depth $h_0-1$ is infeasible; were $Lr_{h_0-1}\le\alpha/2$, then $n_{h_0-1}(\alpha-Lr_{h_0-1})\ge4c_n(1-\alpha)\ell\ge\ell$ and depth $h_0-1$ would be feasible. So $Lr_{h_0-1}>\alpha/2$, $2^{dh_0}<(2L/\alpha)^d$ and $n_{h_0+1}\le256c_n(1-\alpha)\ell_{h_0}/\alpha$; since $J^+_\eta\ge\alpha^{-(d+2)}$ (because $\Delta_\eta\le\alpha$), $T_2$ is absorbed by $T_1$. If $h_0=0$ it need not be.

\emph{Step 8 (two-sided statement).} The proof of \cref{thm:AC1} gives $\Prob\{\chat^+<c^\ast\}\le\beta$; if $c^\ast$ is not attained, through the increasing union $\{\chat^+<c^\ast\}=\bigcup_{\epsilon>0}\{\chat^+<c^\ast-\epsilon\}$. With Step~6 and $B\ge B_{\mathrm{UB}}(\eta)\ge2M_{\det}$, $\Prob\{c^\ast\le\chat^+\le c'\}\ge1-\beta-0.02\beta$. \qed

\paragraph{A numerical check of the proof.}
With $B=10^{12}$ and $40$ runs on the one-dimensional Gaussian peak family with $L=0.8$ (peaked runs rotating over the peak locations $0.37$, $0$ and $0.81$), the mean number of cells split at a depth grows by a factor between $1.36$ and $1.52$ per level from depth $4$ to depth $11$ on the peaked instance, and by exactly $2$ on the flat one, as the volume bound of Step~7 predicts ($\sqrt2$ and $2$); at the last depths the budget truncates the profile.

\subsection{Proof of \texorpdfstring{\cref{thm:calib}}{the calibration theorem}}\label{app:calib}

(a) \Cref{ass:base} holds because $\varsigma>0$. By \cref{lem:cstar}(i), $\Delta_\eta$ is $L_\eta$-Lipschitz with $L_\eta\le L_F$, and $L_F<\varsigma$ is the condition on $L$; so \cref{cor:LBcases}(a) applies with $\lambda:=L_\eta/\varsigma\le\bar\lambda$. Since $V_{d,\lambda}$ increases with $\lambda$, $(\varsigma/2)^d/V_{d,\lambda}\ge(\varsigma(1-\bar\lambda)/(4(1+\bar\lambda)))^d$, and $c_{\alpha,\omega}\ge\frac3{16}\alpha(1-\alpha)$ by \cref{rem:LB}(ii).

(b) Honesty is \cref{thm:AC1}, since $\mathcal P^{\mathrm{glob}}(L)\subset\mathcal P^{\mathrm{loc}}(L,r)$ for every $r$. \Cref{ass:ub} holds with $c_n=1$, so by \cref{thm:UB} every $B\ge B_{\mathrm{UB}}(\eta)$ gives the probability bound; when $h_0\ge1$ the second term of $B_{\mathrm{UB}}(\eta)$ is at most the first (the first-depth term in \cref{app:ub}), so $B\ge2C_{d,a}\alpha(1-\alpha)\bar\ell_\eta L^dJ^+_\eta$ suffices. With $c_n=1$ and $t:=(1-\alpha)^{1/2}\in[2^{-1/2},1]$ we have $(1-\alpha)C_2^2=(t+1+1/t)^2\ge9$ and $C_2\le1+\sqrt2+2$, so $\chi_a\ge9a^2/(1+1.5a)\ge3.6a$ for $a\ge1$; with $\ell_\beta\ge\log(1/0.1525)$ for $\beta<1/4$, this gives $a\le\max\{1,(1+(d+8)\log2/1.88)/3.6\}$, so $a$, $\vartheta$ and $C_{d,a}$ are bounded by constants depending only on $d$, and $C^{\mathrm{cal}}_d:=2C_{d,a}$ with this bound on $a$. Finally, $h_0\ge1$ gives $L>\alpha\ge g_\eta$, and $h_\eta-h_0+1\le\log_2(2\vartheta L/g_\eta)+1$, so $\bar\ell_\eta=\log(1/\beta)+O(1+\log\log(L/g_\eta))$. \qed

\subsection{Matching and the path union}

\Cref{thm:calib} is the case $L>L_F(2-2\omega)/(1-2\omega)$ of the following discussion. Consider instances that satisfy \cref{ass:base,ass:ub}, with $h_0\ge1$ and $L_\eta<\varsigma$. Since $\mathcal A^+$ is honest over $\mathcal P^{\mathrm{loc}}(L,r_{h_0})\supset\mathcal P^{\mathrm{glob}}(L)$, it is among the procedures to which \cref{thm:LB} applies. For $\delta\in[0.02\beta,1/2]$ let $B^\ast(\delta)$ be the smallest budget with which some procedure honest over $\mathcal P^{\mathrm{glob}}(L)$ reaches $\chat\le c^\ast+\eta$ with probability at least $1-\delta$. \Cref{thm:LB} with $\bar\Delta=\Delta_\eta$ applies because $1-\delta\ge1/2$, and \cref{thm:UB} gives $B^\ast(\delta)\le B_{\mathrm{UB}}(\eta)$ because $0.02\beta M_{\det}/(B-M_{\det})\le0.02\beta\le\delta$ once $B\ge2M_{\det}$. Hence
\[
c_{\alpha,\omega}\log\frac1{4\beta}\Bigl(\frac \varsigma2\Bigr)^d\frac1{V_{d,L_\eta/\varsigma}}\int_{\{\Delta_\eta<m_0\}}\frac{dx}{\Delta_\eta^{d+2}}\ \le\ B^\ast(\delta)\ \le\ 2C_{d,a}c_n\alpha(1-\alpha)\bar\ell_\eta L^d\int_\Nset\frac{dx}{\Delta_\eta^{d+2}},
\]
the last inequality because $h_0\ge1$. The two sides have the same integrand. Their ratio depends only on $d$, $c_n$, $\alpha$, $\omega$, on $L_\eta/\varsigma$ and $L/\varsigma$ through $(2L/\varsigma)^dV_{d,L_\eta/\varsigma}$, on $\bar\ell_\eta/\log(1/(4\beta))$, which is $1+O((1+\log\log(L/g_\eta))/\log(1/\beta))$ for $\beta\le1/16$, and on the region term $1+m_0^{-(d+2)}/\int_{\{\Delta_\eta<m_0\}}\Delta_\eta^{-(d+2)}$, which tends to one when $g_\eta$ is small. Both sides depend on $\alpha$ through $\alpha(1-\alpha)$, neither uses a density bound, and atoms are allowed; the local mass of $T$ above $c^\ast$ is absorbed into $\Delta_\eta$ pointwise rather than through global bounds $f_{\min}$ and $f_{\max}$. The same procedure, which depends only on $(L,\alpha,\beta,c_n,d)$, achieves this on every such instance simultaneously; in this sense it is instance-optimal, with five qualifications:
\begin{enumerate}
\item $h_0\ge1$;
\item the gap must be small: the lower bound integrates only over $\{\Delta_\eta<\min(\omega\alpha,\varsigma)\}$;
\item the gap must vary more slowly than $\varsigma$, $L_\eta<\varsigma$; since $L_\eta\le L_F$ by \cref{lem:cstar}(i), this holds whenever $L>L_F(2-2\omega)/(1-2\omega)$, in particular for every $L>2L_F$ with $\omega$ small enough; for smaller $L$, \cref{cor:LBcases}(b) gives a lower bound with the majorant $\bar\Delta_\lambda$ and the ratio acquires the factor $\Gamma^{d+2}$, $\Gamma:=\sup_{\{\bar\Delta_\lambda<m_0\}}\bar\Delta_\lambda/\Delta_\eta$;
\item the constants grow exponentially in $d$ and are not useful as numerical predictions: for $\alpha=\beta=0.05$, $c_n=1$ and $d=1$, $a=1$ and $C_{1,1}\approx1.5\cdot10^6$, consistent with the crossover between $10^7$ and $10^8$ calls in \cref{sec:exp-sep};
\item the declared modulus must exceed that of the instance, $L>L_F/(1-2\omega)$, and the ratio contains $(2L/\varsigma)^dV_{d,L_\eta/\varsigma}$, which is unbounded as $L$ decreases to $L_F/(1-2\omega)$.
\end{enumerate}
For $\delta<0.02\beta$ the two bounds do not match: the upper bound requires $B\ge M_{\det}(1+0.02\beta/\delta)$, while the transportation argument behind \cref{thm:LB} gives at most $\mathrm{kl}(1-\delta,\beta)\le\log(1/\beta)$ per perturbation, whatever $\delta$.

\paragraph{What the path union does and does not do.}
\Citet{demontbrun2024} allot failure probability $\gamma/((h+1)(h+2)2^{dh})$ to each cell; the path union of \cref{thm:AC1} allots $\beta_h$ to each depth, which changes the per-cell sample size at depth $h$ by a factor of about $(1+dh\log2/\log(1/\beta))^{-1}$ (for $\gamma=\beta=0.05$ and $d=2$, the ratio of the logarithmic factors is $1.41$, $1.57$ and $1.73$ at depths $1$--$3$ and $2.71$ at depth $10$). It does not change the rate, which comes from the size of the near-optimal sets and the conversion of layer sums into the integral, as in \citet{bachoc2021} and \citet{demontbrun2024}. The calibration setting adds the one-sided certificate over all thresholds and the Kolmogorov modulus; our proof adds the validity of the running-minimum output under the depth-wise allocation, where only one path of cells is controlled, and the expected-cost argument for \cref{thm:UB}, in which far cells pass with probability proportional to $\beta$. These are the two devices of the companion paper \citep{companionTheory}.

\section{Proofs for \texorpdfstring{\cref{sec:na,sec:critical-rule}}{non-adaptive designs and a declared curvature}}\label{app:nonadaptive}

\subsection{Proof of \texorpdfstring{\cref{thm:NA}}{the non-adaptive lower bound}}\label{app:na}

\emph{The family.} $\|\cdot-u\|^2$ is $2$-Lipschitz on the unit cube in the sup norm, and $\sup_t|\Phi(t-m)-\Phi(t-m')|\le\varphi(0)|m-m'|$, so $P^{(u)}\in\mathcal P^{\mathrm{glob}}(L_F)$ with $L_F:=2b\varphi(0)$. For every $u$, $c^\ast=z_{1-\alpha}$ is attained at $\nu=u$; since $z_{1-\alpha}\ge0$ for $\alpha\le1/2$, $\Delta^{(u)}(\nu)=\Phi(z_{1-\alpha}+b\|\nu-u\|^2)-\Phi(z_{1-\alpha})\le b\varphi(z_{1-\alpha})\|\nu-u\|^2$; and $\Prob_{\theta_\nu}\{c^\ast<T\le c^\ast+\eta\}\le\varphi(0)\eta$.

\emph{The argument.} Suppose that $\Prob_{P^{(u_i)}}(E)\ge1/2$ for every $i$, where $E:=\{\chat\le z_{1-\alpha}+\eta\}$ is the same event for all $i$. For each $i$ let $\Upsilon_i(\nu):=(h-\varsigma\|\nu-u_i\|)_+$, which is supported on $B(u_i,\rho)$, and let $P^{(i)}$ be the binary reweighting of $P^{(u_i)}$ with $\Upsilon_i$ as in Step~1 of \cref{app:lb}, with the split point $c^\ast$ in place of $c'$; that step uses only a fixed split point at which $S_\nu>\alpha'$ and $F_\nu\ge1-\alpha$ on the support of the perturbation. On $B(u_i,\rho)$, $\Delta^{(u_i)}\le b\varphi(z_{1-\alpha})h^2/\varsigma^2\le2\omega\alpha$, so $S_\nu(c^\ast)\ge\alpha'$, and the three-case argument gives $P^{(i)}\in\mathcal P^{\mathrm{glob}}(L)$; only one target point is involved, so neither $L_\Delta<\varsigma$ nor \cref{lem:K} is needed. At $u_i$, $S^{(i)}_{u_i}(c^\ast+\eta)\ge(\alpha-\varphi(0)\eta)(1+h/\alpha)\ge\alpha+h-(1+\omega)\varphi(0)\eta>\alpha$, because $h\le\omega\alpha$ and $h>\varphi(0)\eta/(1-\omega)\ge(1+\omega)\varphi(0)\eta$. As in Steps~2 and~3 of \cref{app:lb}, $\E_{P^{(u_i)}}N(B(u_i,\rho))\ge c_{\alpha,\omega}\log(1/(4\beta))h^{-2}$. For a non-adaptive procedure the law of the call points does not depend on the model, so the left-hand side is the same under every model; the balls are disjoint, so summing over $i$ gives $B\ge Mc_{\alpha,\omega}\log(1/(4\beta))h^{-2}$, a contradiction. Finally $\varsigma/(2h)\ge1$ and $\lfloor x\rfloor\ge x/2$ for $x\ge1$ give $M\ge(\varsigma/(4h))^d$. \qed

\paragraph{Proof of \cref{cor:SEP}.}
On the family of \cref{sec:na}, $P^{(u)}$ lies in $\mathcal P^{\mathrm{glob}}(2b\varphi(0))\subset\mathcal P^{\mathrm{loc}}(L,r)$ for $L>2b\varphi(0)$, as \cref{ass:ub} requires. For $\alpha\le1/2$ and $\eta\le1$, $z_{1-\alpha}\ge0$ and, since $\eta+b\|x-u\|^2\le1+b$ in the sup norm,
\[
\Delta^{(u)}_\eta(x)=\int_{z_{1-\alpha}}^{z_{1-\alpha}+\eta+b\|x-u\|^2}\varphi\ \ge\ c\,(\eta+b\|x-u\|^2),\qquad c:=\varphi(z_{1-\alpha}+1+b),
\]
so $g_\eta\ge c\eta>0$, and $J^+_\eta\le c^{-(d+2)}\int_{\R^d}(b\|y\|^2+\eta)^{-(d+2)}dy=\bar C_d\,c^{-(d+2)}b^{-d/2}\eta^{-(d+4)/2}$ with $\bar C_d:=\int_{\R^d}(1+\|w\|^2)^{-(d+2)}dw$, uniformly in $u$; \cref{thm:UB} gives (i). Part (ii) is \cref{thm:NA}; the separation requires $B$ large enough that the accuracy in (i) also satisfies the upper limits on $\eta$ in \cref{thm:NA}. \qed

\subsection{Proof of \texorpdfstring{\cref{thm:B1}}{the finite-budget honesty of the bias-aware rank}}

Write $\varphi:=\varphi_{c^\ast}$; by (P0$'$), $c^\ast\ge\underline t$, so (P1) applies to $\varphi$.

\begin{lemma}\label{lem:B0}
Under (P0$'$) and (P1), $\min_\Nset\varphi\le1-\alpha$, and the minimum is attained.
\end{lemma}

\begin{proof}
$\varphi$ is continuous on the compact $\Nset$. If the supremum defining $c^\ast$ is attained at $\nu^\ast$, then $\varphi(\nu^\ast)=\Fm_{\nu^\ast}(t_0(\nu^\ast))\le1-\alpha$ by \cref{lem:t0}. Otherwise $\underline t<c^\ast$; suppose $\min\varphi=1-\alpha+2\epsilon$ with $\epsilon>0$. For $c\in[\underline t,c^\ast)$, $\varphi_c$ is continuous and $\varphi_c\uparrow\varphi$ pointwise as $c\uparrow c^\ast$, with a continuous limit, so by Dini's theorem the convergence is uniform: for $c\in[c_1,c^\ast)$, $\varphi_c\ge1-\alpha+\epsilon$ everywhere, so $S_\nu(c)\le1-\varphi_c(\nu)\le\alpha-\epsilon$ for every $\nu$, which gives $t_0(\nu)\le c$ for every $\nu$ and $c^\ast\le c$, a contradiction. The same argument shows $c^\ast<\infty$. \qed
\end{proof}

\begin{proof}[Proof of \cref{thm:B1}]
Take $\nu^\circ\in\arg\min\varphi$, so $\varphi(\nu^\circ)\le1-\alpha$. For $i\notin I(\nu^\circ)$, $\nu^\circ$ is an interior minimum along $\pm e_i$, so $\partial_i\varphi(\nu^\circ)=0$; for $i\in I(\nu^\circ)$, $|\partial_i\varphi(\nu^\circ)|\le L$. For a design point $\nu_j\in\Nset$ let $v:=\nu_j-\nu^\circ$; the segment from $\nu^\circ$ to $\nu_j$ lies in the convex set $\Nset$. The gradient is $H$-Lipschitz, so $\varphi(\nu_j)\le\varphi(\nu^\circ)+\nabla\varphi(\nu^\circ)^\top v+\frac H2\|v\|_2^2\le1-\alpha+g_j(\nu^\circ)$; and $|\partial_i\varphi|\le L$ gives $\varphi(\nu_j)\le1-\alpha+f_j(\nu^\circ)$. So $\Fm_{\nu_j}(c^\ast)=\varphi(\nu_j)\le\bar p_{g^\circ,j}$ for the cell $g^\circ\ni\nu^\circ$, because $\min\{f_j,g_j\}(\nu^\circ)\le\min\{\sup_{\Nset_{g^\circ}}f_j,\sup_{\Nset_{g^\circ}}g_j\}$. By \cref{lem:pac}, $\{\Smax(\chat)>\alpha\}=\{\chat<c^\ast\}\subset\{\chat_{g^\circ}<c^\ast\}=\{\#\{j\in J_{g^\circ}:T_j<c^\ast\}\ge m_{g^\circ}\}$; given the design the indicators are independent with success probabilities at most $\bar p_{g^\circ,j}$, so by coupling the probability is at most $\mathrm{PB}(m_{g^\circ};(\bar p_{g^\circ,j})_j)\le\beta$ (zero if $m_{g^\circ}=k+1$). \qed
\end{proof}

The cell $g^\circ$ is determined by the model, the design and the partition, not by the responses, and the rule treats every cell alike. The rule is valid for statistics with atoms: (P1) concerns $\nu\mapsto\Fm_\nu(t)$ and does not require $T$ to be continuous.

\begin{remark}[Joint calibration]\label{rem:joint}
If the neighbour sets are pairwise disjoint, as for a grid, then for any finite closed cover $\{Q\}$ of $\Nset$ that refines the cells and any design-dependent rank vector $m$, $\Prob\{\Smax(\chat)>\alpha\}\le\max_Q\prod_g\mathrm{PB}(m_g;(p^Q_j)_{j\in J_g})$, with $p^Q_j:=\min\{1,1-\alpha+\sup_{\nu\in Q}\min\{f_j,g_j\}(\nu)\}$: the violation event is the intersection over cells, and with disjoint neighbour sets the cells are independent. Boundary cells, where the gradient need not vanish, must keep level $\beta$; interior cells can use a common level $\beta_1\ge\beta$, and the componentwise smallest feasible rank vector is honest. Overlapping neighbour sets are positively associated (Harris' inequality), so the product is not an upper bound for $k$-nearest-neighbour windows. In the computations of \cref{sec:exp-bias}, joint calibration saves a factor $2.19$ to $2.82$ in budget when the curvature bound is correct, but when the declared curvature is half of the true one its violation probability is $0.10$--$0.15$ on the grids tuned to the declaration, while that of the rule of \cref{thm:B1} is at most $0.0161$. Under the same misspecification the rule of \cref{thm:B1} is not robust on coarse grids either: with four cells its violation probability is $0.9996$ to $1$ for $B\ge10^6$ ($a=1$), in line with \cref{thm:B3}(iii) for wide cells.
\end{remark}

\subsection{Proof of \texorpdfstring{\cref{thm:B2}}{the rate of the non-adaptive grid}}

Each cell has $k$ repeated simulations at its centre $\nu_g$, so $\bar p_{g,j}=:\bar p_g$. In interior directions $|\nu_{g,i}-\nu_i|\le\rho$; in the normal direction of a boundary cell the distance is at most $\rho_\partial$; the endpoints of the middle intervals lie in $[2\rho_\partial,1-2\rho_\partial]$. So $\sup g\le Ld\rho_\partial+\frac H2d\rho^2\le dH\rho^2=:\varepsilon_\rho$, since $\rho_\partial\le H\rho^2/(2L)$, and $\bar p_g\le1-\alpha+\varepsilon_\rho$. Bernstein's inequality with $\bar\sigma^2:=\alpha(1-\alpha)\ge\bar p_g(1-\bar p_g)$ (both $\bar p_g$ and the success probabilities below lie in $[1-\alpha,1]$ and $1-\alpha\ge\frac12$) and $\ell_1:=\log(1/\beta)$ gives $m_g/k\le\bar p_g+\sqrt{2\bar\sigma^2\ell_1/k}+(\ell_1+2)/k$. $\{\chat\le c^\ast+\eta\}=\bigcap_g\{\#\{j:T_j\le c^\ast+\eta\}\ge m_g\}$, and by (P2) the count is $\Bin(k,q_g)$ with $q_g\ge1-\alpha+f_{\min}\eta$; with $\ell_2:=\log(G/\beta')$ and the lower Bernstein tail, each cell fails with probability at most $\beta'/G$ as soon as $f_{\min}\eta\ge\varepsilon_\rho+\sqrt{2\bar\sigma^2\ell_1/k}+\sqrt{2\bar\sigma^2\ell_2/k}+(\ell_1+\ell_2+3)/k$, which the stated $\eta$ ensures since $\sqrt{a}+\sqrt b\le\sqrt{2(a+b)}$ and $(\ell+3)/k\le2\ell/k$ for $\ell\ge3$. A union bound over the $G$ cells concludes. For the rate, $G\le(4/\rho)^d$ and $k\ge B(\rho/4)^d/2$; balancing $H\rho^2$ against $\sqrt{\ell/k}$ gives $\rho^{d+4}\asymp4^d\ell/(BH^2)$ and $\eta\le C_df_{\min}^{-1}(H^{d/2}\ell/B)^{2/(d+4)}\le C_df_{\min}^{-1}(H^{d/2}\bar\ell/B)^{2/(d+4)}$. With $H=\infty$, $\bar p_g\le1-\alpha+dL\rho$ and the same argument gives $(L^d\ell/B)^{1/(d+2)}$. \qed

The term $\log G$ comes from the union bound. In the computations of \cref{sec:exp-bias} the median accuracy does not carry it, because essentially one cell competes for the maximum; but on a model with a flat region of zero gap, which belongs to the class, of the order of $G$ cells are critical and the maximum carries a factor $\sqrt{2\log G}$, so the factor cannot be dropped uniformly over the class by this argument.

\subsection{Proof of \texorpdfstring{\cref{thm:B6}}{the lower bound under a declared curvature}}

\emph{Bumps.} Let $\chi(v):=(1-\|v\|_2^2)_+^2$. Then $\chi(0)=1$, $0\le\chi\le1$, $\nabla\chi(v)=-4v(1-\|v\|_2^2)$ inside the unit ball and $0$ outside, continuous across the sphere; $|\partial_i\chi|\le4r(1-r^2)\le8/(3\sqrt3)=:c_1$; inside the ball $\nabla^2\chi=-4(1-r^2)I+8vv^\top$ has eigenvalues $12r^2-4$ and $-4(1-r^2)$, both at most $8$ in absolute value, and since $\nabla\chi$ is continuous and piecewise $C^1$ along every segment, $\|\nabla\chi(a)-\nabla\chi(b)\|_2\le8\|a-b\|_2$; let $c_2:=8$.

\emph{Alternatives.} Fix $h\in(\Delta_\eta,\bar h]$, $w:=\sqrt{8h/H}$, $c':=z+\eta$, $S:=1-F$, and for $x\in\Nset$ let $\Upsilon_x(\nu):=h\chi((\nu-x)/w)$. As in the proof of \cref{thm:LB}, define $P^{(x)}$ on the null slice by the density ratio $r_\nu(T):=(1-\Upsilon_x(\nu)/F(c'))\ind\{T\le c'\}+(1+\Upsilon_x(\nu)/S(c'))\ind\{T>c'\}$; $\Upsilon_x\le h\le\alpha/4<1-\alpha\le F(c')$, so $r_\nu>0$, $\E r_\nu=1$, and the conditional law of the data given $T$ is unchanged. Because the base model does not depend on $\nu$, $P^{(x)}_\nu(T<t)=F(t-)-\Upsilon_x(\nu)R(t)$ with $R(t):=F(t-)/F(c')$ for $t\le c'$ and $S(t-)/S(c')$ for $t>c'$, which depends on $t$ only and lies in $[0,1]$.

\emph{Location of the threshold.} $S^{(x)}_x(c')=S(c')+h=\alpha-\Delta_\eta+h>\alpha$, so $c^{\ast(x)}>c'$. For every $\nu$, $S^{(x)}_\nu(z+\varepsilon_0)=S(z+\varepsilon_0)(1+\Upsilon_x(\nu)/S(c'))\le S(z+\varepsilon_0)+h\le\alpha-f_{\min}\varepsilon_0+h\le\alpha$, so $c^{\ast(x)}\le z+\varepsilon_0$.

\emph{Membership.} (P1): $\nabla_\nu P^{(x)}_\nu(T<t)=-R(t)(h/w)\nabla\chi((\nu-x)/w)$, so $|\partial_i|\le c_1h/w=\sqrt{8hH/27}\le L$ because $h\le27L^2/(8H)$, and the gradient is $(h/w^2)c_2=H$-Lipschitz; this holds for every $t$. (P0$'$): $c^{\ast(x)}>c'>z>\underline t$. (P2): $F^{(x)}_\nu(c^{\ast(x)})\ge1-\alpha$, and on $[c^{\ast(x)},c^{\ast(x)}+\varepsilon_0]\subset(c',z+2\varepsilon_0]$ the density of $T$ under $P^{(x)}_\nu$ is $f(1+\Upsilon_x/S(c'))\ge f_{\min}$.

\emph{Conflict.} With $E:=\{\chat\le c'\}$, $\Smax[(x)](\chat)\ge S^{(x)}_x(c')>\alpha$ on $E$, so honesty gives $\Prob_{P^{(x)}}(E)\le\beta$.

\emph{Transportation.} On the support of $\Upsilon_x$ one call has relative entropy $\mathrm{kl}(p,q)$ with $p:=S(c')=\alpha-\Delta_\eta\in(\alpha-h,\alpha]$ and $q:=p+\Upsilon_x(\nu)\in(\alpha-h,\alpha+h]$. $q(1-q)$ is concave and at both ends at least $(\alpha-h)(1-\alpha-h)=2c_h$, so $\mathrm{kl}(p,q)\le\chi^2=\Upsilon_x(\nu)^2/(q(1-q))\le h^2/(2c_h)$. With $N_x$ the number of calls on the null slice in the open Euclidean ball of radius $w$ around $x$, the transportation inequality (\cref{app:lower}), valid for adaptive procedures and taken under $P_0$, and $\Prob_{P_0}(E)\ge\frac12\ge\beta\ge\Prob_{P^{(x)}}(E)$ give $\E_{P_0}N_x\ge c_h\log(1/(4\beta))h^{-2}$.

\emph{Summation.} With $m:=\lfloor1/(2w)\rfloor\ge1$ ($h\le H/32$) and centres $x_j:=2w(j+\frac12\mathbf 1)$, $j\in\{0,\dots,m-1\}^d$, the centres lie in $[w,1-w]^d$, and the open Euclidean balls of radius $w$, contained in the open cubes $x_j+(-w,w)^d$, are pairwise disjoint; so $\sum_jN_{x_j}\le B$ pathwise and $B\ge\sum_j\E_{P_0}N_{x_j}\ge m^dc_h\log(1/(4\beta))h^{-2}$. Since $m\ge1/(4w)$, $m^d\ge(4w)^{-d}=(H/(128h))^{d/2}$. All expectations are under the same model $P_0$, so the sum needs no restriction to non-adaptive procedures (in \cref{thm:NA} the base models differ, which is why non-adaptivity is needed there), and since all bumps have the same radius, no covering lemma is needed.

\emph{Median.} $c_h$ and $c_hh^{-(d+4)/2}$ decrease in $h$, so $B\ge C_6h^{-(d+4)/2}$ for $h\in(\Delta_\eta,\bar h]$. With $\Delta_\eta=\int_z^{z+\eta}f\le\bar f\eta$, if $\bar f\eta<\min\{\bar h,(C_6/B)^{2/(d+4)}\}$, any $h$ between $\Delta_\eta$ and that minimum gives a contradiction, so $\Prob_{P_0}\{\chat>c^\ast+\eta\}>1/2$. Since $\bar h\le f_{\min}\varepsilon_0\le\bar f\varepsilon_0$, $\eta_1:=\bar f^{-1}\min\{\bar h,(C_6/B)^{2/(d+4)}\}\le\varepsilon_0$, and every $\eta<\eta_1$ has $\Prob\{\chat-c^\ast\le\eta\}<1/2$. \qed

\subsection{The bias-aware rank in the critical regime}

\begin{proposition}[\Cref{thm:U} with rank excesses of order $\sqrt\kappa$]\label{prop:Uprime}
In the setting of \cref{thm:U}(ii), replace the bounded excess by design-dependent $e_g\ge0$ with (E1) $\sup_{\|u_g\|_\infty\le R}|e_g/(\sa\sqrt{V^\ast})-\lambda|\to0$ for every $R$; (E2) $\sup_{\|\nu_g-\nu^\ast\|<\varepsilon_1}e_g/(\sa\sqrt{V^\ast})\le C_e$; (E3) $\sup_ge_g/W^\ast\to0$. Then $f^\ast\sqrt\kappa(\chat-c^\ast)/\sa\Rightarrow M_\Lambda+\lambda$ and $\Prob\{\chat<c^\ast\}\to\Prob\{M_\Lambda<-\lambda\}$.
\end{proposition}

\begin{proof}
The event identity of \cref{app:thm1} holds for any design-dependent excess, and the centred parts of $D_g$ do not depend on it, so only the four places where boundedness of $e_g$ was used change. In \eqref{eq:mean} the standardized mean of local cells acquires $-\lambda+o(1)$ by (E1). In the far region, $\mu_g(c^\ast-\delta)\ge W_g\delta_{\varepsilon/2}/2-o(W^\ast)\ge c'W^\ast$ by (E3), since the far drift is of order $\kappa$, not $\sqrt\kappa$. In the intermediate region the exponent becomes $\exp(-c\min\{(\Lambda_B\bar b_g+c'x-C_e)_+^2,\kappa\})$ by (E2); choosing $R_1\ge R_0$ with $\Lambda_{\mathrm{lo}}c_1R_1^2\ge2C_e$ restores the shell sums beyond $R_1$. The localization then gives the limit, and the limit $M_\Lambda+\lambda$ has no atoms. For (N), $m_g=(1-\alpha)k+e_g\le k$ for $B$ large by (E3). Random designs are handled as in \cref{app:random-design}. \qed
\end{proof}

\begin{proof}[Proof of \cref{thm:B3}]
It suffices to verify (E1)--(E3) with $\lambda=\Lambda\gamma_H+z_\beta$; here $W_g=V_g=k=\kappa$.
\emph{Ranks.} All windows satisfy $\|\nu_j-\nu_g\|_\infty\le\bar\rho r$, so $\bar p_{g,j}-(1-\alpha)\le Ldr(\bar\rho+s/2)\to0$ uniformly and $s_g^2:=\sum_j\bar p_{g,j}(1-\bar p_{g,j})=k\sa^2(1+o(1))$. The rank is finite for large $k$ since $\mathrm{PB}(k;\bar p)\le(1-\alpha+o(1))^k$. By the Berry--Esseen bound for independent Bernoulli sums, with error at most $C_0/s_g$, $\mathrm{PB}(m_g)\le\beta$ gives $(m_g-\E S)/s_g\ge z_\beta-C/s_g$ and the minimality of $m_g$ gives $(m_g-\E S)/s_g\le z_\beta+C/s_g$; so $e_g=m_g-(1-\alpha)k=\sum_j[\bar p_{g,j}-(1-\alpha)]+z_\beta\sa\sqrt k+o(\sqrt k)$ uniformly.
\emph{(E1).} Local cells are interior. Since $r^2=\sa\Lambda_B/\sqrt k\to0$, eventually $r(\bar\rho+s/2)\le2L/H$ and the second branch is the smaller one. With $w_j:=(\nu_j-\nu_g)/r$, $\sup_{\Nset_g}g_j=\frac H2r^2\sum_i(|w_{j,i}|+s/2)^2$, and by \cref{lem:UB} and the argument of \cref{lem:UC} for (N), $k^{-1}\sum_{J_g}\sum_i(|w_{j,i}|+s/2)^2\to c_\gamma$ uniformly over local cells. With $kr^2=\sa\sqrt k\Lambda_B$, $\sum_j[\bar p_{g,j}-(1-\alpha)]=\sa\sqrt k\Lambda_B\gamma_H(1+o(1))$, so $e_g/(\sa\sqrt k)\to\Lambda\gamma_H+z_\beta$.
\emph{(E2).} For interior cells near $\nu^\ast$, $\sum_j[\bar p_{g,j}-(1-\alpha)]\le k\frac H2r^2d(\bar\rho+s/2)^2$, so $e_g/(\sa\sqrt k)\le\Lambda_B\frac H2d(\bar\rho+s/2)^2+z_\beta+o(1)$.
\emph{(E3).} For all cells, including boundary cells where the first branch may be smaller, $e_g\le kLdr(\bar\rho+s/2)+z_\beta\sa\sqrt k+O(1)=o(k)$.
\emph{Covering cells.} Cells whose box meets $\Nset$ while their centre does not use the nearest neighbours of the projection $\pi(\nu_g)\in\Nset$ of the centre. The proofs of \cref{lem:UB}(b) and \cref{lem:UD}(a),(c) use only that the centre lies in $\Nset$ and that the window points are within $\bar\rho r$ of it, so they apply at $\pi(\nu_g)$; these windows lie within $\bar\rho r$ of $\partial\Nset$, hence at distance at least $\mathrm{dist}(\nu^\ast,\partial\Nset)/2$ from $\nu^\ast$ for $B$ large, and the cells satisfy (E3), with $\bar\rho+s$ in place of $\bar\rho+s/2$ because their points are within $rs$ of $\pi(\nu_g)$. There are at most $C(rs)^{-(d-1)}\le Cs^{-d}B$ of them, so the argument of \cref{lem:SD}(a) bounds the probability that one of them exceeds $c^\ast-\delta$ by $Cs^{-d}Be^{-c\kappa}$, and they do not change the limit. With them the cells cover $\Nset$ and \cref{thm:B1} applies.
By \cref{prop:Uprime}, (i) holds. (ii): by \cref{lem:pac}, $\Prob\{\Smax(\chat^H)>\alpha\}\to\Prob\{M_\Lambda+\Lambda\gamma_H+z_\beta<0\}$. If $A\preceq HI$, the lattice point $u_0$ of the cell containing $\nu^\ast$ has $\|u_0\|_\infty\le s/2$ and $b_K(u_0)\le\frac H2(ds^2/4+d/3)\le\gamma_H$, so $\{M_\Lambda<-\Lambda\gamma_H-z_\beta\}\subset\{Z_K(u_0)<-z_\beta\}$ and $p^H(\Lambda)\le\beta$. (iii): let $Y_\Lambda:=M_\Lambda+\Lambda b_{K,\min}=\sup_u[Z_K(u)-\Lambda(b_K(u)-b_{K,\min})]$. It is non-increasing in $\Lambda$, $Y_\Lambda\ge Z_K(u_{\min})$ for a minimizer $u_{\min}$ of $b_K$ on the lattice, and $Y_\Lambda\downarrow Y_\infty:=\max_{b_K(u)=b_{K,\min}}Z_K(u)$ almost surely as $\Lambda\to\infty$, because the minimizers are finitely many, the other lattice points have $b_K(u)-b_{K,\min}\ge\delta_0>0$, and at those points $Z_K(u)-\Lambda(b_K(u)-b_{K,\min})\le Y_1-(\Lambda-1)\delta_0\to-\infty$ for $\Lambda\ge1$, with $Y_1<\infty$; so $Y_\Lambda=Y_\infty$ for all large $\Lambda$. Write $M_\Lambda+\Lambda\gamma_H+z_\beta=Y_\Lambda+\Lambda(\gamma_H-b_{K,\min})+z_\beta$. If $\gamma_H<b_{K,\min}$, this is at most $Y_1+\Lambda(\gamma_H-b_{K,\min})+z_\beta\to-\infty$ for $\Lambda\ge1$, so $p^H(\Lambda)\to1$. If $\gamma_H>b_{K,\min}$, it is at least $Z_K(u_{\min})+\Lambda(\gamma_H-b_{K,\min})+z_\beta\to+\infty$, so $p^H(\Lambda)\to0$. If $\gamma_H=b_{K,\min}$, the events $\{Y_\Lambda<-z_\beta\}$ increase to $\{Y_\infty<-z_\beta\}$, whose probability is at most $\Prob\{Z_K(u_{\min})<-z_\beta\}=\beta$. As $\Lambda\to0$, $p^H(\Lambda)\le p_K(\Lambda)\to0$, because $\Lambda\gamma_H+z_\beta>0$ for $\beta<1/2$. (iv): as in \cref{cor:Sbeta}. \qed
\end{proof}

\begin{proof}[Proof of \cref{cor:B4}]
$\mathrm{med}(M_\Lambda)+\Lambda\gamma_H+z_\beta=\mathrm{med}(Y_\Lambda)+\Lambda\delta\gamma+z_\beta$, with $0\le\mathrm{med}(Y_\Lambda)\le\mathrm{med}(Y_1)<\infty$ for $\Lambda\ge1$, and $\delta\gamma=\gamma_H-b_{K,\min}\ge\gamma_H-b_K(u_0)\ge Hds/4$. Lower bound: $\Omega_\Lambda[\cdot]\ge c\Lambda^{-d/(d+4)}(\Lambda\delta\gamma+z_\beta)$, minimized where $4\delta\gamma\Lambda=dz_\beta$, with minimum of order $z_\beta^{4/(d+4)}\delta\gamma^{d/(d+4)}$. Upper bound: at $\Lambda=z_\beta/\delta\gamma$, $\Omega_\Lambda[\cdot]\le c(z_\beta/\delta\gamma)^{-d/(d+4)}(\mathrm{med}(Y_1)+2z_\beta)$. (b): at $\Lambda=cz_\beta/\gamma_H$ both bounds are of order $z_\beta^{4/(d+4)}\gamma_H^{d/(d+4)}$, because $\delta\gamma\le\gamma_H$. Finally $z_\beta=\sqrt{2\log(1/\beta)}(1+o(1))$. \qed
\end{proof}

\subsection{Exact computations}\label{app:bias-numerics}

The computations of \cref{sec:exp-bias} use a script in the code repository (see the code availability statement): for a grid design the cells are independent, so the probability of violation is a product of binomial tails and the distribution of $\chat$ is computed exactly, without Monte Carlo. The worst case over the peak location $\nu_0\in[0.3,0.7]$ is taken over $101$ equispaced points together with $21$ points in the cell that contains $1/2$, checked against a scan with $2001$ points (largest relative difference of the accuracy $2.5\cdot10^{-6}$). The declared constants $(L,H)$ are computed on a fine grid; for the tight declaration ($t\ge z$) $H$ equals the true curvature $A=2a\varphi(z)$. The number of cells $G$ is chosen for each budget to minimize the worst median accuracy. The effective number of competing cells is $(\sum_gp_g)^2/\sum_gp_g^2$ with $p_g:=\Prob_{\nu_0}\{\chat_g>c^\ast+\eta_{1/2}\}$ at the worst $\nu_0$. For \cref{thm:B6} we compared the two bounds on the flat instance $T\sim N(0,1)$, with $\alpha=\beta=0.05$, $\beta'=\frac12$ in \cref{thm:B2}, $L=10$ (so that $27L^2/(8H)$ is not binding), the class constants $\varepsilon_0$ and $f_{\min}=\varphi(z+2\varepsilon_0)$, the cells of \cref{thm:B2} counted exactly and $\rho$ optimized for each $B$. The condition $\eta\le\varepsilon_0$ of \cref{thm:B2} needs $B\ge10^6$ for $d=1$ and $B\ge10^8$ for $d=2$ on the decimal grid $10^4,\dots,10^{14}$. For $d=1$, $\varepsilon_0=0.2$ and $H\in\{0.2063,0.5,0.8251,2\}$, the lower bound on the median accuracy is $2.7$--$3.2\%$ of the upper bound, and at the accuracy of the grid the budget form of the lower bound is $1.5$--$2.2\cdot10^{-4}$ times the budget; the budget form is empty ($\Delta_\eta\ge \bar h$) at $B=10^6$ except for $H=0.5$. For $d=2$, $\varepsilon_0=0.5$ and $H\in\{0.5,2\}$, the median ratio is $0.4\%$, the budget ratio is $5.0$--$6.2\cdot10^{-8}$, and the budget form is empty for $B\le10^9$ ($H=0.5$) and $B\le10^{10}$ ($H=2$).

\section{Proofs for \texorpdfstring{\cref{sec:curv-price}}{the price under a declared curvature}}\label{app:curv}

Throughout, $\|\cdot\|_2$ is the Euclidean norm, $v_d$ the volume of the Euclidean unit ball, $c':=c^\ast+\eta$, $\chi(v):=(1-\|v\|_2^2)_+^2$ and $c_1:=8/(3\sqrt3)$, so that $\|\nabla\chi\|_2\le c_1$ and $\nabla\chi$ is $8$-Lipschitz (\cref{app:nonadaptive}). For $\omega\in(0,1/4]$, $\alpha':=\alpha(1-2\omega)$ is as in \cref{app:lb} and $c_{\alpha,\omega}$ as in \cref{sec:lb}. $\Pcl(\infty,H;\underline t)$ denotes the class of \cref{def:classes} without the bound on $|\partial_i\varphi_t|$.

\subsection{Tools}

\begin{lemma}[Right-continuous version]\label{lem:F1}
If $P\in\Pcl(L,H;\underline t)$ and $t\ge\underline t$, then $\nu\mapsto F_\nu(t)$ is $C^1$ on $\Nset$, with $|\partial_iF_\cdot(t)|\le L$ and $H$-Lipschitz gradient. In particular $\Delta_\eta$ is $C^1$ with $H$-Lipschitz gradient.
\end{lemma}

\begin{proof}
As $s\downarrow t$, $\varphi_s\to F_\cdot(t)$ pointwise. Each $\varphi_s$ takes values in $[0,1]$ and has an $H$-Lipschitz gradient, so a second-order expansion along segments of length $\frac12$ in $\Nset$ gives $|\partial_i\varphi_s|\le2+H/4$; the gradients are uniformly bounded and equicontinuous, and by the Arzel\`a--Ascoli theorem a subsequence converges in $C^1$; the limit, which is $F_\cdot(t)$, inherits both bounds. \qed
\end{proof}

We use \cref{lem:F1} at $t=c'\ge c^\ast\ge\underline t$, by (P0$'$), and at $t=c^\ast$.

\paragraph{Condition (SR).} A model satisfies (SR) with constant $H_1$ if $\|\nabla\Delta_\eta(\nu)\|_2^2\le2H_1\Delta_\eta(\nu)$ for all $\nu\in\Nset$. Then $\sqrt{\Delta_\eta}$ is $\sqrt{H_1/2}$-Lipschitz: for $\epsilon>0$, the derivative of $\tau\mapsto(\Delta_\eta(z+\tau(y-z))+\epsilon)^{1/2}$ is at most $\sqrt{2H_1\Delta_\eta}\|y-z\|_2/(2\sqrt{\Delta_\eta+\epsilon})\le\sqrt{H_1/2}\|y-z\|_2$; integrate and let $\epsilon\downarrow0$. If $f\ge0$ is $C^1$ with $H_f$-Lipschitz gradient, $\nabla f(x)\ne0$ and the segment from $x$ in the direction $-\nabla f(x)$ of length $\|\nabla f(x)\|_2/H_f$ lies in $\Nset$, then the descent lemma at the end of the segment gives $0\le f(x)-\|\nabla f(x)\|_2^2/(2H_f)$, an inequality of the type of \citet{glaeser1963}; so the inequality of (SR) holds with $H_1=H_0$ at every point whose descent segment stays in $\Nset$, in particular at points at distance at least $\sqrt dL_0/H_0$ from $\partial\Nset$; (SR) itself is a condition on all of $\Nset$. It fails where $\Delta_\eta$ is small compared with $\|\nabla\Delta_\eta\|_2^2/(2H_1)$, for instance, once $\eta$ is small, near a boundary point where $\Delta$ vanishes with a non-zero normal derivative.

\begin{lemma}[Euclidean variable-radius covering]\label{lem:K2}
Let $\rho:\Nset\to(0,\infty)$ be $\lambda$-Lipschitz for $\|\cdot\|_2$, $\lambda<1$, let $B_x:=\{\nu:\|\nu-x\|_2<\rho_x\}$, $w(x):=1/\mathrm{vol}(B_x\cap\Nset)$ and $D_\rho:=\{x:\rho_x\le1\}$. Then for every $\nu$,
\[
\int_{\{x\in D_\rho:\nu\in B_x\}}w(x)\,dx\le V^\circ_{d,\lambda}:=v_dd^{d/2}\Bigl(\frac{1+\lambda}{1-\lambda}\Bigr)^d,
\]
and for every finite sequence $\nu^{(1)},\dots,\nu^{(n)}$, $\int_{D_\rho}w(x)\#\{q:\nu^{(q)}\in B_x\}\,dx\le V^\circ_{d,\lambda}n$.
\end{lemma}

\begin{proof}
For $x$ in the domain of integration, $\|x-\nu\|_2<\rho_x\le\rho_\nu+\lambda\|x-\nu\|_2$, so the domain has volume at most $v_d(\rho_\nu/(1-\lambda))^d$; and $\rho_x\ge\max\{\|x-\nu\|_2,\rho_\nu-\lambda\|x-\nu\|_2\}\ge\rho_\nu/(1+\lambda)$. $B_x$ contains the sup-norm ball of radius $\rho_x/\sqrt d\le1$ around $x$, whose intersection with $\Nset$ has volume at least $(\rho_x/\sqrt d)^d$, so $w(x)\le(\sqrt d(1+\lambda)/\rho_\nu)^d$. Multiply; the second statement follows by Tonelli's theorem. \qed
\end{proof}

\subsection{The lower bound}

Let $P_0\in\Pcl(L_0,H_0;\underline t)$ with $L_0<\infty$, $L\in(L_0,\infty]$, $H>H_0$, $H'\in(0,H-H_0)$ and $\omega\in(0,1/4]$, and put
\[
\mathcal C_1:=\sqrt2\,c_1\sqrt d\,L_0/\alpha',\qquad\mathcal C_2:=2H_0/\alpha'^2+4dL_0^2/\alpha'^3 .
\]
Let $h_\star$ be the largest $h\in(0,\min\{\omega\alpha/4,H'/8\}]$ with
(h-i) $c_1\sqrt{hH'/8}+2\sqrt dL_0h/\alpha'\le L-L_0$ (void if $L=\infty$) and (h-ii) $\mathcal C_1\sqrt{hH'}+\mathcal C_2h\le H-H_0-H'$; both left-hand sides increase in $h$, so these $h$ form an interval. A function $\psi:\Nset\to[0,\infty)$ is an \emph{admissible majorant of slope} $\lambda\in[0,1)$ if $\sqrt\psi$ is $\lambda\sqrt{H'/8}$-Lipschitz for $\|\cdot\|_2$ and $\psi\ge\Delta_\eta$ on $\{\psi<4h_\star\}$.

\begin{theorem}[Lower bound under a declared curvature, general form]\label{thm:QLB}
Let $\alpha\le1/2$ and $\beta<1/4$. If a procedure with budget $B$ is honest over $\Pcl(L,H;\underline t)$ at levels $(\alpha,\beta)$ and $\Prob_{P_0}\{\chat\le c'\}\ge1/2$, then for every admissible majorant $\psi$ of slope $\lambda$,
\[
B\ \ge\ c_{\alpha,\omega}\log\frac1{4\beta}\,\frac{(H'/8)^{d/2}}{v_dV^\circ_{d,\lambda}}\int_{\{\psi<h_\star\}}\psi(x)^{-(d+4)/2}\,dx .
\]
\end{theorem}

\begin{corollary}[Choices of the majorant]\label{cor:QLBcases}
(a) If $P_0$ satisfies (SR) with $\lambda:=2\sqrt{H_1/H'}<1$, then $\psi=\Delta_\eta$ is admissible.
(b) For every $\lambda\in[0,1)$, the function $\psi_\lambda$ defined by $\sqrt{\psi_\lambda(x)}:=\sup_y[\sqrt{\Delta_\eta(y)}-\lambda\sqrt{H'/8}\|x-y\|_2]$ is admissible; it equals $\Delta_\eta$ under (SR) when $\lambda\ge2\sqrt{H_1/H'}$.
(c) \emph{Quadratic peak.} If $x^\ast\in\Nset$, $\Delta_\eta(x)\le g+a\|x-x^\ast\|_2^2$ on the ball of radius $2\sqrt{h_\star/a}$ around $x^\ast$, $0<g\le h_\star/4$, $\sqrt{g/a}\le1/2$ and $\lambda:=\sqrt{8a/H'}<1$, then $\Prob_{P_0}\{\chat\le c'\}\ge1/2$ implies
\[
B\ \ge\ 2^{-(2d+4)}c_{\alpha,\omega}\log\frac1{4\beta}\Bigl(\frac{H'}{8a}\Bigr)^{d/2}\frac{g^{-2}}{V^\circ_{d,\lambda}} .
\]
If $\Delta\le a\|x-x^\ast\|_2^2$ there and $\Prob_\nu\{c^\ast<T\le c'\}\le f_{\max}\eta$, one can take $g=f_{\max}\eta$ when $f_{\max}\eta\le h_\star/4$ and $\sqrt{f_{\max}\eta/a}\le1/2$.
\end{corollary}

\begin{proof}[Proof of \cref{thm:QLB}]
Fix $\zeta\in(0,h_\star)$ and $D:=\{x:\psi(x)+\zeta<h_\star\}$. For $x\in D$ let $h_x:=\psi(x)+\zeta$, $\rho_x:=\sqrt{8h_x/H'}<1$, $\Upsilon_x(\nu):=h_x\chi((\nu-x)/\rho_x)$ and $B_x:=\{\|\nu-x\|_2<\rho_x\}$. Then $\|\nabla\Upsilon_x\|_2\le c_1\sqrt{h_xH'/8}$ and $\nabla\Upsilon_x$ is $8h_x/\rho_x^2=H'$-Lipschitz.

\emph{Step 1 (the gap on the support).} For $\nu\in\bar B_x$, $\sqrt{\psi(\nu)}\le\sqrt{\psi(x)}+\lambda\sqrt{H'/8}\,\rho_x\le(1+\lambda)\sqrt{h_x}$, so $\psi(\nu)<4h_\star$ and, by admissibility, $\Delta_\eta(\nu)\le\psi(\nu)<4h_\star\le\omega\alpha$, that is $S_\nu(c')>\alpha(1-\omega)>\alpha'$. Also $F_\nu(c')\ge F_\nu(c^\ast)\ge1-\alpha\ge\frac12$ by \cref{lem:t0}(iii), because $t_0(\nu)\le c^\ast<\infty$ (\cref{lem:B0}), so $\Upsilon_x\le h_x<\omega\alpha/4<F_\nu(c')$.

\emph{Step 2 (binary reweighting and membership).} Define $P^{(x)}$ on the null slice by the density ratio $r_\nu(T):=(1-\Upsilon_x(\nu)/F_\nu(c'))\ind\{T\le c'\}+(1+\Upsilon_x(\nu)/S_\nu(c'))\ind\{T>c'\}$, as in Step~1 of \cref{app:lb}, where it is also checked that $t\mapsto P^{(x)}_\nu(T\le t)$ is a distribution function. Then $P^{(x)}_\nu(T<t)=\varphi_t(\nu)-\Upsilon_x(\nu)R_\nu(t)$, with $R_\nu(t):=\Fm_\nu(t)/F_\nu(c')$ for $t\le c'$ and $R_\nu(t):=(1-\varphi_t(\nu))/S_\nu(c')$ for $t>c'$, and $0\le R\le1$. For $t\ge\underline t$, $\varphi_t$ and $F_\cdot(c')$ have gradients bounded by $\sqrt dL_0$ in $\|\cdot\|_2$ and $H_0$-Lipschitz (\cref{lem:F1}). Write $R=uv$ with $u$ the numerator and $v$ the reciprocal of the denominator. In both cases $u$ is at most the denominator, and the denominator is at least $\alpha'$ on $\bar B_x\cap\Nset$ (Step~1; for $t\le c'$ it is at least $\frac12\ge\alpha'$). The product rule then gives, on the compact convex set $\bar B_x\cap\Nset$,
\[
\|\nabla R\|_2\le2\sqrt dL_0/\alpha',\qquad\mathrm{Lip}(\nabla R)\le\mathcal C_2 :
\]
for $t>c'$, $\|\nabla u\|_2\le\sqrt dL_0$, $\mathrm{Lip}(\nabla u)\le H_0$, $\|\nabla v\|_2\le\sqrt dL_0/\alpha'^2$, $\mathrm{Lip}(\nabla v)\le H_0/\alpha'^2+2dL_0^2/\alpha'^3$, $\|u\nabla v\|_2\le\sqrt dL_0/\alpha'$, $\mathrm{Lip}(v\nabla u)\le H_0/\alpha'+dL_0^2/\alpha'^2$ and $\mathrm{Lip}(u\nabla v)\le H_0/\alpha'^2+3dL_0^2/\alpha'^3$; for $t\le c'$ the same bounds hold. Hence, for $t\ge\underline t$:
\begin{itemize}
\item $|\partial_iP^{(x)}_\nu(T<t)|\le L_0+c_1\sqrt{h_xH'/8}+h_x2\sqrt dL_0/\alpha'\le L$ by (h-i);
\item on $\bar B_x\cap\Nset$, $\nabla(\Upsilon R)=R\nabla\Upsilon+\Upsilon\nabla R$ has Lipschitz constant at most $H'+\mathcal C_1\sqrt{h_xH'}+\mathcal C_2h_x$, the cross terms $2\|\nabla R\|_2\|\nabla\Upsilon\|_2$ giving $\mathcal C_1\sqrt{h_xH'}$; for $a\in\bar B_x\cap\Nset$ and $b$ outside the support, $\Upsilon(b)=0$ and $\nabla\Upsilon(b)=0$, so $\|\nabla(\Upsilon R)(a)-\nabla(\Upsilon R)(b)\|_2\le R(a)\|\nabla\Upsilon(a)-\nabla\Upsilon(b)\|_2+|\Upsilon(a)-\Upsilon(b)|\|\nabla R(a)\|_2$, which is at most $(H'+\mathcal C_1\sqrt{h_xH'}/2)\|a-b\|_2$, using the global Lipschitz constant $c_1\sqrt{h_xH'/8}$ of $\Upsilon$;
\item so the gradient of $\nu\mapsto P^{(x)}_\nu(T<t)$ is continuous and $(H_0+H'+\mathcal C_1\sqrt{h_xH'}+\mathcal C_2h_x)$-Lipschitz, at most $H$ by (h-ii).
\end{itemize}
(P0$'$) holds because $c^{\ast(x)}>c'\ge c^\ast\ge\underline t$ by Step~3. So $P^{(x)}\in\Pcl(L,H;\underline t)$.

\emph{Step 3 (conflict).} $\psi(x)<h_\star$, so $\psi(x)\ge\Delta_\eta(x)$ and $S^{(x)}_x(c')=S_x(c')+h_x\ge\alpha+\zeta$: $P^{(x)}$ is violated on $E:=\{\chat\le c'\}$, and honesty gives $\Prob_{P^{(x)}}(E)\le\beta$.

\emph{Step 4 (transportation).} One call in $B_x$ has relative entropy $\mathrm{kl}(p,p+\Upsilon_x(\nu))$ with $p:=S_\nu(c')\in(\alpha',\alpha]$; $q:=p+\Upsilon_x\in(\alpha',\alpha+\omega\alpha/4]$, and $q(1-q)\ge2c_{\alpha,\omega}$ at both ends, so the relative entropy is at most $h_x^2/(2c_{\alpha,\omega})$. As in Step~3 of \cref{app:lb}, $\E_{P_0}N(B_x)\,h_x^2\ge c_{\alpha,\omega}\log(1/(4\beta))$.

\emph{Step 5 (double counting).} $x\mapsto \rho_x$ is $\lambda$-Lipschitz, because $|\sqrt{a+\zeta}-\sqrt{b+\zeta}|\le|\sqrt a-\sqrt b|$, and $D\subset D_\rho$. By \cref{lem:K2}, $\int_Dw(x)\E_{P_0}N(B_x)\,dx\le V^\circ_{d,\lambda}B$, and $w(x)\ge1/\mathrm{vol}(B_x)=(H'/(8h_x))^{d/2}/v_d$. So $V^\circ_{d,\lambda}B\ge c_{\alpha,\omega}\log(1/(4\beta))(H'/8)^{d/2}v_d^{-1}\int_Dh_x^{-(d+4)/2}$; let $\zeta\downarrow0$ and use monotone convergence. \qed
\end{proof}

\begin{proof}[Proof of \cref{cor:QLBcases}]
(a) $\sqrt{\Delta_\eta}$ is $\sqrt{H_1/2}=\lambda\sqrt{H'/8}$-Lipschitz. (b) $\sqrt{\psi_\lambda}$ is a supremum of $\lambda\sqrt{H'/8}$-Lipschitz functions, finite and at least $\sqrt{\Delta_\eta}$ (take $y=x$); under (SR) with $\sqrt{H_1/2}\le\lambda\sqrt{H'/8}$, $\sqrt{\Delta_\eta}$ itself is such a function and is the smallest majorant. (c) $\psi(x):=(\sqrt g+\sqrt a\|x-x^\ast\|_2)^2$ has $\sqrt\psi$ $\sqrt a=\lambda\sqrt{H'/8}$-Lipschitz, $\{\psi<4h_\star\}$ lies in the ball of radius $2\sqrt{h_\star/a}$, and $\psi\ge g+a\|x-x^\ast\|_2^2\ge\Delta_\eta$ there. With $s:=\sqrt{g/a}\le\frac12$, $\psi\le4g\le h_\star$ on $\{\|x-x^\ast\|_2\le s\}$, with $\psi=h_\star$ at most on the null set $\{\|x-x^\ast\|_2=s\}$; the intersection of this ball with the orthant pointing away from the nearer face in each coordinate lies in $\Nset$ and has volume $2^{-d}v_ds^d$. So the integral is at least $2^{-d}v_ds^d(4g)^{-(d+4)/2}=v_d2^{-(2d+4)}a^{-d/2}g^{-2}$. Finally $\Delta_\eta=\Delta+\Prob\{c^\ast<T\le c'\}$. \qed
\end{proof}

\subsection{Honesty of \texorpdfstring{$\mathcal A^H$}{the curvature tree}}

\begin{proof}[Proof of \cref{thm:Hprice}(a)]
By (P0$'$), (P1) and \cref{lem:B0}, whose proof uses only the continuity of $\varphi_c$, $\varphi:=\varphi_{c^\ast}$ attains its minimum at some $\nu^\circ$ with $\varphi(\nu^\circ)\le1-\alpha$. For $i\notin I(\nu^\circ)$, with $I(\nu)$ as before \cref{thm:B1}, $\partial_i\varphi(\nu^\circ)=0$. For $h\ge h_0$ let $v_h$ be the depth-$h$ cell that contains $\nu^\circ$; the cells of one depth partition $\Nset$ and are nested, so this path is determined by the geometry. If $\nu^\circ_i=0$, the $i$-th interval of $v_h$ is the first one and $e(v_h)_i=0$; similarly if $\nu^\circ_i=1$. Hence $\nabla\varphi(\nu^\circ)^\top(e(v_h)-\nu^\circ)=0$, and $|e(v_h)_i-\nu^\circ_i|\le2r_h$ for every $i$, so the descent lemma along the segment in the convex set $\Nset$ gives
\[
\varphi(e(v_h))\le\varphi(\nu^\circ)+\frac H2\|e(v_h)-\nu^\circ\|_2^2\le1-\alpha+2dHr_h^2=\hat p_h .
\]
Under the coupling of \cref{app:ac1}, $E_v:=\{U_v<c^\ast\}$ has $\Prob(E_{v_h})\le\Prob\{\Bin(n_h,\hat p_h)\ge m_h\}\le\beta_h$ (empty if $m_h=n_h+1$). At every time the active cell containing $\nu^\circ$ is some $v_h$, so $\{\chat^H<c^\ast\}=\bigcup_t\{M_t<c^\ast\}\subset\bigcup_{h\ge h_0}E_{v_h}$, of probability at most $\sum_h\beta_h=\beta$; and $\{\Smax(\chat^H)>\alpha\}=\{\chat^H<c^\ast\}$ by \cref{lem:pac}. \qed
\end{proof}

No attainment of $c^\ast$ and no Lipschitz bound are used. With centre points instead of $e(v)$, the first-order term at a boundary minimizer would be of order $Lr_h$; \cref{thm:B1} handles it with thin boundary cells, here the choice of the simulation point removes it.

\subsection{The upper bound}\label{app:curv-ub}

Let $C_2$, $\chi_a$ and $\ell_\beta$ be those of \cref{sec:adaptive}, let $a_H\ge1$ be the smallest number with $\chi_{a_H}\ge1+(d+10)\log2/\ell_\beta$, $\vartheta_H:=\max\{(1+a_H)C_2,4H_1/H\}$, $h^H_\eta:=\min\{h\ge h_0:\vartheta_Hb_h\le g_\eta\}$, $\bar\ell^H_\eta:=\log(1/\beta)+2\log(h^H_\eta-h_0+1)+1$, $\mathcal N_H:=\{v:h_0\le h(v)<h^H_\eta,\ \Delta_\eta(e(v))<\vartheta_Hb_{h(v)}\}$, $M^H_{\det}:=2^{dh_0}n_{h_0}+\sum_{v\in\mathcal N_H}2^dn_{h(v)+1}$ and
\[
C^H_d:=\frac{384}{31}(2d)^{(d+4)/2}d^{-2}\Bigl(\sqrt{\vartheta_H}+\sqrt{H_1/H}\Bigr)^{d+4} .
\]
Since $b_{h_0}<\alpha$ and $b_h=b_{h_0}4^{-(h-h_0)}$, $h^H_\eta-h_0+1\le\log_4(\vartheta_H\alpha/g_\eta)_++2$, which gives the bound on $\bar\ell^H_\eta$ in \cref{thm:Hprice}(b).

\begin{theorem}[Upper bound for $\mathcal A^H$]\label{thm:QUB}
Let $P\in\Pcl(\infty,H;\underline t)$ satisfy (SR), $\alpha\le1/2$, $c_n\ge1/2$, $\beta\le1/4$, $\eta\ge0$ and $g_\eta>0$. Then $M^H_{\det}\le C^H_dc_n\alpha(1-\alpha)\bar\ell^H_\eta H^{d/2}J^H_\eta+2^{dh_0}n_{h_0}$, and for every $B>M^H_{\det}$, $\Prob\{\chat^H>c'\}\le0.0174\beta M^H_{\det}/(B-M^H_{\det})$. In particular \cref{thm:Hprice}(b) holds with $B^H_{\mathrm{UB}}(\eta):=2[C^H_dc_n\alpha(1-\alpha)\bar\ell^H_\eta H^{d/2}J^H_\eta+2^{dh_0}n_{h_0}]$.
\end{theorem}

\begin{proof}
\emph{Ranks.} \Cref{lem:R} holds with $Lr_h$ replaced by $b_h$ in (a)--(c), with the same proofs, since $b_h\le b_{h_0}<\alpha$; in (c), $x_h:=c_n2\alpha(1-\alpha)\ell_h/b_h^2\ge\ell_h\ge1.88$ and $x_{h+1}\ge16x_h$ give $n_{h+1}/n_h\ge10.4$. In (d), $\ell_{k+1}/\ell_k\le1.7359$ (proof of \cref{lem:R}(d)) and $x_{k+1}\le27.8x_k$, so $n_{k+1}\le29n_k$.

\emph{Steps 1--2} are those of \cref{app:ub}: with passing defined by $U_v>c'$ and $\mathcal W$ as there, $\{\chat^H>c'\}\subset\{\mathrm{cost}(\mathcal W)>B\}$.

\emph{Far cells rarely pass.} A cell $v\notin\mathcal N_H$ of depth $h$ has $\Delta_\eta(e(v))\ge\vartheta_Hb_h$ (for $h\ge h^H_\eta$ because $g_\eta\ge\vartheta_Hb_{h^H_\eta}$), so $F_{e(v)}(c')-m_h/n_h\ge(\vartheta_H-C_2)b_h\ge a_HC_2b_h$ and $\Prob\{U_v>c'\}\le\beta_h^{\chi_{a_H}}\le\beta_h2^{-(d+10)}\le q:=0.61\beta2^{-(d+10)}$.

\emph{Far subtrees.} Let $v$ be far of depth $h<h^H_\eta$. Both $e(v)$ and the point of a child lie in the closure of $v$, of diameter $2\sqrt dr_h$, so by (SR)
\[
\sqrt{\Delta_\eta(e(\mathrm{child}))}\ge\sqrt{\vartheta_Hb_h}-\sqrt{H_1/2}\,2\sqrt dr_h=\bigl(\sqrt{2d\vartheta_HH}-\sqrt{2dH_1}\bigr)r_h\ge\tfrac12\sqrt{2d\vartheta_HH}\,r_h=\sqrt{\vartheta_Hb_{h+1}},
\]
because $\vartheta_H\ge4H_1/H$: children of far cells are far. The proof of \cref{lem:farII} holds verbatim with $8$ replaced by any $K$ with $n_{h+1}\le Kn_h$ and $x:=K2^dq$; it does not use that $\mathcal N_H$ is closed under parents. With $K=29$, $x=29\cdot0.61\beta/1024\le0.01728\beta\le0.0044$ and $x/(1-x)\le0.0174\beta$, so the expected cost of the far cells of $\mathcal W$ is at most $0.0174\beta M^H_{\det}$, and Markov's inequality gives the probability bound.

\emph{Layer sums.} Every point $y$ of a cell $v\in\mathcal N_H$ of depth $h$ is within $2\sqrt dr_h$ of $e(v)$, so by (SR) $\sqrt{\Delta_\eta(y)}<\sqrt{\vartheta_Hb_h}+\sqrt{2dH_1}r_h=\sqrt{2d}\,\kappa_Hr_h$, $\kappa_H:=\sqrt{\vartheta_HH}+\sqrt{H_1}$, that is $\Delta_\eta(y)<\sigma_h:=2d\kappa_H^2r_h^2$; hence $|\mathcal N_{H,h}|\le(2r_h)^{-d}\mathrm{vol}\{\Delta_\eta\le\sigma_h\}$. For $h+1\le h^H_\eta$, $b_{h+1}=b_h/4<\alpha/4$ gives $c_n\alpha(1-\alpha)\bar\ell^H_\eta/b_{h+1}^2\ge16c_n(1-\alpha)\bar\ell^H_\eta/\alpha\ge1$ and $\ell_{h+1}\le\bar\ell^H_\eta$, so $n_{h+1}\le3c_n\alpha(1-\alpha)\bar\ell^H_\eta/b_{h+1}^2=12c_n\alpha(1-\alpha)\bar\ell^H_\eta/(d^2H^2r_h^4)$, so
\[
|\mathcal N_{H,h}|2^dn_{h+1}\le12c_n\alpha(1-\alpha)\bar\ell^H_\eta d^{-2}H^{-2}(2d\kappa_H^2)^{(d+4)/2}\mathrm{vol}\{\Delta_\eta\le\sigma_h\}\sigma_h^{-(d+4)/2},
\]
with $H^{-2}\kappa_H^{d+4}=H^{d/2}(\sqrt{\vartheta_H}+\sqrt{H_1/H})^{d+4}$. Since $\sigma_h$ decreases by a factor $4$ per level, $\sum_h\ind\{\Delta_\eta(x)\le\sigma_h\}\sigma_h^{-(d+4)/2}\le\frac{32}{31}\Delta_\eta(x)^{-(d+4)/2}$; integrate over $x$.

\emph{Two-sided statement.} Part (a) gives $\Prob\{\chat^H<c^\ast\}\le\beta$, and $B\ge2M^H_{\det}$ gives $\Prob\{\chat^H>c'\}\le0.0174\beta$. \qed
\end{proof}

\paragraph{The first-depth term.} If $h_0\ge2$, depth $h_0-1$ is infeasible; were $b_{h_0-1}\le\alpha/2$, then $n_{h_0-1}\log(1/\hat p_{h_0-1})\ge4c_n(1-\alpha)\ell\ge\ell$ and it would be feasible. So $b_{h_0-1}>\alpha/2$, $2^{dh_0}<(4dH/\alpha)^{d/2}$ and $n_{h_0}\le1+128c_n(1-\alpha)\ell_{h_0}/\alpha$; since $J^H_\eta\ge\alpha^{-(d+4)/2}$, the term is absorbed in the first one at the cost of a factor depending only on $d$. If $h_0=1$, which happens when $H$ is small compared with $\alpha$, the term $2^dn_1\approx2^d128c_n\alpha(1-\alpha)\ell/(dH)^2$ can exceed the main term by a factor of order $(\alpha/H)^{(d+4)/2}$; it does not depend on $\eta$.

\subsection{Rates, and non-adaptive designs}\label{app:curv-rates}

\begin{proof}[Proof of \cref{cor:Hrates}]
(i) If $\Prob_\nu\{c^\ast<T\le c'\}\ge f_{\min}\eta$ for every $\nu$ and $\Delta(x)\ge a'\|x-x^\ast\|_2^2$, then $J^H_\eta\le a'^{-d/2}(f_{\min}\eta)^{-2}\int_{\R^d}(1+\|w\|_2^2)^{-(d+4)/2}dw$, and \cref{thm:Hprice}(b) gives the upper bound. The lower bound is \cref{cor:QLBcases}(c). (ii) is \cref{prop:QNA} below. \qed
\end{proof}

\begin{proposition}[Non-adaptive designs under a declared curvature]\label{prop:QNA}
On the family $P^{(u)}$ of \cref{sec:na}, which lies in $\Pcl(L_0,H_0;-\infty)$ with $L_0:=2b\varphi(0)$ and $H_0:=2b\varphi(0)+4b^2d\varphi(1)$, let $L>L_0$, $H>H_0$, $H'\in(0,H-H_0)$, $\omega\in(0,1/4]$, $h_\star$ as above, and let $\eta>0$ and $h$ satisfy
\[
(1+\omega/4)\varphi(0)\eta<h\le\min\{h_\star,\ \omega\alpha H'/(8b\varphi(z)),\ H'/32\},\qquad z:=z_{1-\alpha}.
\]
Let $w:=\sqrt{8h/H'}$, $m:=\lfloor1/(2w)\rfloor$, $u_j:=2w(j+\frac12\mathbf1)$ for $j\in\{0,\dots,m-1\}^d$ and $M:=m^d\ge(H'/(128h))^{d/2}$. If a non-adaptive procedure is honest over $\Pcl(L,H;\underline t)$ with $\underline t\le z$ and $B<Mc_{\alpha,\omega}\log(1/(4\beta))h^{-2}$, then $\Prob_{P^{(u_j)}}\{\chat\le c^\ast+\eta\}<1/2$ for some $j$.
\end{proposition}

\begin{proof}
$\partial_i\varphi_t=\varphi(t+b\|\nu-u\|_2^2)2b(\nu_i-u_i)$ and the Hessian is $2b\varphi(\cdot)I+4b^2\varphi'(\cdot)(\nu-u)(\nu-u)^\top$, so $P^{(u)}\in\Pcl(L_0,H_0;-\infty)$ since $\sup|\varphi'|=\varphi(1)$, and $c^\ast=z$ is attained at $u$. Let $P^{(j)}$ be the binary reweighting of $P^{(u_j)}$ at the split point $c^\ast$ with $\Upsilon_j:=h\chi((\nu-u_j)/w)$. On $B(u_j,w)$, $\Delta^{(u_j)}\le b\varphi(z)\|\nu-u_j\|_2^2\le b\varphi(z)8h/H'\le\omega\alpha$, so $S_\nu(c^\ast)>\alpha'$, and Step~2 of the proof of \cref{thm:QLB}, with $c^\ast$ in place of $c'$, gives $P^{(j)}\in\Pcl(L,H;\underline t)$. At $u_j$, $S^{(j)}_{u_j}(c^\ast+\eta)\ge(\alpha-\varphi(0)\eta)(1+h/\alpha)\ge\alpha+h-(1+\omega/4)\varphi(0)\eta>\alpha$, so honesty gives $\Prob_{P^{(j)}}(E)\le\beta$ for $E:=\{\chat\le c^\ast+\eta\}$. If $\Prob_{P^{(u_j)}}(E)\ge1/2$ for every $j$, Step~4 gives $\E_{P^{(u_j)}}N(B(u_j,w))\ge c_{\alpha,\omega}\log(1/(4\beta))h^{-2}$, the expectation under the base model; for a non-adaptive procedure it does not depend on $j$, and the balls are disjoint, so summing gives $B\ge Mc_{\alpha,\omega}\log(1/(4\beta))h^{-2}$, a contradiction. Finally $h\le H'/32$ means $w\le\frac12$, so $m\ge1/(4w)$. \qed
\end{proof}

Taking $h:=2(1+\omega/4)\varphi(0)\eta$, which satisfies the conditions of \cref{prop:QNA} once $\eta$ is small, and using $M\ge(H'/(128h))^{d/2}$, a non-adaptive procedure that is honest over $\Pcl(L,H;\underline t)$ and reaches accuracy $\eta$ with probability one half at every $u_j$ needs $B\ge c_{\alpha,\omega}\log(1/(4\beta))(H'/128)^{d/2}h^{-(d+4)/2}$; so it cannot achieve $\eta\le c(H'^{d/2}\log(1/(4\beta))/B)^{2/(d+4)}$, with $c$ depending only on $d$, $\alpha$, $\omega$ and $\varphi(0)$, once $B$ is so large that this accuracy is small enough. This is the lower half of \cref{cor:Hrates}(ii).

On the same family, (SR) holds with $H_1=2b\varphi(z)$: with $x:=z+\eta+b\|\nu-u\|_2^2$, $\nabla\Delta_\eta=2b\varphi(x)(\nu-u)$ and $\Delta_\eta\ge\varphi(x)(\eta+b\|\nu-u\|_2^2)$, so $\|\nabla\Delta_\eta\|_2^2\le4b\varphi(z)\Delta_\eta$; for $\eta\le1$, $J^H_\eta\le\varphi(z+1+bd)^{-(d+4)/2}b^{-d/2}\eta^{-2}\int_{\R^d}(1+\|w\|_2^2)^{-(d+4)/2}dw$ uniformly in $u$; $g_\eta=\Phi(z+\eta)-\Phi(z)\ge\varphi(z+1)\eta$, attained at $\nu=u$, does not depend on $u$, and neither does the bound on $\bar\ell^H_\eta$; and $H_1=2b\varphi(z)\le H_0\le H$, so $H_1/H\le1$ in $C^H_d$. So \cref{thm:QUB} gives $\mathcal A^H$ the accuracy $(\bar\ell^H_\eta/B)^{1/2}$ up to constants, uniformly in $u$, for $H\ge H_0$.

\subsection{One dimension}\label{app:curv-d1}

Throughout, $d=1$, $f:=\Delta_\eta$, $c':=c^\ast+\eta$, and $C_2$, $\chi_a$, $\ell_\beta$ and $a_H$ are as in \cref{app:curv-ub}. Cells of depth $h\ge1$ have length $2r_h\le\frac12$, so each touches at most one end of $[0,1]$. Let
\[
\vartheta_1:=\max\{(1+a_H)C_2,6\},\qquad K_1:=\tfrac83\vartheta_1+2,\qquad C^\partial:=\max\{\tfrac{384}{31}K_1^{5/2},103\vartheta_1^2\},
\]
$h^\partial_\eta:=\min\{h\ge h_0:\vartheta_1b_h\le g_\eta\}$,
$\mathcal N_\partial:=\{v:h_0\le h(v)<h^\partial_\eta,\ f(e(v))<\vartheta_1b_{h(v)}\}$ and $M^\partial_{\det}:=2^{h_0}n_{h_0}+\sum_{v\in\mathcal N_\partial}2n_{h(v)+1}$. As in \cref{app:curv-ub}, $h^\partial_\eta-h_0+1\le\log_4(\vartheta_1\alpha/g_\eta)_++2$, which gives the bound on $\bar\ell^\partial_\eta$ in \cref{thm:Hd1}(a).

\begin{lemma}[One-sided descent]\label{lem:glaeser1}
Let $f\ge0$ be $C^1$ on $[0,1]$ with $H$-Lipschitz derivative. Then $f'(x)\le f(x)/t+Ht/2$ for $t\in(0,x]$, and $-f'(x)\le f(x)/t+Ht/2$ for $t\in(0,1-x]$. In particular, if $x\in(0,1)$ and $\sqrt{2f(x)/H}\le\min(x,1-x)$, then $|f'(x)|\le\sqrt{2Hf(x)}$.
\end{lemma}

\begin{proof}
$0\le f(x-t)\le f(x)-tf'(x)+Ht^2/2$, and similarly with $f(x+t)$. For the last statement take $t=\sqrt{2f(x)/H}$ if $f(x)>0$; if $f(x)=0$, $x$ is an interior minimum and $f'(x)=0$. At an end the last statement fails: $f(x)=x$ has $f(0)=0$ and $f'(0)=1$. \qed
\end{proof}

\begin{proof}[Proof of \cref{thm:Hd1}(a)]
We follow the proof of \cref{thm:QUB}. The ranks, Steps~1--2 of \cref{app:ub} and the bound $\Prob\{U_v>c'\}\le q:=0.61\beta2^{-11}$ for cells $v\notin\mathcal N_\partial$, which uses only $f(e(v))\ge\vartheta_1b_{h(v)}\ge(1+a_H)C_2b_{h(v)}$ (for $h(v)\ge h^\partial_\eta$ because $f\ge g_\eta$), do not use (SR). (SR) entered in two places; we replace both.

\emph{Children of far cells are far.} Let $v\notin\mathcal N_\partial$ have depth $h<h^\partial_\eta$, so $f(e(v))\ge2\vartheta_1Hr_h^2$; we show $f(e(w))\ge\vartheta_1b_{h+1}=\vartheta_1Hr_h^2/2$ for its children $w$. If $v=[0,2r_h)$, one child has $e(w)=0$, and the other has $e(w)=1.5r_h$. If $f'(0)\ge0$, then $f(1.5r_h)\ge f(0)-1.125Hr_h^2$; if $f'(0)<0$, \cref{lem:glaeser1} with $t=4r_h\le1$ gives $-f'(0)\le f(0)/(4r_h)+2Hr_h$, so $f(1.5r_h)\ge\frac58f(0)-4.125Hr_h^2$. Both are at least $\vartheta_1Hr_h^2/2$ because $\vartheta_1\ge6$. The cell that touches $1$ is symmetric. An interior cell has centre $c$ with $c,1-c\ge3r_h$; with $f(c)=uHr_h^2$, $u\ge2\vartheta_1$, \cref{lem:glaeser1} with $t=3r_h$ gives $|f'(c)|\le(u/3+3/2)Hr_h$, so $f(c\pm r_h/2)\ge((5/6)u-7/8)Hr_h^2\ge\vartheta_1Hr_h^2/2$. Cells of depth at least $h^\partial_\eta$ are outside $\mathcal N_\partial$ by definition, so no child of a cell outside $\mathcal N_\partial$ is in $\mathcal N_\partial$, as \cref{lem:farII} requires.

\emph{Layer sums.} An interior cell $v\in\mathcal N_\partial$ of depth $h$ has centre $c$ with $f(c)<2\vartheta_1Hr_h^2$. \Cref{lem:glaeser1} with $t=\min\{3r_h,\sqrt{2f(c)/H}\}$ gives $|f'(c)|\le\max\{2\sqrt{\vartheta_1},\frac23\vartheta_1+\frac32\}Hr_h=(\frac23\vartheta_1+\frac32)Hr_h$, so $f<\sigma_h:=K_1Hr_h^2$ on the closed cell, and the interior cells of $\mathcal N_\partial$ of depth $h$ are at most $\mathrm{vol}\{f\le\sigma_h\}/(2r_h)$. With $n_{h+1}\le3c_n\alpha(1-\alpha)\bar\ell^\partial_\eta/b_{h+1}^2$ for $h+1\le h^\partial_\eta$, as in the proof of \cref{thm:QUB}, and $\sum_h\ind\{f(x)\le\sigma_h\}\sigma_h^{-5/2}\le\frac{32}{31}f(x)^{-5/2}$, these cells cost at most $\frac{384}{31}K_1^{5/2}c_n\alpha(1-\alpha)\bar\ell^\partial_\eta H^{1/2}\int_0^1f^{-5/2}$. At each depth at most one cell of $\mathcal N_\partial$ touches $0$, namely $[0,2r_h)$ when $f(0)<\vartheta_1b_h$; since $n_{h+1}\le48c_n\alpha(1-\alpha)\bar\ell^\partial_\eta/b_h^2$ and $b_h$ decreases by a factor $4$ per depth, these cells cost at most $102.4\,\vartheta_1^2c_n\alpha(1-\alpha)\bar\ell^\partial_\eta f(0)^{-2}$, and similarly at $1$; note $f(0),f(1)\ge g_\eta>0$.

\emph{Conclusion.} \Cref{lem:farII} with $K=29$ gives an expected cost of the far cells of at most $0.0174\beta M^\partial_{\det}$, so $\Prob\{\chat^H>c'\}\le0.0174\beta M^\partial_{\det}/(B-M^\partial_{\det})$, and $M^\partial_{\det}\le C^\partial c_n\alpha(1-\alpha)\bar\ell^\partial_\eta J^\partial_\eta+2^{h_0}n_{h_0}$. Part (a) of \cref{thm:Hprice} gives $\Prob\{\chat^H<c^\ast\}\le\beta$. \qed
\end{proof}

\emph{Under (SR).} With $s_1:=\sqrt{H_1/2}$ and $u:=s_1/\sqrt{f(0)}$, $\sqrt f$ is $s_1$-Lipschitz, so $\int_0^1f^{-5/2}\ge\int_0^1(\sqrt{f(0)}+s_1x)^{-5}dx=(4s_1)^{-1}f(0)^{-2}[1-(1+u)^{-4}]$; the bracket is at least $15/16$ if $u\ge1$ and at least $u/8$ if $u<1$, and $f\le\alpha$, which gives the bound on the vertex terms stated after \cref{thm:Hd1}.

\begin{lemma}[A one-dimensional decomposition]\label{lem:decomp1}
Let $f\ge0$ be $C^1$ on $[0,1]$ with $H_0$-Lipschitz derivative, $H_0>0$, $s_0:=\sqrt{H_0/2}$, and $\sqrt{\psi(x)}:=\sup_y[\sqrt{f(y)}-s_0|x-y|]$. Let $Z_0:=\{x\in(0,\frac12]:f(x)>H_0x^2/2\}$, $Z_1:=\{x\in[\frac12,1):f(x)>H_0(1-x)^2/2\}$ and $G:=(0,1)\setminus(Z_0\cup Z_1)$. Then either $Z_0=(0,z_0)$ and $Z_1=(1-z_1,1)$ for some $z_0,z_1\in[0,\frac12]$ (an interval with equal ends being empty), or $G=\emptyset$; $\psi=f$ on $\bar G$; and for $h\le H_0/50$, with $0^{-2}:=\infty$,
\[
\int_{\{f<h\}}f^{-5/2}\le\int_{\{\psi<h\}}\psi^{-5/2}+48H_0^{-1/2}\sum_{v\in\{0,1\}:\,f(v)\le H_0/2}f(v)^{-2}.
\]
\end{lemma}

\begin{proof}
On $G$, $|f'|\le\sqrt{2H_0f}$ by \cref{lem:glaeser1}. If $x\in(0,\frac12]\setminus Z_0$ and $y\in[x,\frac12]$, then $|f'(x)|\le H_0x$ and $f(y)\le f(x)+H_0x(y-x)+H_0(y-x)^2/2\le H_0y^2/2$, so $y\notin Z_0$; hence $(0,\frac12]\setminus Z_0$, which is closed in $(0,\frac12]$, is empty or of the form $[z_0,\frac12]$, and similarly at $1$; and $\frac12\in Z_0$ if and only if $\frac12\in Z_1$. If $z_0>0$, then $f(z_0)\le H_0z_0^2/2$, while $f>H_0x^2/2$ on $(0,z_0)$, so $f(z_0)=H_0z_0^2/2$ by continuity, and $z_0\in G$. On $G$, $|(\sqrt{f+\epsilon})'|\le\sqrt{2H_0(f+\epsilon)}/(2\sqrt{f+\epsilon})=s_0$ for $\epsilon>0$, so $\sqrt f$ is $s_0$-Lipschitz on $\bar G$. For $x\in\bar G$ and $y<z_0$, $|f'(z_0)|\le H_0z_0$ gives $f(y)\le\frac{H_0}2(2z_0-y)^2$, so $\sqrt{f(y)}\le s_0(2z_0-y)\le\sqrt{f(z_0)}-s_0(x-z_0)+s_0(x-y)\le\sqrt{f(x)}+s_0(x-y)$; with the mirror argument at $1$, $\psi=f$ on $\bar G$, so $\bar G\cap\{f<h\}\subset\{\psi<h\}$. If $0<f(0)\le H_0/2$, \cref{lem:glaeser1} with $t=\sqrt{2f(0)/H_0}$ gives $-f'(0)\le\sqrt{2H_0f(0)}$, so $f\ge\kappa f(0)$ on $[0,x_1]$, $x_1:=0.45\sqrt{f(0)/H_0}$, $\kappa:=1-0.45\sqrt2-0.45^2/2$, while $f>H_0x^2/2$ on $Z_0$; so $\int_{Z_0}f^{-5/2}\le(0.45\kappa^{-5/2}+2^{5/2}/(4\cdot0.45^4))H_0^{-1/2}f(0)^{-2}\le48H_0^{-1/2}f(0)^{-2}$. If $f(0)>H_0/2$, then $-f'(0)<f(0)+H_0/2<2f(0)$ by \cref{lem:glaeser1} with $t=1$, so $f>f(0)(1-2x-x^2)>0.28H_0>h$ on $[0,0.2)$, while $f>H_0x^2/2\ge0.02H_0\ge h$ on $Z_0\cap[0.2,\frac12]$; so $Z_0\cap\{f<h\}=\emptyset$. If $f(0)=0$ the bound is trivial. The same holds at $1$. \qed
\end{proof}

\begin{proof}[Proof of \cref{thm:Hd1}(b)]
\emph{One point.} Let $x\in[0,1]$ have $f(x)<h_\star$ and $f<4h_\star$ within distance $(8f(x)/H')^{1/2}$ of $x$. Steps~1--4 of the proof of \cref{thm:QLB}, applied to this single $x$, with $\zeta>0$ so small that both conditions hold with $f(x)+\zeta$, and without the covering lemma, give $B\ge\E_{P_0}N(B_x)\ge c_{\alpha,\omega}\log(1/(4\beta))(f(x)+\zeta)^{-2}$; at an end the bump is cut in half, which these steps allow. Let $\zeta\downarrow0$. This needs only $H>H_0$ and $H'\in(0,H-H_0)$.

\emph{The integral.} With $\lambda:=2\sqrt{H_0/H'}<1$, the majorant $\psi_\lambda$ of \cref{cor:QLBcases}(b) has $\sqrt{\psi_\lambda}$ $\sqrt{H_0/2}$-Lipschitz, and \cref{thm:QLB}, with $v_1=2$ and $V^\circ_{1,\lambda}=2(1+\lambda)/(1-\lambda)$, gives
\[
B\ge c_{\alpha,\omega}\log(1/(4\beta))\,(H'/8)^{1/2}(2V^\circ_{1,\lambda})^{-1}\int_{\{\psi_\lambda<h_\star\}}\psi_\lambda^{-5/2}.
\]

\emph{Combination.} Let $h_L$ be the largest $h$ with $h+L_0(8h/H')^{1/2}\le3h_\star$, $h_1:=\min\{h_\star,H_0/50,h_L\}$, and
\[
R^\partial:=H^{1/2}h_1^{-5/2}+\bigl(2+96(H/H_0)^{1/2}\bigr)h_1^{-2},
\]
and $C_\natural:=\max\{2V^\circ_{1,\lambda}(8H/H')^{1/2},\,1+48(H/H_0)^{1/2}\}$.
By \cref{lem:decomp1} with $h=h_1$, the function $\psi$ there being $\psi_\lambda$, $J^\partial_\eta\le H^{1/2}\int_{\{\psi_\lambda<h_\star\}}\psi_\lambda^{-5/2}+(1+48(H/H_0)^{1/2})\sum_{v:f(v)<h_1}f(v)^{-2}+R^\partial$. A vertex with $f(v)<h_1$ satisfies the conditions of the one-point bound, because $|f'|\le L_0$ (\cref{lem:F1}) and $h_1\le h_L$. The largest of the three lower bounds is at least their average, which gives (b) with $c^\partial:=c_{\alpha,\omega}/(3C_\natural)$. If moreover, as a condition on the instance, $\Delta_\eta(v)\le\delta_0:=h_1\bigl(4+192(H/H_0)^{1/2}+2(H/h_1)^{1/2}\bigr)^{-1/2}$ at a vertex $v$ (which holds for small $\eta$ when $\Delta(v)=0$ and $\Prob_v\{c^\ast<T\le c^\ast+\eta\}\to0$), then $J^\partial_\eta\ge\Delta_\eta(v)^{-2}\ge\delta_0^{-2}=2R^\partial$, so (b) gives $B\ge\frac12c^\partial\log(1/(4\beta))J^\partial_\eta$. \qed
\end{proof}

\begin{proof}[Proof of \cref{cor:Hd1}]
$f=\Delta+\Prob_\cdot\{c^\ast<T\le c'\}\ge g\nu+f_{\min}\eta$ on $[0,\delta_0]$; the two terms add, so $\int_0^{\delta_0}f^{-5/2}\le\int_0^\infty(g\nu+f_{\min}\eta)^{-5/2}d\nu=\frac23g^{-1}(f_{\min}\eta)^{-3/2}$, while $f\ge g\delta_0$ on $[\delta_0,1]$, $f(0)\ge f_{\min}\eta$ and $f(1)\ge g\delta_0$. This gives (i). For (ii), $f(0)\le f_{\max}\eta<h_\star$, and within distance $(8f(0)/H')^{1/2}\le(8f_{\max}\eta/H')^{1/2}$ of $0$, $f\le f_{\max}\eta+L_0(8f_{\max}\eta/H')^{1/2}<4h_\star$; the one-point bound in the proof of \cref{thm:Hd1}(b) at $x=0$ gives $B\ge c_{\alpha,\omega}\log(1/(4\beta))f(0)^{-2}$. Under a declared modulus, $\int_0^\infty(g\nu+a)^{-3}d\nu=a^{-2}/(2g)$ gives the bound on $L\int_0^1\Delta_\eta^{-3}$ stated after \cref{cor:Hd1}. \qed
\end{proof}

\section{Numerical evaluation of the limit quantities}\label{app:numerics}

All limit constants are computed from exact Gaussian simulation of the limit fields on a truncated lattice (Cholesky or eigen-decomposition of the exact covariance, or a white-noise decomposition of the windows on a face) or by numerical integration, with fixed seeds; code and outputs are in the code repository (see the code availability statement).

\paragraph{Lattice constants, $d=1$ (\cref{tab:kernels}).}
For the cubic, Epanechnikov and triangular profiles and $s\in\{0.025,0.05,0.1,0.25,0.5,1\}$, $U=0$, $|u|\le30$: the zero $\Lambda'^\ast_K$ of $\psi_K$ from $2\cdot10^5$ draws and $p_K$ from $10^6$ independent draws. At $s=0.1$ two independent computations (Cholesky and eigen-decomposition, different seeds) agree within Monte Carlo error ($\pm0.01$ for $\Lambda'^\ast$, standard error $0.0005$ for $p$). The cubic rows reproduce an earlier independent computation with Brownian increments. The truncation $|u|\le30$ biases $p$ upwards and $\Lambda'_\beta$ downwards, so the bandwidth limits for PAC validity in \cref{tab:kernels} are conservative. $p_K(\Lambda'^\ast_K)$ lies in $[0.502,0.514]$ in all cases.

\paragraph{Continuous index.}
On the finest lattice $s_0=1/160$, $|u|\le6$ ($1921$ points), with $2\cdot10^5$ draws and nested sublattices $s=s_0\{1,\dots,64\}$ sharing the draws, the lattice error $D_s$ is fitted by $cs^p$: $p=1.52$--$1.55$ for the Epanechnikov kernel, $1.53$--$1.56$ for the triangular kernel, consistent with \cref{thm:Uc}(iv), and $p\approx0.52$ for the cube. Extrapolation changes $\Lambda'^\ast$ by at most $0.0004$ for the smooth kernels, giving $\Lambda'^\ast_c\approx1.636$ (Epanechnikov) and $1.986$ (triangular), $c_{\mathrm{crit},c}\approx0.844$ and $0.848$, and at the oracle bandwidth a limit $\sqrt\kappa(\sup_\nu\E S_\nu(\chat)-\alpha)$ of $+0.059$ and $+0.058$ and a probability of violation of $0.615\pm0.001$ and $0.612\pm0.001$ on the finest lattice. For the cube the extrapolation is unreliable (it would give $c_{\mathrm{crit}}\approx1.09$); the finest lattice gives $c_{\mathrm{crit}}=1.08$, a lower bound for the continuous index because refining the lattice can only increase $\Lambda'^\ast$, and a probability of violation of $0.439$ at the oracle bandwidth, an upper bound for the continuous index. An independent computation with different code, on a lattice of spacing $1/80$ with $6\cdot10^5$ draws, gave $\Lambda'^\ast=1.646$ and $1.980$ and probabilities of violation $0.6125$ and $0.6120$.

\paragraph{Finite budgets.}
The finite-budget means of $\sqrt\kappa(\Smax(\chat)-\alpha)/\sa$ were compared with $-\psi_K(\Lambda')$ in the location family $T\mid\nu\sim N(-(\nu-\frac12)^2,1)$ with $s=0.25$: for a deterministic regular grid with sup-norm nearest neighbours ($B=2\cdot10^5$, $400$ replications, and $2\cdot10^6$, $150$ replications) $\chi^2=4.8$ on $10$ degrees of freedom, and for the Epanechnikov-weighted quantile on an i.i.d.\ design, in a confirmation with a new seed ($B=2\cdot10^5$, $1500$ replications), $\chi^2=1.2$ on $5$ degrees of freedom, while the same data give $\chi^2=150$ against the cubic limit; so the kernel dependence of the limit is visible at these budgets. These checks test means only, with a resolution of about $0.02$--$0.08$. For the one-dimensional boundary case ($T\mid\nu\sim N(-\nu,1)$, exact nearest-neighbour windows), the mean offset from the limit is $+0.048\pm0.004$ at $k\approx5.4\cdot10^3$ and $+0.013\pm0.004$ at $k\approx2.5\cdot10^4$, and a constant offset is rejected against offsets decaying in $k$; the order of decay is not identified.

\paragraph{Corner constants (\cref{thm:corner}).}
Sup norm, truncation $\|u\|_\infty\le R$, identical windows counted once (the covariance of distinct windows is positive definite but ill-conditioned), four independent batches per configuration. For $d=1$, $s=0.25$: $\Lambda^\ast_\angle=0.9588\pm0.0014$ ($U=0$) and $0.9814\pm0.0017$ ($U=0.5$), $p_\angle(\Lambda^\ast_\angle)=0.516$. For $d=2$, $\tilde g=(\frac12,\frac12)$: $\Lambda^\ast_\angle=1.8254\pm0.0013$, $2.1129\pm0.0013$ and $1.6967\pm0.0009$ for $(s,U)=(0.5,0)$, $(0.25,0)$ and $(0.5,(\frac12,\frac12))$, with $p_\angle(\Lambda^\ast_\angle)=0.5237$, $0.5220$ and $0.5253$ ($\pm0.0008$); for $\tilde g=(0.2,0.8)$, $s=0.5$, $\Lambda^\ast_\angle=2.1792\pm0.0012$ and $p_\angle=0.5244$. The ratio $\Lambda_{\angle,0.05}/\Lambda^\ast_\angle$ is $0.49$--$0.52$ for $d=2$; since $k\propto\Lambda^{2d/(d+2)}=\Lambda$ for $d=2$, PAC validity at $\beta=0.05$ needs about half of the neighbours at the marginal threshold. The oracle bandwidth of the corner cell, $\Lambda_{\mathrm{MSE}}=\sqrt{2d}$, is anti-conservative on average for $d=1$ and for $d=2$ with $s=0.5$, and conservative for $d=2$ with $s=0.25$. The bias constant $\inf_Ob_\angle$, computed on a lattice of spacing $0.01$, equals the closed form $\frac d2(\prod_i\tilde g_i)^{1/d}$ for $\tilde g=(\frac12,\frac12)$ and $\tilde g=(\frac13,\frac23)$ and exceeds it for $\tilde g=(0.2,0.8)$, where its exact value is $3\sqrt2/10$.

\paragraph{Face constants (\cref{thm:face}).}
The limit of \cref{thm:face}(ii) arises as $\varepsilon_B\to0$. For fixed $\varepsilon$ we computed the Gaussian model $M:=\max_u[Z(u)-\mathrm{drift}(u)]$, the marginal threshold where $\E M=0$, the probability $p^\ast:=\Prob\{M<0\}$ there, and the PAC threshold where $\Prob\{M<0\}=0.05$; the model omits the moderate-deviation and design errors. Here $\varepsilon$ stands for $\varepsilon_B$ times the curvature along the face. (a) Independent cells on $\mathbb Z^{d_F}$ along the face, with drift $a\,r_\ell+\varepsilon\|u\|_2^2$ and $21$ normal layers whose ratios $r_0=1$, $r_\ell=2\sqrt2\,\ell$ are those of the sup-norm windows of $d=2$, by numerical integration (lattice sums for $d_F=1$ and $\varepsilon\ge10^{-3}$, an integral along the face otherwise; at $\varepsilon=10^{-1},10^{-2},10^{-3}$ the two agree to six digits, and so does an independent quadrature of $\E M$): for $d_F=1$, $p^\ast$ increases from $0.528$ at $\varepsilon=1$ to $0.542$ at $10^{-3}$, $0.557$ at $10^{-8}$ and $0.566$ at $10^{-24}$, while the ratio of the marginal to the PAC threshold decreases from $5.3$ to $1.03$; for $d_F=2$ and $3$, $p^\ast=0.568$ and $0.569$ at $\varepsilon=10^{-24}$. (b) The correlated sup-norm windows of $d=2$ with $s=1$, $U=0$, generated exactly from a white-noise decomposition of the windows, with $5\cdot10^4$ to $4\cdot10^5$ draws in $10$ independent batches; the omitted normal layers contribute at most $1.2\cdot10^{-7}$ at the PAC threshold. For $\varepsilon=1,10^{-1},\dots,10^{-4}$, $p^\ast=0.525$, $0.523$, $0.532$, $0.538$, $0.545$ (standard errors $0.0003$--$0.0012$; an independent computation from the exact covariance differs by $0.0001$, $0.0012$ and $0.002$ at $\varepsilon=1$, $10^{-1}$, $10^{-2}$, up to about $2.5$ combined standard errors), and the ratio of the thresholds is $4.9$, $3.6$, $2.1$, $1.5$, $1.3$. In this model, with $\alpha=0.05$, $q\equiv1$ and $\bar g=A=1$ (at fixed $A/\bar g$ the budget scales like $\bar g^{-2}$), $\varepsilon=10^{-1}$ corresponds to $k\approx65$ and $B\approx1.2\cdot10^4$, and $\varepsilon=10^{-2}$ to $B\approx2.3\cdot10^9$. At $k=65$ the Gaussian approximation of a single window is poor: for a window with constant $F_\nu(c^\ast)$ and rank $\lceil(1-\alpha)k\rceil$, the exact binomial probability of exceeding $c^\ast$ at a standardized drift of three is $2.8$ times the Gaussian one, and still $1.18$ times at $k=4000$. These are statements about the Gaussian model, not finite-budget probabilities of violation.

\paragraph{Finite budgets on a face (exploratory).} A small simulation, not pre-specified, of $k$-nearest-neighbour calibration in an idealized model: $d=2$, $\Delta(\nu)=\alpha(1-\exp(-m(\nu)/\alpha))$ with $m(\nu)=0.5\,\nu_N+\frac12(\nu_T-\frac12)^2$, $\alpha=0.05$, an i.i.d.\ uniform design with $B=2\cdot10^5$ or $2\cdot10^6$, sup-norm neighbours with nested neighbour sets, evaluation grids with fixed absolute positions, the rank $\lceil(1-\alpha)k\rceil$, responses entering only through the Bernoulli indicators $\ind\{T_j\le c^\ast\}$, exact Poisson-binomial exceedance probabilities $p_g$, and $4000$ replications. Each configuration uses one draw of the design, and the replications are over the responses; the evaluation points lie in a box of sides $0.25$ (normal) and $0.5$ (along the face) next to $\nu^\ast$, and only cells with standardized drift at most $8$ enter the simulation and the exact $p_g$, the others having Gaussian exceedance probabilities below $10^{-15}$. The one-step bound in the proof of \cref{prop:face-exist} held for all of about $4\cdot10^6$ pairs of a cell and a number of neighbours (largest ratio of the two sides $0.909$); single steps at which the rank excess returns to zero changed $\log\lambda_B$ by at most $0.73$ at $B=2\cdot10^5$ and $0.46$ at $B=2\cdot10^6$, other steps by at most $0.044$ ($200\le k<3600$). The simulated probabilities of violation lay between the two bounds of \cref{prop:sandwich} up to Monte Carlo error (largest violation $0.0008$, against a standard error of $0.0012$). At relative spacings between $0.72$ and $1.46$, where $\sum_gp_g$ was between $0$ and $0.82$, the simulated probability of violation exceeded the lower bound $\prod_g(1-p_g)$ by at most $0.043$; at relative spacings $0.22$ and $0.15$, both with $B=2\cdot10^5$ and the same design and grid, it was $0.41$ against a lower bound of $0.023$, and $0.94$ against $0.77$. The pre-specified simulation of \cref{sec:exp-face}, with real responses, three budgets, two designs per budget and three grids sharing the responses, supersedes this exploratory evidence.

\paragraph{The curvature tree (exploratory).} A run of $\mathcal A^H$ and $\mathcal A^+$, not pre-specified, in $d=1$ with $\alpha=\beta=0.05$, $c_n=1$, $400$ replications at each budget $B=10^4,\dots,10^{12}$ and tight declarations, on $T\mid\nu\sim N(-a(\nu-\theta)^2,1)$. On peaks ($a\in\{1,4\}$, six configurations) the slope of the median accuracy for $B\ge10^6$ was $-0.471$ to $-0.493$ for $\mathcal A^H$ (theory $-1/2$) and $-0.388$ to $-0.394$ for $\mathcal A^+$ (theory $-2/5$); on the flat instance it was $-0.402$ and $-0.337$ (theory $-2/5$ and $-1/3$); and on the instance $T\mid\nu\sim N(-\nu,1)$, whose least favourable point is at the boundary with a non-zero derivative and which violates (SR), it was $-0.494$ and $-0.504$, as \cref{cor:Hd1} predicts. The curves are step-shaped because the depth is discrete, and $\mathcal A^H$ is not uniformly better: at $B=10^4$ its median accuracy on peaks is $1.45$ to $2.08$ times that of $\mathcal A^+$, and on the boundary instance $1.09$ to $4.99$ times at every budget. Over all budgets and configurations $\mathcal A^H$ violated the level in one of $28800$ runs; the largest violation rate of $\mathcal A^+$ in any cell was $7/400$.

The following two studies were part of \cref{sec:experiments} in earlier versions.

\subsection{The value of adaptivity}\label{sec:exp-sep}

\begin{figure}[t]
\centering
\includegraphics[width=\textwidth]{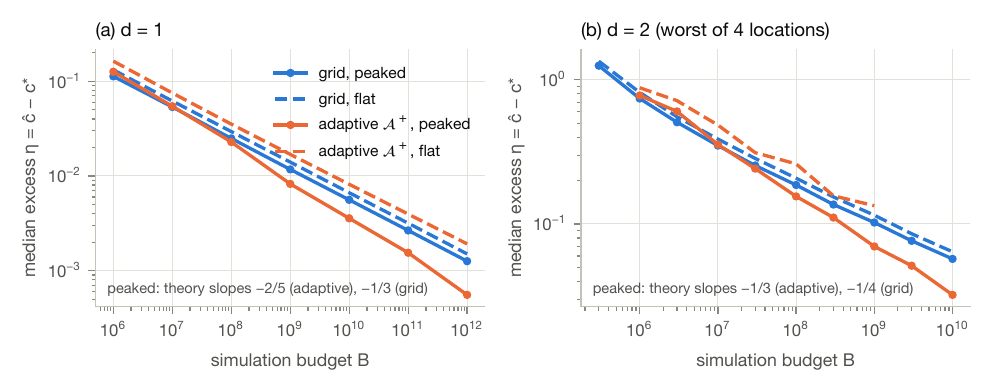}
\caption{Median excess $\eta=\chat-c^\ast$ of the non-adaptive grid and of $\mathcal A^+$ on peaked (solid) and flat (dashed) Gaussian instances. (a) $d=1$, $300$ replications per budget. (b) $d=2$, worst of four peak locations, $30$ replications each.}
\label{fig:sep}
\end{figure}

The non-adaptive comparison procedure partitions $\Nset$ into $G^d$ cubes, with $G$ of the order of $(L^2B/\log B)^{1/(d+2)}$, simulates $n=\lfloor B/G^d\rfloor$ times at each centre, and outputs the largest over the cells of the $m$-th order statistic, with $m$ the smallest integer for which a binomial tail with success probability $1-\alpha+L/(2G)$ is at most $\beta$; it is honest over $\Pcl^{\mathrm{loc}}(L,1/(2G))$ by the single-cell argument of \cref{thm:AC1}. \Cref{fig:sep} shows the median accuracy of this grid procedure and of $\mathcal A^+$ on the Gaussian family of \cref{sec:na} with a quadratic peak, and on a flat instance, with exact Beta sampling of order statistics. In $d=1$ ($L=0.8$, $10^6\le B\le10^{12}$, $300$ replications), the slopes for $B\ge10^7$ are $-0.395$ for $\mathcal A^+$ and $-0.325$ for the grid on the peaked instance, against $-2/5$ and $-1/3$ predicted, and $-0.318$ and $-0.323$ on the flat instance. $\mathcal A^+$ overtakes the grid between $10^7$ and $10^8$ calls (the ratio of the median accuracies is $1.02$ at $10^7$ and $0.92$ at $10^8$), and the ratio is $0.44$ at $10^{12}$. In $d=2$ (a separate run; $L=1.6$; worst of four peak locations, $30$ replications each, so that the curves are noisy and the slopes are indicative only), the peaked slopes for $B\ge10^6$ are $-0.350$ and $-0.275$ against $-1/3$ and $-1/4$, the crossover is between $10^7$ and $3\cdot10^7$, and at $10^{10}$ the ratio is $0.56$; on the flat instance $\mathcal A^+$ stays within a constant factor ($1.16$ at $10^9$) of the grid. The crossover budgets reflect the large constants of \cref{thm:UB}; the theorems are statements about rates.

\subsection{The bias-aware rank: exact computations}\label{sec:exp-bias}

For grid designs the probability of violation and the distribution of $\chat$ can be computed exactly, as products of binomial tails over independent cells. We use two one-dimensional families in the same declared class: an interior peak, $T\mid\nu\sim N(-a(\nu-\nu_0)^2,1)$ with an unknown $\nu_0\in[0.3,0.7]$, and a boundary family, $T\mid\nu\sim N(-\sigma\nu,1)$ or $N(-\sigma(1-\nu),1)$, whose slope attains the declared $L$; $a\in\{1,4\}$, $\alpha=\beta=0.05$, and the declaration $(L,H)$ is the tight one for the interior family, for which $H$ equals the true curvature. For each budget the number of cells minimizes the worst median accuracy over $\nu_0$ (\cref{app:nonadaptive}).
\begin{itemize}
\item \emph{Rates.} For $B\ge10^5$ the worst median accuracy decays with slope $-0.317$ for the first-order rank correction and $-0.412$ to $-0.415$ for the bias-aware rank, against $-1/3$ and $-2/5$; at $B=10^8$ the bias-aware rank is about four times more accurate ($0.0023$ against $0.0092$ for $a=1$).
\item \emph{Honesty and tightness.} On the interior family, for $10^4\le B\le10^8$ (half-decade grid, $a\in\{1,4\}$), the largest violation probability over the family is $0.0015$--$0.0043$ for the bias-aware rank and $0.34$--$0.51$ for the naive rank. On the boundary family, where the slope attains the declared $L$, its violation probability is $0.044$--$0.050$ for $B\ge10^5$: the first-order term of the rule at the boundary is tight.
\item \emph{One window suffices.} With the bias-aware rank, essentially one cell competes for the maximum (an effective number of competing cells of $1.01$--$2.17$, not growing with $B$), whereas with the first-order correction the number of competing cells grows like a small power of $B$; this is the finite-budget counterpart of the missing $\sqrt{\log\log(1/\beta)}$ factor in \cref{cor:B4}.
\end{itemize}

\section{Protocol of the frozen test}\label{app:protocol}

\paragraph{Order of operations.}
(1) The statistic was trained (seed fixed in advance), the truth and all limit predictions were computed from closed forms and simulations of the limit fields, and a reproduction run regenerated them byte for byte. (2) The design document, the reading rules, the code, the trained weights, the truth, the predictions and the environment were frozen in a manifest of SHA-256 hashes; the hash of the manifest itself was recorded. No calibration response of the main run had been generated or seen. (3) The main run was executed with fixed seeds in six single-threaded processes; a run manifest recorded the hashes of the outputs, and the freeze manifest was checked again. (4) The summary script checked the run manifest and applied the frozen reading rules. Before freezing, two deterministic parts of an earlier version of the code (the honesty checks of the bias-aware rank and an exploratory misspecification study) and a semi-analytic finite-budget estimate that uses no calibration responses had been run as checks; the tolerance for the mean excess was widened from $0.06$ to $0.08$ on the basis of the estimate. Both are disclosed in the design document and do not enter the tests of \cref{sec:exp-frozen}.

\paragraph{Model and truth.}
With the learned weights $w_0=-0.294698$, $w_1=0.899805$, $w_2=-0.435272$ and $\widehat v=0.133225$, $\widehat m-\mu_0\sim N(\delta(\nu),\sigma_m^2)$ with $\delta(\nu)=d_0+(w_1+w_2)\sin(\pi\nu)$ and $\sigma_m^2=(w_1^2+w_2^2)/10$, and for $t\ge0$, $F_\nu(t)=\Phi((R-\delta)/\sigma_m)-\Phi((-R-\delta)/\sigma_m)$ with $R=\sqrt{t\widehat v}$. For fixed $t>0$, $\partial F/\partial\delta=(\varphi(b)-\varphi(a))/\sigma_m$ with $a=(R-\delta)/\sigma_m$, $b=(-R-\delta)/\sigma_m$ and $b^2-a^2=4R\delta/\sigma_m^2$, so $F$ is even in $\delta$ and strictly decreasing in $|\delta|$. Since $w_1+w_2>0$ and $\delta(\nu)\in[\delta(0),\delta(\frac12)]=[-0.1945,0.2700]$ with $|\delta(0)|<\delta(\frac12)$, $F_\nu(t)$ has its unique minimum over $\nu$ at $\frac12$ for every $t$; so $\Smax(c)=1-F_{1/2}(c)$, $\nu^\ast=\frac12$, and $\{\Smax(\chat)>\alpha\}=\{\chat<c^\ast\}$ exactly. Truth: $c^\ast=4.6982911142$, $A=1.46590317$, $f^\ast=0.02767884$, $\Delta(0)=\Delta(1)=0.019552$; the gap is not monotone in $|\nu-\nu^\ast|$, but its only zero is $\frac12$ and it is bounded away from zero away from $\frac12$, as (A2) requires.

\paragraph{Configurations and predictions.}
Evaluation points form the fixed grid $\{(j+\frac12)h\}\cap[0,1]$ with $h=sr$, so the offset $U_B=(\frac12-\nu^\ast/h)\bmod1$ varies with $B$; each configuration's prediction uses its own $U$. Nearest neighbours use the sup norm and rank $\lceil0.95k\rceil$ with $k$ a multiple of $20$; the Epanechnikov-weighted quantile and Epanechnikov local linear quantile regression (maximized over $X_0=[0.1,0.9]$) use the bandwidth that gives the target $\Lambda'$. Limit fields are truncated at $|u|\le15$. $28$ configurations in total; those restricted to $X_0$ share the predictions of the unrestricted ones because $X_0$ only removes cells with $|u|\gtrsim6$, where $\Lambda'b(u)\gg1$.

\paragraph{Reading rules (frozen).}
\begin{itemize}
\item Point predictions (each $k$-NN and kernel-weighted configuration): consistent if the absolute difference between the observed and the predicted value is within the tolerance, which for violation rates is $2\sqrt{p(1-p)/1000}+0.03+2\,\mathrm{se}_{\lim}$ and for the mean excess $2\,\mathrm{se}_{\mathrm{obs}}+0.08+2\,\mathrm{se}_{\lim}$; the margins $0.03$ and $0.08$ allow for finite-$\kappa$ corrections. Local linear: violation rates by the same rule, mean excess reported only.
\item Ordering (descriptive): violation rates non-decreasing in $\Lambda'$ up to two paired standard errors.
\item Sign change: at each $B$, mean excess negative at $\Lambda'=0.75$, positive at $\Lambda'=1.5$, with paired difference above two standard errors.
\item Kernel dependence: at the oracle bandwidths, the differences (Epanechnikov minus nearest neighbours) of violation rates and of mean excess are positive and within $2\,\mathrm{se}_{\mathrm{paired}}+0.03$ (rates) and $+0.08$ (excess) of their predictions.
\item Local linear versus kernel-weighted quantile (same kernel, $X_0$): $|$difference of violation rates$|\le2\,\mathrm{se}_{\mathrm{paired}}+0.03$; difference of mean excess reported only.
\item Isolated inconsistencies are read as evidence against the limit only if the same configuration is inconsistent in the same direction at both budgets without shrinking, or several configurations are inconsistent in the same direction.
\item All configurations are reported; no configuration or rule was changed after freezing.
\end{itemize}

\paragraph{Results not in \cref{sec:exp-frozen}.}
All $52$ point checks were consistent ($44$ distinct ones, \cref{sec:exp-frozen}); the largest standardized residual of a mean excess was $+3.60$ (nearest neighbours, $\Lambda'=0.1$, $B=10^5$), within its tolerance, and the differences of the mean excess between the kernels deviated from their predictions by $-0.039$ and $-0.017$, shrinking with $\kappa$. The differences of mean excess between local linear regression and the kernel-weighted quantile were $-0.031\pm0.003$ and $-0.027\pm0.003$ at $B=10^5$ and $-0.009\pm0.002$ and $-0.013\pm0.002$ at $B=10^6$, with paired correlations $0.994$--$0.998$; they shrink by a factor $0.30$--$0.48$, faster than $\kappa^{-1/4}$ ($0.63$) and close to $\kappa^{-1/2}$ ($0.40$).

\paragraph{Confirmation run.}
Pre-specified before it was generated: the same frozen code and predictions, a new master seed, $B=10^6$, $2000$ replications, the ten distinct nearest-neighbour and kernel-weighted configurations, and the statistic $\mathrm{CE}:=$ mean over replications of the average over configurations of (violation indicator $-$ predicted probability), with standard error from the replication-level averages, so that the correlation between configurations is accounted for. Rule: if the $95\%$ interval contains zero, the common excess seen in the main run is reported as a chance fluctuation; if it lies above zero, the excess is reported as systematic without a mechanism; if below, both runs are reported side by side. Result: $\mathrm{CE}=-0.0017\pm0.0082$, interval $[-0.0177,0.0143]$; five independent segments $-0.006$, $-0.005$, $+0.007$, $+0.005$, $-0.009$; mean standardized excess $-0.002\pm0.020$. The fixed-effect combination with the main run, $+0.008\pm0.007$, is descriptive only, because the main-run value was selected after seeing the data.

\section{Protocol of the pre-specified simulation on a face}\label{app:protocol-face}

\paragraph{Order of operations.}
(1) A scouting design, separate from the designs of the run, fixed for each $(B,s_0)$ the number of neighbours $k_{\mathrm{ref}}$ with $\lambda_B(k_{\mathrm{ref}})\approx e^{-\gamma}$ and a box of evaluation points around $\nu^\ast$, whose boundary cells have standardized drift above $12$ at every number of neighbours; this uses no responses. (2) For the six designs of the run the predictions of \cref{sec:exp-face} were computed, together with upper bounds, by Bernstein and Chernoff inequalities, on the exceedance probabilities of the cells in the box with standardized drift above $10$ and of the cells outside the box; only the cells with standardized drift at most $10$ enter the simulation, and those with drift at most $7$ the Gaussian approximations. (3) A smoke run on a separate design and with a separate seed checked, in its first replications, that these cells give the same $\chat$ as all cells of the box. (4) The design document, the code, the predictions and the environment were frozen in a manifest of SHA-256 hashes; the hash of the design document was recorded before any response, including those of the smoke run, was generated, and the hash of the manifest before the main run. (5) The main run used $24$ single-threaded processes; a run manifest recorded the hashes of the outputs, the freeze manifest was checked again, and the summary script checked the run manifest.

\paragraph{Reading rules (frozen).}
With $\hat P$ the simulated probability of violation, $\mathrm{se}:=(\max(\hat P(1-\hat P),1/2000)/2000)^{1/2}$, and $L:=\prod_g(1-p_g)$, $U:=\prod_{g\in I}(1-p_g)$ for a greedily chosen set $I$ of cells with pairwise disjoint windows:
\begin{itemize}
\item (R0) completeness: all replications present, all box checks passed, and the upper bound for the omitted cells at most $10^{-6}$.
\item (R1) \cref{prop:sandwich}: $L-3\,\mathrm{se}-(\text{bound of R0})\le\hat P\le U+3\,\mathrm{se}$ in every configuration; a failure is treated as a coding error.
\item (R2) Poisson regime on coarse grids ($s_0=1$): $|\hat P-L|\le0.05+2\,\mathrm{se}$ in every configuration.
\item (R3) Gaussian approximation: $|\hat P-P_{GC}|\le0.03+2(\mathrm{se}^2+\mathrm{se}_{GC}^2)^{1/2}$ in every configuration, $\mathrm{se}_{GC}$ being the Monte Carlo error of $P_{GC}$ ($10^5$ Gaussian draws); $P_G$ reported only.
\item (R4) trend in $B$: for each $s_0$, the mean $\bar E(B)$ of $\hat P-L$ over the $k$ with $0.05\le L\le0.95$, averaged over the two designs, with standard errors over replications, which account for the correlation between numbers of neighbours; the set of $k$ depends only on the predictions; $D:=\bar E(2\cdot10^7)-\bar E(2\cdot10^5)$ is read as a decrease, no detected change or an increase according to whether its $95\%$ interval lies below, contains or lies above zero.
\item (R5) thresholds, descriptive, without a pass criterion: $k_{\mathrm{PAC}}$, where $\hat P$ first reaches $0.05$, and $k_{\mathrm{marg}}$, where the mean size excess first reaches $0$, both by linear interpolation in $\log k$, with bootstrap standard errors over the responses.
\item All configurations are reported; no configuration or rule was changed after freezing.
\end{itemize}

\paragraph{Results by rule.}
(R0) failed in part: all $12000$ replications were present and all box checks passed, but for $B=2\cdot10^5$ the bound for the omitted cells exceeded $10^{-6}$ at the two smallest numbers of neighbours of every configuration, with $1.1\cdot10^{-5}$ to $5.8\cdot10^{-5}$ at the smallest and $1.6\cdot10^{-6}$ to $1.8\cdot10^{-5}$ at the second smallest; it was at most $6.6\cdot10^{-7}$ at the other numbers of neighbours for $B=2\cdot10^5$ and at most $3.2\cdot10^{-7}$ for $B\ge2\cdot10^6$; omitting cells can only raise $\hat P$, so the true probability lies in $[\hat P-\text{bound},\hat P]$. The summary script did not implement (R0); it was checked after the run by a separate script, which is not in the manifest, and the derived numbers of \cref{sec:exp-face} were computed from the summary output by another script outside the manifest. Both scripts and their outputs are recorded with SHA-256 hashes in a post-run manifest, whose own hash begins \texttt{895db50a}. (R1) held in all $216$ configurations, (R2) in all $72$ (largest $|\hat P-L|$ at most $0.025$), and (R3) in all $216$ (largest $|\hat P-P_{GC}|$ at most $0.029$; largest $|\hat P-P_G|$ at most $0.103$). (R4): $D=-0.006\pm0.006$ for $s_0=1$ (no change detected), $-0.014\pm0.006$ for $s_0=0.5$ (decrease) and $+0.013\pm0.007$ for $s_0=0.25$ (no change detected); the three decisions are not corrected for multiplicity. (R5) is in \cref{tab:e8}; the bootstrap does not include the variation between designs, and the two designs of a budget differed in $\hat P$ by at most $0.055$, $0.044$ and $0.014$ at $B=2\cdot10^5$, $2\cdot10^6$ and $2\cdot10^7$.

\section{Protocol of the LF2I benchmark}\label{app:protocol-lf2i}

\paragraph{Order of operations.}
Before any calibration response: the source code of \texttt{lf2i} 0.3.1 was read (simulator \texttt{OnOff} and quantile regression; the package itself was not run; its regressor and search, which are those of scikit-learn, were called directly with the settings of the package); the oracle quantities were computed from exact Poisson probabilities on an $801$-point grid in $\nu$ (truncation mass below $10^{-13}$; the curvature of $\nu\mapsto F_\nu(t)$ by exact differentiation of the Poisson weights); a scouting script and two timing prototypes with separate seeds were run, the latter printing a few single critical values; and the SHA-256 hash of the design document was recorded. A smoke run with a separate seed showed that at $\mu_0=1$ the curvature tree cannot complete its first depth with $10^5$ calls; the design was amended before freezing, adding $B=10^6$ for the tree, changing the number of replications of A0, and stating that an infinite output is counted as no violation in (R3); the amendment is recorded in the design document, and the hashes of the two versions begin \texttt{b67e9dde} and \texttt{457ad438}. The code, the oracle quantities, the smoke outputs, the amended design and the environment were then frozen in a manifest whose hash was recorded; the main run used single-threaded processes in a separate environment with scikit-learn 1.9.1; a run manifest recorded the hashes of the outputs, and the summary script checked it. The freeze manifest and the run manifest have hashes beginning \texttt{be42647f} and \texttt{8f595cfa}; the derived numbers were computed after the run by a script outside the manifest.

\paragraph{Reading rules (frozen).}
A calibration violates the level if $\max_\nu\Prob_{\mu_0,\nu}(T>\chat)>\alpha$, computed exactly; an infinite output does not violate. (R0) completeness: all replications present and truncation mass at most $10^{-10}$. (R1) for A0--A3, configurations with $\hat V-2\,\mathrm{se}>0.05$ are listed. (R2) monotonicity of $\hat V$ in the smoothing parameter within A1--A3 and within the nearest-neighbour calibrations, up to two paired standard errors; descriptive. (R3) for the curvature tree, $\hat V\le0.05+2\,\mathrm{se}$ in every configuration; a failure is treated as a coding error. (R4) medians of $\chat-c^\ast$, average size excess and the tuning chosen by cross-validation, reported.

\paragraph{Results by rule.}
(R0) held. (R1): all $22$ configurations. (R2): monotone in $8$ of $12$; the four exceptions are A1--A3 at $B\le10^4$, where leaves of size $B/100$ gave the lowest probability. (R3) held in all $8$ configurations, with no violation in any run. The cross-validation of A0 chose depth one or three in most replications. The rules do not mention ties: a critical value equal to $c^\ast$, which nearest neighbours can return because their output is a sample value, was counted as no violation, in agreement with \cref{lem:pac}; all probabilities were computed from one table of the values of $T$.

\end{document}